\documentclass[format=acmsmall, review=false]{acmart}
\usepackage{acm-ec-26}
\setcitestyle{acmnumeric}

\usepackage[utf8]{inputenc}
\usepackage{nicefrac}
\usepackage{enumitem}
\usepackage{wrapfig}
\usepackage{array}

\AtEndPreamble{\theoremstyle{acmdefinition}\newtheorem{remark}[theorem]{Remark}}
\DeclareMathOperator{\dom}{dom}
\DeclareMathOperator*{\argmin}{arg\,min}
\newcommand{\RR}{\mathbb{R}}
\newcommand{\NN}{\mathbb{N}}
\newcommand{\I}{\mathcal{I}}
\newcommand{\LL}{\mathcal{L}}
\newcommand{\KL}{\mathrm{KL}}
\newcommand{\proj}{\operatorname{proj}_{\mathcal{B}}}
\DeclareMathOperator{\eqgap}{eqgap}
\newcommand{\nnz}{\mathrm{nnz}}

\providecommand{\expnum}[1]{\ifcsname expnum@#1\endcsname\csname expnum@#1\endcsname\else\textbf{??#1??}\fi}
\expandafter\def\csname expnum@datasets.netherlands-amsterdam-252.cap-ratio\endcsname{3.7}
\expandafter\def\csname expnum@datasets.netherlands-amsterdam-252.distinct-ballots\endcsname{8{,}244}
\expandafter\def\csname expnum@datasets.netherlands-amsterdam-252.failing-percent\endcsname{36}
\expandafter\def\csname expnum@datasets.netherlands-amsterdam-252.m\endcsname{85}
\expandafter\def\csname expnum@datasets.netherlands-amsterdam-252.n\endcsname{8{,}520}
\expandafter\def\csname expnum@datasets.netherlands-amsterdam-252.nnz\endcsname{154{,}755}
\expandafter\def\csname expnum@datasets.netherlands-amsterdam-621.cap-ratio\endcsname{3.1}
\expandafter\def\csname expnum@datasets.netherlands-amsterdam-621.distinct-ballots\endcsname{9{,}750}
\expandafter\def\csname expnum@datasets.netherlands-amsterdam-621.failing-percent\endcsname{47}
\expandafter\def\csname expnum@datasets.netherlands-amsterdam-621.m\endcsname{60}
\expandafter\def\csname expnum@datasets.netherlands-amsterdam-621.n\endcsname{10{,}081}
\expandafter\def\csname expnum@datasets.netherlands-amsterdam-621.nnz\endcsname{180{,}141}
\expandafter\def\csname expnum@datasets.poland-warszawa-2020-praga-poludnie.cap-ratio\endcsname{5.3}
\expandafter\def\csname expnum@datasets.poland-warszawa-2020-praga-poludnie.distinct-ballots\endcsname{11{,}426}
\expandafter\def\csname expnum@datasets.poland-warszawa-2020-praga-poludnie.failing-percent\endcsname{65}
\expandafter\def\csname expnum@datasets.poland-warszawa-2020-praga-poludnie.m\endcsname{134}
\expandafter\def\csname expnum@datasets.poland-warszawa-2020-praga-poludnie.n\endcsname{14{,}897}
\expandafter\def\csname expnum@datasets.poland-warszawa-2020-praga-poludnie.nnz\endcsname{136{,}254}
\expandafter\def\csname expnum@datasets.poland-warszawa-2020-ursynow.cap-ratio\endcsname{5.1}
\expandafter\def\csname expnum@datasets.poland-warszawa-2020-ursynow.distinct-ballots\endcsname{8{,}781}
\expandafter\def\csname expnum@datasets.poland-warszawa-2020-ursynow.failing-percent\endcsname{69}
\expandafter\def\csname expnum@datasets.poland-warszawa-2020-ursynow.m\endcsname{121}
\expandafter\def\csname expnum@datasets.poland-warszawa-2020-ursynow.n\endcsname{10{,}105}
\expandafter\def\csname expnum@datasets.poland-warszawa-2020-ursynow.nnz\endcsname{114{,}796}
\expandafter\def\csname expnum@datasets.poland-warszawa-2021-bielany.cap-ratio\endcsname{4.0}
\expandafter\def\csname expnum@datasets.poland-warszawa-2021-bielany.distinct-ballots\endcsname{6{,}498}
\expandafter\def\csname expnum@datasets.poland-warszawa-2021-bielany.failing-percent\endcsname{84}
\expandafter\def\csname expnum@datasets.poland-warszawa-2021-bielany.m\endcsname{132}
\expandafter\def\csname expnum@datasets.poland-warszawa-2021-bielany.n\endcsname{8{,}172}
\expandafter\def\csname expnum@datasets.poland-warszawa-2021-bielany.nnz\endcsname{85{,}523}
\expandafter\def\csname expnum@datasets.poland-warszawa-2022-ursynow.cap-ratio\endcsname{4.5}
\expandafter\def\csname expnum@datasets.poland-warszawa-2022-ursynow.distinct-ballots\endcsname{5{,}759}
\expandafter\def\csname expnum@datasets.poland-warszawa-2022-ursynow.failing-percent\endcsname{64}
\expandafter\def\csname expnum@datasets.poland-warszawa-2022-ursynow.m\endcsname{107}
\expandafter\def\csname expnum@datasets.poland-warszawa-2022-ursynow.n\endcsname{6{,}672}
\expandafter\def\csname expnum@datasets.poland-warszawa-2022-ursynow.nnz\endcsname{77{,}302}
\expandafter\def\csname expnum@datasets.poland-warszawa-2023-praga-polnoc.cap-ratio\endcsname{6.2}
\expandafter\def\csname expnum@datasets.poland-warszawa-2023-praga-polnoc.distinct-ballots\endcsname{2{,}503}
\expandafter\def\csname expnum@datasets.poland-warszawa-2023-praga-polnoc.failing-percent\endcsname{29}
\expandafter\def\csname expnum@datasets.poland-warszawa-2023-praga-polnoc.m\endcsname{91}
\expandafter\def\csname expnum@datasets.poland-warszawa-2023-praga-polnoc.n\endcsname{2{,}818}
\expandafter\def\csname expnum@datasets.poland-warszawa-2023-praga-polnoc.nnz\endcsname{32{,}433}
\expandafter\def\csname expnum@datasets.poland-warszawa-2023.cap-ratio\endcsname{5.8}
\expandafter\def\csname expnum@datasets.poland-warszawa-2023.distinct-ballots\endcsname{68{,}844}
\expandafter\def\csname expnum@datasets.poland-warszawa-2023.failing-percent\endcsname{55}
\expandafter\def\csname expnum@datasets.poland-warszawa-2023.m\endcsname{138}
\expandafter\def\csname expnum@datasets.poland-warszawa-2023.n\endcsname{78{,}904}
\expandafter\def\csname expnum@datasets.poland-warszawa-2023.nnz\endcsname{648{,}967}
\expandafter\def\csname expnum@datasets.poland-warszawa-2024-bielany.cap-ratio\endcsname{5.9}
\expandafter\def\csname expnum@datasets.poland-warszawa-2024-bielany.distinct-ballots\endcsname{4{,}921}
\expandafter\def\csname expnum@datasets.poland-warszawa-2024-bielany.failing-percent\endcsname{27}
\expandafter\def\csname expnum@datasets.poland-warszawa-2024-bielany.m\endcsname{100}
\expandafter\def\csname expnum@datasets.poland-warszawa-2024-bielany.n\endcsname{5{,}501}
\expandafter\def\csname expnum@datasets.poland-warszawa-2024-bielany.nnz\endcsname{63{,}803}
\expandafter\def\csname expnum@datasets.poland-wrocaw-2015-150-500.cap-ratio\endcsname{11.1}
\expandafter\def\csname expnum@datasets.poland-wrocaw-2015-150-500.distinct-ballots\endcsname{197}
\expandafter\def\csname expnum@datasets.poland-wrocaw-2015-150-500.failing-percent\endcsname{22}
\expandafter\def\csname expnum@datasets.poland-wrocaw-2015-150-500.m\endcsname{197}
\expandafter\def\csname expnum@datasets.poland-wrocaw-2015-150-500.n\endcsname{131{,}778}
\expandafter\def\csname expnum@datasets.poland-wrocaw-2015-150-500.nnz\endcsname{131{,}778}
\expandafter\def\csname expnum@frank-wolfe.approval.budget\endcsname{30}
\expandafter\def\csname expnum@frank-wolfe.approval.final-cert\endcsname{0.12}
\expandafter\def\csname expnum@frank-wolfe.approval.final-gap\endcsname{$7.2\times10^{-3}$}
\expandafter\def\csname expnum@frank-wolfe.approval.iterations\endcsname{70}
\expandafter\def\csname expnum@frank-wolfe.approval.md-gap-same-steps\endcsname{$2.6\times10^{-4}$}
\expandafter\def\csname expnum@frank-wolfe.approval.md-time-to-fw-gap\endcsname{0.0069}
\expandafter\def\csname expnum@frank-wolfe.approval.s-per-iteration\endcsname{0.43}
\expandafter\def\csname expnum@frank-wolfe.dense.budget\endcsname{170}
\expandafter\def\csname expnum@frank-wolfe.dense.final-cert\endcsname{0.30}
\expandafter\def\csname expnum@frank-wolfe.dense.final-gap\endcsname{$6.5\times10^{-1}$}
\expandafter\def\csname expnum@frank-wolfe.dense.iterations\endcsname{50}
\expandafter\def\csname expnum@frank-wolfe.dense.md-gap-same-steps\endcsname{$1.1\times10^{-3}$}
\expandafter\def\csname expnum@frank-wolfe.dense.md-time-to-fw-gap\endcsname{0.0027}
\expandafter\def\csname expnum@frank-wolfe.dense.s-per-iteration\endcsname{3.4}
\expandafter\def\csname expnum@frank-wolfe.sparse.budget\endcsname{30}
\expandafter\def\csname expnum@frank-wolfe.sparse.final-cert\endcsname{0.13}
\expandafter\def\csname expnum@frank-wolfe.sparse.final-gap\endcsname{$9.1\times10^{-3}$}
\expandafter\def\csname expnum@frank-wolfe.sparse.iterations\endcsname{62}
\expandafter\def\csname expnum@frank-wolfe.sparse.md-gap-same-steps\endcsname{$2.3\times10^{-4}$}
\expandafter\def\csname expnum@frank-wolfe.sparse.md-time-to-fw-gap\endcsname{0.0070}
\expandafter\def\csname expnum@frank-wolfe.sparse.s-per-iteration\endcsname{0.49}
\expandafter\def\csname expnum@large-scale.admm.approval-cert-1e-6\endcsname{26}
\expandafter\def\csname expnum@large-scale.admm.approval-final-gap\endcsname{$7.4\times10^{-13}$}
\expandafter\def\csname expnum@large-scale.admm.approval-gap-1e-6\endcsname{9.1}
\expandafter\def\csname expnum@large-scale.admm.dense-cert-1e-6\endcsname{$\infty$}
\expandafter\def\csname expnum@large-scale.admm.dense-cert-1e-6-reached\endcsname{0/20}
\expandafter\def\csname expnum@large-scale.admm.dense-final-gap\endcsname{$9.0\times10^{-6}$}
\expandafter\def\csname expnum@large-scale.admm.dense-gap-1e-6\endcsname{$\infty$}
\expandafter\def\csname expnum@large-scale.admm.dense-gap-1e-6-reached\endcsname{0/20}
\expandafter\def\csname expnum@large-scale.admm.sparse-cert-1e-6\endcsname{26}
\expandafter\def\csname expnum@large-scale.admm.sparse-final-gap\endcsname{$6.8\times10^{-13}$}
\expandafter\def\csname expnum@large-scale.admm.sparse-gap-1e-6\endcsname{9.2}
\expandafter\def\csname expnum@large-scale.badmm.approval-cert-1e-6\endcsname{$\infty$}
\expandafter\def\csname expnum@large-scale.badmm.approval-cert-1e-6-reached\endcsname{0/20}
\expandafter\def\csname expnum@large-scale.badmm.approval-final-gap\endcsname{$2.6\times10^{-3}$}
\expandafter\def\csname expnum@large-scale.badmm.approval-gap-1e-6\endcsname{$\infty$}
\expandafter\def\csname expnum@large-scale.badmm.approval-gap-1e-6-reached\endcsname{0/20}
\expandafter\def\csname expnum@large-scale.badmm.dense-cert-1e-6\endcsname{$\infty$}
\expandafter\def\csname expnum@large-scale.badmm.dense-cert-1e-6-reached\endcsname{0/20}
\expandafter\def\csname expnum@large-scale.badmm.dense-final-gap\endcsname{$3.7\times10^{-4}$}
\expandafter\def\csname expnum@large-scale.badmm.dense-gap-1e-6\endcsname{$\infty$}
\expandafter\def\csname expnum@large-scale.badmm.dense-gap-1e-6-reached\endcsname{0/20}
\expandafter\def\csname expnum@large-scale.badmm.sparse-cert-1e-6\endcsname{$\infty$}
\expandafter\def\csname expnum@large-scale.badmm.sparse-cert-1e-6-reached\endcsname{0/20}
\expandafter\def\csname expnum@large-scale.badmm.sparse-final-gap\endcsname{$4.0\times10^{-3}$}
\expandafter\def\csname expnum@large-scale.badmm.sparse-gap-1e-6\endcsname{$\infty$}
\expandafter\def\csname expnum@large-scale.badmm.sparse-gap-1e-6-reached\endcsname{0/20}
\expandafter\def\csname expnum@large-scale.lbadmm.approval-cert-1e-6\endcsname{30}
\expandafter\def\csname expnum@large-scale.lbadmm.approval-final-gap\endcsname{$7.8\times10^{-12}$}
\expandafter\def\csname expnum@large-scale.lbadmm.approval-gap-1e-6\endcsname{6.9}
\expandafter\def\csname expnum@large-scale.lbadmm.dense-cert-1e-6\endcsname{$\infty$}
\expandafter\def\csname expnum@large-scale.lbadmm.dense-cert-1e-6-reached\endcsname{0/20}
\expandafter\def\csname expnum@large-scale.lbadmm.dense-final-gap\endcsname{$8.0\times10^{-5}$}
\expandafter\def\csname expnum@large-scale.lbadmm.dense-gap-1e-6\endcsname{$\infty$}
\expandafter\def\csname expnum@large-scale.lbadmm.dense-gap-1e-6-reached\endcsname{0/20}
\expandafter\def\csname expnum@large-scale.lbadmm.sparse-cert-1e-6\endcsname{30}
\expandafter\def\csname expnum@large-scale.lbadmm.sparse-final-gap\endcsname{$1.5\times10^{-13}$}
\expandafter\def\csname expnum@large-scale.lbadmm.sparse-gap-1e-6\endcsname{6.1}
\expandafter\def\csname expnum@large-scale.md-newton.approval-cert-1e-6\endcsname{1.8}
\expandafter\def\csname expnum@large-scale.md-newton.approval-final-gap\endcsname{$2.0\times10^{-14}$}
\expandafter\def\csname expnum@large-scale.md-newton.approval-gap-1e-6\endcsname{1.8}
\expandafter\def\csname expnum@large-scale.md-newton.dense-cert-1e-6\endcsname{1.5}
\expandafter\def\csname expnum@large-scale.md-newton.dense-final-gap\endcsname{$4.3\times10^{-14}$}
\expandafter\def\csname expnum@large-scale.md-newton.dense-gap-1e-6\endcsname{1.5}
\expandafter\def\csname expnum@large-scale.md-newton.sparse-cert-1e-6\endcsname{1.8}
\expandafter\def\csname expnum@large-scale.md-newton.sparse-final-gap\endcsname{$2.2\times10^{-14}$}
\expandafter\def\csname expnum@large-scale.md-newton.sparse-gap-1e-6\endcsname{1.8}
\expandafter\def\csname expnum@large-scale.md-scaling-1-round.approval-cert-1e-6\endcsname{14}
\expandafter\def\csname expnum@large-scale.md-scaling-1-round.approval-final-gap\endcsname{$1.0\times10^{-14}$}
\expandafter\def\csname expnum@large-scale.md-scaling-1-round.approval-gap-1e-6\endcsname{2.6}
\expandafter\def\csname expnum@large-scale.md-scaling-1-round.dense-cert-1e-6\endcsname{$\infty$}
\expandafter\def\csname expnum@large-scale.md-scaling-1-round.dense-cert-1e-6-reached\endcsname{0/20}
\expandafter\def\csname expnum@large-scale.md-scaling-1-round.dense-final-gap\endcsname{$1.1\times10^{-5}$}
\expandafter\def\csname expnum@large-scale.md-scaling-1-round.dense-gap-1e-6\endcsname{$\infty$}
\expandafter\def\csname expnum@large-scale.md-scaling-1-round.dense-gap-1e-6-reached\endcsname{0/20}
\expandafter\def\csname expnum@large-scale.md-scaling-1-round.sparse-cert-1e-6\endcsname{14}
\expandafter\def\csname expnum@large-scale.md-scaling-1-round.sparse-final-gap\endcsname{$1.0\times10^{-14}$}
\expandafter\def\csname expnum@large-scale.md-scaling-1-round.sparse-gap-1e-6\endcsname{2.0}
\expandafter\def\csname expnum@large-scale.md-scaling.approval-cert-1e-6\endcsname{14}
\expandafter\def\csname expnum@large-scale.md-scaling.approval-final-gap\endcsname{$1.0\times10^{-14}$}
\expandafter\def\csname expnum@large-scale.md-scaling.approval-gap-1e-6\endcsname{2.7}
\expandafter\def\csname expnum@large-scale.md-scaling.dense-cert-1e-6\endcsname{$\infty$}
\expandafter\def\csname expnum@large-scale.md-scaling.dense-cert-1e-6-reached\endcsname{0/20}
\expandafter\def\csname expnum@large-scale.md-scaling.dense-final-gap\endcsname{$1.1\times10^{-5}$}
\expandafter\def\csname expnum@large-scale.md-scaling.dense-gap-1e-6\endcsname{$\infty$}
\expandafter\def\csname expnum@large-scale.md-scaling.dense-gap-1e-6-reached\endcsname{0/20}
\expandafter\def\csname expnum@large-scale.md-scaling.sparse-cert-1e-6\endcsname{15}
\expandafter\def\csname expnum@large-scale.md-scaling.sparse-final-gap\endcsname{$1.0\times10^{-14}$}
\expandafter\def\csname expnum@large-scale.md-scaling.sparse-gap-1e-6\endcsname{2.4}
\expandafter\def\csname expnum@main-cert.admm.approval-1e-4\endcsname{0.074}
\expandafter\def\csname expnum@main-cert.admm.approval-1e-6\endcsname{0.074}
\expandafter\def\csname expnum@main-cert.admm.dense-1e-4\endcsname{1.4}
\expandafter\def\csname expnum@main-cert.admm.dense-1e-6\endcsname{2.3}
\expandafter\def\csname expnum@main-cert.admm.real-1e-4\endcsname{0.39}
\expandafter\def\csname expnum@main-cert.admm.real-1e-6\endcsname{0.50}
\expandafter\def\csname expnum@main-cert.admm.sparse-1e-4\endcsname{0.075}
\expandafter\def\csname expnum@main-cert.admm.sparse-1e-6\endcsname{0.075}
\expandafter\def\csname expnum@main-cert.badmm.approval-1e-4\endcsname{0.28}
\expandafter\def\csname expnum@main-cert.badmm.approval-1e-6\endcsname{0.70}
\expandafter\def\csname expnum@main-cert.badmm.dense-1e-4\endcsname{4.5}
\expandafter\def\csname expnum@main-cert.badmm.dense-1e-6\endcsname{7.2}
\expandafter\def\csname expnum@main-cert.badmm.real-1e-4\endcsname{7.2}
\expandafter\def\csname expnum@main-cert.badmm.real-1e-4-reached\endcsname{8/10}
\expandafter\def\csname expnum@main-cert.badmm.real-1e-6\endcsname{7.2}
\expandafter\def\csname expnum@main-cert.badmm.real-1e-6-reached\endcsname{8/10}
\expandafter\def\csname expnum@main-cert.badmm.sparse-1e-4\endcsname{0.89}
\expandafter\def\csname expnum@main-cert.badmm.sparse-1e-6\endcsname{1.7}
\expandafter\def\csname expnum@main-cert.frank-wolfe.approval-1e-4\endcsname{$\infty$}
\expandafter\def\csname expnum@main-cert.frank-wolfe.approval-1e-4-reached\endcsname{0/20}
\expandafter\def\csname expnum@main-cert.frank-wolfe.approval-1e-6\endcsname{$\infty$}
\expandafter\def\csname expnum@main-cert.frank-wolfe.approval-1e-6-reached\endcsname{0/20}
\expandafter\def\csname expnum@main-cert.frank-wolfe.dense-1e-4\endcsname{$\infty$}
\expandafter\def\csname expnum@main-cert.frank-wolfe.dense-1e-4-reached\endcsname{0/20}
\expandafter\def\csname expnum@main-cert.frank-wolfe.dense-1e-6\endcsname{$\infty$}
\expandafter\def\csname expnum@main-cert.frank-wolfe.dense-1e-6-reached\endcsname{0/20}
\expandafter\def\csname expnum@main-cert.frank-wolfe.sparse-1e-4\endcsname{$\infty$}
\expandafter\def\csname expnum@main-cert.frank-wolfe.sparse-1e-4-reached\endcsname{0/20}
\expandafter\def\csname expnum@main-cert.frank-wolfe.sparse-1e-6\endcsname{$\infty$}
\expandafter\def\csname expnum@main-cert.frank-wolfe.sparse-1e-6-reached\endcsname{0/20}
\expandafter\def\csname expnum@main-cert.lbadmm.approval-1e-4\endcsname{0.11}
\expandafter\def\csname expnum@main-cert.lbadmm.approval-1e-6\endcsname{0.71}
\expandafter\def\csname expnum@main-cert.lbadmm.dense-1e-4\endcsname{0.86}
\expandafter\def\csname expnum@main-cert.lbadmm.dense-1e-6\endcsname{14}
\expandafter\def\csname expnum@main-cert.lbadmm.real-1e-4\endcsname{0.21}
\expandafter\def\csname expnum@main-cert.lbadmm.real-1e-6\endcsname{0.85}
\expandafter\def\csname expnum@main-cert.lbadmm.real-1e-6-reached\endcsname{9/10}
\expandafter\def\csname expnum@main-cert.lbadmm.sparse-1e-4\endcsname{0.11}
\expandafter\def\csname expnum@main-cert.lbadmm.sparse-1e-6\endcsname{0.74}
\expandafter\def\csname expnum@main-cert.md-newton.approval-1e-4\endcsname{0.015}
\expandafter\def\csname expnum@main-cert.md-newton.approval-1e-6\endcsname{0.015}
\expandafter\def\csname expnum@main-cert.md-newton.dense-1e-4\endcsname{0.044}
\expandafter\def\csname expnum@main-cert.md-newton.dense-1e-6\endcsname{0.044}
\expandafter\def\csname expnum@main-cert.md-newton.real-1e-4\endcsname{0.014}
\expandafter\def\csname expnum@main-cert.md-newton.real-1e-6\endcsname{0.014}
\expandafter\def\csname expnum@main-cert.md-newton.sparse-1e-4\endcsname{0.015}
\expandafter\def\csname expnum@main-cert.md-newton.sparse-1e-6\endcsname{0.015}
\expandafter\def\csname expnum@main-cert.md-scaling-1-round.approval-1e-4\endcsname{0.035}
\expandafter\def\csname expnum@main-cert.md-scaling-1-round.approval-1e-6\endcsname{0.24}
\expandafter\def\csname expnum@main-cert.md-scaling-1-round.dense-1e-4\endcsname{0.11}
\expandafter\def\csname expnum@main-cert.md-scaling-1-round.dense-1e-6\endcsname{1.1}
\expandafter\def\csname expnum@main-cert.md-scaling-1-round.real-1e-4\endcsname{0.040}
\expandafter\def\csname expnum@main-cert.md-scaling-1-round.real-1e-6\endcsname{0.14}
\expandafter\def\csname expnum@main-cert.md-scaling-1-round.sparse-1e-4\endcsname{0.034}
\expandafter\def\csname expnum@main-cert.md-scaling-1-round.sparse-1e-6\endcsname{0.22}
\expandafter\def\csname expnum@main-cert.md-scaling.approval-1e-4\endcsname{0.037}
\expandafter\def\csname expnum@main-cert.md-scaling.approval-1e-6\endcsname{0.23}
\expandafter\def\csname expnum@main-cert.md-scaling.dense-1e-4\endcsname{0.11}
\expandafter\def\csname expnum@main-cert.md-scaling.dense-1e-6\endcsname{1.1}
\expandafter\def\csname expnum@main-cert.md-scaling.real-1e-4\endcsname{0.059}
\expandafter\def\csname expnum@main-cert.md-scaling.real-1e-6\endcsname{0.17}
\expandafter\def\csname expnum@main-cert.md-scaling.sparse-1e-4\endcsname{0.038}
\expandafter\def\csname expnum@main-cert.md-scaling.sparse-1e-6\endcsname{0.23}
\expandafter\def\csname expnum@main-cert.mosek.approval-1e-4\endcsname{7.9}
\expandafter\def\csname expnum@main-cert.mosek.approval-1e-6\endcsname{$\infty$}
\expandafter\def\csname expnum@main-cert.mosek.approval-1e-6-reached\endcsname{0/20}
\expandafter\def\csname expnum@main-cert.mosek.dense-1e-4\endcsname{87}
\expandafter\def\csname expnum@main-cert.mosek.dense-1e-4-reached\endcsname{16/20}
\expandafter\def\csname expnum@main-cert.mosek.dense-1e-6\endcsname{$\infty$}
\expandafter\def\csname expnum@main-cert.mosek.dense-1e-6-reached\endcsname{0/20}
\expandafter\def\csname expnum@main-cert.mosek.real-1e-4\endcsname{$\infty$}
\expandafter\def\csname expnum@main-cert.mosek.real-1e-4-reached\endcsname{1/10}
\expandafter\def\csname expnum@main-cert.mosek.real-1e-6\endcsname{$\infty$}
\expandafter\def\csname expnum@main-cert.mosek.real-1e-6-reached\endcsname{0/10}
\expandafter\def\csname expnum@main-cert.mosek.sparse-1e-4\endcsname{7.6}
\expandafter\def\csname expnum@main-cert.mosek.sparse-1e-4-reached\endcsname{19/20}
\expandafter\def\csname expnum@main-cert.mosek.sparse-1e-6\endcsname{$\infty$}
\expandafter\def\csname expnum@main-cert.mosek.sparse-1e-6-reached\endcsname{0/20}
\expandafter\def\csname expnum@main-gap.admm.approval-1e-4\endcsname{0.044}
\expandafter\def\csname expnum@main-gap.admm.approval-1e-6\endcsname{0.062}
\expandafter\def\csname expnum@main-gap.admm.dense-1e-4\endcsname{0.85}
\expandafter\def\csname expnum@main-gap.admm.dense-1e-6\endcsname{1.4}
\expandafter\def\csname expnum@main-gap.admm.real-1e-4\endcsname{0.14}
\expandafter\def\csname expnum@main-gap.admm.real-1e-6\endcsname{0.23}
\expandafter\def\csname expnum@main-gap.admm.sparse-1e-4\endcsname{0.045}
\expandafter\def\csname expnum@main-gap.admm.sparse-1e-6\endcsname{0.063}
\expandafter\def\csname expnum@main-gap.badmm.approval-1e-4\endcsname{0.12}
\expandafter\def\csname expnum@main-gap.badmm.approval-1e-6\endcsname{0.22}
\expandafter\def\csname expnum@main-gap.badmm.dense-1e-4\endcsname{1.3}
\expandafter\def\csname expnum@main-gap.badmm.dense-1e-6\endcsname{2.6}
\expandafter\def\csname expnum@main-gap.badmm.real-1e-4\endcsname{2.2}
\expandafter\def\csname expnum@main-gap.badmm.real-1e-6\endcsname{5.0}
\expandafter\def\csname expnum@main-gap.badmm.sparse-1e-4\endcsname{0.23}
\expandafter\def\csname expnum@main-gap.badmm.sparse-1e-6\endcsname{0.60}
\expandafter\def\csname expnum@main-gap.frank-wolfe.approval-1e-4\endcsname{$\infty$}
\expandafter\def\csname expnum@main-gap.frank-wolfe.approval-1e-4-reached\endcsname{0/20}
\expandafter\def\csname expnum@main-gap.frank-wolfe.approval-1e-6\endcsname{$\infty$}
\expandafter\def\csname expnum@main-gap.frank-wolfe.approval-1e-6-reached\endcsname{0/20}
\expandafter\def\csname expnum@main-gap.frank-wolfe.dense-1e-4\endcsname{$\infty$}
\expandafter\def\csname expnum@main-gap.frank-wolfe.dense-1e-4-reached\endcsname{0/20}
\expandafter\def\csname expnum@main-gap.frank-wolfe.dense-1e-6\endcsname{$\infty$}
\expandafter\def\csname expnum@main-gap.frank-wolfe.dense-1e-6-reached\endcsname{0/20}
\expandafter\def\csname expnum@main-gap.frank-wolfe.sparse-1e-4\endcsname{$\infty$}
\expandafter\def\csname expnum@main-gap.frank-wolfe.sparse-1e-4-reached\endcsname{0/20}
\expandafter\def\csname expnum@main-gap.frank-wolfe.sparse-1e-6\endcsname{$\infty$}
\expandafter\def\csname expnum@main-gap.frank-wolfe.sparse-1e-6-reached\endcsname{0/20}
\expandafter\def\csname expnum@main-gap.lbadmm.approval-1e-4\endcsname{0.044}
\expandafter\def\csname expnum@main-gap.lbadmm.approval-1e-6\endcsname{0.26}
\expandafter\def\csname expnum@main-gap.lbadmm.dense-1e-4\endcsname{0.60}
\expandafter\def\csname expnum@main-gap.lbadmm.dense-1e-6\endcsname{6.1}
\expandafter\def\csname expnum@main-gap.lbadmm.real-1e-4\endcsname{0.058}
\expandafter\def\csname expnum@main-gap.lbadmm.real-1e-6\endcsname{0.35}
\expandafter\def\csname expnum@main-gap.lbadmm.sparse-1e-4\endcsname{0.038}
\expandafter\def\csname expnum@main-gap.lbadmm.sparse-1e-6\endcsname{0.22}
\expandafter\def\csname expnum@main-gap.md-newton.approval-1e-4\endcsname{0.015}
\expandafter\def\csname expnum@main-gap.md-newton.approval-1e-6\endcsname{0.015}
\expandafter\def\csname expnum@main-gap.md-newton.dense-1e-4\endcsname{0.044}
\expandafter\def\csname expnum@main-gap.md-newton.dense-1e-6\endcsname{0.044}
\expandafter\def\csname expnum@main-gap.md-newton.real-1e-4\endcsname{0.014}
\expandafter\def\csname expnum@main-gap.md-newton.real-1e-6\endcsname{0.014}
\expandafter\def\csname expnum@main-gap.md-newton.sparse-1e-4\endcsname{0.015}
\expandafter\def\csname expnum@main-gap.md-newton.sparse-1e-6\endcsname{0.015}
\expandafter\def\csname expnum@main-gap.md-scaling-1-round.approval-1e-4\endcsname{0.014}
\expandafter\def\csname expnum@main-gap.md-scaling-1-round.approval-1e-6\endcsname{0.079}
\expandafter\def\csname expnum@main-gap.md-scaling-1-round.dense-1e-4\endcsname{0.074}
\expandafter\def\csname expnum@main-gap.md-scaling-1-round.dense-1e-6\endcsname{0.62}
\expandafter\def\csname expnum@main-gap.md-scaling-1-round.real-1e-4\endcsname{0.0087}
\expandafter\def\csname expnum@main-gap.md-scaling-1-round.real-1e-6\endcsname{0.024}
\expandafter\def\csname expnum@main-gap.md-scaling-1-round.sparse-1e-4\endcsname{0.014}
\expandafter\def\csname expnum@main-gap.md-scaling-1-round.sparse-1e-6\endcsname{0.071}
\expandafter\def\csname expnum@main-gap.md-scaling.approval-1e-4\endcsname{0.017}
\expandafter\def\csname expnum@main-gap.md-scaling.approval-1e-6\endcsname{0.082}
\expandafter\def\csname expnum@main-gap.md-scaling.dense-1e-4\endcsname{0.074}
\expandafter\def\csname expnum@main-gap.md-scaling.dense-1e-6\endcsname{0.62}
\expandafter\def\csname expnum@main-gap.md-scaling.real-1e-4\endcsname{0.020}
\expandafter\def\csname expnum@main-gap.md-scaling.real-1e-6\endcsname{0.040}
\expandafter\def\csname expnum@main-gap.md-scaling.sparse-1e-4\endcsname{0.017}
\expandafter\def\csname expnum@main-gap.md-scaling.sparse-1e-6\endcsname{0.074}
\expandafter\def\csname expnum@main-gap.mosek.approval-1e-4\endcsname{6.0}
\expandafter\def\csname expnum@main-gap.mosek.approval-1e-6\endcsname{7.9}
\expandafter\def\csname expnum@main-gap.mosek.dense-1e-4\endcsname{59}
\expandafter\def\csname expnum@main-gap.mosek.dense-1e-6\endcsname{80}
\expandafter\def\csname expnum@main-gap.mosek.real-1e-4\endcsname{16}
\expandafter\def\csname expnum@main-gap.mosek.real-1e-6\endcsname{$\infty$}
\expandafter\def\csname expnum@main-gap.mosek.real-1e-6-reached\endcsname{2/10}
\expandafter\def\csname expnum@main-gap.mosek.sparse-1e-4\endcsname{6.1}
\expandafter\def\csname expnum@main-gap.mosek.sparse-1e-6\endcsname{7.6}
\expandafter\def\csname expnum@solvers.clarabel.dense-cert\endcsname{$9.1\times10^{-6}$}
\expandafter\def\csname expnum@solvers.clarabel.dense-gap\endcsname{$4.6\times10^{-7}$}
\expandafter\def\csname expnum@solvers.clarabel.dense-time\endcsname{255}
\expandafter\def\csname expnum@solvers.clarabel.sparse-cert\endcsname{$9.3\times10^{-6}$}
\expandafter\def\csname expnum@solvers.clarabel.sparse-gap\endcsname{$1.1\times10^{-7}$}
\expandafter\def\csname expnum@solvers.clarabel.sparse-time\endcsname{6.6}
\expandafter\def\csname expnum@solvers.clarabel.sparse-time-reached\endcsname{3/4}
\expandafter\def\csname expnum@solvers.copt-cvxpy.dense-cert\endcsname{$6.9\times10^{-4}$}
\expandafter\def\csname expnum@solvers.copt-cvxpy.dense-gap\endcsname{$1.6\times10^{-5}$}
\expandafter\def\csname expnum@solvers.copt-cvxpy.dense-time\endcsname{147}
\expandafter\def\csname expnum@solvers.copt-cvxpy.sparse-cert\endcsname{$2.0\times10^{-4}$}
\expandafter\def\csname expnum@solvers.copt-cvxpy.sparse-gap\endcsname{$2.1\times10^{-6}$}
\expandafter\def\csname expnum@solvers.copt-cvxpy.sparse-time\endcsname{6.3}
\expandafter\def\csname expnum@solvers.copt.dense-cert\endcsname{$1.4\times10^{-4}$}
\expandafter\def\csname expnum@solvers.copt.dense-gap\endcsname{$2.8\times10^{-7}$}
\expandafter\def\csname expnum@solvers.copt.dense-time\endcsname{496}
\expandafter\def\csname expnum@solvers.copt.sparse-cert\endcsname{$2.4\times10^{-5}$}
\expandafter\def\csname expnum@solvers.copt.sparse-gap\endcsname{$4.0\times10^{-8}$}
\expandafter\def\csname expnum@solvers.copt.sparse-time\endcsname{7.0}
\expandafter\def\csname expnum@solvers.ecos.dense-cert\endcsname{$1.2\times10^{-5}$}
\expandafter\def\csname expnum@solvers.ecos.dense-gap\endcsname{$4.0\times10^{-6}$}
\expandafter\def\csname expnum@solvers.ecos.dense-time\endcsname{141}
\expandafter\def\csname expnum@solvers.ecos.sparse-cert\endcsname{$1.1\times10^{-6}$}
\expandafter\def\csname expnum@solvers.ecos.sparse-gap\endcsname{$2.5\times10^{-8}$}
\expandafter\def\csname expnum@solvers.ecos.sparse-time\endcsname{6.4}
\expandafter\def\csname expnum@solvers.mosek-cvxpy.dense-cert\endcsname{$2.5\times10^{-5}$}
\expandafter\def\csname expnum@solvers.mosek-cvxpy.dense-gap\endcsname{$3.4\times10^{-9}$}
\expandafter\def\csname expnum@solvers.mosek-cvxpy.dense-time\endcsname{251}
\expandafter\def\csname expnum@solvers.mosek-cvxpy.sparse-cert\endcsname{$2.5\times10^{-5}$}
\expandafter\def\csname expnum@solvers.mosek-cvxpy.sparse-gap\endcsname{$1.6\times10^{-7}$}
\expandafter\def\csname expnum@solvers.mosek-cvxpy.sparse-time\endcsname{11}
\expandafter\def\csname expnum@solvers.mosek.dense-cert\endcsname{$2.7\times10^{-5}$}
\expandafter\def\csname expnum@solvers.mosek.dense-gap\endcsname{$3.3\times10^{-7}$}
\expandafter\def\csname expnum@solvers.mosek.dense-time\endcsname{92}
\expandafter\def\csname expnum@solvers.mosek.sparse-cert\endcsname{$2.2\times10^{-5}$}
\expandafter\def\csname expnum@solvers.mosek.sparse-gap\endcsname{$3.9\times10^{-8}$}
\expandafter\def\csname expnum@solvers.mosek.sparse-time\endcsname{9.9}
\expandafter\def\csname expnum@solvers.scs.dense-cert\endcsname{$1.5\times10^{-1}$}
\expandafter\def\csname expnum@solvers.scs.dense-gap\endcsname{$6.2\times10^{-2}$}
\expandafter\def\csname expnum@solvers.scs.dense-time\endcsname{606}
\expandafter\def\csname expnum@solvers.scs.sparse-cert\endcsname{$3.5\times10^{-1}$}
\expandafter\def\csname expnum@solvers.scs.sparse-gap\endcsname{$6.0\times10^{-5}$}
\expandafter\def\csname expnum@solvers.scs.sparse-time\endcsname{600}
\expandafter\def\csname expnum@sweep-caps-cert.admm.cap-ratio-1-05\endcsname{0.13}
\expandafter\def\csname expnum@sweep-caps-cert.admm.cap-ratio-1-25\endcsname{0.076}
\expandafter\def\csname expnum@sweep-caps-cert.admm.cap-ratio-2\endcsname{0.076}
\expandafter\def\csname expnum@sweep-caps-cert.admm.cap-ratio-5\endcsname{0.12}
\expandafter\def\csname expnum@sweep-caps-cert.badmm.cap-ratio-1-05\endcsname{0.77}
\expandafter\def\csname expnum@sweep-caps-cert.badmm.cap-ratio-1-25\endcsname{0.70}
\expandafter\def\csname expnum@sweep-caps-cert.badmm.cap-ratio-2\endcsname{2.9}
\expandafter\def\csname expnum@sweep-caps-cert.badmm.cap-ratio-2-reached\endcsname{4/5}
\expandafter\def\csname expnum@sweep-caps-cert.badmm.cap-ratio-5\endcsname{7.3}
\expandafter\def\csname expnum@sweep-caps-cert.badmm.cap-ratio-5-reached\endcsname{4/5}
\expandafter\def\csname expnum@sweep-caps-cert.lbadmm.cap-ratio-1-05\endcsname{0.46}
\expandafter\def\csname expnum@sweep-caps-cert.lbadmm.cap-ratio-1-25\endcsname{0.64}
\expandafter\def\csname expnum@sweep-caps-cert.lbadmm.cap-ratio-2\endcsname{0.77}
\expandafter\def\csname expnum@sweep-caps-cert.lbadmm.cap-ratio-5\endcsname{1.1}
\expandafter\def\csname expnum@sweep-caps-cert.md-newton.cap-ratio-1-05\endcsname{0.013}
\expandafter\def\csname expnum@sweep-caps-cert.md-newton.cap-ratio-1-25\endcsname{0.015}
\expandafter\def\csname expnum@sweep-caps-cert.md-newton.cap-ratio-2\endcsname{0.015}
\expandafter\def\csname expnum@sweep-caps-cert.md-newton.cap-ratio-5\endcsname{0.015}
\expandafter\def\csname expnum@sweep-caps-cert.md-scaling-1-round.cap-ratio-1-05\endcsname{0.13}
\expandafter\def\csname expnum@sweep-caps-cert.md-scaling-1-round.cap-ratio-1-25\endcsname{0.21}
\expandafter\def\csname expnum@sweep-caps-cert.md-scaling-1-round.cap-ratio-2\endcsname{0.33}
\expandafter\def\csname expnum@sweep-caps-cert.md-scaling-1-round.cap-ratio-5\endcsname{0.35}
\expandafter\def\csname expnum@sweep-caps-cert.md-scaling.cap-ratio-1-05\endcsname{0.15}
\expandafter\def\csname expnum@sweep-caps-cert.md-scaling.cap-ratio-1-25\endcsname{0.22}
\expandafter\def\csname expnum@sweep-caps-cert.md-scaling.cap-ratio-2\endcsname{0.33}
\expandafter\def\csname expnum@sweep-caps-cert.md-scaling.cap-ratio-5\endcsname{0.35}
\expandafter\def\csname expnum@sweep-caps-cert.mosek.cap-ratio-1-05\endcsname{$\infty$}
\expandafter\def\csname expnum@sweep-caps-cert.mosek.cap-ratio-1-05-reached\endcsname{0/5}
\expandafter\def\csname expnum@sweep-caps-cert.mosek.cap-ratio-1-25\endcsname{$\infty$}
\expandafter\def\csname expnum@sweep-caps-cert.mosek.cap-ratio-1-25-reached\endcsname{0/5}
\expandafter\def\csname expnum@sweep-caps-cert.mosek.cap-ratio-2\endcsname{$\infty$}
\expandafter\def\csname expnum@sweep-caps-cert.mosek.cap-ratio-2-reached\endcsname{0/5}
\expandafter\def\csname expnum@sweep-caps-cert.mosek.cap-ratio-5\endcsname{$\infty$}
\expandafter\def\csname expnum@sweep-caps-cert.mosek.cap-ratio-5-reached\endcsname{0/5}
\expandafter\def\csname expnum@sweep-caps-gap.admm.cap-ratio-1-05\endcsname{0.081}
\expandafter\def\csname expnum@sweep-caps-gap.admm.cap-ratio-1-25\endcsname{0.064}
\expandafter\def\csname expnum@sweep-caps-gap.admm.cap-ratio-2\endcsname{0.069}
\expandafter\def\csname expnum@sweep-caps-gap.admm.cap-ratio-5\endcsname{0.077}
\expandafter\def\csname expnum@sweep-caps-gap.badmm.cap-ratio-1-05\endcsname{0.76}
\expandafter\def\csname expnum@sweep-caps-gap.badmm.cap-ratio-1-25\endcsname{0.60}
\expandafter\def\csname expnum@sweep-caps-gap.badmm.cap-ratio-2\endcsname{1.3}
\expandafter\def\csname expnum@sweep-caps-gap.badmm.cap-ratio-5\endcsname{4.1}
\expandafter\def\csname expnum@sweep-caps-gap.lbadmm.cap-ratio-1-05\endcsname{0.20}
\expandafter\def\csname expnum@sweep-caps-gap.lbadmm.cap-ratio-1-25\endcsname{0.19}
\expandafter\def\csname expnum@sweep-caps-gap.lbadmm.cap-ratio-2\endcsname{0.21}
\expandafter\def\csname expnum@sweep-caps-gap.lbadmm.cap-ratio-5\endcsname{0.17}
\expandafter\def\csname expnum@sweep-caps-gap.md-newton.cap-ratio-1-05\endcsname{0.013}
\expandafter\def\csname expnum@sweep-caps-gap.md-newton.cap-ratio-1-25\endcsname{0.015}
\expandafter\def\csname expnum@sweep-caps-gap.md-newton.cap-ratio-2\endcsname{0.015}
\expandafter\def\csname expnum@sweep-caps-gap.md-newton.cap-ratio-5\endcsname{0.015}
\expandafter\def\csname expnum@sweep-caps-gap.md-scaling-1-round.cap-ratio-1-05\endcsname{0.065}
\expandafter\def\csname expnum@sweep-caps-gap.md-scaling-1-round.cap-ratio-1-25\endcsname{0.071}
\expandafter\def\csname expnum@sweep-caps-gap.md-scaling-1-round.cap-ratio-2\endcsname{0.075}
\expandafter\def\csname expnum@sweep-caps-gap.md-scaling-1-round.cap-ratio-5\endcsname{0.067}
\expandafter\def\csname expnum@sweep-caps-gap.md-scaling.cap-ratio-1-05\endcsname{0.067}
\expandafter\def\csname expnum@sweep-caps-gap.md-scaling.cap-ratio-1-25\endcsname{0.076}
\expandafter\def\csname expnum@sweep-caps-gap.md-scaling.cap-ratio-2\endcsname{0.077}
\expandafter\def\csname expnum@sweep-caps-gap.md-scaling.cap-ratio-5\endcsname{0.069}
\expandafter\def\csname expnum@sweep-caps-gap.mosek.cap-ratio-1-05\endcsname{7.9}
\expandafter\def\csname expnum@sweep-caps-gap.mosek.cap-ratio-1-25\endcsname{9.1}
\expandafter\def\csname expnum@sweep-caps-gap.mosek.cap-ratio-2\endcsname{9.1}
\expandafter\def\csname expnum@sweep-caps-gap.mosek.cap-ratio-2-reached\endcsname{4/5}
\expandafter\def\csname expnum@sweep-caps-gap.mosek.cap-ratio-5\endcsname{8.0}
\expandafter\def\csname expnum@sweep-density-cert.admm.density-0-01\endcsname{0.025}
\expandafter\def\csname expnum@sweep-density-cert.admm.density-0-05\endcsname{0.072}
\expandafter\def\csname expnum@sweep-density-cert.admm.density-0-2\endcsname{0.19}
\expandafter\def\csname expnum@sweep-density-cert.badmm.density-0-01\endcsname{0.24}
\expandafter\def\csname expnum@sweep-density-cert.badmm.density-0-05\endcsname{0.49}
\expandafter\def\csname expnum@sweep-density-cert.badmm.density-0-2\endcsname{1.8}
\expandafter\def\csname expnum@sweep-density-cert.lbadmm.density-0-01\endcsname{0.055}
\expandafter\def\csname expnum@sweep-density-cert.lbadmm.density-0-05\endcsname{0.47}
\expandafter\def\csname expnum@sweep-density-cert.lbadmm.density-0-2\endcsname{1.5}
\expandafter\def\csname expnum@sweep-density-cert.md-newton.density-0-01\endcsname{0.0087}
\expandafter\def\csname expnum@sweep-density-cert.md-newton.density-0-05\endcsname{0.012}
\expandafter\def\csname expnum@sweep-density-cert.md-newton.density-0-2\endcsname{0.019}
\expandafter\def\csname expnum@sweep-density-cert.md-scaling-1-round.density-0-01\endcsname{0.0053}
\expandafter\def\csname expnum@sweep-density-cert.md-scaling-1-round.density-0-05\endcsname{0.18}
\expandafter\def\csname expnum@sweep-density-cert.md-scaling-1-round.density-0-2\endcsname{0.40}
\expandafter\def\csname expnum@sweep-density-cert.md-scaling.density-0-01\endcsname{0.0098}
\expandafter\def\csname expnum@sweep-density-cert.md-scaling.density-0-05\endcsname{0.14}
\expandafter\def\csname expnum@sweep-density-cert.md-scaling.density-0-2\endcsname{0.40}
\expandafter\def\csname expnum@sweep-density-cert.mosek.density-0-01\endcsname{$\infty$}
\expandafter\def\csname expnum@sweep-density-cert.mosek.density-0-01-reached\endcsname{0/5}
\expandafter\def\csname expnum@sweep-density-cert.mosek.density-0-05\endcsname{$\infty$}
\expandafter\def\csname expnum@sweep-density-cert.mosek.density-0-05-reached\endcsname{0/5}
\expandafter\def\csname expnum@sweep-density-cert.mosek.density-0-2\endcsname{$\infty$}
\expandafter\def\csname expnum@sweep-density-cert.mosek.density-0-2-reached\endcsname{0/5}
\expandafter\def\csname expnum@sweep-density-gap.admm.density-0-01\endcsname{0.015}
\expandafter\def\csname expnum@sweep-density-gap.admm.density-0-05\endcsname{0.045}
\expandafter\def\csname expnum@sweep-density-gap.admm.density-0-2\endcsname{0.11}
\expandafter\def\csname expnum@sweep-density-gap.badmm.density-0-01\endcsname{0.21}
\expandafter\def\csname expnum@sweep-density-gap.badmm.density-0-05\endcsname{0.37}
\expandafter\def\csname expnum@sweep-density-gap.badmm.density-0-2\endcsname{0.94}
\expandafter\def\csname expnum@sweep-density-gap.lbadmm.density-0-01\endcsname{0.030}
\expandafter\def\csname expnum@sweep-density-gap.lbadmm.density-0-05\endcsname{0.082}
\expandafter\def\csname expnum@sweep-density-gap.lbadmm.density-0-2\endcsname{0.52}
\expandafter\def\csname expnum@sweep-density-gap.md-newton.density-0-01\endcsname{0.0087}
\expandafter\def\csname expnum@sweep-density-gap.md-newton.density-0-05\endcsname{0.012}
\expandafter\def\csname expnum@sweep-density-gap.md-newton.density-0-2\endcsname{0.019}
\expandafter\def\csname expnum@sweep-density-gap.md-scaling-1-round.density-0-01\endcsname{0.0048}
\expandafter\def\csname expnum@sweep-density-gap.md-scaling-1-round.density-0-05\endcsname{0.034}
\expandafter\def\csname expnum@sweep-density-gap.md-scaling-1-round.density-0-2\endcsname{0.14}
\expandafter\def\csname expnum@sweep-density-gap.md-scaling.density-0-01\endcsname{0.0073}
\expandafter\def\csname expnum@sweep-density-gap.md-scaling.density-0-05\endcsname{0.035}
\expandafter\def\csname expnum@sweep-density-gap.md-scaling.density-0-2\endcsname{0.15}
\expandafter\def\csname expnum@sweep-density-gap.mosek.density-0-01\endcsname{0.79}
\expandafter\def\csname expnum@sweep-density-gap.mosek.density-0-05\endcsname{6.5}
\expandafter\def\csname expnum@sweep-density-gap.mosek.density-0-2\endcsname{16}
\expandafter\def\csname expnum@sweep-size-cert.admm.n-1000\endcsname{0.041}
\expandafter\def\csname expnum@sweep-size-cert.admm.n-10000\endcsname{0.12}
\expandafter\def\csname expnum@sweep-size-cert.admm.n-100000\endcsname{1.3}
\expandafter\def\csname expnum@sweep-size-cert.admm.n-2000\endcsname{0.046}
\expandafter\def\csname expnum@sweep-size-cert.admm.n-20000\endcsname{0.22}
\expandafter\def\csname expnum@sweep-size-cert.admm.n-5000\endcsname{0.074}
\expandafter\def\csname expnum@sweep-size-cert.admm.n-50000\endcsname{0.55}
\expandafter\def\csname expnum@sweep-size-cert.badmm.n-1000\endcsname{0.19}
\expandafter\def\csname expnum@sweep-size-cert.badmm.n-10000\endcsname{1.2}
\expandafter\def\csname expnum@sweep-size-cert.badmm.n-100000\endcsname{26}
\expandafter\def\csname expnum@sweep-size-cert.badmm.n-2000\endcsname{0.86}
\expandafter\def\csname expnum@sweep-size-cert.badmm.n-20000\endcsname{2.6}
\expandafter\def\csname expnum@sweep-size-cert.badmm.n-5000\endcsname{2.7}
\expandafter\def\csname expnum@sweep-size-cert.badmm.n-50000\endcsname{6.4}
\expandafter\def\csname expnum@sweep-size-cert.lbadmm.n-1000\endcsname{0.20}
\expandafter\def\csname expnum@sweep-size-cert.lbadmm.n-10000\endcsname{0.89}
\expandafter\def\csname expnum@sweep-size-cert.lbadmm.n-100000\endcsname{2.6}
\expandafter\def\csname expnum@sweep-size-cert.lbadmm.n-2000\endcsname{0.40}
\expandafter\def\csname expnum@sweep-size-cert.lbadmm.n-20000\endcsname{1.8}
\expandafter\def\csname expnum@sweep-size-cert.lbadmm.n-5000\endcsname{0.83}
\expandafter\def\csname expnum@sweep-size-cert.lbadmm.n-50000\endcsname{1.1}
\expandafter\def\csname expnum@sweep-size-cert.md-newton.n-1000\endcsname{0.011}
\expandafter\def\csname expnum@sweep-size-cert.md-newton.n-10000\endcsname{0.020}
\expandafter\def\csname expnum@sweep-size-cert.md-newton.n-100000\endcsname{0.12}
\expandafter\def\csname expnum@sweep-size-cert.md-newton.n-2000\endcsname{0.011}
\expandafter\def\csname expnum@sweep-size-cert.md-newton.n-20000\endcsname{0.030}
\expandafter\def\csname expnum@sweep-size-cert.md-newton.n-5000\endcsname{0.014}
\expandafter\def\csname expnum@sweep-size-cert.md-newton.n-50000\endcsname{0.056}
\expandafter\def\csname expnum@sweep-size-cert.md-scaling-1-round.n-1000\endcsname{0.075}
\expandafter\def\csname expnum@sweep-size-cert.md-scaling-1-round.n-10000\endcsname{0.25}
\expandafter\def\csname expnum@sweep-size-cert.md-scaling-1-round.n-100000\endcsname{0.54}
\expandafter\def\csname expnum@sweep-size-cert.md-scaling-1-round.n-2000\endcsname{0.13}
\expandafter\def\csname expnum@sweep-size-cert.md-scaling-1-round.n-20000\endcsname{0.52}
\expandafter\def\csname expnum@sweep-size-cert.md-scaling-1-round.n-5000\endcsname{0.34}
\expandafter\def\csname expnum@sweep-size-cert.md-scaling-1-round.n-50000\endcsname{0.25}
\expandafter\def\csname expnum@sweep-size-cert.md-scaling.n-1000\endcsname{0.085}
\expandafter\def\csname expnum@sweep-size-cert.md-scaling.n-10000\endcsname{0.26}
\expandafter\def\csname expnum@sweep-size-cert.md-scaling.n-100000\endcsname{0.59}
\expandafter\def\csname expnum@sweep-size-cert.md-scaling.n-2000\endcsname{0.13}
\expandafter\def\csname expnum@sweep-size-cert.md-scaling.n-20000\endcsname{0.51}
\expandafter\def\csname expnum@sweep-size-cert.md-scaling.n-5000\endcsname{0.24}
\expandafter\def\csname expnum@sweep-size-cert.md-scaling.n-50000\endcsname{0.37}
\expandafter\def\csname expnum@sweep-size-cert.mosek.n-1000\endcsname{$\infty$}
\expandafter\def\csname expnum@sweep-size-cert.mosek.n-1000-reached\endcsname{0/3}
\expandafter\def\csname expnum@sweep-size-cert.mosek.n-10000\endcsname{$\infty$}
\expandafter\def\csname expnum@sweep-size-cert.mosek.n-10000-reached\endcsname{0/3}
\expandafter\def\csname expnum@sweep-size-cert.mosek.n-100000\endcsname{$\infty$}
\expandafter\def\csname expnum@sweep-size-cert.mosek.n-100000-reached\endcsname{0/3}
\expandafter\def\csname expnum@sweep-size-cert.mosek.n-2000\endcsname{$\infty$}
\expandafter\def\csname expnum@sweep-size-cert.mosek.n-2000-reached\endcsname{0/3}
\expandafter\def\csname expnum@sweep-size-cert.mosek.n-20000\endcsname{$\infty$}
\expandafter\def\csname expnum@sweep-size-cert.mosek.n-20000-reached\endcsname{0/3}
\expandafter\def\csname expnum@sweep-size-cert.mosek.n-5000\endcsname{$\infty$}
\expandafter\def\csname expnum@sweep-size-cert.mosek.n-5000-reached\endcsname{0/3}
\expandafter\def\csname expnum@sweep-size-cert.mosek.n-50000\endcsname{$\infty$}
\expandafter\def\csname expnum@sweep-size-cert.mosek.n-50000-reached\endcsname{0/3}
\expandafter\def\csname expnum@sweep-size-gap.admm.n-1000\endcsname{0.028}
\expandafter\def\csname expnum@sweep-size-gap.admm.n-10000\endcsname{0.10}
\expandafter\def\csname expnum@sweep-size-gap.admm.n-100000\endcsname{0.95}
\expandafter\def\csname expnum@sweep-size-gap.admm.n-2000\endcsname{0.038}
\expandafter\def\csname expnum@sweep-size-gap.admm.n-20000\endcsname{0.17}
\expandafter\def\csname expnum@sweep-size-gap.admm.n-5000\endcsname{0.063}
\expandafter\def\csname expnum@sweep-size-gap.admm.n-50000\endcsname{0.41}
\expandafter\def\csname expnum@sweep-size-gap.badmm.n-1000\endcsname{0.14}
\expandafter\def\csname expnum@sweep-size-gap.badmm.n-10000\endcsname{0.81}
\expandafter\def\csname expnum@sweep-size-gap.badmm.n-100000\endcsname{12}
\expandafter\def\csname expnum@sweep-size-gap.badmm.n-2000\endcsname{0.60}
\expandafter\def\csname expnum@sweep-size-gap.badmm.n-20000\endcsname{1.6}
\expandafter\def\csname expnum@sweep-size-gap.badmm.n-5000\endcsname{1.0}
\expandafter\def\csname expnum@sweep-size-gap.badmm.n-50000\endcsname{5.3}
\expandafter\def\csname expnum@sweep-size-gap.lbadmm.n-1000\endcsname{0.084}
\expandafter\def\csname expnum@sweep-size-gap.lbadmm.n-10000\endcsname{0.28}
\expandafter\def\csname expnum@sweep-size-gap.lbadmm.n-100000\endcsname{0.89}
\expandafter\def\csname expnum@sweep-size-gap.lbadmm.n-2000\endcsname{0.096}
\expandafter\def\csname expnum@sweep-size-gap.lbadmm.n-20000\endcsname{0.42}
\expandafter\def\csname expnum@sweep-size-gap.lbadmm.n-5000\endcsname{0.23}
\expandafter\def\csname expnum@sweep-size-gap.lbadmm.n-50000\endcsname{0.44}
\expandafter\def\csname expnum@sweep-size-gap.md-newton.n-1000\endcsname{0.011}
\expandafter\def\csname expnum@sweep-size-gap.md-newton.n-10000\endcsname{0.020}
\expandafter\def\csname expnum@sweep-size-gap.md-newton.n-100000\endcsname{0.12}
\expandafter\def\csname expnum@sweep-size-gap.md-newton.n-2000\endcsname{0.011}
\expandafter\def\csname expnum@sweep-size-gap.md-newton.n-20000\endcsname{0.030}
\expandafter\def\csname expnum@sweep-size-gap.md-newton.n-5000\endcsname{0.014}
\expandafter\def\csname expnum@sweep-size-gap.md-newton.n-50000\endcsname{0.056}
\expandafter\def\csname expnum@sweep-size-gap.md-scaling-1-round.n-1000\endcsname{0.036}
\expandafter\def\csname expnum@sweep-size-gap.md-scaling-1-round.n-10000\endcsname{0.084}
\expandafter\def\csname expnum@sweep-size-gap.md-scaling-1-round.n-100000\endcsname{0.20}
\expandafter\def\csname expnum@sweep-size-gap.md-scaling-1-round.n-2000\endcsname{0.037}
\expandafter\def\csname expnum@sweep-size-gap.md-scaling-1-round.n-20000\endcsname{0.11}
\expandafter\def\csname expnum@sweep-size-gap.md-scaling-1-round.n-5000\endcsname{0.069}
\expandafter\def\csname expnum@sweep-size-gap.md-scaling-1-round.n-50000\endcsname{0.11}
\expandafter\def\csname expnum@sweep-size-gap.md-scaling.n-1000\endcsname{0.037}
\expandafter\def\csname expnum@sweep-size-gap.md-scaling.n-10000\endcsname{0.093}
\expandafter\def\csname expnum@sweep-size-gap.md-scaling.n-100000\endcsname{0.23}
\expandafter\def\csname expnum@sweep-size-gap.md-scaling.n-2000\endcsname{0.042}
\expandafter\def\csname expnum@sweep-size-gap.md-scaling.n-20000\endcsname{0.12}
\expandafter\def\csname expnum@sweep-size-gap.md-scaling.n-5000\endcsname{0.071}
\expandafter\def\csname expnum@sweep-size-gap.md-scaling.n-50000\endcsname{0.13}
\expandafter\def\csname expnum@sweep-size-gap.mosek.n-1000\endcsname{2.0}
\expandafter\def\csname expnum@sweep-size-gap.mosek.n-10000\endcsname{15}
\expandafter\def\csname expnum@sweep-size-gap.mosek.n-100000\endcsname{154}
\expandafter\def\csname expnum@sweep-size-gap.mosek.n-2000\endcsname{4.4}
\expandafter\def\csname expnum@sweep-size-gap.mosek.n-20000\endcsname{39}
\expandafter\def\csname expnum@sweep-size-gap.mosek.n-5000\endcsname{7.7}
\expandafter\def\csname expnum@sweep-size-gap.mosek.n-50000\endcsname{74}
\expandafter\def\csname expnum@sweep-size-gap.mosek.n-50000-reached\endcsname{2/3}

\AtBeginDocument{  \fancypagestyle{firstpagestyle}{\fancyhf{}}%
}
\makeatletter
\AtEndDocument{\gdef\@ACM@checkaffil{}}
\makeatother

\title{Lindahl Equilibrium with Caps: Theory and Algorithms}

\author{Fatih S. Aktaş}
\affiliation{%
  \department{Department of Industrial Engineering and Operations Research}
  \institution{Columbia University}
  \city{New York}
  \state{NY}
  \country{USA}}
\author{Christian Kroer}
\affiliation{%
  \department{Department of Industrial Engineering and Operations Research}
  \institution{Columbia University}
  \city{New York}
  \state{NY}
  \country{USA}}

\begin{abstract}
In this paper, we study the computation of Lindahl equilibrium for divisible public goods with funding caps. Kroer and Peters proposed a convex program that computes such an equilibrium. While Lindahl equilibria in the funding-capped setting may generally display multiplicity with non-unique utilities, Kroer and Peters left open the question of whether their convex program defines a refinement that recovers uniqueness of utilities. 
We answer this question positively: every agent receives the same utility at any optimal solution of the convex program. 
In fact, we show that the equilibria selected by the convex program have unique, multiplicatively separable price-to-value ratios on funded projects, determined by the dual multipliers of the budget and cap constraints.
Moreover, our analysis of the convex program shows how to compute alternative optima via linear programming, which consequently gives a simple sufficient condition for the uniqueness of the optimum. 
On the algorithmic side, we initiate the study of first-order methods for the capped setting, developing algorithms based on mirror descent, ADMM, and Bregman ADMM. We show that mirror descent generalizes proportional response dynamics to the capped setting, with each iteration reducing to a matrix scaling problem. We establish convergence under inexact projections and local linear convergence for a variant performing a single scaling pass per iteration. To accelerate convergence, we develop a hybrid algorithm that uses mirror descent to identify the binding constraints and subsequently applies Newton's method, which converges locally quadratically under strict complementarity and primal--dual uniqueness. 
In our experiments, the hybrid algorithm is two to three orders of magnitude faster than MOSEK, while achieving a better Lindahl-equilibrium approximation quality than MOSEK. 
\end{abstract}

\begin{document}

\begin{titlepage}
\renewcommand{\addcontentsline}[3]{}
\maketitle

\vspace{1cm}
\setcounter{tocdepth}{1}
\tableofcontents

\end{titlepage}

\section{Introduction}
\label{sec:intro}

Allocating a common budget across divisible public projects is a central problem in economics and operations research. Important applications include participatory budgeting, where citizens decide how municipal funds are spent \cite{aziz2021participatory, rey2023computational}, and donor coordination, where multiple funders jointly support public initiatives \cite{brandl2022funding, brandt2023coordinating}. In such settings, the goal is to compute an allocation that fairly and efficiently aggregates heterogeneous agent valuations while respecting resource constraints.

We study the case in which each agent has a budget and each project has a funding cap. We analyze this model through the lens of the \emph{Lindahl equilibrium}, a classical solution concept for public-goods markets \cite{foley1970lindahl}. Without caps, a Lindahl equilibrium is Pareto efficient and lies in the core \cite{foley1970lindahl,fain2016core}. With caps on the projects, it satisfies weak Pareto efficiency and weak core stability, recovering the strong versions under additional conditions on the caps and the prices \cite{kroer2025computing}.

In the uncapped setting, Lindahl equilibria coincide with the allocations of maximum (budget-weighted) Nash social welfare \cite{fain2016core}, so Eisenberg--Gale-type convex programs and proportional response dynamics can be used to compute them \cite{brandl2022funding,zhao2023convergence}. With caps, this equivalence breaks. Nonetheless, Kroer and Peters \cite{kroer2025computing} showed that a capped Lindahl equilibrium can still be computed through a convex program of Shmyrev type (stated in \eqref{eq:lindahl_eq} in Section~\ref{sec:model}). Kroer and Peters also show that an approximate equilibrium of any prescribed accuracy can be computed in polynomial time through this program \cite[Theorem~9]{kroer2025computing}.
However, Kroer and Peters point out an unsatisfying fact about Lindahl equilibria in the capped setting: there may be multiple equilibria, with non-unique utilities for agents.
Kroer and Peters explicitly leave open the question of whether their convex program yields a refinement of the set of Lindahl equilibria that can recover uniqueness, and whether natural first-order methods or dynamics exist for the capped setting. We answer both questions positively.

Our analysis relies on two sets of price factors, \(\theta_i\) and \(\pi_j\), derived from the dual multipliers of the budget and cap constraints, respectively. We show that the personalized prices \(v_{ij}\theta_i\pi_j\) associated with any optimal dual solution support every optimal primal allocation (Proposition~\ref{prop:kkt}).
Our contributions are as follows.

\begin{itemize}[leftmargin=*,itemsep=2pt,topsep=2pt]
\item \textbf{Structure (Section~\ref{sec:theory_cvxopt}).} All optimal solutions give every agent the same utility (Theorem~\ref{thm:unique_utility}), the optimal set is an explicit polytope (Theorem~\ref{thm:alternative_opt}), and the optimal solution is unique when the columns of the valuation matrix are linearly independent (Corollary~\ref{cor:unique_solution}).
\item \textbf{Dynamics (Section~\ref{sec:dynamics}).} Mirror descent on \eqref{eq:lindahl_eq} is a capped version of proportional response. The agents bid in proportion to value, and a matrix scaling rescales the bids to the budgets and caps. At an optimal solution, the price factors $\theta$ and $\pi$ are such scaling factors. With exact rescaling, or with rescaling stopped at summable tolerances, the iterates converge to an optimal solution, and along the exact iteration a single closed-form pass eventually meets any fixed tolerance (Theorem~\ref{thm:cpr}). With exactly one pass per step, the method converges linearly near a nondegenerate optimal solution, that is, one that satisfies strict complementarity and is unique together with its multipliers (Theorem~\ref{thm:cpr_one}).
\item \textbf{Newton's method (Section~\ref{sec:newton}).} Once the binding constraints are known, the equilibrium solves a square system whose Newton step is a symmetric linear system with at most $m$ unknowns for $m$ projects. Under strict complementarity, its Jacobian is nonsingular exactly when the optimal solution and its multipliers are unique, and Newton's method then converges quadratically (Theorem~\ref{thm:newton_local}). We introduce a hybrid method, MD-Newton, which runs a few steps of proportional response, switches to Newton's method, and returns to proportional response if the latter fails. With rescaling stopped at summable tolerances, MD-Newton converges to an optimal solution on every instance (Theorem~\ref{thm:cpr}). If, in addition, the optimal solution is nondegenerate and the cutoff below which a project counts as unfunded is small enough, it identifies the binding constraints after finitely many steps, and Newton's method then converges quadratically (Theorem~\ref{thm:newton_hybrid}).
\item \textbf{Splitting methods (Section~\ref{sec:theory_badmm}).} We derive two Bregman ADMM methods with closed-form updates, prove that they converge for a sufficiently small constant dual step size, and show that both return Lindahl prices (Theorem~\ref{thm:convergence} and Proposition~\ref{prop:lbadmm_prices}).
    \item \textbf{Experiments (Section~\ref{sec:numerical}).}
We measure equilibrium accuracy by the maximum relative utility gain
available to any agent at the computed prices. MD-Newton achieves an
accuracy of $10^{-6}$ in a median of \expnum{main-cert.md-newton.sparse-1e-6}
to \expnum{main-cert.md-newton.dense-1e-6} seconds on random instances
with $5{,}000$ agents and $200$ projects, and \expnum{main-cert.md-newton.real-1e-6}
seconds on ten real elections. On the same random instances, MOSEK
requires \expnum{main-gap.mosek.sparse-1e-6} to \expnum{main-gap.mosek.dense-1e-6}
seconds to attain a normalized objective gap of $10^{-6}$.
MOSEK fails to achieve the same equilibrium accuracy on any instance, even at its default solver tolerance of \(10^{-8}\).
\end{itemize}

\subsection{Related work}
\label{ap:related}

\textbf{Lindahl equilibrium and fairness.} Public-goods allocation has long been studied through the lenses of efficiency and stability. Samuelson \cite{samuelson1954pure} emphasized the efficiency foundations of public-goods provision, and Foley \cite{foley1970lindahl} formalized the Lindahl equilibrium in a general-equilibrium model with public goods and proved its existence and core inclusion. The fixed-budget model studied here is that of Fain et al.\ \cite{fain2016core}.

\textbf{Computation without caps.} For uncapped public-goods markets, computation is well understood. Eisenberg--Gale-type convex formulations \cite{eisenberg1959consensus}, adapted to public goods by Fain et al.\ \cite{fain2016core}, give an optimization route, and Brandl et al.\ \cite{brandl2022funding} analyzed proportional response dynamics for this setting. Zhao \cite{zhao2023convergence} established an $O(1/T)$ convergence rate for these dynamics, and Kroer and Peters \cite{kroer2025computing} interpreted them as mirror descent, using the relative smoothness of the objective \cite{birnbaum2011distributed,bauschke2017descent}. Tao and Zheng \cite{tao2026fisher} relate Lindahl equilibria to Fisher markets through a duality and derive proportional response dynamics beyond linear utilities. They describe the computation of equilibria with caps and general utilities as largely open. Zhang, Chen and Ye \cite{zhang2026interior} develop interior-point algorithms with complexity guarantees for economies with both private and public goods. For monotone concave utilities, Pyne and Verma \cite{pyne2026approximating} compute approximate core allocations in polynomial time and show that approximating a Lindahl equilibrium within some constant factor is PPAD-hard under the PCP-for-PPAD conjecture.

\textbf{The capped setting.} Funding caps break the equivalence between Lindahl equilibrium and Nash welfare, and exact computation in the divisible setting remained open for a long time \cite{fain2016core,jiang2020approximately}. Approximation results exist for indivisible settings \cite{munagala2022approximate}. The exact divisible problem was resolved by Kroer and Peters \cite{kroer2025computing} through the convex program \eqref{eq:lindahl_eq}, which they solve with a conic interior-point solver. We are not aware of earlier proportional-response dynamics or first-order methods for caps on the total funding of a project. For private goods, proportional response with caps on individual bids is analyzed in \cite{birnbaum2011distributed}, and spending-restricted equilibria \cite{cole2017convex} and Fisher markets with earning limits \cite{bei2019earning} cap the total spending on a good, which is the counterpart of a funding cap.

\textbf{Matrix scaling and inexact Bregman steps.} The projection in capped proportional response is a matrix scaling with inequality constraints on the row and column sums. With equality constraints, the alternating scaling iteration is Sinkhorn's \cite{sinkhorn1967concerning}, which converges linearly whenever finite scalings exist, at a rate governed by the algebraic connectivity of a bipartite graph \cite{qu2023sinkhorn}. With inequality constraints, it falls within the scaling algorithms of \cite{chizat2018scaling}. For a fixed projection subproblem, alternating scaling is a block-coordinate method on the dual of the projection and converges at least linearly \cite[Theorem~2.1]{luo1992convergence} (the rates of \cite{qu2023sinkhorn} are proved for equality constraints, where the factors are not bounded by one). Inside mirror descent, however, the bids change at every outer step, so for outer convergence under inexact projections we rely on the inexact Bregman proximal gradient framework of Yang and Toh \cite{yang2026inexact}. We show that a stopped scaling meets their stopping criterion, so their results yield the convergence. Closest to our one-round variant is Mirror Sinkhorn \cite{ballu2023mirror}, which on equality-constrained transport polytopes follows each entropic mirror step by a single normalization of either the rows or the columns and obtains sublinear ergodic rates with diminishing step sizes (of order $1/\sqrt t$ or $1/t$) for objectives that are Lipschitz continuous or strongly convex relative to the entropy. Our objective is instead relatively smooth (neither Lipschitz continuous nor strongly convex), our constraints are inequalities, and we keep the step size $1$ and study last-iterate convergence (Theorem~\ref{thm:cpr_one}).

\textbf{Newton-type methods.} The method of Section~\ref{sec:newton} is a primal--dual active-set strategy, a method of semismooth Newton type \cite{qi1993nonsmooth,hintermuller2002primal}, applied to the dual of \eqref{eq:lindahl_eq}. It takes one Newton step for the current guess of the binding constraints and then updates the guess. For entropic optimal transport (equality constraints), Newton's method on the dual scaling equations is Sinkhorn--Newton \cite{brauer2017sinkhorn}. Combining a first-order method with a finishing step that recovers an exact equilibrium has a recent precedent in Fisher markets, where Chen, Jiang and So \cite{chen2025accelerated} pair an accelerated price-adjustment method with an exact recovery oracle. Our finishing step is Newton's method on a system whose size and conditioning are governed by the structure of Section~\ref{sec:theory_cvxopt}.

\textbf{ADMM and Bregman ADMM.} ADMM \cite{boyd2011distributed} is a standard splitting framework, but its usefulness depends on whether the subproblems are easy to solve. In our setting, with the quadratic penalty, the update of one of the two blocks requires the solution of scalar equations that have no closed form. Bregman ADMM \cite{wang2014bregman} replaces the quadratic penalty by a Bregman distance and allows additional proximal terms. We use it to derive closed-form updates for \eqref{eq:lindahl_eq} and prove iterate convergence, which the general theory does not yield.

\section{Model and preliminaries}
\label{sec:model}\label{sec:intro_slater}

\paragraph{Setting.} Let $N$ be a set of $n$ agents and $M$ a set of $m$ projects. Agent $i$ has a budget $B_i>0$ and a value $v_{ij}\ge0$ per unit of funding of project $j$, and project $j$ has a funding cap $C_j>0$. We write $S=\{(i,j):v_{ij}>0\}$, $M_i=\{j:v_{ij}>0\}$ and $N_j=\{i:v_{ij}>0\}$, and we assume that every agent values some project and every project is valued by some agent. For a vector $a$, $D_a$ is the diagonal matrix with diagonal $a$, and $\mathbf{1}$ and $\mathbf{0}$ are arrays of ones and zeros. An allocation is a vector $x$ with $\mathbf{0}\le x\le C$, and the utility of agent $i$ is $u_i(x)=\sum_{j\in M}v_{ij}x_j$.

\begin{definition}[Lindahl equilibrium]
\label{def:lindahl}
An allocation $x$ and a matrix $P\in\RR^{n\times m}_+$ of personalized prices form a Lindahl equilibrium if
\begin{itemize}[leftmargin=*,itemsep=1pt,topsep=2pt]
    \item $x$ is affordable: $Px\le B$;
    \item $x$ maximizes every agent's utility: for each $i\in N$ and each $y$ with $\mathbf{0}\le y\le C$ and $\sum_{j\in M}P_{ij}y_j\le B_i$, we have $u_i(x)\ge u_i(y)$;
    \item $x$ maximizes profit: $\sum_{i\in N}P_{ij}\le1$ for every $j\in M$, with equality if $x_j>0$.
\end{itemize}
The equilibrium is \emph{zero-respecting} if $P_{ij}=0$ whenever $v_{ij}=0$ and $x_j>0$, that is, no agent pays for a funded project that it does not value \cite{kroer2025computing}.
\end{definition}

\paragraph{The convex program.} Kroer and Peters \cite{kroer2025computing} propose the following convex program for the equilibrium computation:
\begingroup\renewcommand{\theHequation}{CP}%
\begin{equation}
\tag{CP}
\label{eq:lindahl_eq}
\begin{aligned}
\min_{b\ge\mathbf{0}}\quad & f(b)=\sum_{(i,j)\in S}b_{ij}\log\frac{b_{ij}}{v_{ij}\,x_j},\qquad\text{where } x_j=\sum_{i\in N_j}b_{ij},\\
\text{s.t.}\quad & \sum_{j\in M_i}b_{ij}\le B_i\quad(i\in N),\qquad \sum_{i\in N_j}b_{ij}\le C_j\quad(j\in M).
\end{aligned}
\end{equation}
\endgroup
Here $b_{ij}$ is the contribution of agent $i$ to project $j$, a variable defined on $(i,j)\in S$. We call $b$ the contribution matrix and $x$ its allocation. We use the convention $0\log0=0$, and a project with $x_j=0$ contributes zero to the objective. The feasible set $\mathcal{B}$ is a nonempty polytope on which $f$ is convex and continuous, so an optimal solution exists. Let $f^*$ be the optimal value and $\mathcal{B}^*$ the optimal set. Slater's condition holds, so a dual optimal solution exists and the KKT conditions characterize the optimal solutions \cite{boyd2004convex}. As in \cite{kroer2025computing}, we assume $v_{ij}>1$ on $S$, so an agent who does not exhaust its budget at an optimal solution values only projects at their caps (see the paragraphs after Proposition~\ref{prop:kkt}). Scaling up the valuations of agents who exhaust their budgets does not change $\mathcal{B}^*$, though arbitrary rescaling can change it in general (Remark~\ref{rem:diag_scale_posterior}).

For nonnegative arrays $y$ and $z$ with the same index set, we write $\KL(y\|z)=\sum\bigl(y\log(y/z)-y+z\bigr)$, where a term with $y=0$ equals $z$ and a term with $y>0=z$ is infinite. The objective is $1$-smooth relative to the entropy $h(b)=\sum_{(i,j)\in S}(b_{ij}\log b_{ij}-b_{ij})$; that is, $f(b)\le f(b')+\langle\nabla f(b'),b-b'\rangle+\KL(b\|b')$ for all $b\in\mathcal{B}$ and all $b'$ that are positive on $S$ \cite{bauschke2017descent,kroer2025computing}.

\paragraph{Measuring accuracy.} We measure the accuracy of a feasible $b$ in two ways. The first is the \emph{objective gap} $(f(b)-f^*)/\sum_{i\in N}B_i$. The second, the \emph{equilibrium gap}, measures how far $b$ is from a Lindahl equilibrium, which is more economically meaningful. Let $x$ be the allocation of $b$, and set the prices to $P_{ij}=b_{ij}/x_j$ on funded projects (see Section~\ref{ap:certificate} for the unfunded projects). Then $x$ is affordable and maximizes profit at the prices $P$; it remains to check utility maximization. Let $\hat u_i=\max\{u_i(y):\mathbf{0}\le y\le C,\ \sum_{j\in M}P_{ij}y_j\le B_i\}$ be the maximum utility that agent $i$ can afford at these prices. The equilibrium gap is the largest relative utility gain available to an agent,
\begin{equation}
\label{eq:certificate}
\eqgap(b)=\max_{i\in N}\ \frac{\hat u_i-u_i(x)}{u_i(x)} ,
\end{equation}
and we call $(x,P)$ an \emph{$\varepsilon$-Lindahl equilibrium} if $\eqgap(b)\le\varepsilon$. Thus, $\eqgap(b)=0$ if and only if $(x,P)$ is a Lindahl equilibrium. Kroer and Peters use the same name for a notion with an additive error in the utilities \cite[Definition~6]{kroer2025computing}, in which the allocation may also exceed the total budget and profit maximization is relaxed. In our definition, the error is relative, and the other two conditions hold exactly, so an $\varepsilon$-Lindahl equilibrium has the accuracy $\varepsilon\max_iu_i(x)$ in their sense. Moreover, no coalition $N'\subseteq N$ can afford, with its joint budget $\sum_{i\in N'}B_i$, an allocation in which each member obtains more than $1+\varepsilon$ times its utility at $x$ (Section~\ref{ap:certificate}). Evaluating $\eqgap(b)$ requires only sorting each agent's valued projects by $v_{ij}/P_{ij}$ and filling them greedily, in $O(\nnz(v)\log m)$ total time.

\section{Structure of the optimal solutions}
\label{sec:theory_cvxopt}
Let $\lambda\in\RR^n_+$ and $\mu\in\RR^m_+$ be Lagrange multipliers corresponding to the budget and cap constraints of \eqref{eq:lindahl_eq}. Throughout the paper, we also often work with the factor forms $\theta_i=e^{-\lambda_i}$ and $\pi_j=e^{-\mu_j}$, which lie in $(0,1]$, and with the \emph{appeal} $A_j(\theta)=\sum_{i\in N_j}v_{ij}\theta_i$ of project $j$, written as $A_j$ when $\theta$ is clear. We first show that the Lagrangian of \eqref{eq:lindahl_eq} can be minimized column by column in closed form, by Gibbs' inequality.

\begin{lemma}[Column lemma]
\label{lem:column}
The Lagrangian of \eqref{eq:lindahl_eq},
\[
\LL(b;\lambda,\mu)=f(b)+\sum_{i\in N}\lambda_i\Bigl(\sum_{j\in M_i}b_{ij}-B_i\Bigr)+\sum_{j\in M}\mu_j\Bigl(\sum_{i\in N_j}b_{ij}-C_j\Bigr),
\]
separates over the columns of $b$: $\LL(b;\lambda,\mu)=\sum_{j\in M}g_j(b_j)-\lambda^\top B-\mu^\top C$, where $g_j(b_j)=\sum_{i\in N_j}b_{ij}\log\bigl(b_{ij}/(v_{ij}\theta_i\pi_jx_j)\bigr)$ and $x_j=\sum_{i\in N_j}b_{ij}$. Over $b_j\ge\mathbf{0}$:
\begin{enumerate}
\item[(i)] if $\pi_jA_j<1$, the minimum of $g_j$ is $0$, attained only at $b_j=\mathbf{0}$;
\item[(ii)] if $\pi_jA_j=1$, the minimum of $g_j$ is $0$, attained exactly on the ray $b_{ij}=v_{ij}\theta_i\pi_j\,t$ $(i\in N_j)$, $t\ge0$;
\item[(iii)] if $\pi_jA_j>1$, $g_j$ is unbounded below.
\end{enumerate}
\end{lemma}
\begin{proof}
For $x_j>0$, let $p_i=b_{ij}/x_j$ and $q_i=v_{ij}\theta_i/A_j$ for $i\in N_j$; both are probability vectors, and $g_j(b_j)=x_j\bigl(\sum_ip_i\log(p_i/q_i)-\log(\pi_jA_j)\bigr)$. The sum is the Kullback--Leibler divergence of $p$ from $q$, which is nonnegative and zero only when $p=q$; and $g_j(\mathbf{0})=0$. If $\pi_jA_j<1$, then $g_j(b_j)>0$ whenever $x_j>0$. If $\pi_jA_j=1$, then $g_j(b_j)=x_j\sum_ip_i\log(p_i/q_i)\ge0$, with equality if and only if $x_j=0$ or $p=q$, that is, $b_{ij}=q_ix_j=v_{ij}\theta_i\pi_jx_j$. If $\pi_jA_j>1$, the choice $p=q$ gives $g_j(b_j)=-x_j\log(\pi_jA_j)$, which tends to $-\infty$ as $x_j\to\infty$.
\end{proof}

The results of this section compare optimal solutions, so we next show that all of them share the same multipliers.

\begin{proposition}[Optimality conditions with shared multipliers]
\label{prop:kkt}
Let $(\lambda,\mu)$ be a dual optimal solution of \eqref{eq:lindahl_eq}, with factors $\theta$ and $\pi$. Every optimal solution $b$, with allocation $x$, satisfies dual feasibility \ref{cond:K0}, stationarity \ref{cond:K1} and complementary slackness \ref{cond:K2}:
\begin{enumerate}[label=\textup{(K\arabic*)},ref=\textup{(K\arabic*)},start=0,leftmargin=*,itemsep=1pt,topsep=2pt]
\item\label{cond:K0} $\pi_jA_j\le1$ for every $j\in M$;
\item\label{cond:K1} $b_{ij}=v_{ij}\theta_i\pi_jx_j$ for every $(i,j)\in S$; summing over $i$ implies $\pi_jA_j=1$ whenever $x_j>0$;
\item\label{cond:K2} if $\theta_i<1$, then $\sum_{j\in M_i}b_{ij}=B_i$; if $\pi_j<1$, then $x_j=C_j$.
\end{enumerate}
Conversely, a feasible $b$ and multipliers $\lambda,\mu\ge\mathbf{0}$ that satisfy \ref{cond:K0}--\ref{cond:K2} are primal and dual optimal.
\end{proposition}
\begin{proof}
A dual optimal solution exists by Slater's condition. By strong duality, $f^*=\min_{b'\ge\mathbf{0}}\LL(b';\lambda,\mu)\le\LL(b;\lambda,\mu)\le f(b)=f^*$ for every optimal $b$, where the last inequality uses the feasibility of $b$ and $\lambda,\mu\ge\mathbf{0}$. Hence both inequalities are equalities. The second gives complementary slackness, which is \ref{cond:K2}. The first says that $b$ minimizes $\LL(\cdot;\lambda,\mu)$ over $b\ge\mathbf{0}$. The minimum is finite, so \ref{cond:K0} follows from Lemma \ref{lem:column}(iii). Since $\LL$ separates over columns, each $b_j$ minimizes $g_j$, and \ref{cond:K1} follows from Lemma \ref{lem:column}(i)--(ii). For the converse, \ref{cond:K0}, \ref{cond:K1} and Lemma \ref{lem:column} show that every column $b_j$ minimizes $g_j$, so $b$ minimizes $\LL(\cdot\,;\lambda,\mu)$ over $b\ge\mathbf{0}$, and \ref{cond:K2} gives $\LL(b;\lambda,\mu)=f(b)$. Therefore, the dual function at $(\lambda,\mu)$ equals $f(b)$, and weak duality gives $f(b)=f^*$, with $(\lambda,\mu)$ dual optimal.
\end{proof}

These conditions have a direct economic interpretation. By \ref{cond:K1}, agent $i$ pays $P_{ij}=b_{ij}/x_j=v_{ij}\theta_i\pi_j$ per unit of a funded project $j$. The agent factor $\theta_i$ is the price that agent $i$ pays per unit of value on a project with $\pi_j=1$. The project factor $\pi_j\le1$ acts as a discount that all agents share: when $A_j>1$, the undiscounted prices $v_{ij}\theta_i$ of project $j$ would add up to more than its unit cost, and $\pi_j$ scales all of them down so that the total price $\pi_jA_j$ is $1$. By \ref{cond:K2}, only a project at its cap carries such a discount. A project is called semi-funded if $0 < x_j < C_j$.

\phantomsection\label{ap:shared_dual}%
Fix a dual optimal solution with factors $(\theta,\pi)$. By Proposition~\ref{prop:kkt}, conditions \ref{cond:K0}--\ref{cond:K2} hold for every optimal solution and partition the projects into three classes: $M^c=\{j:\pi_j<1\}$, whose caps bind in every optimal solution; $M^<=\{j:\pi_j=1,\ A_j<1\}$, which every optimal solution leaves unfunded; and $M^0=\{j:\pi_j=1,\ A_j=1\}$, the only projects whose funding can vary across optimal solutions (Lemma~\ref{lem:J0}). Indeed, by \ref{cond:K0}, every project lies in exactly one of these sets. By \ref{cond:K2}, every optimal solution has $x_j=C_j$ on $M^c$, and summing \ref{cond:K1} over $i$ gives $x_j=\pi_jA_jx_j$, so $x_j=0$ on $M^<$. Moreover, a project with $x_j=0$ has $\pi_j=1$ by \ref{cond:K2}, because $C_j>0$, and hence $A_j\le1$ by \ref{cond:K0}.

An agent with $\theta_i=1$ values only projects of $M^c$: every project $j$ that it values has $A_j\ge v_{ij}\theta_i=v_{ij}>1$, so $\pi_j<1$ by \ref{cond:K0}. In particular, an agent who does not exhaust its budget, which has $\theta_i=1$ by \ref{cond:K2}, values only projects that are at their caps in every optimal solution, so it could not spend more on any project that it values. This is the purpose of the normalization $v_{ij}>1$. Without it, an agent who does not exhaust its budget may value a project below its cap \cite{kroer2025computing}. Even the utilities then need not be unique: for one agent and one project with $v=B=C=1$, the objective vanishes on the whole feasible set. Note also that every agent values a funded project: an agent with $\theta_i=1$ values only projects at their caps, an agent with $\theta_i<1$ exhausts its budget, and every agent values some project (Section~\ref{sec:model}).

\paragraph{Lindahl prices.}\phantomsection\label{par:lindahl_prices} Every optimal solution $b$, with allocation $x$, yields a zero-respecting Lindahl equilibrium, which recovers \cite[Theorem~8]{kroer2025computing}. Let $P_{ij}=v_{ij}\theta_i\pi_j$ for $(i,j)\in S$ and $P_{ij}=0$ otherwise, so that the prices are zero-respecting and an unfunded project, where $\pi_j=1$, has the prices $v_{ij}\theta_i$. By \ref{cond:K1}, $\sum_{j\in M}P_{ij}x_j=\sum_{j\in M_i}b_{ij}\le B_i$, so $x$ is affordable. By \ref{cond:K0} and \ref{cond:K1}, $\sum_{i\in N}P_{ij}=\pi_jA_j\le1$, with equality if $x_j>0$, so $x$ maximizes profit. For the utilities, let $\mathbf{0}\le y\le C$ with $\sum_{j\in M}P_{ij}y_j\le B_i$. If $\theta_i=1$, every project that agent $i$ values is at its cap, so $u_i(y)\le u_i(x)$. If $\theta_i<1$, agent $i$ spends $\sum_{j\in M}P_{ij}x_j=B_i$ by \ref{cond:K2}, and $v_{ij}=P_{ij}/(\theta_i\pi_j)$ gives
\[
\theta_i\bigl(u_i(y)-u_i(x)\bigr)=\sum_{j\in M_i}P_{ij}(y_j-x_j)+\sum_{j\in M_i}P_{ij}\Bigl(\frac{1}{\pi_j}-1\Bigr)(y_j-x_j)\le0 .
\]
Here the first sum is at most $B_i-B_i=0$, and a term of the second sum has $\pi_j<1$ only if $x_j=C_j\ge y_j$ by \ref{cond:K2}. In other words, agent $i$ receives the value $1/(\theta_i\pi_j)$ per unit of money, which exceeds $1/\theta_i$ only on capped projects, of which it cannot buy more.

\begin{remark}[Separable price-to-value ratios]
\label{rem:price_discrimination}
The Lindahl equilibrium of an optimal solution has separable price-to-value ratios: $P_{ij}/v_{ij}=\theta_i\pi_j$ on every funded project $j$ and for every $i\in N_j$, with $\pi_j=1$ on every project below its cap. Hence, for any two agents $i$ and $i'$, the ratio of their price-to-value ratios is $\theta_i/\theta_{i'}$ on every funded project that both value, and no project is discounted unless its cap binds. Other Lindahl equilibria can violate either property. For example, consider four projects with the caps $(2,2,10,10)$ and two agents with budget $3$ each and the valuations $(20,10,4,0)$ and $(10,10,0,4)$. At the optimal solution, both agents pay $1/2$ per unit of Project~2, which they value equally. In a second Lindahl equilibrium, Agent~1 pays $1/3$ and Agent~2 pays $2/3$ for it. In a third one, the price-to-value ratios are separable, but Project~3 carries a discount although its funding is far below its cap. Appendix~\ref{ap:separable_example} compares the three equilibria.
\end{remark}

The remaining results of this section rely on the following lemma, which uses the classes $M^c$, $M^0$ and $M^<$ of a fixed dual optimal solution.

\begin{lemma}[Difference lemma]
\label{lem:J0}
Let $b$ and $b'$ be optimal solutions with allocations $x$ and $x'$. Then $x_j=x'_j$ for every $j\notin M^0$, and $\sum_{j\in M^0}v_{ij}(x_j-x'_j)=0$ for every agent $i$.
\end{lemma}
\begin{proof}
For $j\in M^c$, $x_j=x'_j=C_j$ by \ref{cond:K2}, and for $j\in M^<$, $x_j=x'_j=0$ (see above). Now fix an agent $i$. If $\theta_i<1$, agent $i$ exhausts its budget in both solutions by \ref{cond:K2}, and by \ref{cond:K1} its spending is $\theta_i\sum_j\pi_jv_{ij}x_j$. Hence $\theta_i\sum_{j\in M}\pi_jv_{ij}x_j=B_i=\theta_i\sum_{j\in M}\pi_jv_{ij}x'_j$. The terms with $j\notin M^0$ cancel, and $\pi_j=1$ on $M^0$, so $\sum_{j\in M^0}v_{ij}(x_j-x'_j)=0$. If $\theta_i=1$, agent $i$ values no project of $M^0$ (see above), so $v_{ij}=0$ for all $j\in M^0$, and the sum vanishes.
\end{proof}

Although an optimal solution need not be unique, we now show that the choice among the optimal solutions does not change any agent's utility.

\begin{theorem}[Utility invariance]
\label{thm:unique_utility}
All optimal solutions of \eqref{eq:lindahl_eq} induce the same utility vector.
\end{theorem}
\begin{proof}
Let $x$ and $x'$ be the allocations of two optimal solutions. For every agent $i$, Lemma \ref{lem:J0} gives $u_i(x)-u_i(x')=\sum_{j\in M}v_{ij}(x_j-x'_j)=\sum_{j\in M^0}v_{ij}(x_j-x'_j)=0$.
\end{proof}

This answers the first question of \cite{kroer2025computing}. Since capped Lindahl equilibria do not have unique utilities in general, the convex program \eqref{eq:lindahl_eq} is a meaningful refinement of the set of Lindahl equilibria: for fixed valuations, it selects a single utility vector, supported by the separable prices of Remark~\ref{rem:price_discrimination}. Note, however, that rescaling the valuations of an agent who does not exhaust its budget can change the optimal allocation (Remark~\ref{rem:diag_scale_posterior}).

Moreover, Theorem~\ref{thm:unique_utility} proves a conjecture on approval elections, the special case of equal budgets, unit caps and equal values for all approved projects. For these elections, Goel, Jiang and Zhou \cite{goel2026nash} study the allocations that maximize Nash welfare with discounts on the fully funded projects. They show that these allocations are optimal for the program of \cite{kroer2025computing} and conjecture that the utility of each voter is the same in all of them (Corollary~\ref{cor:nash_core} in Appendix~\ref{ap:nash_core}).

The utilities are also stable with respect to the objective value. Let $u^*$ denote the utility vector of the optimal solutions. For every feasible $b$ with allocation $x$ and every agent $i$, we have $|u_i(x)-u^*_i|\le c_i\sqrt{f(b)-f^*}+c'_i\,(f(b)-f^*)$, where the constants $c_i$ and $c'_i$ do not depend on $b$ (Proposition~\ref{prop:utility_stability} in Appendix~\ref{ap:utility_stability}).

The next result describes the optimal set as a polytope.

\begin{theorem}[The optimal set]
\label{thm:alternative_opt}
Let $b^*$ be an optimal solution of \eqref{eq:lindahl_eq} with allocation $x^*$, and let $\theta$, $\pi$ and $M^0$ come from a dual optimal solution. The optimal solutions of \eqref{eq:lindahl_eq} are exactly the matrices $D_\theta vD_\pi D_x$ with $x$ in the polytope
\[
\mathcal{X}^*=\Bigl\{x:\ x_j=x^*_j\,(j\notin M^0),\ 0\le x_j\le C_j\,(j\in M^0),\ \textstyle\sum_{j\in M^0}v_{ij}(x_j-x^*_j)=0\,(i\in N)\Bigr\}.
\]
Hence checking for and computing alternative optimal solutions reduces to linear programming.
\end{theorem}
\begin{proof}
Let $b$ be an optimal solution with allocation $x$. By Lemma~\ref{lem:J0}, $x\in\mathcal{X}^*$, and by \ref{cond:K1}, $b=D_\theta vD_\pi D_x$. Conversely, let $x\in\mathcal{X}^*$ and $b=D_\theta vD_\pi D_x$. Then $b\ge\mathbf{0}$, and the column sums of $b$ are $\pi_jA_jx_j$. They equal $x_j$: on $M^0$ because $\pi_j=A_j=1$, and off $M^0$ because $x_j=x^*_j$ and $\pi_jA_jx^*_j=x^*_j$ by \ref{cond:K1} for $b^*$. Thus, $b$ has the allocation $x\le C$, and the caps hold. The row sums are
\[
\sum_{j\in M}b_{ij}=\theta_i\sum_{j\in M}\pi_jv_{ij}x^*_j+\theta_i\sum_{j\in M^0}v_{ij}(x_j-x^*_j)=\sum_{j\in M}b^*_{ij}\le B_i ,
\]
because $\pi_j=1$ on $M^0$, the second sum vanishes by the definition of $\mathcal{X}^*$, and the first is the row sum of $b^*$ by \ref{cond:K1}. Therefore, $b$ is feasible. It satisfies \ref{cond:K0} because $(\theta,\pi)$ is dual optimal, \ref{cond:K1} by construction, and \ref{cond:K2} because its row sums equal those of $b^*$ and $x_j=x^*_j=C_j$ whenever $\pi_j<1$. By the converse in Proposition~\ref{prop:kkt}, $b$ is optimal.
\end{proof}

We next examine when the optimal solution is unique.

\begin{corollary}[Sufficient condition for uniqueness]
\label{cor:unique_solution}
If the columns of $v$ are linearly independent, then \eqref{eq:lindahl_eq} has a unique optimal solution. More generally, it suffices that, for some dual optimal solution, the columns of $v$ indexed by $M^0$ are linearly independent.
\end{corollary}
\begin{proof}
Let $\mathcal{X}^*$ be the polytope of Theorem~\ref{thm:alternative_opt} for this dual optimal solution, and let $x\in\mathcal{X}^*$. Then $d=(x_j-x^*_j)_{j\in M^0}$ satisfies $v_{M^0}d=\mathbf{0}$, where $v_{M^0}$ collects the columns of $v$ indexed by $M^0$. If these columns are linearly independent, which holds in particular when all columns of $v$ are, then $d=\mathbf{0}$, so $\mathcal{X}^*=\{x^*\}$, and $b^*=D_\theta vD_\pi D_{x^*}$ is the only optimal solution.
\end{proof}

The first condition can be checked prior to solving the model. When $n\ge m$, it holds almost surely for dense valuations whose joint distribution has a density, and it also holds in all ten elections of Section~\ref{sec:numerical} (Appendix~\ref{ap:real_data_information}). When it fails, the selected allocation could in principle depend on the algorithm. Finally, even when the optimal solution is unique, the Lagrange multipliers need not be, although the prices of funded projects always are (Proposition~\ref{prop:dual_scale}).

\subsection{The impact of valuation encoding}
\label{sec:coding}
The selection made by the program depends on how the valuations are coded. Lindahl equilibria do not change when the valuations of an agent are multiplied by a positive number. Under cap-sufficiency, a condition on the caps under which every agent exhausts its budget, the optimal solutions of \eqref{eq:lindahl_eq} do not change either, as long as all positive valuations remain above one (Definition~\ref{def:cap_sufficient} and Lemma~\ref{lemma:diag_scale} in Appendix~\ref{ap:diag_scale_proof}).

\begin{remark}
\label{rem:diag_scale_posterior}
Scaling up the valuations of agents who exhaust their budgets at an optimal solution does not change the optimal set $\mathcal{B}^*$ of \eqref{eq:lindahl_eq}. Indeed, by \ref{cond:K1} and Lemma~\ref{lem:J0}, each agent's total spending is the same at every optimal solution. Multiplying row~$i$ of~$v$ by $d_i \ge 1$ for agents who exhaust their budgets (with $d_i = 1$ for the rest) shifts the objective by $-\sum_i (\log d_i)\sum_j b_{ij} \ge -\sum_i (\log d_i)B_i$, with equality at every original optimal solution (as in Lemma~\ref{lemma:diag_scale}), so $\mathcal{B}^*$ is unchanged. In particular, if every agent exhausts its budget at an optimal solution, scaling valuations up by any $d_i \ge 1$ preserves $\mathcal{B}^*$. Scaling down by $d_i \in (\theta_i, 1)$ for agents with $\theta_i < 1$ (with $d_i = 1$ for the rest, for a dual optimal pair $(\theta,\pi)$) also preserves $\mathcal{B}^*$, since the factors $\theta_i/d_i < 1$ leave \ref{cond:K0}--\ref{cond:K2} equivalent for the original and rescaled instances (Proposition~\ref{prop:kkt}).

When an agent does not exhaust its budget, the coding of valuations can change the optimal solution. Let $B=(1,1)$, let Agent 1 value only Project 1 and Agent 2 value Projects 1 and 2, all with value $c>1$, and let $C_1=1$ and $C_2\ge1$. The optimal solution has $b_{21}=1/(1+c)$ and $b_{11}=b_{22}=c/(1+c)$, with $\theta=(1,1/c)$ and $\pi=(1/(1+c),1)$, so $x_2=c/(1+c)$ depends on $c$. For example, approvals coded as $2$ give $x_2=2/3$, and coded as $10$ give $x_2=10/11$. Agent 1's budget constraint has slack $1/(1+c)$, and $\theta_1=1$.
\end{remark}

In our ten Pabulib elections, approvals are coded as $2$ (Appendix~\ref{ap:real_data_information}). Every voter exhausts its budget at the optimum in six of them, so any larger coding gives the same optimal solution by Remark~\ref{rem:diag_scale_posterior}. In the remaining four, at most about $22$ percent of the voters do not exhaust their budgets, and in a check with MOSEK, recoding the approvals from $2$ to $10$ moved no project's allocation by more than $0.5$ percent of its cap. For any fixed coding, the utilities remain unique by Theorem~\ref{thm:unique_utility}.

\subsection{Approximate Lindahl equilibrium}
\label{ap:certificate}
Let $b$ be feasible with allocation $x$. The equilibrium gap of Section~\ref{sec:model} is computed at prices built from $b$, and no dual solution is needed. On a funded project, $P_{ij}=b_{ij}/x_j$. On an unfunded project, any prices that sum to at most $1$ preserve affordability and profit maximization, since $x_j=0$. These prices must therefore be chosen, and a low price makes a project attractive and the equilibrium gap large. We choose them by imitating an optimal solution, where agent $i$ pays $\theta_i\pi_j$ per unit of value on every funded project $j$ by \ref{cond:K1}, and an unfunded project can be priced at $v_{ij}\theta_i$, because these prices sum to $A_j\le1$ by \ref{cond:K0}. A feasible $b$ does not come with such factors, so we recover them from $b$ as follows:
\begin{itemize}[leftmargin=*,itemsep=1pt,topsep=2pt]
\item for agent $i$, let $\hat\theta_i=\max\{b_{ij}/(v_{ij}x_j):x_j>0,\ b_{ij}>0\}$, its largest price per unit of value among the funded projects that it pays for, with $\hat\theta_i=1$ if it pays for none;
\item for an unfunded project $j$, let $\hat\pi_j=\min\{1,1/A_j(\hat\theta)\}$, the largest factor that \ref{cond:K0} and $\pi_j\le1$ allow, and set $P_{ij}=v_{ij}\hat\theta_i\hat\pi_j$ for $i\in N_j$.
\end{itemize}
These prices sum to $\min\{1,A_j(\hat\theta)\}\le1$. In other words, if $A_j(\hat\theta)\le1$, each agent $i$ pays $\hat\theta_i$ per unit of value for project $j$, and only if $A_j(\hat\theta)>1$ are the prices scaled down. The factors $\hat\theta$ and $\hat\pi$ serve only to price the unfunded projects, and they need not be dual optimal, even at an optimal solution. With these prices, $\eqgap(b^*)=0$ at every optimal solution $b^*$ (Appendix~\ref{ap:certificate_proof}). We set $\eqgap(b)=\infty$ if some agent has $u_i(x)=0<\hat u_i$.

\paragraph{Coalitions.} The equilibrium gap also bounds the gain of any nonempty coalition $N'\subseteq N$, by the argument that places a Lindahl equilibrium in the core \cite{foley1970lindahl}. Let $\eqgap(b)<\infty$, and let $y$ with $\mathbf{0}\le y\le C$ be an allocation that the coalition can afford with its joint budget, $\sum_{j\in M}y_j\le\sum_{i\in N'}B_i$. Summing over $N'$ and using $\sum_{i\in N'}P_{ij}\le\sum_{i\in N}P_{ij}\le1$ gives $\sum_{i\in N'}\sum_{j\in M}P_{ij}y_j\le\sum_{j\in M}y_j\le\sum_{i\in N'}B_i$. Hence some agent $i\in N'$ satisfies $\sum_{j\in M}P_{ij}y_j\le B_i$, so $u_i(y)\le\hat u_i\le(1+\eqgap(b))\,u_i(x)$. Thus, $x$ lies in the weak core up to the factor $1+\eqgap(b)$.

\paragraph{The point that is evaluated.} The iterates of the multiplicative methods carry unfunded projects at tiny positive levels, whose shares $b_{ij}/x_j$ are meaningless as prices. We therefore set to zero every column of $b$ whose allocation is below $10^{-6}\max_jx_j$, which keeps the matrix feasible, and compute the equilibrium gap of the resulting matrix; the objective gap is that of $b$ itself. The threshold is relative to the largest allocation, not to the cap of the project.

\section{Capped proportional response}
\label{sec:dynamics}

Without caps, a Lindahl equilibrium can be computed by proportional response~\cite{brandl2022funding}, the public-goods analogue of the proportional response dynamics of Fisher markets~\cite{wu2007proportional,birnbaum2011distributed}, in which each agent splits its budget in proportion to its current utility from each project:
\begin{equation}
\label{eq:pr}
b^{k+1}_{ij}=B_i\,\frac{v_{ij}x^k_j}{u_i(x^k)},\qquad x^{k+1}_j=\sum_{i\in N_j}b^{k+1}_{ij}.
\end{equation}
Kroer and Peters \cite{kroer2025computing} show that this is mirror descent with the entropy regularizer $h$ and step size $1$ on the uncapped program, and it converges at the rate $O(1/k)$ \cite{zhao2023convergence}. With caps, the same mirror descent step from a point $b^k$ with allocation $x^k$ becomes
\begin{equation}
\label{eq:md_step_main}
b^{k+1}=\argmin_{b\in\mathcal{B}}\ \langle\nabla f(b^k),b\rangle+\KL(b\|b^k)=\argmin_{b\in\mathcal{B}}\ \KL(b\|a^{k+1}),\qquad\text{where } a^{k+1}_{ij}=v_{ij}x^k_j .
\end{equation}

Each iteration amounts to the KL projection of the proportional-response \emph{bids} $a^{k+1}$ onto $\mathcal{B}$. Kroer and Peters note that this step does not appear to lead to a closed-form update \cite{kroer2025computing}. However, the projection reduces to a matrix scaling problem, as we show next.

\paragraph{Matrix scaling.} For bids $a$ that are positive on $S$ and factors $\theta\in(0,1]^n$ and $\pi\in(0,1]^m$, let
\begin{equation}
\label{eq:scaling_maps}
\Theta_a(\pi)_i=\min\Bigl\{1,\ \frac{B_i}{\sum_{j\in M_i}a_{ij}\pi_j}\Bigr\},\qquad
\Pi_a(\theta)_j=\min\Bigl\{1,\ \frac{C_j}{\sum_{i\in N_j}\theta_ia_{ij}}\Bigr\}.
\end{equation}
The projection of $a$ is $D_\theta aD_\pi$ for any pair of factors with $\theta=\Theta_a(\pi)$ and $\pi=\Pi_a(\theta)$ (Lemma~\ref{lem:md_scaling}). The factors $\theta$ and $\pi$ scale the proportional-response bids down whenever the total of an agent exceeds its budget or the total of a project exceeds its cap. At an optimal allocation $x^*$, the price factors of Section~\ref{sec:theory_cvxopt} are such a pair for the bids $a_{ij}=v_{ij}x^*_j$, where $\Pi_a(\theta)_j=1$ if $x^*_j=0$, and $D_\theta aD_\pi$ is then an optimal solution by \ref{cond:K1}. One step of the mirror descent algorithm multiplies the funding of every project by its discounted appeal,
\begin{equation}
\label{eq:cpr_alloc}
x^{k+1}_j=x^k_j\,\pi^{k+1}_jA_j(\theta^{k+1}),
\end{equation}
so a project whose funding converges to a positive value must have $\pi_jA_j=1$ in the limit, which is exactly condition \ref{cond:K1}. We also show that the funding of a project whose appeal stays below one by a fixed margin decays geometrically near a solution.

\paragraph{One round per step.} We compute the scaling by alternating the two maps of \eqref{eq:scaling_maps}, which is Sinkhorn's iteration \cite{sinkhorn1967concerning} with inequality constraints \cite{chizat2018scaling}. It is warm-started from the project factors of the previous step. One pass $\theta=\Theta_a(\pi)$, $\pi=\Pi_a(\theta)$ over both factors is called a \emph{round}, which costs $O(\nnz(v))$ operations. We repeat the rounds until the budget residual, the largest fraction of its budget by which an agent overspends, or underspends although $\theta_i<1$, is below a tolerance threshold (see \eqref{eq:md_residual} in Appendix~\ref{ap:md}). A final row scaling then removes any overspending and restores feasibility.

Without caps, once every agent's total bid exceeds its budget, a single round reduces to \eqref{eq:pr}. With caps, we call the resulting method \emph{capped proportional response}. In its simplest version, each mirror descent step takes a single round followed by the final row scaling, yielding a closed-form update: form the bids, scale rows to the budgets, scale columns to the caps, and rescale any row that still exceeds its budget (which can occur when a warm-started $\pi_j$ increases).

\begin{theorem}[Capped proportional response]
\label{thm:cpr}
Run capped proportional response from an allocation $x^0>\mathbf{0}$, and let $b^0$ be any matrix that is positive on $S$ and has allocation $x^0$.
\begin{enumerate}[label=\textup{(\alph*)},ref=\textup{(\alph*)},leftmargin=*,itemsep=1pt,topsep=2pt]
\item\label{cpr:exact} With exact projections, $f(b^k)-f^*\le\KL(b^*\|b^0)/k$ for every optimal solution $b^*$ and every $k\ge1$, and $b^k$ converges to an optimal solution with maximal support, i.e., one whose support is the union of the supports of all optimal solutions.
\item\label{cpr:round} With exact projections and any $\mathrm{tol}>0$, the first round of the warm-started scaling already has a residual of at most $\mathrm{tol}$ at every step $k\ge K(\mathrm{tol})$, where $K(\mathrm{tol})=O(1/\mathrm{tol}^2)$, and $K(\mathrm{tol})=O(\log(1/\mathrm{tol}))$ if the allocations converge linearly.
\item\label{cpr:inexact} With projections stopped at tolerances $\mathrm{tol}_k\le1$ such that $\sum_k\mathrm{tol}_k<\infty$, the iterates still converge to an optimal solution of maximal support, and $\min_{1\le l\le k}f(b^l)-f^*=O(1/k)$.
\end{enumerate}
\end{theorem}

Together with Proposition~\ref{prop:utility_stability}, part~\ref{cpr:exact} implies that the utilities of the agents converge at the rate $O(1/\sqrt{k})$. Parts~\ref{cpr:exact} and \ref{cpr:inexact} (Propositions~\ref{prop:md_support} and~\ref{prop:md_inexact}) rely on the theory of Bregman proximal gradient methods \cite{bauschke2017descent,yang2026inexact}. Since $f$ is $1$-smooth relative to $h$, each step is a Bregman proximal gradient step with step size $1$, and a scaling stopped at the tolerance $\mathrm{tol}$ is such a step with an error proportional to $\mathrm{tol}$ (Lemma~\ref{lem:md_criterion}). Summable errors preserve the convergence of the exact method \cite{yang2026inexact}. Part~\ref{cpr:round} concerns the exact iteration and explains why the scaling algorithm is cheap: consecutive bids differ only by a column scaling, $a^{k+1}_{ij}=a^k_{ij}\,x^k_j/x^{k-1}_j$, so the previous factors are almost exact once the allocation changes slowly. More precisely, the residual after the first round is bounded by the last change of the allocation (Lemma~\ref{lem:md_one_round}), and along the exact iteration this change tends to zero (Theorem~\ref{thm:md_one_round}). With the tolerance level $10^{-4}$, the scaling algorithm took $1.0004$ to $1.0013$ rounds per step on average in our tuning experiments (Remark~\ref{rem:md_counts}). This suggests taking exactly one round per step.

Part~\ref{cpr1:local} of the next theorem and our results on Newton's method (Theorems~\ref{thm:newton_local} and~\ref{thm:newton_hybrid}) rely on the following condition. Its name comes from linear programming, where an optimal basis that is both primal and dual nondegenerate gives unique primal and dual solutions, which are strictly complementary.

\begin{definition}[Nondegenerate optimal solution]
\label{def:nondegenerate}
An optimal solution $b^*$ with allocation $x^*$ and dual optimal factors $(\theta^*,\pi^*)$ is \emph{nondegenerate} if
\begin{enumerate}[label=\textup{(\roman*)},ref=\textup{(\roman*)},leftmargin=*,itemsep=1pt,topsep=2pt]
\item\label{nd:sc} strict complementarity holds: every agent with $\theta^*_i=1$ spends less than $B_i$, every project with $\pi^*_j=1$ has $x^*_j<C_j$, and every project with $x^*_j=0$ has $A_j(\theta^*)<1$; and
\item\label{nd:unique} $b^*$ is the unique optimal solution, and $(\theta^*,\pi^*)$ are the unique dual optimal factors.
\end{enumerate}
\end{definition}

Under condition \ref{nd:sc}, the classes $M^c$, $M^0$ and $M^<$ of Section~\ref{sec:theory_cvxopt} consist of exactly the projects at their caps, the semi-funded projects and the unfunded projects, respectively, and $N^b=\{i:\theta^*_i<1\}$ of exactly the agents who exhaust their budgets. Condition~\ref{nd:unique} is a separate assumption, since \eqref{eq:lindahl_eq} can have several optimal solutions (Theorem~\ref{thm:alternative_opt}). Its primal part holds, for example, when the columns of $v$ are linearly independent (Corollary~\ref{cor:unique_solution}).

\begin{theorem}[Exactly one round per step]
\label{thm:cpr_one}
Consider capped proportional response with exactly one round per step, and let $\mu^k=-\log\pi^k$.
\begin{enumerate}[label=\textup{(\alph*)},ref=\textup{(\alph*)},leftmargin=*,itemsep=1pt,topsep=2pt]
\item\label{cpr1:tv} If $\sum_k\|\mu^{k+1}-\mu^k\|_\infty<\infty$, then $b^k$ converges to an optimal solution of maximal support, and $\min_{1\le l\le k}f(b^l)-f^*=O(1/k)$.
\item\label{cpr1:local} Suppose that \eqref{eq:lindahl_eq} has a nondegenerate optimal solution $b^*$ (Definition~\ref{def:nondegenerate}). Once the iterates $(x^k,\pi^k)$ enter a sufficiently small neighborhood of $(x^*,\pi^*)$, they converge linearly to $(x^*,\pi^*)$, and the condition of \ref{cpr1:tv} holds.
\end{enumerate}
\end{theorem}

Part~\ref{cpr1:tv} is proved in Proposition~\ref{prop:md_one_tv}. A single round from any warm start leaves a residual of at most $e^{\|\mu^{k+1}-\mu^k\|_\infty}-1$ (Lemma~\ref{lem:md_warm_any}). If the cap multipliers have finite variation, these residuals are summable, and the argument for Theorem~\ref{thm:cpr}\ref{cpr:inexact} applies.

For part~\ref{cpr1:local}, we first show that the step without the final row scaling is a contraction near $(x^*,\pi^*)$ in a suitable norm (Theorem~\ref{thm:md_local}), and we then extend linear convergence to the full step (Theorem~\ref{thm:md_local_final}). Two quantities bound the rate of this contraction. The first is the largest appeal $A_j(\theta^*)$ of an unfunded project. Near the solution, every step multiplies the allocation of such a project by approximately its appeal, so a project that is almost funded loses its funding slowly. The second is a number $\kappa<1$, the spectral norm of a symmetric matrix of the appeal and spending shares at $b^*$. Under strict complementarity, this norm reaches one only when primal or dual uniqueness fails. On small random instances, the rates that the linearized step predicts match the measured ones up to $0.002$ without the final row scaling and up to $0.02$ with it (Remark~\ref{rem:md_local_rates}).

Whether the one-round method converges without the summability condition in \ref{cpr1:tv} remains open.

We regard capped proportional response as a natural dynamics: an agent needs to know only its own values and the current funding and discounts of the projects it values, and a project only the bids it receives.

\section{Newton's method on the active face}
\label{sec:newton}

As the local analysis of Section~\ref{sec:dynamics} shows, proportional response slows down when the appeal of an unfunded project is close to one. Proposition~\ref{prop:kkt} suggests a resolution: once we know the binding constraints, the optimality conditions \ref{cond:K0}--\ref{cond:K2} are a small smooth system.

\paragraph{The face system.} We call a guess $(N^b,M^c,M^0,M^<)$ of the agents whose budgets bind and of the three project classes a \emph{face}. On a face we set $\theta_i=1$ for $i\notin N^b$, $x_j=C_j$ on $M^c$ and $x_j=0$ on $M^<$, and keep as unknowns $\lambda=(\lambda_i)_{i\in N^b}$, or equivalently $\theta_i=e^{-\lambda_i}$, and $(x_j)_{j\in M^0}$. By \ref{cond:K1}, a funded project has $\pi_j=1/A_j(\theta)$. Thus, on the funded projects $M^+=M^c\cup M^0$, the prices are $P_{ij}=v_{ij}\theta_i/A_j(\theta)$, the contributions $b_{ij}=P_{ij}x_j$, and agent $i$ spends $s_i=\sum_{j\in M^+}P_{ij}x_j$. It remains to solve
\begin{equation}
\label{eq:face_system}
\sum_{j\in M^c}\frac{v_{ij}\theta_iC_j}{A_j(\theta)}+\sum_{j\in M^0}\frac{v_{ij}\theta_ix_j}{A_j(\theta)}=B_i\quad(i\in N^b),\qquad \sum_{i\in N}v_{ij}\theta_i=1\quad(j\in M^0),
\end{equation}
that is, the agents of $N^b$ exhaust their budgets, and the projects of $M^0$ carry no discount. The system is square, with $|N^b|+|M^0|$ unknowns. By the converse in Proposition~\ref{prop:kkt}, a solution is an optimal solution to \eqref{eq:lindahl_eq} as soon as it passes the primal--dual feasibility conditions that the face leaves out:
\begin{equation}
\label{eq:face_signs}
\begin{aligned}
&\theta_i\le1\ (i\in N^b),\qquad s_i\le B_i\ (i\notin N^b),\\
&A_j\ge1\ (j\in M^c),\qquad 0\le x_j\le C_j\ (j\in M^0),\qquad A_j\le1\ (j\in M^<).
\end{aligned}
\end{equation}

\paragraph{Newton's method.} We solve \eqref{eq:face_system} by Newton's method in the scale-invariant form $\log(s_i/B_i)=0$ ($i\in N^b$) and $\log A_j(\theta)=0$ ($j\in M^0$), whose residual $F$ is independent of the budget units. Eliminating the step in $\lambda$ leaves a symmetric linear system with only $|M^+|\le m$ unknowns in the Gram matrix $\sum_{i\in N^b}p_ip_i^\top/s_i$ of the agents' prices $p_i=(P_{ij})_{j\in M^+}$ (Appendix~\ref{ap:newton_reduction}). A Newton step therefore costs $O(\sum_{i\in N}|M_i|^2+m^3)$ operations, linear in the number of agents. We take damped steps by using a line search on the residual $\|F\|_2^2$. After each step, we check the sign conditions \eqref{eq:face_signs}, reassign every violating index to the corresponding class, and continue on the new face. This is the primal--dual active-set strategy, a method of semismooth Newton type \cite{qi1993nonsmooth,hintermuller2002primal}.

\paragraph{The dual view.} The system \eqref{eq:face_system} also follows from the dual of \eqref{eq:lindahl_eq}. For given budget multipliers $\lambda$, the optimal cap multipliers are $\mu_j=\max\{0,\log A_j(e^{-\lambda})\}$. Substituting them shows that the dual problem amounts to minimizing a convex function $\mathcal D$ over $\lambda\ge\mathbf{0}$, and by strong duality its minimum is $-f^*$. Hence, for every feasible $b$ and every $\lambda\ge\mathbf{0}$,
\begin{equation}
\label{eq:dual_gap}
f(b)-f^*\le f(b)+\mathcal D(\lambda),\qquad \mathcal D(\lambda)=\sum_{i\in N}B_i\lambda_i+\sum_{j\in M}C_j\max\bigl\{0,\log A_j(e^{-\lambda})\bigr\},
\end{equation}
and the right-hand side of the inequality is zero at an optimal pair. The terms of $\mathcal D$ have kinks at $A_j=1$. A face selects the smooth piece of each term and imposes $\log A_j(e^{-\lambda})=0$ for $j\in M^0$, and \eqref{eq:face_system} is the KKT system of the resulting smooth problem, with the allocations $x_j$ ($j\in M^0$) as the multipliers of these constraints (Lemma~\ref{lem:face_kkt}).

\begin{theorem}[Local quadratic convergence]
\label{thm:newton_local}
Let $b^*$ be an optimal solution with dual optimal factors $(\theta^*,\pi^*)$ that satisfies strict complementarity, part~\ref{nd:sc} of Definition~\ref{def:nondegenerate}. The Jacobian of the system \eqref{eq:face_system} of its face at the solution is nonsingular if and only if $b^*$ is nondegenerate, that is, if and only if part~\ref{nd:unique} holds as well. In this case, Newton's method on this face converges quadratically from every nearby starting point. The line search accepts its full steps, and its iterates satisfy \eqref{eq:face_signs} strictly, so the face never changes.
\end{theorem}

Thus, the Jacobian is singular in exactly the two ways in which Section~\ref{sec:theory_cvxopt} allows non-uniqueness: along directions of the polytope of Theorem~\ref{thm:alternative_opt}, and along rescalings of the factors of a group of agents and capped projects whose budgets and caps balance (Proposition~\ref{prop:dual_scale}). The proof writes the Jacobian as a row scaling of the KKT matrix of the dual restricted to the face (Lemma~\ref{lem:face_kkt} and \eqref{eq:face_jacobian} in Appendix~\ref{ap:newton}), shows that its kernel consists of exactly these directions (Lemmas~\ref{lem:face_kernel} and~\ref{lem:face_degeneracy}), and then applies the classical local theory of Newton's method \cite[Theorem~11.2]{nocedal2006numerical}.

Theorem~\ref{thm:newton_local} is a local guarantee: starting far away from the solution, active-set Newton can cycle or fail to converge. Capped proportional response is complementary to this. With exact projections or summable tolerances, it converges from every positive starting point (Theorem~\ref{thm:cpr}), but near the solution it can be much slower than Newton's method. Our hybrid algorithm combines the two.

\paragraph{MD-Newton.} Our hybrid algorithm, MD-Newton, first runs $k_0$ steps of capped proportional response with one round per step. It then obtains a face from the current iterate $(x,\theta,\pi)$: the agents with $\theta_i<1$ form $N^b$, the projects with $\pi_j<1$ form $M^c$, the remaining projects with $x_j\le\vartheta C_j$, for a small cutoff $\vartheta>0$, form $M^<$, and all other projects form $M^0$. Newton's method starts from this iterate on this face. The attempt succeeds if, within a fixed number of steps, Newton's method converges, up to the tolerances stated below, to a solution of \eqref{eq:face_system} that satisfies \eqref{eq:face_signs}. Such a solution is optimal by Proposition~\ref{prop:kkt}, and the algorithm stops. Otherwise, proportional response continues from the iterate at which it was interrupted, and Newton's method is tried again once the number of proportional-response steps has doubled. The next theorem gives conditions under which every sufficiently late attempt starts on the correct face and converges quadratically.

\begin{theorem}[Finite identification and quadratic convergence]
\label{thm:newton_hybrid}
Suppose that \eqref{eq:lindahl_eq} has a nondegenerate optimal solution $b^*$ (Definition~\ref{def:nondegenerate}) with allocation $x^*$, and let $0<\vartheta<x^*_j/C_j$ for every $j\in M^0$. Run capped proportional response from an allocation $x^0>\mathbf{0}$, with exact projections or with summable projection tolerances. Then there is a $K\ge1$ such that, for every $k\ge K$, the face obtained from the $k$th iterate is the face of $b^*$, and Newton's method started from this iterate converges quadratically to the optimal solution, with iterates that satisfy \eqref{eq:face_signs}. The same holds with exactly one round per step, provided that $x^k\to x^*$.
\end{theorem}

We prove Theorems~\ref{thm:newton_local} and~\ref{thm:newton_hybrid} in Appendices~\ref{ap:newton_local_proof} and~\ref{ap:newton_hybrid_proof}. If the steps after a failed Newton attempt use summable tolerances, MD-Newton converges to an optimal solution on every instance, even a degenerate one (Theorem~\ref{thm:cpr}\ref{cpr:inexact}). Our implementation uses one round per step, for which Theorem~\ref{thm:newton_hybrid} assumes that the allocations converge. It stops when \eqref{eq:face_signs} holds up to a relative slack of $10^{-12}$ and the residual of \eqref{eq:face_system} is at most $10^{-14}$, or at most $10^{-12}$ once the line search finds no further decrease. It then restores feasibility, and \eqref{eq:dual_gap} bounds the objective gap of the returned point. With $k_0=20$, the first attempt succeeded in all of our experiments.

When primal or dual uniqueness fails, Newton's method with least-squares steps still converges quadratically under strict complementarity (Theorem~\ref{thm:newton_singular}). Our implementation uses an LU factorization and relies on its safeguards (Remark~\ref{rem:newton_singular}).

\section{Splitting methods}
\label{sec:theory_badmm}

In the mirror descent step, the budget and cap multipliers are coupled, which prevents a simple closed-form update. Introducing an auxiliary variable $\beta$ with the constraint $b=\beta$ and a corresponding dual variable $U$ reformulates \eqref{eq:lindahl_eq} in the standard form of the alternating direction method of multipliers (ADMM). One block carries the objective and one family of constraints, the other block the other family. Standard ADMM uses a quadratic penalty in the augmented Lagrangian. Then the first block update requires the solution of scalar equations with the Lambert $W$ function (Appendix~\ref{ap:admm}). Using a Bregman distance instead of the quadratic penalty avoids these equations \cite{wang2014bregman}. With the Bregman distance generated by the entropy $h$, both block updates are given in multiplicative closed form, akin to proportional response (Appendix~\ref{ap:splitting}). \emph{BADMM} pairs the objective with the caps, so that its first block separates over the projects and its second block scales the rows to the budgets. \emph{LBADMM} pairs the objective with the budgets and linearizes it through relative smoothness, which adds the proximal term $\KL(x\|x^k)$ of the allocations \cite{wang2014bregman}. Its iteration $k$ reads
\begin{equation}
\label{eq:lbadmm_main}
b^{k+1}_{ij}=K_i\sqrt{v_{ij}x^k_j\,\beta^k_{ij}}\;e^{U^k_{ij}/2},\qquad
\beta^{k+1}_{ij}=L_j\,b^{k+1}_{ij}\,e^{-U^k_{ij}},\qquad
U^{k+1}=U^k+\tau(\beta^{k+1}-b^{k+1}),
\end{equation}
where $K_i\le1$ scales row $i$ to its budget and $L_j\le1$ scales column $j$ to its cap. The update of the variable $b$ is a proportional-response-like step with step size $1/2$, which takes the geometric mean of the bid $v_{ij}x^k_j$ and $\beta^k_{ij}$ and then tilts it by the dual variable (Appendix~\ref{ap:lbadmm_dynamics}). Both methods cost $O(\nnz(v))$ operations per iteration, and with a sufficiently small constant dual step size they converge from every positive start (Theorem~\ref{thm:convergence}).

Standard ADMM converges by classical theory \cite{boyd2011distributed}, whereas the Bregman variants require a separate analysis, because optimal solutions can lie on the boundary, where $\nabla h$ is unbounded.

\begin{theorem}[Convergence of the iterates]
\label{thm:convergence}
Let $(b^k,\beta^k,U^k)$ be generated by BADMM or LBADMM from starting points that are positive on $S$, with $U^0=\mathbf{0}$ and a constant dual step size $0<\tau\le\rho/(2\bar M)$, where $\rho$ is the penalty parameter ($\rho=1$ for LBADMM) and $\bar M=\max\{\max_iB_i,\max_jC_j\}$. Then $b^k$ and $\beta^k$ converge to an optimal solution $b^*$ of \eqref{eq:lindahl_eq} with maximal support.
\end{theorem}

\begin{proposition}[BADMM and LBADMM return Lindahl prices]
\label{prop:lbadmm_prices}
Under the assumptions of Theorem~\ref{thm:convergence}, the scalings $K^k$ and $L^k$ and the dual variable $U^k$ of LBADMM converge to $\bar K$, $\bar L$ and $\bar U$. The factors $\theta_i=\bar K_i^2$ and $\pi_j=\bar L_j$ are those of a dual optimal solution of \eqref{eq:lindahl_eq}, so $P_{ij}=v_{ij}\theta_i\pi_j$ are the Lindahl prices of Section~\ref{par:lindahl_prices}, and $\bar U_{ij}=\log\pi_j$ for all $i\in N_j$ on every funded project $j$. For BADMM, where $L^k_i\le1$ scales row $i$ to its budget in the $\beta$-update and $\mu^k_j\ge0$ is the cap multiplier of project $j$ in the $b$-update, the same holds with $L^k$, $\mu^k$ and $U^k$ converging to $\bar L$, $\bar\mu$ and $\bar U$, the factors $\theta_i=\bar L_i^{\rho}$ and $\pi_j=e^{-\bar\mu_j}$, and $\bar U_{ij}=\log\theta_i$ for all $i\in N_j$ on every funded project $j$.
\end{proposition}

For LBADMM, $e^{\bar U_{ij}}=\pi_j$ on the funded projects, so in the limit its $b$-update in \eqref{eq:lbadmm_main} responds to the discounted valuations $v_{ij}\pi_j$. We prove Theorem \ref{thm:convergence} and Proposition \ref{prop:lbadmm_prices} in Appendices~\ref{ap:conv_thm} and~\ref{ap:prices_proof}. They do not follow immediately from the theory of Bregman ADMM \cite{wang2014bregman}, which yields a nonincreasing Lyapunov function and vanishing residuals, but not the convergence of the iterates. We add a lower bound on the iterates wherever some optimal solution is positive and use the fact that every primal optimal solution forms a saddle point with every dual optimal solution. An argument of Opial's type \cite{opial1967weak} then shows that the whole sequence converges, to an optimal solution of maximal support. For the prices, a group of agents and capped projects whose budgets and caps balance requires a separate argument, because the primal limit fixes the factors of such a group only up to a common scale. Hence, BADMM and LBADMM are closed-form iterations whose global convergence requires no condition on the iterates, whereas for capped proportional response with a single pass per step we prove it only under a condition on the cap multipliers (Theorem~\ref{thm:cpr_one}). Our analysis uses a constant dual step size, but an adaptive one was significantly faster in our experiments (Remark~\ref{rem:tau_selection}).

However, standard ADMM reached the accuracy $10^{-6}$ faster than LBADMM and BADMM on every family of our main comparison (Tables~\ref{tab:main_cert} and~\ref{tab:main_gap}). Halley's method solves its scalar equations cheaply, and on dense instances ADMM needs less than a tenth of the iterations of LBADMM (Appendix~\ref{ap:admm}). With a fixed penalty parameter, a convergent ADMM run sets every project whose limiting appeal is below one to zero in finitely many iterations, whereas the multiplicative methods only shrink such projects asymptotically (Proposition~\ref{prop:admm_zero}). Unlike Newton's method, the three splitting methods require no factorization, so their cost per iteration stays linear in the number of nonzero valuations, however many projects are funded.

\section{Experiments}
\label{sec:numerical}

\paragraph{Setup.} We compare eight methods. \emph{MD-scaling} is capped proportional response with the scaling run to the tolerance $10^{-4}$, and \emph{MD-scaling (1 round)} takes one round per step. \emph{MD-Newton} is the method of Section~\ref{sec:newton} with $k_0=20$. \emph{LBADMM} and \emph{BADMM} are the splitting methods of Section~\ref{sec:theory_badmm}. As baselines, we use \emph{ADMM}, that is, standard ADMM with its scalar equations solved to the tolerance $10^{-12}$, \emph{Frank--Wolfe} with a warm-started linear-programming oracle, and \emph{MOSEK} \cite{mosek}, the interior-point solver used by \cite{kroer2025computing}, applied to the exponential-cone model of \eqref{eq:lindahl_eq} at tolerance $10^{-6}$ and at its default tolerance $10^{-8}$. We chose all parameters on separate tuning instances and then fixed them (Appendix~\ref{ap:implementation_details}). Table~\ref{tab:as_run} lists where the methods as run differ from the versions covered by our theorems. 

\begin{table}[t]
\caption{The methods as analyzed and as run.}
\label{tab:as_run}
\centering
\small
\begin{tabular}{@{}>{\raggedright\arraybackslash}p{0.2\textwidth}>{\raggedright\arraybackslash}p{0.43\textwidth}>{\raggedright\arraybackslash}p{0.3\textwidth}@{}}
\toprule
Method & Analyzed & Run \\
\midrule
MD-scaling & exact projections, or tolerances with a finite sum (Theorem~\ref{thm:cpr}) & the fixed tolerance $10^{-4}$, for which the best iterate comes within a constant times $10^{-4}$ of $f^*$ (Proposition~\ref{prop:md_inexact}) \\
\addlinespace
MD-scaling (1 round) and the proportional-response steps of \mbox{MD-Newton} & convergence if the cap multipliers have finite variation, and linear convergence near a nondegenerate optimal solution (Theorem~\ref{thm:cpr_one}) & one round per step \\
\addlinespace
Newton phase of \mbox{MD-Newton} & under strict complementarity, quadratic convergence with Newton steps if the optimal solution and its multipliers are unique (Theorem~\ref{thm:newton_local}), and with least-squares steps otherwise (Theorem~\ref{thm:newton_singular}) & Newton steps by an LU factorization, with a line search and the sign conditions \eqref{eq:face_signs} \\
\addlinespace
BADMM, LBADMM & constant dual step size (Theorem~\ref{thm:convergence}, Proposition~\ref{prop:lbadmm_prices}) & adaptive dual step size (Remark~\ref{rem:tau_selection}) \\
\addlinespace
ADMM & fixed penalty parameter \cite{boyd2011distributed} & penalty parameter adapted by residual balancing \\
\bottomrule
\end{tabular}
\end{table}

We generated three families of $20$ random instances with $n=5{,}000$ and $m=200$. In the \emph{dense} family, every valuation is uniform on $[2,10]$. In the \emph{sparse} family, each agent values every project independently with probability $0.1$ and, in addition, one project chosen at random, so it values at least one project and about $21$ on average. The positive valuations are again uniform on $[2,10]$. The \emph{approval} family consists of the same instances as the sparse family, but with every positive valuation replaced by $2$, which mimics approval ballots. Budgets and caps are uniform on $[2,10]$, and we scale the caps so that $\sum_jC_j=1.25\sum_iB_i$ to make the problems nontrivial. The real instances are ten approval elections from Pabulib \cite{faliszewski2023participatory} with \expnum{datasets.poland-warszawa-2023-praga-polnoc.n} to \expnum{datasets.poland-wrocaw-2015-150-500.n} voters and up to \expnum{datasets.poland-warszawa-2023.nnz} approvals (Table~\ref{table:data_information} and Appendix~\ref{ap:real_data_information}). To test how the methods scale, we also generated $20$ much larger instances per family, with about $2\cdot10^7$ nonzero valuations each: $n=10^6$ agents for the sparse and approval families, and $n=10^5$ agents for the dense family. We refer to the runs on these instances as the large-scale study.

\begin{table}[t]
\caption{The election instances. The column ``distinct ballots'' counts the different approval sets. The last column is the share of voters for whom the local condition of cap-sufficiency fails (Definition~\ref{def:cap_sufficient}); cap-sufficiency guarantees that every voter exhausts its budget.}
\label{table:data_information}
\centering
\resizebox{\textwidth}{!}{\begin{tabular}{lrrrrrr}
\toprule
Election & voters $n$ & projects $m$ & nonzeros & distinct ballots & $\sum_j C_j / \sum_i B_i$ & voters failing cap-suff.\ (\%) \\
\midrule
Warszawa 2023 Praga-P{\'o}{\l}noc & 2{,}818 & 91 & 32{,}433 & 2{,}503 & 6.2 & 29 \\
Warszawa 2024 Bielany & 5{,}501 & 100 & 63{,}803 & 4{,}921 & 5.9 & 27 \\
Warszawa 2022 Ursyn{\'o}w & 6{,}672 & 107 & 77{,}302 & 5{,}759 & 4.5 & 64 \\
Warszawa 2021 Bielany & 8{,}172 & 132 & 85{,}523 & 6{,}498 & 4.0 & 84 \\
Warszawa 2020 Ursyn{\'o}w & 10{,}105 & 121 & 114{,}796 & 8{,}781 & 5.1 & 69 \\
Wroc{\l}aw 2015 & 131{,}778 & 197 & 131{,}778 & 197 & 11.1 & 22 \\
Warszawa 2020 Praga-Po{\l}udnie & 14{,}897 & 134 & 136{,}254 & 11{,}426 & 5.3 & 65 \\
Amsterdam 252 & 8{,}520 & 85 & 154{,}755 & 8{,}244 & 3.7 & 36 \\
Amsterdam 621 & 10{,}081 & 60 & 180{,}141 & 9{,}750 & 3.1 & 47 \\
Warszawa 2023 & 78{,}904 & 138 & 648{,}967 & 68{,}844 & 5.8 & 55 \\
\bottomrule
\end{tabular}
}
\end{table}

All methods run with $16$ threads on the same machine. For MOSEK we measure the time that the solver reports, and all solve times exclude the evaluation of the equilibrium gap (Appendix~\ref{ap:implementation_details}). The other methods run for up to twice the time that MOSEK takes at its default tolerance, with a minimum of $30$ seconds and a maximum of $30$ minutes, and for up to $30$ seconds in the large-scale study. A level that a method does not reach in that time appears as $\infty$ or $(k/N)$ in the tables (see the caption of Table~\ref{tab:main_cert}), and Appendix~\ref{ap:more_results} discusses these cases. The reference value $f^*$ is computed by a reference run of capped proportional response with near-exact projections (tolerance $10^{-10}$), started from the best point that any method returned and stopped after $20$ seconds. The reference run is not plotted, and it lowers the best value of the methods by at most $10^{-13}\sum_i B_i$. We evaluate the equilibrium gap whenever a method's solve time grows by a factor of $10^{1/5}$ ($10^{1/2}$ in the large-scale study) and report the first time at which it is at most the given level.

\begin{figure}[t]
\centering
\includegraphics[width=\textwidth]{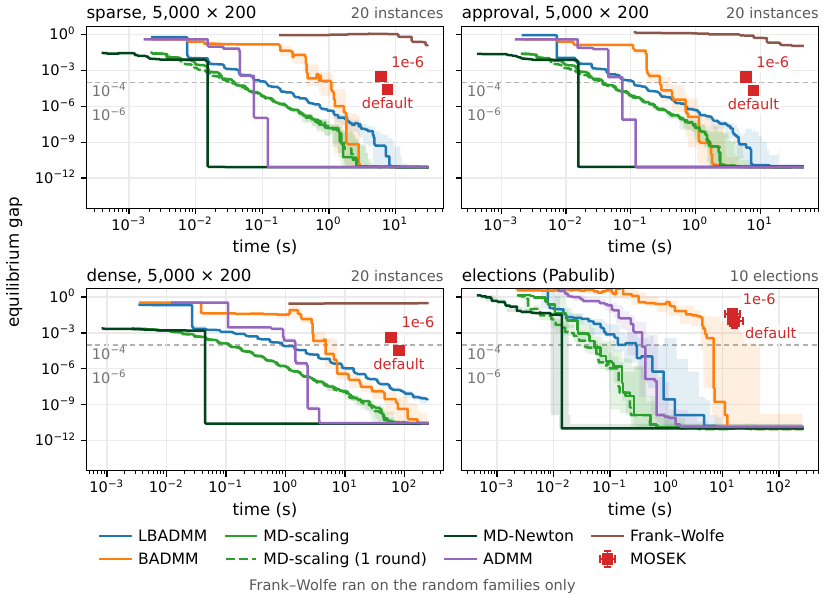}
\caption{Equilibrium gap \eqref{eq:certificate} against time: medians over the instances of each family, with bands from the 25th to the 75th percentile. MOSEK is shown by the median time and equilibrium gap of its two tolerances.}
\label{fig:overview}
\end{figure}

\begin{table}[t]
\caption{Median time in seconds until the equilibrium gap \eqref{eq:certificate} is at most $10^{-4}$ and $10^{-6}$. A count $(k/N)$ means that only $k$ of the $N$ instances reached the level, and $\infty$ that the median instance did not. Frank--Wolfe ran on the random families only.}
\label{tab:main_cert}
\centering
\resizebox{\textwidth}{!}{\begin{tabular}{lrrrrrrrr}
\toprule
 & \multicolumn{2}{c}{random sparse} & \multicolumn{2}{c}{random approval} & \multicolumn{2}{c}{random dense} & \multicolumn{2}{c}{Pabulib} \\
\cmidrule(lr){2-3}\cmidrule(lr){4-5}\cmidrule(lr){6-7}\cmidrule(lr){8-9}
Method & $10^{-4}$ & $10^{-6}$ & $10^{-4}$ & $10^{-6}$ & $10^{-4}$ & $10^{-6}$ & $10^{-4}$ & $10^{-6}$ \\
\midrule
LBADMM & 0.11 & 0.74 & 0.11 & 0.71 & 0.86 & 14 & 0.21 & 0.85\,{\scriptsize(9/10)} \\
BADMM & 0.89 & 1.7 & 0.28 & 0.70 & 4.5 & 7.2 & 7.2\,{\scriptsize(8/10)} & 7.2\,{\scriptsize(8/10)} \\
MD-scaling & 0.038 & 0.23 & 0.037 & 0.23 & 0.11 & 1.1 & 0.059 & 0.17 \\
MD-scaling (1 round) & 0.034 & 0.22 & 0.035 & 0.24 & 0.11 & 1.1 & 0.040 & 0.14 \\
MD-Newton & \textbf{0.015} & \textbf{0.015} & \textbf{0.015} & \textbf{0.015} & \textbf{0.044} & \textbf{0.044} & \textbf{0.014} & \textbf{0.014} \\
ADMM & 0.075 & 0.075 & 0.074 & 0.074 & 1.4 & 2.3 & 0.39 & 0.50 \\
Frank--Wolfe & $\infty$\,{\scriptsize(0/20)} & $\infty$\,{\scriptsize(0/20)} & $\infty$\,{\scriptsize(0/20)} & $\infty$\,{\scriptsize(0/20)} & $\infty$\,{\scriptsize(0/20)} & $\infty$\,{\scriptsize(0/20)} & -- & -- \\
MOSEK & 7.6\,{\scriptsize(19/20)} & $\infty$\,{\scriptsize(0/20)} & 7.9 & $\infty$\,{\scriptsize(0/20)} & 87\,{\scriptsize(16/20)} & $\infty$\,{\scriptsize(0/20)} & $\infty$\,{\scriptsize(1/10)} & $\infty$\,{\scriptsize(0/10)} \\
\bottomrule
\end{tabular}
}
\end{table}

\paragraph{Equilibrium accuracy.} MD-Newton is the fastest method in the median at both levels on every family (Figure~\ref{fig:overview}, Table~\ref{tab:main_cert}). Capped proportional response alone, with one round per step, reaches the equilibrium gap $10^{-4}$ on the random families in \expnum{main-cert.md-scaling-1-round.sparse-1e-4} to \expnum{main-cert.md-scaling-1-round.dense-1e-4} seconds and $10^{-6}$ in \expnum{main-cert.md-scaling-1-round.sparse-1e-6} to \expnum{main-cert.md-scaling-1-round.dense-1e-6} seconds. Running the scaling to the tolerance $10^{-4}$ instead of a single round changes these times little. At $10^{-6}$, ADMM is second to MD-Newton on the sparse and approval families (\expnum{main-cert.admm.sparse-1e-6} and \expnum{main-cert.admm.approval-1e-6} seconds), but it is slower than capped proportional response on the dense family and on the elections. LBADMM and BADMM reach $10^{-6}$ on all instances of the three random families, but they are slower than capped proportional response and miss this level on one and two elections, respectively. Frank--Wolfe reaches $10^{-4}$ on no instance. Its objective gap decreases slowly per iteration, and the usual convergence bound does not apply, because the objective has an infinite curvature constant (Appendix~\ref{ap:more_results}).

MOSEK needs \expnum{main-gap.mosek.sparse-1e-6} to \expnum{main-gap.mosek.dense-1e-6} seconds for an objective gap of $10^{-6}$ on the random families, and it reaches this gap on only \expnum{main-gap.mosek.real-1e-6-reached} elections (Table~\ref{tab:main_gap}). However, none of its solutions, at either tolerance, has an equilibrium gap of at most $10^{-6}$, and on only \expnum{main-cert.mosek.real-1e-4-reached} elections is its equilibrium gap at most $10^{-4}$. An accurate objective value therefore does not imply an equally accurate equilibrium. For example, on the dense tuning instances, the solutions at the default tolerance have a median objective gap of \expnum{solvers.mosek.dense-gap} but a median equilibrium gap of \expnum{solvers.mosek.dense-cert} (Table~\ref{tab:solvers}).

\begin{figure}[t]
\centering
\includegraphics[width=0.62\textwidth]{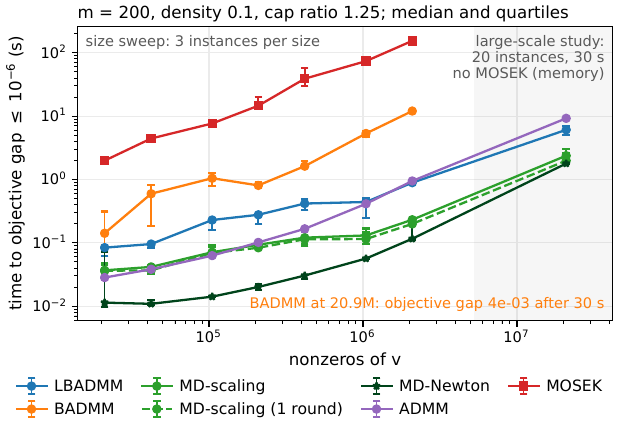}
\caption{Median time to the objective gap $10^{-6}$ against the number of nonzero valuations, on sparse instances with $m=200$.}
\label{fig:scaling}
\end{figure}

\begin{figure}[t]
\centering
\includegraphics[width=\textwidth]{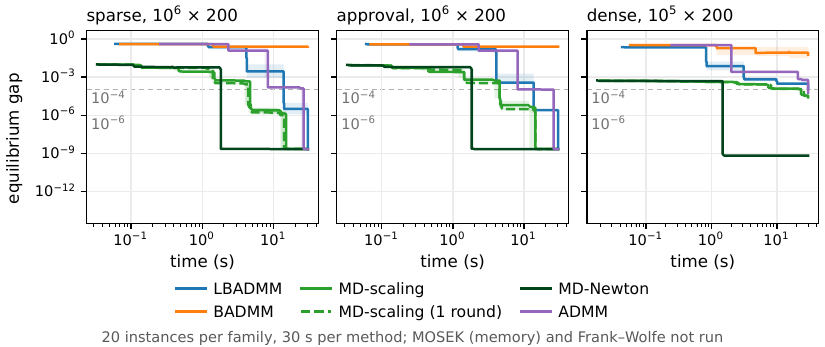}
\caption{Equilibrium gap \eqref{eq:certificate} against time in the large-scale study, as in Figure~\ref{fig:overview}.}
\label{fig:overview_large}
\end{figure}

\paragraph{Scaling.} Figure~\ref{fig:scaling} shows how the methods scale on the sparse family with $m=200$, from $2\cdot10^4$ to $2\cdot10^7$ nonzero valuations. Over this range, the time to the objective gap $10^{-6}$ grows at most about linearly in the number of nonzero valuations for every method that reaches it. MOSEK takes \expnum{sweep-size-gap.mosek.n-1000} seconds at the smallest size and \expnum{sweep-size-gap.mosek.n-100000} seconds at $2.1\cdot10^6$ nonzeros, where it uses $17.6$ GB of memory, so the largest instances do not fit into memory.
On the largest instances, MD-Newton reaches the equilibrium gap $10^{-6}$ in \expnum{large-scale.md-newton.sparse-cert-1e-6} seconds on both the sparse and the approval family, and the one-round version of capped proportional response reaches the objective gap $10^{-6}$ in \expnum{large-scale.md-scaling-1-round.sparse-gap-1e-6} and \expnum{large-scale.md-scaling-1-round.approval-gap-1e-6} seconds (Table~\ref{tab:large} and Figure~\ref{fig:overview_large}). The dense family with $10^5$ agents is the hardest for the first-order methods. MD-Newton reaches the equilibrium gap $10^{-6}$ there in \expnum{large-scale.md-newton.dense-cert-1e-6} seconds, while the others are still at objective gaps between \expnum{large-scale.admm.dense-final-gap} and \expnum{large-scale.badmm.dense-final-gap} after $30$ seconds.

\begin{table}[t]
\caption{Large-scale study: median time in seconds to the objective gap $10^{-6}$ and to the equilibrium gap $10^{-6}$ within the $30$ seconds given to each method, and the median objective gap of the returned point.}
\label{tab:large}
\centering
\resizebox{\textwidth}{!}{\begin{tabular}{lrrrrrrrrr}
\toprule
 & \multicolumn{3}{c}{large sparse (1{,}000{,}000 $\times$ 200)} & \multicolumn{3}{c}{large approval (1{,}000{,}000 $\times$ 200)} & \multicolumn{3}{c}{large dense (100{,}000 $\times$ 200)} \\
\cmidrule(lr){2-4}\cmidrule(lr){5-7}\cmidrule(lr){8-10}
 & obj.\ gap & eq.\ gap & obj.\ gap & obj.\ gap & eq.\ gap & obj.\ gap & obj.\ gap & eq.\ gap & obj.\ gap \\
Method & $10^{-6}$ & $10^{-6}$ & at 30\,s & $10^{-6}$ & $10^{-6}$ & at 30\,s & $10^{-6}$ & $10^{-6}$ & at 30\,s \\
\midrule
LBADMM & 6.1 & 30 & $1.5\times10^{-13}$ & 6.9 & 30 & $7.8\times10^{-12}$ & $\infty$\,{\scriptsize(0/20)} & $\infty$\,{\scriptsize(0/20)} & $8.0\times10^{-5}$ \\
BADMM & $\infty$\,{\scriptsize(0/20)} & $\infty$\,{\scriptsize(0/20)} & $4.0\times10^{-3}$ & $\infty$\,{\scriptsize(0/20)} & $\infty$\,{\scriptsize(0/20)} & $2.6\times10^{-3}$ & $\infty$\,{\scriptsize(0/20)} & $\infty$\,{\scriptsize(0/20)} & $3.7\times10^{-4}$ \\
MD-scaling & 2.4 & 15 & $1.0\times10^{-14}$ & 2.7 & 14 & $1.0\times10^{-14}$ & $\infty$\,{\scriptsize(0/20)} & $\infty$\,{\scriptsize(0/20)} & $1.1\times10^{-5}$ \\
MD-scaling (1 round) & 2.0 & 14 & $1.0\times10^{-14}$ & 2.6 & 14 & $1.0\times10^{-14}$ & $\infty$\,{\scriptsize(0/20)} & $\infty$\,{\scriptsize(0/20)} & $1.1\times10^{-5}$ \\
MD-Newton & \textbf{1.8} & \textbf{1.8} & $2.2\times10^{-14}$ & \textbf{1.8} & \textbf{1.8} & $2.0\times10^{-14}$ & \textbf{1.5} & \textbf{1.5} & $4.3\times10^{-14}$ \\
ADMM & 9.2 & 26 & $6.8\times10^{-13}$ & 9.1 & 26 & $7.4\times10^{-13}$ & $\infty$\,{\scriptsize(0/20)} & $\infty$\,{\scriptsize(0/20)} & $9.0\times10^{-6}$ \\
\bottomrule
\end{tabular}
}
\end{table}

Dense instances tend to have many projects that are almost funded, that is, with an appeal just below one. Such projects slow down capped proportional response (Theorem~\ref{thm:md_local}), whereas Newton's method converges quadratically once it starts on the correct face close enough to the solution (Theorem~\ref{thm:newton_local}). Appendix~\ref{ap:more_results} reports the progress per iteration (Figure~\ref{fig:iterations}), a comparison of conic solvers, the effect of the warm-up length on MD-Newton (Table~\ref{tab:warmup}), and sweeps over size, caps and density, in which MD-Newton is the fastest method except at the lowest density.

\section{Conclusion}
\label{sec:conclusion}

We studied the convex program of Kroer and Peters for Lindahl equilibrium with funding caps and proved that its optimal solutions yield unique agent utilities. To compute an equilibrium, we studied first-order methods for solving their convex program. Our strongest method is a hybrid algorithm that warm-starts with a capped variant of proportional response and then refines the iterate with active-set Newton steps. In our experiments on real elections, this method computes a $10^{-6}$-Lindahl equilibrium within a fraction of a second.

Several questions remain open. For capped proportional response with one round per step, we prove convergence only locally or under a condition on the variation of the cap multipliers, and an unconditional global proof is still missing. Our analysis of Newton's method is likewise local and assumes strict complementarity. At degenerate solutions, the implementation relies on its line search, its sign checks and the return to proportional response. Finally, all of our test instances have at most $200$ projects, as is typical for real elections. With many more projects, the cost of a Newton step, which is cubic in the number of funded projects, may favor first-order methods.

\begin{acks}
This research was supported by the Office of Naval Research awards \mbox{N00014-23-1-2374} and \mbox{N00014-26-1-2490}, and the National Science Foundation award \mbox{IIS-2238960}.
\end{acks}

\bibliographystyle{ACM-Reference-Format}
\bibliography{references}

\newpage
\appendix

\section{Cap-sufficiency and the normalization of valuations}
\label{ap:model_details}\label{ap:diag_scale_proof}
Budget exhaustion is not guaranteed at a Lindahl equilibrium, and the inequality constraints of \eqref{eq:lindahl_eq} accommodate this. A sufficient condition for every optimal solution to exhaust every budget is cap-sufficiency \cite{kroer2025computing}. Apart from Lemma~\ref{lemma:diag_scale}, none of our results assumes it.

\begin{definition}
\label{def:cap_sufficient}
An instance $(v,B,C)$ is \emph{cap-sufficient} if $\sum_{j\in M_i}C_j\ge\sum_{k\in N:\,M_i\cap M_k\ne\emptyset}B_k$ for every $i\in N$ and $\sum_{j\in M}C_j\ge\sum_{i\in N}B_i$.
\end{definition}

Cap-sufficiency can be verified prior to solving the model. The local condition says that the projects valued by agent $i$ can absorb the budgets of all agents who share a valued project with $i$, and the global condition plays the same role for the whole market. If $v_{ij}>0$ for all $i,j$, cap-sufficiency reduces to the global condition, which excludes only trivial instances. Indeed, if $v_{ij}>0$ for all $i,j$ and $\sum_jC_j<\sum_iB_i$, funding every project to its cap is a Lindahl equilibrium with the prices $P_{ij}=B_i/\sum_{k\in N}B_k$. For approval ballots with equal budgets the local condition is restrictive, and it fails for \expnum{datasets.poland-wrocaw-2015-150-500.failing-percent} to \expnum{datasets.poland-warszawa-2021-bielany.failing-percent} percent of the voters in the elections of Table~\ref{table:data_information}.

The normalization $v_{ij}>1$ on $S$ is obtained by rescaling the valuations of each agent. Under cap-sufficiency, such a rescaling changes neither the Lindahl equilibria nor the optimal solutions, which is the scale-freeness noted in \cite[Section~5.4]{kroer2025computing}.

\begin{lemma}
\label{lemma:diag_scale}
Let $(v,B,C)$ be a cap-sufficient instance with $v_{ij}>1$ on $S$, and let $v' = Dv$ for a diagonal matrix $D$ with positive entries such that $v'_{ij}>1$ on $S$. Then any Lindahl equilibrium $(x,P)$ for $(v,B,C)$ is also a Lindahl equilibrium for $(v',B,C)$, and any optimal solution $b^*$ of \eqref{eq:lindahl_eq} for $(v,B,C)$ is also optimal for $(v',B,C)$.
\end{lemma}

\begin{proof}
\begin{enumerate}
    \item \textbf{Lindahl equilibrium.} The candidate allocation and price pair $(x,P)$ is unchanged, so only the utility-maximization condition must be checked. Multiplying all valuations of one agent by a positive constant does not change that agent's maximizers. Thus $(x,P)$ is also a Lindahl equilibrium for the instance $(v',B,C)$.

    \item \textbf{Optimization.} Since $v_{ij}>1$ and $v'_{ij}>1$ on $S$, and the instance is cap-sufficient, every optimal solution satisfies the budget constraints tightly. Multiplying a row of $v$ by a positive constant therefore changes the objective only by a constant on the feasible set with tight budgets. Hence an optimal solution for one instance is optimal for the other.
\end{enumerate}
\end{proof}

\section{Structure of the optimal solutions: further results}
\label{ap:structure}

\subsection{The equilibrium gap of an optimal solution}
\label{ap:certificate_proof}

We show that the equilibrium gap of Section~\ref{ap:certificate} is zero at every optimal solution $b^*$. Let $x$ be the allocation of $b^*$, and let $(\theta^*,\pi^*)$ be dual optimal factors. By \ref{cond:K1}, agent $i$ pays for every funded project that it values, $\theta^*_i\pi^*_j$ per unit of value, so $\hat\theta_i=\theta^*_i\max_j\pi^*_j\le\theta^*_i$, with the maximum over the funded projects that it values, of which there is at least one (see the paragraphs after Proposition~\ref{prop:kkt}). Fix an agent $i$.
\begin{itemize}[leftmargin=*,itemsep=1pt,topsep=2pt]
\item If $\theta^*_i=1$, every project that agent $i$ values is at its cap (see the paragraphs after Proposition~\ref{prop:kkt}), so no affordable bundle yields a higher utility.
\item If $\theta^*_i<1$, agent $i$ exhausts its budget by \ref{cond:K2}. A funded project on which agent $i$ pays less per unit of value than $\hat\theta_i$, $\theta^*_i\pi^*_j<\hat\theta_i$, has $\pi^*_j<\hat\theta_i/\theta^*_i\le1$, so its cap binds by \ref{cond:K2}, and agent $i$ cannot buy more of it. An unfunded project that agent $i$ values has $A_j(\hat\theta)\le A_j(\theta^*)\le1$ by \ref{cond:K0}, so its price is $v_{ij}\hat\theta_i$, that is, $\hat\theta_i$ per unit of value, the highest price per unit of value that agent $i$ pays on a funded project. Therefore, $x$ takes every project with a lower price per unit of value up to its cap and spends the rest of the budget on projects with the price $\hat\theta_i$ per unit of value, which solves the fractional knapsack problem that defines $\hat u_i$.
\end{itemize}
In both cases $\hat u_i=u_i(x)$, so $\eqgap(b^*)=0$.

\subsection{Multiple optimal solutions}
\label{ap:multiple}

Linear dependence of the columns of $v$ does not by itself imply that the optimal solution is not unique. Two optimal solutions can differ only on the projects of $M^0$, those with $\pi_j=1$ and $A_j=1$ (Lemma~\ref{lem:J0}), and such a project may be unfunded, or at its cap, in a particular optimal solution. Therefore, the relevant dependence must involve the columns of $M^0$. In Table~\ref{table:fairness} (Appendix~\ref{ap:separable_example}), the four columns of $v$ are dependent, but only Projects 3 and 4 lie in $M^0$, and their columns are independent, so the optimal solution is unique. In Table~\ref{table:non_unique_lindahl}, all three projects lie in $M^0$, their columns are dependent, and there are multiple optimal solutions. In $b^*$ below, Projects 1 and 2 are at their caps with $\pi_j=1$, and Project 3 is unfunded.

\begin{table}[ht]
\centering
\begin{tabular}{lcccccl}\toprule
& $B_i$ & Project 1 & Project 2 & Project 3 \\ \midrule
Agent 1 &  3 & 2 & 4 & 3 \\
Agent 2 &  3 & 4 & 2 & 3 \\ \midrule
$C_j$ & & 3 & 3 & 6 \\ \bottomrule
\end{tabular}
\caption{An instance with multiple optimal solutions.}
\label{table:non_unique_lindahl}
\end{table}

Two optimal solutions with completely disjoint support are

\begin{equation}
\label{eq:alternative_opt}
\begin{aligned}
&b^* =
\begin{bmatrix}
1 & 2 & 0 \\
2 & 1 & 0 \\
\end{bmatrix},\
  b' =
\begin{bmatrix}
0 & 0 & 3 \\
0 & 0 & 3 \\
\end{bmatrix}.
\end{aligned}
\end{equation}

Note that the class $M^0$ can depend on the chosen dual optimal solution, whereas the polytope $\mathcal{X}^*$ does not, since it is the set of optimal allocations.

\paragraph{Checking uniqueness.} The optimal solution is unique if and only if $\mathcal{X}^*=\{x^*\}$, that is, if and only if no nonzero $d\in\RR^{M^0}$ satisfies
\begin{equation}
\label{eq:direction_J0}
\sum_{j\in M^0}v_{ij}d_j=0\quad(i\in N),\qquad d_j\ge0\ \text{ if } x^*_j=0,\qquad d_j\le0\ \text{ if } x^*_j=C_j .
\end{equation}
Every point of $\mathcal{X}^*$ satisfies \ref{cond:K0}--\ref{cond:K2} with the fixed dual factors and is therefore optimal, so the test involves only these linear constraints. If some solution of \eqref{eq:direction_J0} has $d_j\ne0$ for a project at zero or at its cap, it can be scaled so that $\sum_{x^*_j=0}d_j-\sum_{x^*_j=C_j}d_j=1$ (both sums over $M^0$), and one linear program finds it. Otherwise, only the allocations of the projects of $M^0$ strictly between zero and their caps can change, and the question is whether their columns of $v$ are linearly independent, which a QR decomposition decides.

\paragraph{Example.} In Table \ref{table:non_unique_lindahl}, $\theta=(1/6,1/6)$ and $\pi=(1,1,1)$, so $A_j=1$ for all three projects and $M^0=\{1,2,3\}$. For $b^*$ in \eqref{eq:alternative_opt}, $x^*=(3,3,0)$. The equations $2d_1+4d_2+3d_3=0$ and $4d_1+2d_2+3d_3=0$ give $d_1=d_2$ and $d_3=-2d_1$, so
\[
\mathcal{X}^*=\{(3-\sigma,\,3-\sigma,\,2\sigma):0\le\sigma\le3\},\qquad b_{ij}=v_{ij}x_j/6 .
\]
The endpoints $\sigma=0$ and $\sigma=3$ are $b^*$ and $b'$ of \eqref{eq:alternative_opt}, both agents have utility $18$ throughout, and the points with $0<\sigma<3$ fund all three projects. These are the optimal solutions of maximal support that LBADMM reaches (Theorem \ref{thm:convergence}).

\subsection{The multipliers and their scale}
\label{ap:dual_scale}
By Proposition~\ref{prop:kkt}, any dual optimal solution can be used in Theorems~\ref{thm:unique_utility} and~\ref{thm:alternative_opt} and Corollary~\ref{cor:unique_solution}. Fix an optimal solution $b^*$ with allocation $x^*$. By Proposition~\ref{prop:kkt}, the set of dual optimal solutions does not depend on this choice. Consider the bipartite graph whose nodes are the agents and the funded projects ($x^*_j>0$), with an edge $(i,j)$ whenever $v_{ij}>0$, and call a connected component that contains a project a \emph{group}. We write a group as $\Gamma=(N_\Gamma,M_\Gamma)$, with its agents $N_\Gamma\subseteq N$ and its projects $M_\Gamma\subseteq M$. Under the assumptions of Section~\ref{sec:model}, every agent belongs to a group, since it values a funded project (see the paragraphs after Proposition~\ref{prop:kkt}). We keep the case of an agent in no group so that the statements do not depend on the normalization. The agents of a group pay only for projects of the group, and these projects are paid only by agents of the group. A group $\Gamma$ is called \emph{balanced} if all its agents exhaust their budgets and all its projects are at their caps; then $\sum_{i\in N_\Gamma}B_i=\sum_{j\in M_\Gamma}C_j$.

By \ref{cond:K1}, every edge $(i,j)$ of a group gives one linear equation for the logarithms of the factors, $\log\theta_i+\log\pi_j=\log\bigl(b^*_{ij}/(v_{ij}x^*_j)\bigr)$. On a connected graph, the sums along the edges fix the numbers on the nodes up to one shift. In matrix terms, part~(a) holds because the unsigned incidence matrix of a connected bipartite graph has rank one less than its number of nodes \cite[Theorem~8.2.1]{godsil2001algebraic}. The path argument below also gives the limits in part~(b). We use it for Proposition~\ref{prop:dual_scale}(a), for the convergence of the factors in Theorem~\ref{thm:newton_hybrid}, and for the convergence of LBADMM's scalings (Appendix~\ref{ap:prices_proof}).

\begin{lemma}[Sums along the edges]
\label{lem:edge_sums}
Let $\Gamma$ be a connected bipartite graph on agents and projects, with numbers $\alpha_i$ on its agents and $\gamma_j$ on its projects, and fix a project $j_0$ of $\Gamma$. Along a path from $j_0$ to a node $w$ of $\Gamma$, with edges $e_1,e_2,\dots$, the alternating sum of the edge sums $\alpha_i+\gamma_j$, $e=(i,j)$, with the sign $+$ on $e_1,e_3,\dots$ and $-$ on $e_2,e_4,\dots$, equals $\alpha_w+\gamma_{j_0}$ if $w$ is an agent and $\gamma_{j_0}-\gamma_w$ if $w$ is a project. Hence:
\begin{enumerate}
\item[(a)] if $(\alpha',\gamma')$ has the same edge sums as $(\alpha,\gamma)$, then $\alpha'_i=\alpha_i+\sigma$ for every agent and $\gamma'_j=\gamma_j-\sigma$ for every project of $\Gamma$, where $\sigma=\gamma_{j_0}-\gamma'_{j_0}$;
\item[(b)] if the edge sums of a sequence $(\alpha^k,\gamma^k)$ converge, then $\alpha^k_i+\gamma^k_{j_0}$ and $\gamma^k_j-\gamma^k_{j_0}$ converge for every agent $i$ and project $j$ of $\Gamma$. In particular, if one of the numbers $\alpha^k_i$ and $\gamma^k_j$ converges, all of them do.
\end{enumerate}
\end{lemma}
\begin{proof}
Two consecutive edges of the path share a node, whose number enters their edge sums with opposite signs in the alternating sum and cancels. Only the numbers at the two ends remain, with the signs stated. For (a), apply this to $(\alpha'-\alpha,\gamma'-\gamma)$, whose edge sums are zero. For (b), the alternating sum along a fixed path converges because each of its terms does. If moreover one number converges, then so does $\gamma^k_{j_0}$, and with it every number.
\end{proof}

\begin{proposition}
\label{prop:dual_scale}
Let $(\theta,\pi)$ be the factors of a dual optimal solution.
\begin{enumerate}
\item[(a)] The factors of the dual optimal solutions are exactly the pairs $(\theta',\pi')$ obtained from $(\theta,\pi)$ by rescaling the balanced groups: $\theta'_i=t_\Gamma\theta_i$ for $i\in N_\Gamma$ and $\pi'_j=\pi_j/t_\Gamma$ for $j\in M_\Gamma$, with a number $t_\Gamma>0$ for each balanced group $\Gamma$, and $(\theta',\pi')=(\theta,\pi)$ elsewhere, such that $\theta'\le\mathbf{1}$, $\pi'\le\mathbf{1}$, and $A_j(\theta')=\sum_{i\in N_j}v_{ij}\theta'_i\le1$ for every unfunded project $j$.
\item[(b)] Taking each $t_\Gamma$ as small as $\pi'\le\mathbf{1}$ allows gives such a pair, the smallest choice; in it, every balanced group has a project with $\pi'_j=1$. The dual optimal solution is unique if and only if, at the smallest choice, every balanced group has an agent with $\theta'_i=1$ or an agent who values an unfunded project $j$ with $A_j(\theta')=1$.
\item[(c)] On every project that some optimal solution funds, the prices $P_{ij}=v_{ij}\theta_i\pi_j$ are the same for every dual optimal solution.
\end{enumerate}
\end{proposition}
\begin{proof}
(a) By Proposition~\ref{prop:kkt}, factors in $(0,1]^{n+m}$ come from a dual optimal solution if and only if they satisfy \ref{cond:K0}--\ref{cond:K2} with $b^*$. Let $(\theta',\pi')$ be such factors. By \ref{cond:K1}, $\theta'_i\pi'_j=b^*_{ij}/(v_{ij}x^*_j)=\theta_i\pi_j$ on every edge, so $(\log\theta',\log\pi')$ and $(\log\theta,\log\pi)$ solve the same linear system, one equation per edge. By Lemma~\ref{lem:edge_sums}(a), they differ on each group by a shift: $\theta'_i=t_\Gamma\theta_i$ and $\pi'_j=\pi_j/t_\Gamma$ for a number $t_\Gamma>0$. By \ref{cond:K2}, an agent with a slack budget or a project below its cap has factor $1$ in both pairs. This covers every agent in no group, who values no funded project and spends nothing, and every unfunded project; and every group that is not balanced has such an agent or project, which forces $t_\Gamma=1$. Thus, $(\theta',\pi')$ rescales only the balanced groups, and it meets the conditions in (a): its factors are at most $1$, and \ref{cond:K0} with $\pi'_j=1$ gives $A_j(\theta')\le1$ on unfunded projects. Conversely, such a rescaling keeps the products $\theta'_i\pi'_j$ on the edges, so \ref{cond:K1} still holds, and $\pi'_jA_j(\theta')=\pi_jA_j(\theta)=1$ on every funded project, because every agent who values it belongs to its group. It satisfies \ref{cond:K0} on unfunded projects by assumption, and \ref{cond:K2} because in a balanced group all budgets and caps bind.

(b) On a balanced group $\Gamma$, the condition $\pi'\le\mathbf{1}$ reads $t_\Gamma\ge\max_{j\in M_\Gamma}\pi_j$. Take $t_\Gamma=\max_{j\in M_\Gamma}\pi_j$, which is at most $1$, for every balanced group. Compared with $(\theta,\pi)$ itself, which has $t_\Gamma=1$, this only lowers the factors $\theta'_i$ and with them the appeals $A_j(\theta')$, so $\theta'\le\mathbf{1}$ and $A_j(\theta')\le1$ still hold, and the choice is admissible. It is the smallest choice, and in it every balanced group has a project with $\pi'_j=1$. We rename its factors $(\theta,\pi)$. By (a), the dual optimal solutions are now the choices with $t_\Gamma\ge1$ for every balanced group that keep $\theta'\le\mathbf{1}$ and $A_j(\theta')\le1$ on the unfunded projects.

Raising $t_\Gamma$ above $1$ multiplies $\theta_i$ by $t_\Gamma$ on the agents of $\Gamma$, while every unfunded project keeps $\pi_j=1$, since it belongs to no group. In other words, the prices of the group's funded projects do not change, because $\theta$ rises and $\pi$ falls by the same factor, but the prices $v_{ij}\theta'_i$ of the unfunded projects that the group's agents value rise. Therefore, an agent of $\Gamma$ with $\theta_i=1$ rules out every $t_\Gamma>1$, and so does an agent of $\Gamma$ who values an unfunded project $j$ with $A_j(\theta)=1$: that project is at break-even, and for $t_\Gamma>1$ its prices would add up to $A_j(\theta')>1$, so funding it would be profitable, which \ref{cond:K0} excludes. If $\Gamma$ has neither, every constraint that involves $t_\Gamma$ has slack, and $t_\Gamma$ can be increased slightly. It suffices to consider one group at a time, because the constraints only become more restrictive as any $t_\Gamma$ grows, so if an admissible choice has $t_\Gamma>1$ for some $\Gamma$, setting the other numbers back to $1$ keeps it admissible. Hence the dual optimal solution is unique if and only if every balanced group has an agent with $\theta_i=1$ or an agent who values an unfunded project $j$ with $A_j(\theta)=1$.

(c) On a project funded by an optimal solution $b$, \ref{cond:K1} for $b$ gives $v_{ij}\theta_i\pi_j=b_{ij}/x_j$ for every dual optimal solution.
\end{proof}

\paragraph{Example.} Let
\[
v=\begin{bmatrix}4&0&\omega\\0&4&\omega\end{bmatrix},\qquad B=(1,1),\qquad C=(1,1,10),\qquad 1<\omega\le2 .
\]
Each agent funds its own project, $b^*=\left[\begin{smallmatrix}1&0&0\\0&1&0\end{smallmatrix}\right]$, which is optimal because $\theta=(1/4,1/4)$ and $\pi=(1,1,1)$ satisfy \ref{cond:K0}--\ref{cond:K2}. The groups $\{\text{Agent }1,\text{Project }1\}$ and $\{\text{Agent }2,\text{Project }2\}$ are both balanced. By \ref{cond:K1}, $\theta_i\pi_i=1/4$, so $\pi_i\le1$ requires $\theta_i\ge1/4$, and the unfunded Project 3 requires $\omega(\theta_1+\theta_2)\le1$.
\begin{itemize}
\item For $\omega=2$, the smallest choice $\theta=(1/4,1/4)$ gives $\omega(\theta_1+\theta_2)=1$, so the dual optimal solution is unique. All three projects are in $M^0$, and $\mathcal{X}^*=\{(1-\sigma,1-\sigma,2\sigma):0\le\sigma\le1\}$: the agents can shift spending from their own projects to Project 3 without changing their utilities.
\item For $\omega=3/2$, the smallest choice gives $\omega(\theta_1+\theta_2)=3/4<1$, so the dual optimal solution is not unique. The dual optimal solutions are $\theta_1,\theta_2\ge1/4$ with $\theta_1+\theta_2\le2/3$ and $\pi_i=1/(4\theta_i)$, a triangle: the two groups share the slack of Project 3. At the smallest choice $M^0=\{1,2\}$, these two columns of $v$ are independent, and $b^*$ is the unique optimal solution.
\end{itemize}
In both cases, the funded projects have prices $P_{11}=P_{22}=1$ for every dual optimal solution. For $\omega=3/2$, the prices $v_{i3}\theta_i$ of the unfunded Project 3 vary with the dual optimal solution. Uniqueness of the optimal solution and uniqueness of the dual optimal solution are thus independent of each other. The instance of Table \ref{table:non_unique_lindahl} restricted to Projects 1 and 2 is a single balanced group with no unfunded project ($C_1+C_2=B_1+B_2$), so its dual optimal solution is not unique: $\theta=(t,t)$ and $\pi=(1/(6t),1/(6t))$ for every $t\in[1/6,1]$. In the full instance, Project 3 adds $6t\le1$, which fixes $t=1/6$.

\paragraph{Computing a dual optimal solution.} BADMM and LBADMM return one (Proposition~\ref{prop:lbadmm_prices}), and so do MD-Newton and interior-point solvers. Given only an optimal solution $b^*$, part~(a) gives one group by group, from the products $r_{ij}=b^*_{ij}/(v_{ij}x^*_j)=\theta_i\pi_j$ on the edges. In a group, choose a root: an agent with a slack budget, with $\theta_i=1$; otherwise a project below its cap, with $\pi_j=1$; otherwise any project, with $\pi_j=1$. Then walk a spanning tree of the group from the root, computing $\theta$ and $\pi$ together: an agent with known $\theta_i$ gives each of its projects $\pi_j=r_{ij}/\theta_i$, and a project with known $\pi_j$ gives each of its agents $\theta_i=r_{ij}/\pi_j$. In a balanced group, finally multiply the factors $\theta_i$ and divide the factors $\pi_j$ by the largest $\pi_j$, so that it becomes $1$. Agents in no group get $\theta_i=1$, and unfunded projects get $\pi_j=1$. This is the smallest choice of part~(b). The classes then follow, with $M^0=\{j:\pi_j=1,\ A_j=1\}$; if this pair satisfies strict complementarity, $M^0$ consists of the semi-funded projects.

\subsection{Stability of the utilities}
\label{ap:utility_stability}
Theorem~\ref{thm:unique_utility} concerns optimal solutions, whereas an algorithm returns a feasible $b$ whose objective value is only close to $f^*$. The next result shows that the utilities of such a point are close to those of the optimal solutions. Fix a dual optimal solution $(\lambda,\mu)$ with factors $(\theta,\pi)$ and classes $M^c$, $M^0$ and $M^<$, and an optimal solution $b^*$ with allocation $x^*$. Let $u^*_i=u_i(x^*)$, which does not depend on the choice of $b^*$ by Theorem~\ref{thm:unique_utility}. Recall that $x^*_j=C_j$ on $M^c$ and $x^*_j=0$ on $M^<$, and that $\pi_jA_j=1$ on every funded project (by \ref{cond:K1} and \ref{cond:K2}). Thus, $A_j=1/\pi_j>1$ on $M^c$, while $A_j=1$ on $M^0$ and $A_j<1$ on $M^<$ by definition. As in the proof of Lemma~\ref{lem:column}, let $q_{ij}=v_{ij}\theta_i/A_j$ for $(i,j)\in S$, so that $\sum_{i\in N_j}q_{ij}=1$ for every project $j$. On the projects of $M^c$ and $M^0$, these are the prices $v_{ij}\theta_i\pi_j$ of the paragraph \emph{Lindahl prices} after Proposition~\ref{prop:kkt}. By \ref{cond:K1}, $b^*_{ij}=q_{ij}x^*_j$ for all $(i,j)\in S$, since $\pi_j=1/A_j$ on funded projects and both sides vanish on unfunded ones. For a feasible $b$ with allocation $x$, let $s_i=\sum_{j\in M_i}b_{ij}$ be the spending of agent $i$, and let $p_{ij}=b_{ij}/x_j$ on the projects with $x_j>0$, which are the prices of $b$ on its funded projects (Section~\ref{ap:certificate}). We write $p_j=(p_{ij})_{i\in N_j}$ and $q_j=(q_{ij})_{i\in N_j}$, which are probability vectors, and $W=\sum_{i\in N}B_i$.

\begin{proposition}[Stability of the utilities]
\label{prop:utility_stability}
Let $b$ be feasible with allocation $x$, and let $\delta=f(b)-f^*$.
\begin{enumerate}
\item[(a)] The error of the objective value is
\[
\delta=\sum_{j:\,x_j>0}x_j\,\KL(p_j\|q_j)+\sum_{i\in N}\lambda_i(B_i-s_i)+\sum_{j\notin M^0}|\log A_j|\,|x_j-x^*_j| ,
\]
and each of the three sums is nonnegative.
\item[(b)] For every agent $i$ with $\theta_i<1$,
\[
\theta_i\,|u_i(x)-u^*_i|\le\sqrt{2W\delta}+\delta\,\Bigl(\frac{1}{\lambda_i}+\sum_{j\in M_i\setminus M^0}\frac{|v_{ij}\theta_i-q_{ij}|}{|\log A_j|}\Bigr).
\]
\item[(c)] For every agent $i$ with $\theta_i=1$, we have $0\le u^*_i-u_i(x)\le\delta\sum_{j\in M_i}v_{ij}/\log A_j$.
\end{enumerate}
In particular, $|u_i(x)-u^*_i|\le c_i\sqrt{\delta}+c'_i\,\delta$ for every agent $i$ and every feasible $b$, with constants $c_i$ and $c'_i$ that depend only on the instance and on the chosen dual optimal solution.
\end{proposition}
\begin{proof}
(a) Let $x_j>0$. For $i\in N_j$, we have $b_{ij}=x_jp_{ij}$ and $q_{ij}/v_{ij}=\theta_i/A_j$, so $\log\bigl(b_{ij}/(v_{ij}x_j)\bigr)=\log(p_{ij}/q_{ij})+\log\theta_i-\log A_j$. We multiply by $b_{ij}$ and sum over the pairs $(i,j)\in S$ with $b_{ij}>0$, as the other pairs do not contribute to $f(b)$. Since $\log\theta_i=-\lambda_i$, and since $p_j$ and $q_j$ are probability vectors, this yields
\[
f(b)=\sum_{j:\,x_j>0}x_j\,\KL(p_j\|q_j)-\sum_{i\in N}\lambda_is_i-\sum_{j\in M}x_j\log A_j .
\]
The same formula holds for $b^*$. There, the first sum vanishes because $b^*_{ij}=q_{ij}x^*_j$, the second is $\sum_i\lambda_iB_i$ by \ref{cond:K2}, and $x^*_j\log A_j$ equals $C_j\log A_j$ on $M^c$ and zero on all other projects. Hence $f^*=-\sum_{i\in N}\lambda_iB_i-\sum_{j\in M^c}C_j\log A_j$, and subtracting the two formulas gives
\[
\delta=\sum_{j:\,x_j>0}x_j\,\KL(p_j\|q_j)+\sum_{i\in N}\lambda_i(B_i-s_i)+\sum_{j\in M^c}(C_j-x_j)\log A_j-\sum_{j\in M^<}x_j\log A_j .
\]
The projects of $M^0$ do not appear because $\log A_j=0$ there. On $M^c$, $\log A_j>0$ and $C_j-x_j=|x_j-x^*_j|$, and on $M^<$, $\log A_j<0$ and $x_j=|x_j-x^*_j|$, which gives the third sum of (a). The first sum is nonnegative because the divergences are, and the second because $\lambda\ge\mathbf{0}$ and $s_i\le B_i$.

(b) and (c). By (a), each of the three sums is at most $\delta$. We use this in three ways.
\begin{enumerate}
\item[(i)] By Pinsker's inequality, $\KL(p_j\|q_j)\ge\frac12\|p_j-q_j\|_1^2$, which is the $1$-strong convexity of the negative entropy on the unit simplex with respect to $\|\cdot\|_1$ \cite[Example~5.27]{beck2017first}. Since $\sum_jx_j=\sum_is_i\le W$, the Cauchy--Schwarz inequality gives
\[
\sum_{j:\,x_j>0}x_j\|p_j-q_j\|_1\le\Bigl(\sum_{j}x_j\Bigr)^{1/2}\Bigl(\sum_{j:\,x_j>0}x_j\|p_j-q_j\|_1^2\Bigr)^{1/2}\le\sqrt{2W\delta}.
\]
Since $b_{ij}-q_{ij}x_j=x_j(p_{ij}-q_{ij})$ if $x_j>0$, and both terms vanish if $x_j=0$, it follows that $\bigl|s_i-\sum_{j\in M_i}q_{ij}x_j\bigr|\le\sum_{j\in M_i}|b_{ij}-q_{ij}x_j|\le\sqrt{2W\delta}$ for every agent $i$.
\item[(ii)] For every agent $i$, $\lambda_i(B_i-s_i)\le\delta$.
\item[(iii)] For every project $j\notin M^0$, $|x_j-x^*_j|\le\delta/|\log A_j|$.
\end{enumerate}
Let $\theta_i<1$. Since $A_j=1$ on $M^0$, we have $q_{ij}=v_{ij}\theta_i$ there, and therefore
\[
\theta_i\bigl(u_i(x)-u^*_i\bigr)=\sum_{j\in M_i}v_{ij}\theta_i(x_j-x^*_j)=\sum_{j\in M_i}q_{ij}(x_j-x^*_j)+\sum_{j\in M_i\setminus M^0}(v_{ij}\theta_i-q_{ij})(x_j-x^*_j).
\]
Agent $i$ exhausts its budget at $b^*$ by \ref{cond:K2}, so $\sum_{j\in M_i}q_{ij}x^*_j=\sum_{j\in M_i}b^*_{ij}=B_i$. Hence the first sum on the right equals $\bigl(\sum_{j\in M_i}q_{ij}x_j-s_i\bigr)-(B_i-s_i)$, which is at most $\sqrt{2W\delta}+\delta/\lambda_i$ in absolute value by (i) and (ii). The second sum is bounded by (iii), which proves (b).

Let $\theta_i=1$. Agent $i$ values only projects of $M^c$ (see the paragraphs after Proposition~\ref{prop:kkt}), where $x^*_j=C_j\ge x_j$ and $\log A_j>0$. Hence $u^*_i-u_i(x)=\sum_{j\in M_i}v_{ij}(C_j-x_j)\ge0$, and (iii) gives (c).
\end{proof}

For $\delta=0$, parts (b) and (c) give Theorem~\ref{thm:unique_utility} again. The exponent $1/2$ cannot be improved in general. For $v=\bigl(\begin{smallmatrix}4&2\\2&4\end{smallmatrix}\bigr)$, $B=(1,1)$ and $C=(2,2)$, the optimal solution is $b^*=\frac13\bigl(\begin{smallmatrix}2&1\\1&2\end{smallmatrix}\bigr)$ with $\theta=(1/6,1/6)$ and $\pi=(1,1)$, and the feasible points $b^*+t\bigl(\begin{smallmatrix}1&-1\\1&-1\end{smallmatrix}\bigr)$ with $|t|\le1/3$ have $u_1(x)-u^*_1=4t$ and $\delta=t^2/2+O(t^4)$. The constant of (b) grows with $1/\theta_i$ and $1/\lambda_i$. The differences $v_{ij}\theta_i-q_{ij}=q_{ij}(A_j-1)$ compensate the factors $1/|\log A_j|$ near the threshold $A_j=1$, whereas the constant of (c) grows with $1/\log A_j$ when a capped project is close to this threshold. We therefore regard the proposition as a statement about stability, and measure the accuracy of a computed point by the equilibrium gap. Together with Theorem~\ref{thm:cpr}\ref{cpr:exact}, it shows that the utilities converge at the rate $O(1/\sqrt{k})$ along capped proportional response with exact projections.

\subsection{Utilities in the Nash core}
\label{ap:nash_core}
In an approval election, each voter $i\in N$ approves a nonempty set $M_i\subseteq M$ of candidates, and a fractional committee is a vector $x\in[0,1]^m$ with $\sum_{j\in M}x_j\le W$, where $W>0$ is the size of the committee. The utility of voter $i$ is $\sum_{j\in M_i}x_j$. Goel, Jiang and Zhou \cite[Definition~3]{goel2026nash} attach discounts $\pi\in(0,1]^m$ to the candidates, and they say that a pair $(\pi,x)$ is in the \emph{fractional Nash core} if $x_j=1$ whenever $\pi_j<1$ and if $x$ is an optimal solution of
\[
\max_{y\ge\mathbf{0}}\ \sum_{i\in N}\log\Bigl(\sum_{j\in M_i}\pi_jy_j\Bigr)\qquad\text{s.t.}\quad\sum_{j\in M}y_j\le W .
\]
Note that this problem does not include the caps $y\le\mathbf{1}$. By \cite[Theorem~9]{goel2026nash}, every such pair yields an optimal solution of the program of \cite{kroer2025computing}. Goel, Jiang and Zhou conjecture the following statement \cite[Section~6]{goel2026nash}.

\begin{corollary}[Utilities in the Nash core]
\label{cor:nash_core}
The utility $\sum_{j\in M_i}x_j$ of each voter $i\in N$ is the same for all pairs $(\pi,x)$ in the fractional Nash core.
\end{corollary}
\begin{proof}
We view the election as the instance of \eqref{eq:lindahl_eq} with the budgets $B_i=W/n$, the caps $C_j=1$, and the values $v_{ij}=c$ for $j\in M_i$ and $v_{ij}=0$ otherwise, where $c>1$ is a constant. We first show that for every pair $(\pi,x)$ in the fractional Nash core, $x$ is the allocation of an optimal solution of \eqref{eq:lindahl_eq}, provided that $c$ is large enough.

The optimal value of the maximization is finite, because every $M_i$ is nonempty, so $\sum_{j\in M_i}\pi_jx_j>0$ for every voter $i$. Let $\theta_i=B_i/\bigl(c\sum_{j\in M_i}\pi_jx_j\bigr)$, and let $c$ be large enough that $\theta_i<1$ for every $i$. With $A_j=\sum_{i\in N_j}v_{ij}\theta_i$, the partial derivative of the objective with respect to $y_j$ at $y=x$ is
\[
\sum_{i\in N_j}\frac{\pi_j}{\sum_{l\in M_i}\pi_lx_l}=\sum_{i\in N_j}\frac{c\,\theta_i\pi_j}{B_i}=\frac nW\,\pi_jA_j .
\]
Since $x$ is optimal, $\sum_{j\in M}\pi_jA_j(y_j-x_j)\le0$ for every feasible $y$, where
\[
\sum_{j\in M}\pi_jA_jx_j=\sum_{i\in N}c\,\theta_i\sum_{j\in M_i}\pi_jx_j=\sum_{i\in N}B_i=W .
\]
Taking $y_j=W$ for a single candidate $j$ and zero for the others yields $\pi_jA_j\le1$. Therefore, $W=\sum_{j\in M}\pi_jA_jx_j\le\sum_{j\in M}x_j\le W$, and hence $\pi_jA_j=1$ whenever $x_j>0$. In particular, a candidate without any approval has $x_j=0$, and we may remove it from the election.

Let $b_{ij}=v_{ij}\theta_i\pi_jx_j$ for $(i,j)\in S$. The column sums of $b$ are $\pi_jA_jx_j=x_j\le C_j$, and its row sums are $c\,\theta_i\sum_{j\in M_i}\pi_jx_j=B_i$. Thus, $b$ is feasible with allocation $x$, and it satisfies \ref{cond:K0} and \ref{cond:K1} with the factors $(\theta,\pi)$. Condition \ref{cond:K2} holds because every budget is exhausted and $x_j=1=C_j$ whenever $\pi_j<1$. By Proposition~\ref{prop:kkt}, $b$ is an optimal solution of \eqref{eq:lindahl_eq}, and $\pi$ consists of the project factors of a dual optimal solution.

Now let $(\pi,x)$ and $(\pi',x')$ be two pairs in the fractional Nash core, and choose $c$ large enough for both. Then $x$ and $x'$ are the allocations of two optimal solutions of the same program, so $c\sum_{j\in M_i}x_j=c\sum_{j\in M_i}x'_j$ for every voter $i$ by Theorem~\ref{thm:unique_utility}.
\end{proof}

\subsection{Comparison of three Lindahl equilibria}
\label{ap:separable_example}
We compare the three Lindahl equilibria of Remark~\ref{rem:price_discrimination}. Table~\ref{table:fairness} gives the instance, and \eqref{eq:fairness_opt} gives the optimal solution $b^*$ and two other Lindahl equilibria $\bar{b}$ and $\check{b}$ with their prices.
\begin{table}[ht]
\centering
\begin{tabular}{lccccc}\toprule
& $B_i$ & Project 1 & Project 2 & Project 3 & Project 4  \\ \midrule
Agent 1 & 3 & 20 & 10 & 4 & 0 \\
Agent 2 & 3 & 10 & 10 & 0 & 4 \\ \midrule
$C_j$ & & 2 & 2 &10 & 10 \\ \bottomrule
\end{tabular}
\caption{An instance with several Lindahl equilibria.}
\label{table:fairness}
\end{table}
\begin{equation}
\label{eq:fairness_opt}
\begin{alignedat}{3}
b^* &=
\begin{bmatrix}
4/3 & 1 & 2/3 & 0 \\
2/3 & 1 & 0  & 4/3 \\
\end{bmatrix},&
\enspace\bar{b} &=
\begin{bmatrix}
4/3 & 2/3 & 1 & 0 \\
2/3 & 4/3 & 0  & 1 \\
\end{bmatrix}, & 
\enspace\check{b} &=
\begin{bmatrix}
8/5 & 4/3 & 1/15 & 0 \\
2/5 & 2/3 & 0  & 29/15 \\
\end{bmatrix}, \\
P^* &=
\begin{bmatrix}
2/3 & 1/2 & 1 & 0 \\
1/3 & 1/2 & 0 & 1 \\
\end{bmatrix}, &
\enspace\bar{P} &=
\begin{bmatrix}
2/3 & 1/3 & 1 & 0 \\
1/3 & 2/3 & 0 & 1 \\
\end{bmatrix}, &
\enspace\check{P} &=
\begin{bmatrix}
4/5 & 2/3 & 1 & 0 \\
1/5 & 1/3 & 0 & 1 \\
\end{bmatrix}.
\end{alignedat}
\end{equation}

\paragraph{Prices that are not separable.} The equilibrium $\bar{b}$ violates the separable structure. Both agents value Project 2 equally, yet $\bar{b}$ induces $\bar{P}_{12} = 1/3$ and $\bar{P}_{22} = 2/3$, that is, bang-per-buck ratios of $30$ and $15$. Under $b^*$, the shared discount $\pi_j$ ensures that both agents face the same price $P^*_{12}=P^*_{22} = 1/2$. Equal valuations do not always imply equal prices, since the agent factor $\theta_i$ also enters the price $P_{ij} = v_{ij}\theta_i \pi_j$. Here, the agents share the same $\theta_i$ because of their symmetric outside opportunities, namely Project 3 for Agent 1 and Project 4 for Agent 2.

\paragraph{A discount without scarcity.} The equilibrium $\check{b}$ also has separable price-to-value ratios, with $\check\theta=(1/2,1/4)$ and $\check\pi=(2/25,2/15,1/2,1)$, but its project factors are not those of an optimal solution. Projects 3 and 4 are both semi-funded, yet $\check\pi_3/\check\pi_4=1/2$, whereas every optimal solution has $\pi_3=\pi_4=1$. This artificial discount on Project 3 allows Agent 1's factor to be twice Agent 2's. Under $\check b$, Agent 1 pays twice as much per unit of value as Agent 2 on both shared projects ($1/25$ against $1/50$ on Project 1 and $1/15$ against $1/30$ on Project 2), although the two agents have equal budgets and symmetric outside options. Under $b^*$, both agents pay the same price per unit of value on every shared project. The discount also distorts Agent 1's price signal and shifts contributions away from Project 3, although this project is not scarce. The condition $\pi_j=1$ on projects below their caps means that no project is discounted without scarcity. In this sense, $b^*$ treats the two agents more evenly. The comparison concerns prices, not utilities, since utilities depend on the scale of each agent's valuations, which does not change the set of Lindahl equilibria (Lemma \ref{lemma:diag_scale}). A price-to-value ratio depends on this scale as well. However, its ratio to the price-to-value ratio of a semi-funded project valued by the same agent does not, and at an optimal solution it equals the discount $\pi_j$ for every such agent. On Project 1, it is $2/15$ for both agents under $b^*$, whereas under $\check b$ it is $4/25$ for Agent 1 and $2/25$ for Agent 2.

\section{Capped proportional response: analysis}
\label{ap:md}
We analyze capped proportional response, that is, mirror descent with the entropy $h$ and step size $1$ on \eqref{eq:lindahl_eq}, and prove Theorems~\ref{thm:cpr} and \ref{thm:cpr_one}. Each step consists of a proportional-response bid followed by a KL projection onto the feasible set. Proposition~\ref{prop:md_support}, Theorem~\ref{thm:md_one_round} and Proposition~\ref{prop:md_inexact} prove parts \ref{cpr:exact}, \ref{cpr:round} and \ref{cpr:inexact} of Theorem~\ref{thm:cpr}, and Proposition~\ref{prop:md_one_tv} with Theorems~\ref{thm:md_local} and~\ref{thm:md_local_final} proves Theorem~\ref{thm:cpr_one}.

\paragraph{Notation.} We use the notation of Sections~\ref{sec:model}--\ref{sec:dynamics}: $b_{ij}$ is a variable only for $(i,j)\in S$, $v_{ij}>1$ on $S$, $\mathcal{B}$ is the feasible set of \eqref{eq:lindahl_eq}, $x_j=\sum_{i\in N_j}b_{ij}$ is the allocation of $b$, $A_j(\theta)=\sum_{i\in N_j}v_{ij}\theta_i$, and $D_\theta aD_\pi$ is the array with entries $\theta_ia_{ij}\pi_j$. Since $B_h(b,b')=\KL(b\|b')$ and $B_{h-f}(b,b')=\KL(x\|x')$ for the allocations $x$ and $x'$ of $b$ and $b'$, because $h-f=\sum_j(x_j\log x_j-x_j)+\sum_{(i,j)\in S}b_{ij}\log v_{ij}$, we have, for $b\ge\mathbf{0}$ and $b'$ positive on $S$,
\begin{equation}
\label{eq:md_rel_smooth}
f(b)=f(b')+\langle\nabla f(b'),b-b'\rangle+\KL(b\|b')-\KL(x\|x')\le f(b')+\langle\nabla f(b'),b-b'\rangle+\KL(b\|b'),
\end{equation}
that is, $f$ is $1$-smooth relative to $h$ \cite{bauschke2017descent}.

\subsection{The method and its convergence}
\label{ap:md_method}
One step of mirror descent from a point $b^k$ that is positive on $S$ is
\[
b^{k+1}=\argmin_{b\in\mathcal{B}}\ \langle\nabla f(b^k),b\rangle+\KL(b\|b^k).
\]
Since $\nabla f(b)_{ij}=\log\bigl(b_{ij}/(v_{ij}x_j)\bigr)$, the objective equals $\KL(b\|a^{k+1})$ up to a constant, where
\begin{equation}
\label{eq:md_bids}
a^{k+1}_{ij}=v_{ij}x^k_j\qquad\bigl((i,j)\in S\bigr)
\end{equation}
are the proportional-response bids of Section~\ref{sec:dynamics}. Therefore, $b^{k+1}=\proj(a^{k+1})$, where $\proj(a)=\argmin_{b\in\mathcal{B}}\KL(b\|a)$ is the KL projection onto $\mathcal{B}$. Note that a step uses only the current allocation. The method starts from an allocation $x^0>\mathbf{0}$, and we let $b^0$ be any matrix that is positive on $S$ and has allocation $x^0$. It need not be feasible, and whichever $b^0$ we choose, the step from $b^0$ is the first step of the method.

\paragraph{Positivity.} Every iterate is positive on $S$, so $\nabla f(b^k)$ is defined. For $b^0$ this holds by its choice. If $b^k$ is positive on $S$, then so are its allocation $x^k$ and the bids $a^{k+1}$, and hence so is $b^{k+1}=\proj(a^{k+1})$. This is the usual property of KL projections: $\mathcal{B}$ contains points that are positive on $S$, and the derivative $\log(b_{ij}/a_{ij})$ of $\KL(b\|a)$ tends to $-\infty$ as $b_{ij}\to0$, so the projection has no zero entry on $S$. Lemma~\ref{lem:md_scaling} below makes it explicit: $b^{k+1}=D_{\theta^{k+1}}a^{k+1}D_{\pi^{k+1}}$ with factors in $(0,1]$, so that the allocations evolve as in \eqref{eq:cpr_alloc}.

\paragraph{Mirror descent as a Bregman proximal gradient method.} A step minimizes $\I_{\mathcal{B}}(b)+\langle\nabla f(b^k),b-b^k\rangle+\KL(b\|b^k)$, where $\I_{\mathcal{B}}$ is the indicator function of $\mathcal{B}$, zero on $\mathcal{B}$ and $+\infty$ elsewhere. This is the Bregman proximal gradient step of \cite{bauschke2017descent} with the kernel $h$ and the step size $1$, and the step of \cite{yang2026inexact} with their step parameter and their smoothness constant both equal to $1$. We use two results of these papers below, so we check their assumptions here.
\begin{itemize}[leftmargin=*,itemsep=1pt,topsep=2pt]
\item \emph{The kernel.} The entropy $h$ is essentially smooth and strictly convex on the positive orthant, and its domain $\RR^S_+$ is closed.
\item \emph{The objective.} The function $f$ is convex and continuous on $\RR^S_+$, since each column of its sum is a linear term plus a perspective of the negative entropy, and it is differentiable on the positive orthant. It is $1$-smooth relative to $h$: the identity in \eqref{eq:md_rel_smooth} holds for every $b\ge\mathbf{0}$ and every $b'$ that is positive on $S$.
\item \emph{The problem.} The set $\mathcal{B}$ is compact and contains points that are positive on $S$, so $f^*$ is finite and attained. Every step has a unique solution, which is positive on $S$ (Lemma~\ref{lem:md_scaling}). The starting point $b^0$ need not be feasible. This is covered, because the convexity of $f$ and the identity in \eqref{eq:md_rel_smooth} hold on all of $\RR^S_+$, which contains $b^0$, and from $b^1$ on all iterates are feasible.
\item \emph{Assumption~B of \cite{yang2026inexact}.} For $u\ge\mathbf{0}$, the sets $\{y>\mathbf{0}:\KL(u\|y)\le\alpha\}$ are bounded, and $\KL(u\|y^k)\to0$ whenever $y^k>\mathbf{0}$ converges to $u$. If $u^k\ge\mathbf{0}$ is bounded, $y^k>\mathbf{0}$ converges to $\bar y$ and $\KL(u^k\|y^k)\to0$, then $u^k\to\bar y$, because $\KL(u\|y)\ge\sum(\sqrt{u}-\sqrt{y})^2$.
\end{itemize}

The next proposition restates Theorem~\ref{thm:cpr}\ref{cpr:exact}, which it proves.
\begin{proposition}
\label{prop:md_support}
Let $b^k$ be the iterates of mirror descent with exact projections, started from an allocation $x^0>\mathbf{0}$. Then $f(b^k)-f^*\le\KL(b^*\|b^0)/k$ for $k\ge1$ and every optimal solution $b^*$ \cite{kroer2025computing}. The iterates $b^k$ converge to an optimal solution $b^\infty$, and the support of $b^\infty$ is the union of the supports of all optimal solutions: $b^\infty$ funds every project that some optimal solution funds.
\end{proposition}
\begin{proof}
\emph{Rate.} The descent inequality of the Bregman proximal gradient step \cite[Lemma~5]{bauschke2017descent}, with the step size $1$, reads, for every $k\ge0$,
\begin{equation}
\label{eq:md_descent}
f(b^{k+1})-f(u)\le\KL(u\|b^k)-\KL(u\|b^{k+1})\qquad(u\in\mathcal{B}).
\end{equation}
With $u=b^k$ for $k\ge1$, it gives $f(b^{k+1})\le f(b^k)-\KL(b^k\|b^{k+1})$, so $f(b^k)$ is non-increasing for $k\ge1$. With $u=b^*$, summing over the steps $0,\dots,k-1$ gives $\sum_{l=1}^k\bigl(f(b^l)-f^*\bigr)\le\KL(b^*\|b^0)$, and hence $k\bigl(f(b^k)-f^*\bigr)\le\KL(b^*\|b^0)$.

\emph{Convergence.} With exact projections, every step meets the stopping criterion of \cite{yang2026inexact} with zero error, and the iterates lie in the compact set $\mathcal{B}$. Therefore, $b^k$ converges to an optimal solution $b^\infty$ by \cite[Theorem~3.3]{yang2026inexact}.

\emph{Support.} With $u=b^*$, \eqref{eq:md_descent} gives $\KL(b^*\|b^{k+1})\le\KL(b^*\|b^k)$ for every optimal solution $b^*$, and each term of $\KL(b^*\|b^k)$ is nonnegative. Thus, for $(i,j)$ with $b^*_{ij}>0$, $b^*_{ij}\log(b^*_{ij}/b^k_{ij})-b^*_{ij}+b^k_{ij}\le\KL(b^*\|b^0)$, hence
\[
b^k_{ij}\ge b^*_{ij}\exp\bigl(-1-\KL(b^*\|b^0)/b^*_{ij}\bigr)>0\qquad(k\ge0).
\]
The limit $b^\infty$ is therefore positive wherever some optimal solution is. Being optimal itself, its support is the union of the supports of all optimal solutions.
\end{proof}
Note that when the optimal solution is not unique, the limit can depend on the starting point.

\subsection{Computing the projection}
\label{ap:md_projection}
Each step requires the KL projection of positive bids onto $\mathcal{B}$. As in Section~\ref{sec:dynamics}, we compute it by alternating row and column scalings, which is Sinkhorn's iteration \cite{sinkhorn1967concerning} with factors capped at one because the constraints are inequalities \cite{chizat2018scaling}.

\paragraph{The projection is a matrix scaling.} Recall the maps $\Theta_a$ and $\Pi_a$ of \eqref{eq:scaling_maps}, for $a$ positive on $S$, $\theta\in(0,1]^n$ and $\pi\in(0,1]^m$. We call $(\theta,\pi)$ \emph{exact factors} for $a$ if $\theta=\Theta_a(\pi)$ and $\pi=\Pi_a(\theta)$.

\begin{lemma}[The projection is a scaling]
\label{lem:md_scaling}
Let $a$ be positive on $S$. Exact factors for $a$ exist, and $\proj(a)=D_\theta aD_\pi$ for every pair $(\theta,\pi)$ of exact factors. In particular, $\proj(a)$ is positive on $S$, a row with $\theta_i<1$ sums to the budget $B_i$, and a column with $\pi_j<1$ sums to the cap $C_j$.
\end{lemma}
\begin{proof}
The objective $\KL(\cdot\|a)$ is strictly convex, and $\mathcal{B}$ contains points that are positive on $S$ and satisfy every constraint strictly. Therefore, $\proj(a)$ exists, is unique, and satisfies the KKT conditions with some $\lambda\in\RR^n_+$ and $\mu\in\RR^m_+$: $\log(b_{ij}/a_{ij})+\lambda_i+\mu_j=0$ on $S$, $\lambda_i>0$ only if row $i$ sums to $B_i$, and $\mu_j>0$ only if column $j$ sums to $C_j$. With $\theta=e^{-\lambda}$ and $\pi=e^{-\mu}$, $b=D_\theta aD_\pi$. If $\theta_i<1$, then $\theta_i\sum_ja_{ij}\pi_j=B_i$, so $\theta_i=B_i/\sum_ja_{ij}\pi_j<1$; if $\theta_i=1$, feasibility gives $\sum_ja_{ij}\pi_j\le B_i$. In either case, $\theta_i=\Theta_a(\pi)_i$, and in the same way $\pi=\Pi_a(\theta)$.

Conversely, let $(\theta,\pi)$ be exact factors and $b=D_\theta aD_\pi$. Then $\theta_i\sum_ja_{ij}\pi_j=\min\{B_i,\sum_ja_{ij}\pi_j\}\le B_i$, and likewise for the columns, so $b$ is feasible. With $\lambda=-\log\theta$ and $\mu=-\log\pi$, $(b,\lambda,\mu)$ satisfies the KKT conditions, which suffice for this convex problem. Hence $b=\proj(a)$.
\end{proof}

\paragraph{The scaling iteration.} Starting from a vector $\pi^{(0)}\in(0,1]^m$, the iteration alternates the two maps:
\begin{equation}
\label{eq:md_sinkhorn}
\theta^{(t)}=\Theta_a\bigl(\pi^{(t-1)}\bigr),\qquad \pi^{(t)}=\Pi_a\bigl(\theta^{(t)}\bigr),\qquad t=1,2,\dots
\end{equation}
One pass is called a \emph{round}. Without caps ($\pi\equiv\mathbf{1}$), one round scales down every row whose bids exceed its budget, so the step is exactly proportional response \eqref{eq:pr} once every agent bids at least its budget, $u_i(x^k)\ge B_i$. With $v_{ij}>1$, this holds from some step on, because an agent that exhausts its budget in one step bids more than its budget in the next, and the bids of any other agent grow by at least the factor $\min_{j\in M_i}v_{ij}$. In general, \eqref{eq:md_sinkhorn} is exact block-coordinate ascent on the concave dual of the projection,
\[
\Phi_a(\lambda,\mu)=\sum_{(i,j)\in S}a_{ij}\bigl(1-e^{-\lambda_i-\mu_j}\bigr)-\lambda^\top B-\mu^\top C,\qquad \lambda,\mu\ge\mathbf{0}.
\]
Indeed, for fixed $\mu=-\log\pi^{(t-1)}$, the maximizer over $\lambda\ge\mathbf{0}$ is unique, and it is $\lambda=-\log\theta^{(t)}$; likewise for $\mu$.

After round $t$, $\pi^{(t)}=\Pi_a(\theta^{(t)})$, so the caps hold with complementary slackness, and it remains to check the budgets. Let $\varrho_i=\theta^{(t)}_i\sum_ja_{ij}\pi^{(t)}_j/B_i$ be the fraction of agent $i$'s budget spent at $(\theta^{(t)},\pi^{(t)})$. The factors are exact if and only if also $\theta^{(t)}=\Theta_a(\pi^{(t)})$, that is, if and only if no agent overspends, $\varrho_i\le1$, and every agent with $\theta^{(t)}_i<1$ exhausts its budget, $\varrho_i=1$. We measure the violation of these conditions by
\begin{equation}
\label{eq:md_residual}
\mathrm{res}\bigl(\theta^{(t)},\pi^{(t)}\bigr)=\max_{i\in N}\begin{cases}|\varrho_i-1|&\text{if }\theta^{(t)}_i<1,\\ \max\{\varrho_i-1,0\}&\text{if }\theta^{(t)}_i=1.\end{cases}
\end{equation}
In other words, no agent may overspend by more than the fraction $\mathrm{res}$ of its budget, and an agent whose budget should bind may not underspend by more than the same fraction. Equivalently, $B_i$ times the term of agent $i$ is the size of the projected gradient of $\Phi_a$ with respect to $\lambda_i\ge0$, since $\partial\Phi_a/\partial\lambda_i=B_i(\varrho_i-1)$ and $\lambda_i=0$ exactly when $\theta_i=1$; the projected gradient with respect to $\mu$ vanishes after the column step.

The iteration stops at the first round with $\mathrm{res}\le\mathrm{tol}$. Its point $D_{\theta^{(t)}}aD_{\pi^{(t)}}$ satisfies the caps, but an agent may still overspend by up to the tolerance, so the iteration returns $D_{\tilde\theta}aD_{\pi^{(t)}}$ with $\tilde\theta_i=\theta^{(t)}_i\min\{1,1/\varrho_i\}$. This scales every row that exceeds its budget down to the budget and leaves the other rows as they are. It only lowers column sums, so the caps still hold, and the returned point is feasible. Here $\tilde\theta_i=\min\{\theta^{(t)}_i,\theta^{(t+1)}_i\}$, because the next row step of the iteration is $\theta^{(t+1)}_i=\Theta_a(\pi^{(t)})_i=\min\{1,\theta^{(t)}_i/\varrho_i\}$. Thus, the final row scaling coincides with that row step, except that it raises no factor, since raising the factor of an agent that underspends could violate the caps of some projects. In optimal transport, the rounding step of \cite[Algorithm~2]{altschuler2017near}, which makes the output of Sinkhorn's iteration feasible, starts with the same scaling down of the rows. Within mirror descent, the iteration for the bids $a^{k+1}$ starts from the column factors $\pi^k$ of the previous step (\emph{warm start}).

\subsection{One scaling round per step}
\label{ap:md_rounds}

In our experiments, the warm-started iteration \eqref{eq:md_sinkhorn} took about one round per mirror descent step (Remark~\ref{rem:md_counts}). The reason is that consecutive bids differ only by a rescaling of the columns: by \eqref{eq:md_bids}, for $k\ge1$,
\begin{equation}
\label{eq:md_bids_ratio}
a^{k+1}_{ij}=v_{ij}x^k_j=a^k_{ij}\,r^k_j\quad\bigl((i,j)\in S\bigr),\qquad\text{where }r^k_j=x^k_j/x^{k-1}_j .
\end{equation}
If the allocation had not changed in the last step, the previous factors would therefore solve the new projection exactly. Lemma~\ref{lem:md_one_round} bounds the residual after one warm-started round by the change of the allocation, measured on the binding budgets and caps, and Theorem~\ref{thm:md_one_round} shows that this change eventually falls below any tolerance.

The next lemma concerns a single projection and compares two pairs of factors. Here, $(\theta,\pi)$ are exact factors for the old bids $a$, that is, $\theta=\Theta_a(\pi)$ and $\pi=\Pi_a(\theta)$, so that $D_\theta aD_\pi$ is the exact projection of $a$ (Lemma~\ref{lem:md_scaling}). With exact projections, these are the factors $(\theta^k,\pi^k)$ of the previous step. Mirror descent applies the lemma with $a=a^k$ and $r=r^k$, so that the new bids are $a'=a^{k+1}$ by \eqref{eq:md_bids_ratio}. The factors $(\theta',\pi')$ are those after one round for the new bids, warm-started at $\pi$. Note that they are not the exact factors $(\theta^{k+1},\pi^{k+1})$ of the new projection, and the lemma bounds their residual. Since the lemma assumes exact old factors, it does not cover projections stopped at a tolerance. For those, Step~1 of its proof still applies (Lemma~\ref{lem:md_warm_any}), and Proposition~\ref{prop:md_inexact} gives the guarantees. The following table summarizes the notation of the lemma, of its proof, and of Theorem~\ref{thm:md_one_round}.

\begin{center}
\small
\begin{tabular}{@{}lll@{}}
\toprule
Symbol & Meaning & In Theorem~\ref{thm:md_one_round}\\
\midrule
$a$ & old bids & $a^k$, by \eqref{eq:md_bids}\\
$(\theta,\pi)$ & exact factors: $\theta=\Theta_a(\pi)$ and $\pi=\Pi_a(\theta)$ & $(\theta^k,\pi^k)$\\
$b=D_\theta aD_\pi$ & exact projection of $a$ & $b^k$, with allocation $x^k$\\
$s_i=\sum_jb_{ij}$ & spending of agent $i$ at $b$ & $s^k_i$\\
$E_i=\sum_ja_{ij}\pi_j$ & agent $i$'s bids before its row scaling; $s_i=\theta_iE_i$ & \\
$D_j=\sum_ia_{ij}\theta_i$ & bids on project $j$ before its column scaling & \\
$r_j$ & rescaling of the bids on project $j$ & $r^k_j=x^k_j/x^{k-1}_j$\\
$a'_{ij}=a_{ij}r_j$ & new bids & $a^{k+1}$, by \eqref{eq:md_bids_ratio}\\
$\theta'=\Theta_{a'}(\pi)$ & row factors after one row step for $a'$ from $\pi$ & not $\theta^{k+1}$\\
$E'_i=\sum_ja'_{ij}\pi_j$ & agent $i$'s bids in that row step; $E'_i=E_i(1+\delta_i)$ & \\
$\pi'=\Pi_{a'}(\theta')$ & column factors after one round for $a'$ & not $\pi^{k+1}$\\
$D'_j=\sum_ia'_{ij}\theta'_i$ & bids on project $j$ in that column step & $x^k_jA_j(\theta')$\\
$\delta_i$ & relative change of agent $i$'s spending at its old shares & \\
$I$, $J$ & budgets and caps that bind before or after the round & \\
$\varepsilon_{\mathrm{row}}$, $\varepsilon_{\mathrm{col}}$ & largest $|\log(1+\delta_i)|$ on $I$; largest $|\log r_j|$ on $J$ & \\
\bottomrule
\end{tabular}
\end{center}

\begin{lemma}[One warm-started round]
\label{lem:md_one_round}
Let $a$ be positive on $S$, let $(\theta,\pi)$ be exact factors for $a$, and let $b=D_\theta aD_\pi$, with row sums $s_i=\sum_jb_{ij}$, the spending of the agents. Let $r\in\RR^m$ be positive, and let $a'_{ij}=a_{ij}r_j$. One round of \eqref{eq:md_sinkhorn} for $a'$ from $\pi^{(0)}=\pi$ gives $\theta'=\Theta_{a'}(\pi)$ and $\pi'=\Pi_{a'}(\theta')$. Define
\[
\delta_i=\sum_{j\in M_i}\frac{b_{ij}}{s_i}\,(r_j-1)\quad(i\in N),\qquad
\varepsilon_{\mathrm{col}}=\max_{j\in J}|\log r_j|,\qquad \varepsilon_{\mathrm{row}}=\max_{i\in I}|\log(1+\delta_i)|,
\]
where $I=\{i:\theta_i<1\text{ or }\theta'_i<1\}$ and $J=\{j:\pi_j<1\text{ or }\pi'_j<1\}$ are the budgets and caps that bind before or after the round, and $\max\emptyset=0$. Then
\[
\mathrm{res}(\theta',\pi')\le e^{\varepsilon_{\mathrm{col}}+\varepsilon_{\mathrm{row}}}-1 .
\]
\end{lemma}

Both quantities measure the deviation of $r$ from $\mathbf{1}$ on the binding constraints. In mirror descent, $\log r_j$ is the logarithmic change of project $j$'s allocation in the last step, so $\varepsilon_{\mathrm{col}}$ is the largest such change among the projects whose caps bind; a project at its cap in both steps has $r_j=1$ and adds nothing. The number $\delta_i$ is the average of the projects' relative changes $r_j-1$, weighted by agent $i$'s spending shares $b_{ij}/s_i$. It is the relative change of agent $i$'s spending if every project's allocation changed as in the last step and agent $i$ kept its shares, and $\varepsilon_{\mathrm{row}}$ is the largest such change among the agents whose budgets bind. Here $1+\delta_i=\sum_j(b_{ij}/s_i)r_j>0$.

In contrast to a contraction of the residual from one round to the next, which would be a statement about the scaling iteration for fixed bids, the lemma shows that the first round, started from the factors of the previous projection, leaves a residual of the order of the last change in the allocation. These changes vanish as mirror descent converges, and Theorem~\ref{thm:md_one_round} makes this quantitative.

\begin{proof}
The proof consists of three steps: Step~1 reduces the residual to the change of the column factors, and Steps~2 and~3 follow the two maps of the round in order. Step~2 bounds the change of the row factors, which the round computes first, by $\varepsilon_{\mathrm{row}}$, and Step~3 bounds the change of the column factors by the change of their bids, $\varepsilon_{\mathrm{col}}$, plus the change of the row factors. Steps~2 and~3 use one elementary function: for a number $\ell>0$, let
\[
\psi_\ell(s)=\log\min\{1,\ell/e^s\}=\min\{0,\log\ell-s\}\qquad(s\in\RR).
\]
Its slope is $0$ or $-1$, so it is $1$-Lipschitz, $|\psi_\ell(s')-\psi_\ell(s)|\le|s'-s|$, and it vanishes for $s\le\log\ell$. Both scaling maps have this form: $\log\Theta_a(\pi)_i=\psi_{B_i}\bigl(\log\sum_ja_{ij}\pi_j\bigr)$ and $\log\Pi_a(\theta)_j=\psi_{C_j}\bigl(\log\sum_ia_{ij}\theta_i\bigr)$. Thus, the logarithm of the ratio of two factors for the same budget or cap is a difference of two values of $\psi_\ell$, which in absolute value is at most the distance between the two arguments.

\emph{Step 1: the residual is controlled by the change of the column factors.} Let $E'_i=\sum_ja'_{ij}\pi_j$ and $w_{ij}=a'_{ij}\pi_j/E'_i$, so that $w_{ij}\ge0$ and $\sum_jw_{ij}=1$. Since $\theta'_i=\min\{1,B_i/E'_i\}$, we have $\theta'_iE'_i=\min\{B_i,E'_i\}$, and the fraction of agent $i$'s budget spent at $(\theta',\pi')$ is
\[
\varrho_i=\frac{\theta'_i}{B_i}\sum_ja'_{ij}\pi'_j=\min\Bigl\{1,\frac{E'_i}{B_i}\Bigr\}\sum_jw_{ij}\,\frac{\pi'_j}{\pi_j}.
\]
The first factor is at most $1$, and it equals $1$ if $\theta'_i<1$. Hence $\varrho_i-1\le\max\{0,\sum_jw_{ij}(\pi'_j/\pi_j-1)\}$, and if $\theta'_i<1$, then $1-\varrho_i=\sum_jw_{ij}(1-\pi'_j/\pi_j)$. In both cases, the term of agent $i$ in \eqref{eq:md_residual} is at most $\sum_jw_{ij}|\pi'_j/\pi_j-1|$, an average with the weights $w_{ij}$, and hence at most its largest term. Therefore,
\[
\mathrm{res}(\theta',\pi')\le\max_{j\in M}\Bigl|\frac{\pi'_j}{\pi_j}-1\Bigr| .
\]

\emph{Step 2: a row factor changes by at most the change of spending at fixed shares.} If $i\notin I$, then $\theta'_i=\theta_i=1$. Let $i\in I$. This step uses the row half of exactness, $\theta=\Theta_a(\pi)$: with $E_i=\sum_ja_{ij}\pi_j$, we have $\theta_i=\min\{1,B_i/E_i\}$. The row step of the round uses the same column factors $\pi$, so $\theta'_i=\min\{1,B_i/E'_i\}$. Hence $\log(\theta'_i/\theta_i)=\psi_{B_i}(\log E'_i)-\psi_{B_i}(\log E_i)$, and $|\log(\theta'_i/\theta_i)|\le|\log(E'_i/E_i)|$. To compute the ratio, note that $b_{ij}=\theta_ia_{ij}\pi_j$ and $s_i=\theta_iE_i$, so that $a_{ij}\pi_j/E_i=b_{ij}/s_i$: these are agent $i$'s spending shares at the old projection $b$, and they sum to $1$. Therefore
\[
\frac{E'_i}{E_i}=\sum_j\frac{a_{ij}\pi_j}{E_i}\,r_j=\sum_j\frac{b_{ij}}{s_i}\,r_j=1+\sum_j\frac{b_{ij}}{s_i}\,(r_j-1)=1+\delta_i .
\]
In other words, the total bid of agent $i$ changes by the average change of its bids, weighted by its old shares. Hence $|\log(\theta'_i/\theta_i)|\le|\log(1+\delta_i)|\le\varepsilon_{\mathrm{row}}$ for every agent $i$.

\emph{Step 3: a column factor changes by at most the change of its bids plus the change of the row factors.} If $j\notin J$, then $\pi'_j=\pi_j=1$. Let $j\in J$. This step uses the column half of exactness, $\pi=\Pi_a(\theta)$: with $D_j=\sum_ia_{ij}\theta_i$, we have $\pi_j=\min\{1,C_j/D_j\}$. The column step of the round gives $\pi'_j=\min\{1,C_j/D'_j\}$ with $D'_j=\sum_ia'_{ij}\theta'_i=r_j\sum_ia_{ij}\theta'_i$. Hence $\log(\pi'_j/\pi_j)=\psi_{C_j}(\log D'_j)-\psi_{C_j}(\log D_j)$, and
\[
\Bigl|\log\frac{\pi'_j}{\pi_j}\Bigr|\le\Bigl|\log\frac{D'_j}{D_j}\Bigr|\le|\log r_j|+\Bigl|\log\sum_{i\in N_j}\frac{a_{ij}\theta_i}{D_j}\,\frac{\theta'_i}{\theta_i}\Bigr|\le|\log r_j|+\max_{i\in N_j}\Bigl|\log\frac{\theta'_i}{\theta_i}\Bigr| .
\]
The middle term is the logarithm of an average of the ratios $\theta'_i/\theta_i$, $i\in N_j$, with the weights $a_{ij}\theta_i/D_j\ge0$, which sum to $1$. Since the logarithm is increasing, the logarithm of this average lies between the smallest and the largest of the numbers $\log(\theta'_i/\theta_i)$. By Step~2, the last term is at most $\varepsilon_{\mathrm{row}}$, and $|\log r_j|\le\varepsilon_{\mathrm{col}}$ because $j\in J$. Therefore, $|\log(\pi'_j/\pi_j)|\le\varepsilon_{\mathrm{col}}+\varepsilon_{\mathrm{row}}$ for every project $j$.

\emph{Conclusion.} Let $\varepsilon=\varepsilon_{\mathrm{col}}+\varepsilon_{\mathrm{row}}$. By Step~3, $-\varepsilon\le\log(\pi'_j/\pi_j)\le\varepsilon$, so $e^{-\varepsilon}-1\le\pi'_j/\pi_j-1\le e^{\varepsilon}-1$ for every project $j$. The lower end is at most $0$ and no larger in size than the upper end, because $(e^{\varepsilon}-1)-(1-e^{-\varepsilon})=(e^{\varepsilon/2}-e^{-\varepsilon/2})^2\ge0$. Hence $|\pi'_j/\pi_j-1|\le e^{\varepsilon}-1$, and Step~1 gives the claim.
\end{proof}

\begin{theorem}[One round per step]
\label{thm:md_one_round}
Let $b^k$ be the iterates of mirror descent with exact projections, started from an allocation $x^0>\mathbf{0}$, with $b^0$ as in Appendix~\ref{ap:md_method}, and let $(\theta^k,\pi^k)$ be exact factors of the $k$th projection, so that $b^k=D_{\theta^k}a^kD_{\pi^k}$. Let $\eta_k=\|x^k-x^{k-1}\|_1$, $V_j=\sum_{i\in N_j}v_{ij}$, $\bar v=\max_{(i,j)\in S}v_{ij}$, $\underline{B}=\min_iB_i$, and
\[
c=2\max_{j\in M}\frac{V_j}{C_j}+\frac{4\bar v}{\underline{B}},\qquad \bar\eta=\min\Bigl\{\min_{j\in M}\frac{C_j}{2V_j},\ \frac{\underline{B}}{4\bar v}\Bigr\}.
\]
\begin{enumerate}
\item[(a)] If $\eta_k\le\bar\eta$, then one round of \eqref{eq:md_sinkhorn} for $a^{k+1}$ from $\pi^{(0)}=\pi^k$ gives $\mathrm{res}\le e^{c\eta_k}-1$.
\item[(b)] For every optimal solution $b^*$ and every $k\ge2$, $\eta_k\le\bigl(2\textstyle\sum_iB_i\,\KL(b^*\|b^0)/(k-1)\bigr)^{1/2}$.
\item[(c)] Hence, for every $\mathrm{tol}>0$, one round meets the tolerance at every step $k\ge K(\mathrm{tol})$, that is, for the bids $a^k$ from $\pi^{(0)}=\pi^{k-1}$, where
\[
K(\mathrm{tol})=2+\max\Bigl\{1,\ 2\Bigl(\sum_iB_i\Bigr)\KL(b^*\|b^0)\,\max\Bigl\{\frac{c^2}{\log^2(1+\mathrm{tol})},\ \frac{1}{\bar\eta^2}\Bigr\}\Bigr\}.
\]
Since $1/\bar\eta\le c$, the term $1/\bar\eta^2$ is redundant for $\mathrm{tol}\le e-1$, and since $\log(1+\mathrm{tol})\approx\mathrm{tol}$ for small $\mathrm{tol}$, $K(\mathrm{tol})=O(1/\mathrm{tol}^2)$. If the allocations converge linearly, $\|x^k-x^\infty\|_1\le c_0q^k$ with $q<1$, then $\eta_k\le2c_0q^{k-1}$, and one round suffices from some $k=O(\log(1/\mathrm{tol})/\log(1/q))$ on.
\end{enumerate}
\end{theorem}
\begin{proof}
(a) We show that $\varepsilon_{\mathrm{col}}+\varepsilon_{\mathrm{row}}\le c\eta_k$; Lemma~\ref{lem:md_one_round} then gives the claim. The lemma applies with the old bids $a=a^k$, their exact factors $(\theta,\pi)=(\theta^k,\pi^k)$, the projection $b=b^k$ with row sums $s_i=s^k_i$, and $r=r^k$, so that $a'=a^{k+1}$ by \eqref{eq:md_bids_ratio}. Thus $E_i=\sum_ja^k_{ij}\pi^k_j$ and $E'_i=\sum_ja^{k+1}_{ij}\pi^k_j$, and $(\theta',\pi')$ are the factors after one round for $a^{k+1}$ from $\pi^k$, not the exact factors $(\theta^{k+1},\pi^{k+1})$. Two facts are used throughout: no coordinate of the allocation moves by more than the total movement, $|x^k_j-x^{k-1}_j|\le\eta_k$, and all factors are at most $1$. Both parts below distinguish a cap or budget that binds before the round from one that starts binding during it.

\emph{Columns.} Let $j\in J$. The mean value theorem for the logarithm gives $|\log u-\log w|\le|u-w|/\min\{u,w\}$ for $u,w>0$, so
\[
|\log r^k_j|=|\log x^k_j-\log x^{k-1}_j|\le\frac{\eta_k}{\min\{x^k_j,x^{k-1}_j\}},
\]
and it remains to bound $x^k_j$ and $x^{k-1}_j$ away from zero. If the cap binds before the round, $\pi^k_j<1$, then $x^k_j=C_j$ by Lemma~\ref{lem:md_scaling}, and $x^{k-1}_j\ge C_j-\eta_k\ge C_j/2$, since $\eta_k\le\bar\eta\le C_j/(2V_j)$ and $V_j>1$. Therefore, $|\log r^k_j|\le2\eta_k/C_j$. If the cap starts binding during the round, $\pi^k_j=1$ and $\pi'_j<1$, then $\pi'_j=\min\{1,C_j/D'_j\}<1$ means $D'_j>C_j$, where $D'_j=\sum_ia^{k+1}_{ij}\theta'_i=x^k_jA_j(\theta')\le x^k_jV_j$ because $\theta'\le\mathbf{1}$. Thus, $x^k_j>C_j/V_j$, that is, a cap can start binding only on a project whose allocation is already at least the fraction $1/V_j$ of the cap. Since $\eta_k\le C_j/(2V_j)$, $x^{k-1}_j\ge x^k_j-\eta_k\ge C_j/(2V_j)$, hence $|\log r^k_j|\le2V_j\eta_k/C_j$. This bound covers both cases, so $\varepsilon_{\mathrm{col}}\le2\eta_k\max_jV_j/C_j$. The columns use the part $\min_jC_j/(2V_j)$ of $\bar\eta$.

\emph{Rows.} Let $i\in I$. Unlike for the columns, no allocation has to be bounded away from zero here, since the bid $b^k_{ij}=\theta^k_iv_{ij}x^{k-1}_j\pi^k_j$ contains $x^{k-1}_j$, which cancels the denominator of $r^k_j$, so only absolute changes remain,
\[
s^k_i\delta_i=\sum_jb^k_{ij}\bigl(r^k_j-1\bigr)=\theta^k_i\sum_jv_{ij}\pi^k_j\bigl(x^k_j-x^{k-1}_j\bigr),\qquad\text{so}\qquad\bigl|s^k_i\delta_i\bigr|\le\bar v\eta_k .
\]
It remains to bound the spending $s^k_i$ away from zero. If the budget binds before the round, $\theta^k_i<1$, then $s^k_i=B_i$ by Lemma~\ref{lem:md_scaling}, and $|\delta_i|\le\bar v\eta_k/B_i$. If the budget starts binding during the round, $\theta^k_i=1$ and $\theta'_i<1$, then $s^k_i=E_i$, and the row step of the round computed $\theta'_i=\min\{1,B_i/E'_i\}$ with $E'_i=\sum_ja^{k+1}_{ij}\pi^k_j=\sum_jb^k_{ij}r^k_j=s^k_i(1+\delta_i)$; so $\theta'_i<1$ means $E'_i>B_i$. Hence $s^k_i>B_i-s^k_i\delta_i\ge B_i-\bar v\eta_k\ge B_i/2$, since $\eta_k\le\underline{B}/(4\bar v)$, and $|\delta_i|\le2\bar v\eta_k/B_i$. That is, an agent whose budget starts binding after a small change of the allocation was already spending close to its budget. In both cases, $|\delta_i|\le2\bar v\eta_k/B_i\le\frac12$, again since $\eta_k\le\underline{B}/(4\bar v)$. The mean value theorem with $u=1+\delta_i$ and $w=1$ gives $|\log(1+\delta_i)|\le|\delta_i|/(1-|\delta_i|)\le2|\delta_i|$, so $\varepsilon_{\mathrm{row}}\le4\bar v\eta_k/\underline{B}$. The rows use the part $\underline{B}/(4\bar v)$ of $\bar\eta$. Adding the two bounds gives $\varepsilon_{\mathrm{col}}+\varepsilon_{\mathrm{row}}\le c\eta_k$.

(b) Let $k\ge2$, so that $b^{k-1}\in\mathcal{B}$. Three facts give a rate for the length of a single step, which the summability of the step lengths alone would not. First, a step decreases $f$ by at least its length in $\KL$: \eqref{eq:md_descent} for the step from $b^{k-1}$, with $u=b^{k-1}$, gives $f(b^k)\le f(b^{k-1})-\KL(b^{k-1}\|b^k)$. Second, this decrease is at most the remaining gap $f(b^{k-1})-f^*$. Third, the gap is at most $\KL(b^*\|b^0)/(k-1)$ by Proposition~\ref{prop:md_support}. Together,
\[
\KL\bigl(b^{k-1}\|b^k\bigr)\le f(b^{k-1})-f(b^k)\le f(b^{k-1})-f^*\le\frac{\KL(b^*\|b^0)}{k-1}.
\]
To pass to the norm $\|\cdot\|_1$, the sum of the absolute values of the entries, note that every point of $\mathcal{B}$ has total mass at most $W=\sum_iB_i$, and that on $\mathcal{B}$ the entropy $h$ is $(1/W)$-strongly convex with respect to $\|\cdot\|_1$. Indeed, for $y$ positive on $S$ and any $d\in\RR^S$, the Cauchy--Schwarz inequality gives
\[
d^\top\nabla^2h(y)\,d=\sum_{(i,j)\in S}\frac{d_{ij}^2}{y_{ij}}\ge\frac{\|d\|_1^2}{\sum_{(i,j)\in S}y_{ij}} .
\]

For $b,b'\in\mathcal{B}$ positive on $S$, Taylor's theorem with the Lagrange remainder gives a point $\xi$ on the segment between them with
\[
\KL(b\|b')=B_h(b,b')=\tfrac12\,(b-b')^\top\nabla^2h(\xi)\,(b-b')\ge\frac{\|b-b'\|_1^2}{2W},
\]
where the inequality is the bound above with $y=\xi$: like $b$ and $b'$, the point $\xi$ is positive on $S$ and has total mass at most $W$. With $b=b^{k-1}$ and $b'=b^k$, this gives $\eta_k\le\|b^k-b^{k-1}\|_1\le\bigl(2W\,\KL(b^{k-1}\|b^k)\bigr)^{1/2}$, which is (b).

(c) Note that the index shifts twice. Step~$k$ projects the bids $a^k$, formed from $x^{k-1}$, starting from the column factors $\pi^{k-1}$ of the previous projection, whose bids $a^{k-1}$ are formed from $x^{k-2}$. Therefore, step~$k$ is governed by the movement $\eta_{k-1}$ of the previous step, while $\eta_k$ is the outcome of step~$k$ and governs step~$k+1$. In turn, (b) bounds the movement of a step through the gap before that step, so $\eta_{k-1}$ is bounded through the gap at $b^{k-2}$, which is at most $\KL(b^*\|b^0)/(k-2)$ by Proposition~\ref{prop:md_support}. In detail, one round meets the tolerance at step $k$ if two requirements on $\eta_{k-1}$ hold: $\eta_{k-1}\le\bar\eta$, so that (a) applies with $k-1$ in place of $k$, and $e^{c\eta_{k-1}}-1\le\mathrm{tol}$, so that its bound meets the tolerance, that is, $\eta_{k-1}\le\log(1+\mathrm{tol})/c$. Together they read $\eta_{k-1}\le\eta(\mathrm{tol})=\min\{\bar\eta,\log(1+\mathrm{tol})/c\}$. Let $k\ge K(\mathrm{tol})$. Then $k-1\ge2$, so (b) gives $\eta_{k-1}^2\le2(\sum_iB_i)\KL(b^*\|b^0)/(k-2)$, and since $1/\min\{u,w\}^2=\max\{1/u^2,1/w^2\}$ for $u,w>0$,
\[
k-2\ge2\Bigl(\sum_iB_i\Bigr)\KL(b^*\|b^0)\,\max\Bigl\{\frac{c^2}{\log^2(1+\mathrm{tol})},\ \frac{1}{\bar\eta^2}\Bigr\}=\frac{2(\sum_iB_i)\KL(b^*\|b^0)}{\eta(\mathrm{tol})^2}.
\]
Hence $\eta_{k-1}\le\eta(\mathrm{tol})$. Also, $1/\bar\eta=\max\{\max_j2V_j/C_j,\,4\bar v/\underline{B}\}\le c$, so for $\mathrm{tol}\le e-1$, $\log(1+\mathrm{tol})/c\le1/c\le\bar\eta$ and $\eta(\mathrm{tol})=\log(1+\mathrm{tol})/c$. Under linear convergence, $\eta_k\le\|x^k-x^\infty\|_1+\|x^{k-1}-x^\infty\|_1\le2c_0q^{k-1}$, so $\eta_{k-1}\le\eta(\mathrm{tol})$ once $k\ge2+\log(2c_0/\eta(\mathrm{tol}))/\log(1/q)$, which is $O(\log(1/\mathrm{tol})/\log(1/q))$.
\end{proof}

The constants $c$ and $\bar\eta$, and hence $K(\mathrm{tol})$, come from worst-case bounds and are far from tight. The proof bounds the changes on the binding budgets and caps by the total movement $\eta_k$ of the allocation, using the largest valuation and the smallest budget, and it bounds $\eta_k$ through the worst-case rate of Proposition~\ref{prop:md_support}. Thus, $K(\mathrm{tol})$ only shows that finitely many steps need more than one round. In a check on three instances, these were among the first $125$ steps (Remark~\ref{rem:md_counts}). Note that the threshold $\bar\eta$ is not a parameter of the method. It only ensures that the lower bounds in the proof of (a), on $x_j$, $s_i$ and $1+\delta_i$, keep at least half of their size. A larger threshold would give the same result with a larger $c$. By (b), $\eta_k\le\bar\eta$ for all large $k$, and $\bar\eta$ does not enter $K(\mathrm{tol})$ for $\mathrm{tol}\le e-1$.

The bound $K(\mathrm{tol})=O(1/\mathrm{tol}^2)$ combines the residual bound $e^{c\eta_k}-1\approx c\eta_k$ of (a) with the decay of $\eta_k$ like $1/\sqrt k$ in (b), where the square root results from bounding the norm $\|\cdot\|_1$ by $\KL$; for small $\mathrm{tol}$, $K(\mathrm{tol})\approx2(\sum_iB_i)\KL(b^*\|b^0)\,c^2/\mathrm{tol}^2$.

The implemented method stops each projection at a tolerance and starts the next one from inexact factors, so the theorem does not apply to it. The next remark reports how many rounds its projections took in our experiments.

\begin{remark}[Measured round counts]
\label{rem:md_counts}
We measured the rounds per step in the experiments with which we chose the tolerance. These covered seven random instances with $n=5000$ and $m=200$, three dense and four with density $0.1$, at the tolerances $10^{-3}$, $10^{-4}$, $10^{-6}$, $10^{-9}$ and $10^{-12}$ and 10 seconds for each instance and tolerance, which is $50{,}000$ to $85{,}000$ steps at the first three tolerances. The mean number of rounds per step was $1.0000$ to $1.0004$ at $\mathrm{tol}=10^{-3}$, and $1.0004$ to $1.0013$ at $\mathrm{tol}=10^{-4}$, the value we use. Tighter tolerances cost more: $1.01$ to $1.03$ rounds at $10^{-6}$, up to $8.8$ at $10^{-9}$, and up to $118$ at $10^{-12}$. Late in the iteration, the residual after one round is far below $10^{-4}$. Over steps $1{,}001$ to $2{,}000$ of a check on three instances (one sparse random, one dense random, one election), its median was $5\cdot10^{-9}$ to $7\cdot10^{-8}$. At $10^{-4}$, every extra round came in the first steps, while the set of binding caps settles. In that check, the last step with more than one round was step $58$, $70$ or $123$, depending on the instance, with at most $11$ rounds in a step.
\end{remark}

\subsection{Inexact projections}
\label{ap:md_inexact}

Proposition~\ref{prop:md_support} and Theorem~\ref{thm:md_one_round} assume exact projections. We now treat projections that are stopped early, as the implemented method does, and show that the method converges when the tolerances decrease summably. A stopped projection is an inexact Bregman proximal gradient step in the sense of Yang and Toh \cite{yang2026inexact}, and the next lemma shows that its error is at most a constant times the residual at which it stops.

\begin{lemma}[The error of a stopped projection]
\label{lem:md_criterion}
Let $x>\mathbf{0}$ be an allocation, so that $x\le C$, let $W\ge\max\{\sum_iB_i,\sum_jx_j\}$, and let $a_{ij}=v_{ij}x_j$ on $S$. Let the scaling iteration \eqref{eq:md_sinkhorn} for $a$ stop at a round $t$ whose residual \eqref{eq:md_residual}, which we denote by $\mathrm{res}$, is at most $r$, and let $b=D_{\tilde\theta}aD_\pi$ be its output, with $\pi=\pi^{(t)}$ and the row scaling $\tilde\theta$ of Appendix~\ref{ap:md_projection}. With $V_j$ and $\bar v$ as in Theorem~\ref{thm:md_one_round}, let
\[
c_r=\sum_{i\in N}B_i\log\frac{(1+r)\bar vW}{B_i}+\sum_{j\in M}C_j\log V_j .
\]
Then $b\in\mathcal{B}$ is positive on $S$, and
\begin{equation}
\label{eq:md_criterion}
\bigl\langle\log(b/a),\,u-b\bigr\rangle\ \ge\ -c_r\,\mathrm{res}\qquad\text{for all }u\in\mathcal{B}.
\end{equation}
Complementary slackness holds up to the residual: every agent with $\tilde\theta_i<1$ spends at least $(1-\mathrm{res})B_i$ at $b$, and every project with $\pi_j<1$ receives at least $C_j/(1+\mathrm{res})$.
\end{lemma}
\begin{proof}
The output $b$ is an exact scaling of the bids, so the only error is in complementary slackness. A budget or a cap whose multiplier is positive may have some slack. We show that the left-hand side of \eqref{eq:md_criterion} is at least minus the sum of these slacks, weighted by their multipliers, and then bound the slacks by the residual and the multipliers by constants.

Write $\theta=\theta^{(t)}$, and let $\varrho_i$ be the fractions in \eqref{eq:md_residual}. Then $\tilde\theta_i=\theta_i\min\{1,1/\varrho_i\}$ and $\varrho_i\le1+\mathrm{res}$, so $\theta/(1+\mathrm{res})\le\tilde\theta\le\theta$. Let $s_i$ and $\xi_j$ be the row and column sums of $b$. We write $\xi_j$ for the allocation of $b$, because $x$ is the allocation that the bids were made from (in a step of the method, $x=x^k$ and $\xi=x^{k+1}$). Then $s_i=\min\{\varrho_i,1\}B_i\le B_i$, and $\xi_j\le\pi_j\sum_ia_{ij}\theta_i\le C_j$ because $\pi=\Pi_a(\theta)$. Hence $b$ is feasible, and it is positive on $S$ because $a$ and the factors are.

Let $\tilde\lambda=-\log\tilde\theta\ge\mathbf{0}$ and $\mu=-\log\pi\ge\mathbf{0}$. Since $\log(b_{ij}/a_{ij})=-\tilde\lambda_i-\mu_j$, for every $u\in\mathcal{B}$,
\begin{align*}
\bigl\langle\log(b/a),\,u-b\bigr\rangle
&=\sum_i\tilde\lambda_i\Bigl(s_i-\sum_ju_{ij}\Bigr)+\sum_j\mu_j\Bigl(\xi_j-\sum_iu_{ij}\Bigr)\\
&\ge-\sum_i\tilde\lambda_i(B_i-s_i)-\sum_j\mu_j(C_j-\xi_j).
\end{align*}

\emph{Budgets.} Let $\tilde\lambda_i>0$, that is, $\tilde\theta_i<1$. If $\theta_i<1$, the residual gives $1-\varrho_i\le\mathrm{res}$, so $B_i-s_i\le\mathrm{res}\,B_i$. If $\theta_i=1$, then $\varrho_i>1$ and $s_i=B_i$.

\emph{Caps.} Let $\mu_j>0$, that is, $\pi_j<1$. Then $\pi_j\sum_ia_{ij}\theta_i=C_j$, so $\xi_j=\pi_j\sum_ia_{ij}\tilde\theta_i\ge C_j/(1+\mathrm{res})$ and $C_j-\xi_j\le\mathrm{res}\,C_j$. These two bounds are the last claim of the lemma.

\emph{Multipliers.} Since $x\le C$, we have $\sum_ia_{ij}\theta_i\le V_jx_j\le V_jC_j$, so $\pi_j\ge1/V_j$ and $\mu_j\le\log V_j$. The row factors are $\theta=\Theta_a(\pi')$ for some $\pi'\le\mathbf{1}$, and $\sum_ja_{ij}\pi'_j\le\bar v\sum_jx_j\le\bar vW$, so $\theta_i\ge\min\{1,B_i/(\bar vW)\}=B_i/(\bar vW)$, as $W\ge B_i$ and $\bar v>1$. The row scaling divides them by at most $1+\mathrm{res}\le1+r$, so $\tilde\lambda_i\le\log\bigl((1+r)\bar vW/B_i\bigr)$. Together, these bounds give \eqref{eq:md_criterion}.
\end{proof}

In the terms of \cite{yang2026inexact}, \eqref{eq:md_criterion} says that $-\log(b/a)$ belongs to the $(c_r\,\mathrm{res})$-subdifferential of the indicator function of $\mathcal{B}$ at $b$. For the bids $a^{k+1}$ of a mirror descent step, $\log(b^{k+1}/a^{k+1})=\nabla f(b^k)+\nabla h(b^{k+1})-\nabla h(b^k)$. Therefore, the step meets their absolute stopping criterion with both of their points equal to $b^{k+1}$, a zero error vector, and the error $c_r\,\mathrm{res}$ of \eqref{eq:md_criterion}. Their one-step inequality \cite[Lemma~3.1]{yang2026inexact} then reads
\begin{equation}
\label{eq:md_descent_inexact}
f(b^{k+1})-f(u)\le\KL(u\|b^k)-\KL(u\|b^{k+1})+c_r\,\mathrm{res}\qquad(u\in\mathcal{B}),
\end{equation}
which is the descent inequality \eqref{eq:md_descent} with the error of the step added: the error of a step is proportional to the residual at which its projection stops. The inequality holds for every single step, however its projection was stopped, and the next proposition adds these inequalities up. A stopping test with a tolerance is always met, because the scaling iteration reaches every $\mathrm{tol}>0$ after finitely many rounds. Indeed, its rounds are cyclic coordinate ascent on the concave dual $\Phi_a$ (within a block, the coordinates do not interact), so its iterates converge, at least linearly, to a maximizer of $\Phi_a$ \cite[Theorem~2.1]{luo1992convergence}, that is, to exact factors, and the residual \eqref{eq:md_residual} tends to $0$.

\begin{proposition}[Inexact projections]
\label{prop:md_inexact}
Run mirror descent from an allocation $x^0>\mathbf{0}$, computing the $k$th projection by \eqref{eq:md_sinkhorn} from any $\pi^{(0)}\in(0,1]^m$ (for instance, warm-started), stopped after any number of rounds, at least one, and followed by the row scaling. Let $\mathrm{res}_k$ be the residual \eqref{eq:md_residual} at which the $k$th projection stops, and suppose that $\mathrm{res}_k\le r$ for every $k$. Let $b^0$ be as in Appendix~\ref{ap:md_method}, and let $c_r$ be the constant of Lemma~\ref{lem:md_criterion} for $W=\max\{\sum_iB_i,\sum_jx^0_j\}$. Then, for every optimal solution $b^*$ and every $k\ge1$:
\begin{enumerate}
\item[(a)] the best and the last iterate satisfy
\begin{align*}
\min_{1\le l\le k}f(b^l)-f^*&\le\frac{\KL(b^*\|b^0)+c_r\sum_{l=1}^k\mathrm{res}_l}{k},\\
f(b^k)-f^*&\le\frac{\KL(b^*\|b^0)+c_r\sum_{l=1}^kl\,\mathrm{res}_l}{k};
\end{align*}
\item[(b)] if $\sum_k\mathrm{res}_k<\infty$, then $b^k$ converges to an optimal solution $b^\infty$, and the support of $b^\infty$ is the union of the supports of all optimal solutions.
\end{enumerate}
\end{proposition}
\begin{proof}
Every step starts from an allocation $x^k$ with $\sum_jx^k_j\le W$: for $k=0$ by the choice of $W$, and for $k\ge1$ because $b^k\in\mathcal{B}$. By Lemma~\ref{lem:md_criterion}, the step from $b^k$ to $b^{k+1}$ therefore satisfies \eqref{eq:md_descent_inexact} with an error of at most $c_r\,\mathrm{res}_{k+1}$, for every $k\ge0$.

\emph{(a) Rates.} With $u=b^*$, summing \eqref{eq:md_descent_inexact} over the steps $0,\dots,k-1$ gives
\begin{equation}
\label{eq:md_sum_inexact}
\sum_{l=1}^k\bigl(f(b^l)-f^*\bigr)\le\KL(b^*\|b^0)+c_r\sum_{l=1}^k\mathrm{res}_l ,
\end{equation}
and hence the first bound, since the smallest term is at most the average. With $u=b^l$ for $l\ge1$, \eqref{eq:md_descent_inexact} gives $f(b^{l+1})\le f(b^l)+c_r\,\mathrm{res}_{l+1}$, so $f(b^k)\le f(b^l)+c_r\sum_{p=l+1}^k\mathrm{res}_p$ for $1\le l\le k$. Summing over $l$, in which $\mathrm{res}_p$ occurs $p-1$ times, and using \eqref{eq:md_sum_inexact} gives $k\bigl(f(b^k)-f^*\bigr)\le\KL(b^*\|b^0)+c_r\sum_{p=1}^kp\,\mathrm{res}_p$, the second bound.

\emph{(b) Convergence and support.} Let $\sum_k\mathrm{res}_k<\infty$. The errors $c_r\,\mathrm{res}_{k+1}$ are then summable, the assumptions of \cite{yang2026inexact} hold (Appendix~\ref{ap:md_method}), and the iterates lie in the compact set $\mathcal{B}$. Therefore, $b^k$ converges to an optimal solution $b^\infty$ by \cite[Theorem~3.3]{yang2026inexact}. With $u=b^*$, \eqref{eq:md_descent_inexact} and $f(b^{k+1})\ge f^*$ give $\KL(b^*\|b^k)\le\KL(b^*\|b^0)+c_r\sum_{l\ge1}\mathrm{res}_l$ for every optimal solution $b^*$ and every $k\ge0$, a bound that does not depend on $k$. The last part of the proof of Proposition~\ref{prop:md_support} now applies with this bound in place of $\KL(b^*\|b^0)$, so $b^\infty$ has maximal support.
\end{proof}

With exact projections, the errors are zero, which is how Proposition~\ref{prop:md_support} obtains the convergence of its iterates. More generally, the proposition covers the three ways in which the projections are stopped in this paper.
\begin{itemize}[leftmargin=*,itemsep=1pt,topsep=2pt]
\item \emph{Summable tolerances.} If the $k$th projection is stopped at the first round with $\mathrm{res}\le\mathrm{tol}_k$, where $\mathrm{tol}_k\in(0,1]$ and $\sum_k\mathrm{tol}_k<\infty$, then $\mathrm{res}_k\le\mathrm{tol}_k$, and the proposition applies with $r=1$. Therefore, $b^k$ converges to an optimal solution of maximal support, the best iterate keeps the rate $O(1/k)$ of Proposition~\ref{prop:md_support}, and the last iterate keeps it if $\sum_kk\,\mathrm{tol}_k<\infty$. This is Theorem~\ref{thm:cpr}\ref{cpr:inexact}.
\item \emph{A fixed tolerance.} If every projection is stopped at the same tolerance $\mathrm{tol}\le1$, as in our experiments, the residuals need not be summable, but part (a) still applies with $r=1$, and its first bound gives
\[
\min_{1\le l\le k}f(b^l)-f^*\le\frac{\KL(b^*\|b^0)}{k}+c_1\,\mathrm{tol}.
\]
Thus, the best iterate comes within $c_1\,\mathrm{tol}$ of the optimal value, whether or not the iterates converge. The bound also holds with the average of the residuals $\mathrm{res}_1,\dots,\mathrm{res}_k$ in place of $\mathrm{tol}$, and late in our experiments the residuals were far below the tolerance (Remark~\ref{rem:md_safeguard}).
\item \emph{Exactly one round per step.} Here no tolerance is prescribed, and Proposition~\ref{prop:md_one_tv} gives a condition under which the residuals are summable.
\end{itemize}

\begin{remark}[Tolerances in practice]
\label{rem:md_safeguard}
A schedule such as $\mathrm{tol}_k=10^{-4}\min\{1,(10^4/k)^{1.1}\}$ is summable, so part (b) of Proposition~\ref{prop:md_inexact} applies to it. Our experiments use the fixed tolerance $10^{-4}$, to which part (a) applies. In these experiments, the errors of Lemma~\ref{lem:md_criterion} were far smaller than the tolerance suggests, since its bound holds with the residual of the stopping round. With a warm start, the residual after one round is bounded by the last step's change when the previous factors are exact (Lemma~\ref{lem:md_one_round}), and late in our experiments its median was $5\cdot10^{-9}$ to $7\cdot10^{-8}$ (Remark~\ref{rem:md_counts}). The schedule above equals $10^{-4}$ for the first $10^4$ steps and stays above $7\cdot10^{-8}$ until step $7\cdot10^6$. For exact projections under linear convergence, the argument of Theorem~\ref{thm:md_one_round}(c) also shows that one round meets a decreasing tolerance such as the schedule above from some step on, because $\log(1/\mathrm{tol}_k)=O(\log k)$.
\end{remark}

\subsection{Exactly one round per step}
\label{ap:md_one}

We now turn to mirror descent with exactly one round of \eqref{eq:md_sinkhorn} per step, from the previous column factors and followed by the row scaling. Each step is then given in closed form: bids, one budget scaling, one cap scaling and a row down-scaling. For equality constraints, Mirror Sinkhorn \cite{ballu2023mirror} is a method of this kind (Section~\ref{ap:related}). Part (b) of Proposition~\ref{prop:md_inexact} requires summable residuals, which a fixed number of rounds does not give in advance. The next lemma bounds the residual of a step by the change of its column factors, so the residuals are summable when the cap multipliers have finite variation (Proposition~\ref{prop:md_one_tv}). We then show that, near a nondegenerate optimal solution, the step without the row scaling is a contraction (Theorem~\ref{thm:md_local}) and the iterates of the full step converge linearly (Theorem~\ref{thm:md_local_final}), so that the condition of Proposition~\ref{prop:md_one_tv} holds there.

\begin{lemma}[An arbitrary warm start]
\label{lem:md_warm_any}
Let $a$ be positive on $S$, let $\pi,\pi'\in(0,1]^m$, and let $\theta'=\Theta_a(\pi)$. Then $\mathrm{res}(\theta',\pi')\le\max_j|\pi'_j/\pi_j-1|$, with the residual \eqref{eq:md_residual} for the bids $a$.
\end{lemma}
\begin{proof}
This is Step~1 of the proof of Lemma~\ref{lem:md_one_round}. It uses only $\theta'=\Theta_a(\pi)$: neither that $\pi$ belongs to exact factors for other bids, nor how $\pi'$ is obtained.
\end{proof}

\begin{proposition}[Finite variation of the cap multipliers]
\label{prop:md_one_tv}
Run mirror descent from an allocation $x^0>\mathbf{0}$ with exactly one round of \eqref{eq:md_sinkhorn} per step, from the previous column factors $\pi^k$ ($\pi^0=\mathbf{1}$), followed by the row scaling. Let $\mu^k=-\log\pi^k$, let $\mathrm{res}_k$ be the residual of the $k$th step, and let $\bar V=\max_jV_j$, with $V_j$ as in Theorem~\ref{thm:md_one_round}. Then, for every $k\ge0$,
\[
\mathrm{res}_{k+1}\le e^{\|\mu^{k+1}-\mu^k\|_\infty}-1\le\bar V-1 .
\]
Hence, if $\sum_k\|\mu^{k+1}-\mu^k\|_\infty<\infty$, then $\sum_k\mathrm{res}_k<\infty$, and Proposition~\ref{prop:md_inexact} applies with $r=\bar V-1$: $b^k$ converges to an optimal solution of maximal support, and $\min_{1\le l\le k}f(b^l)-f^*=O(1/k)$.
\end{proposition}
\begin{proof}
By Lemma~\ref{lem:md_warm_any}, applied to the $(k+1)$st step, $\mathrm{res}_{k+1}\le\max_j|\pi^{k+1}_j/\pi^k_j-1|$. Since $\pi^{k+1}_j/\pi^k_j=e^{\mu^k_j-\mu^{k+1}_j}$ and $|e^t-1|\le e^{|t|}-1$ for every real $t$, this is at most $e^{\|\mu^{k+1}-\mu^k\|_\infty}-1$, the first inequality. Every allocation satisfies $x^k\le C$, so $\pi^{k+1}_j\ge1/V_j$ for every $k\ge0$, as in the proof of Lemma~\ref{lem:md_criterion}, and $\pi^0=\mathbf{1}$. Hence $0\le\mu^k_j\le\log V_j$ for every $k$ and $j$, every increment $\|\mu^{k+1}-\mu^k\|_\infty$ is at most $\log\bar V$, and the second inequality follows. Finally, for $0\le t\le\log\bar V$, the mean value theorem gives $e^t-1=te^{\xi}$ with some $\xi$ between $0$ and $t$, so $e^t-1\le\bar Vt$. Hence $\mathrm{res}_{k+1}\le\bar V\,\|\mu^{k+1}-\mu^k\|_\infty$, and finite variation of the cap multipliers gives $\sum_k\mathrm{res}_k<\infty$.
\end{proof}

The condition holds, for example, if $\mu^k$ converges linearly, or if each $\mu^k_j$ is eventually monotone, since $0\le\mu^k_j\le\log V_j$. In a stress test with $18$ instances of $60$ to $120$ agents from nine families meant to be difficult (for instance tight caps, caps below the budgets, identical projects and single approvals), each solved from three starting points, the first $1{,}500$ steps of every one of the $54$ sequences had $\sum_k\mathrm{res}_k\le8$ and $\sum_k\|\mu^{k+1}-\mu^k\|_\infty\le12.3$.

\paragraph{Local contraction.} We now show that, near a nondegenerate optimal solution, one round per step contracts. The proof linearizes the step: a deviation is passed from the projects to the agents in proportion to their spending shares, and back to the projects in proportion to their appeal shares. This map is a contraction except along directions in which the optimal solution or its multipliers could change, and nondegeneracy rules those out. Consider the step without the final row scaling. From $(x,\pi)$, with $\theta=\Theta_{vx}(\pi)$ for the bids $vx$ (entries $v_{ij}x_j$), it sets
\begin{equation}
\label{eq:md_one_step}
\pi'_j=\min\Bigl\{1,\frac{C_j}{x_jA_j(\theta)}\Bigr\},\qquad x'_j=\pi'_jx_jA_j(\theta)=\min\{C_j,\,x_jA_j(\theta)\},
\end{equation}
with $\pi'_j=1$ if $x_j=0$, so that $D_\theta(vx)D_{\pi'}$ has allocation $x'$ and may exceed the budgets by the residual. Let $b^*$ be an optimal solution with allocation $x^*$ and dual optimal factors $(\theta^*,\pi^*)$. Then $(x^*,\pi^*)$ is a fixed point of \eqref{eq:md_one_step}, with $\theta=\theta^*$. Indeed, by \ref{cond:K1}, the bids of agent $i$ sum to $\sum_jv_{ij}x^*_j\pi^*_j=s^*_i/\theta^*_i$, where $s^*_i$ is its spending at $b^*$. This spending is positive, since an agent with $\theta^*_i<1$ spends $B_i$, and an agent with $\theta^*_i=1$ values only projects at their caps (see the paragraphs after Proposition~\ref{prop:kkt}) and pays $v_{ij}\pi^*_jC_j>0$ for each of them. Therefore, $\Theta_{vx^*}(\pi^*)=\theta^*$, by \ref{cond:K2} for the agents with $\theta^*_i<1$ and by feasibility for the others. Also, $x^*_jA_j(\theta^*)=x^*_j/\pi^*_j$ on funded projects by \ref{cond:K1}, and a project with $\pi^*_j<1$ is at its cap by \ref{cond:K2}, so $x'=x^*$ and $\pi'=\pi^*$; on unfunded projects, $x'_j=0$ and $\pi'_j=1=\pi^*_j$. Let $b^*$ be nondegenerate (Definition~\ref{def:nondegenerate}), with the agents $N^b=\{i:\theta^*_i<1\}$ whose budgets bind and the classes $M^c$, $M^0$ and $M^<$ of Section~\ref{sec:theory_cvxopt}. By strict complementarity, $M^c$ consists of the projects at their caps, $M^0=\{j:0<x^*_j<C_j\}$, and $M^<$ consists of the unfunded projects; let $M^+=M^c\cup M^0$ be the funded projects. For $i\in N^b$ and $j,l\in M^+$, let $P_{ij}=v_{ij}\theta^*_i/A_j(\theta^*)$ be agent $i$'s share of project $j$'s appeal, $s_{il}=b^*_{il}/B_i$ its spending share on project $l$, and
\[
Y_{jl}=\sum_{i\in N^b}P_{ij}s_{il},
\]
the probability of moving from project $j$ to an agent by appeal shares, and on to project $l$ by spending shares. Both kinds of shares are obtained from $b^*$. On funded projects $\pi^*_jA_j(\theta^*)=1$, so $P_{ij}=v_{ij}\theta^*_i\pi^*_j=b^*_{ij}/x^*_j$ is the price that agent $i$ pays for project $j$ at $b^*$ (Proposition~\ref{prop:kkt}), and $s_{ij}$ is the same contribution divided by the agent's budget instead of the project's allocation. Let $D_0$ be the diagonal matrix on $M^+$ with ones on $M^0$ and zeros on $M^c$, and let $\hat Y=D_{x^*}^{1/2}YD_{x^*}^{-1/2}$, with $x^*$ restricted to $M^+$.

\begin{theorem}[Local contraction]
\label{thm:md_local}
Let $b^*$ be a nondegenerate optimal solution (Definition~\ref{def:nondegenerate}). Then $\hat Y$ is symmetric with $0\preceq\hat Y\preceq I$, and $\kappa=\|\hat Y-D_0\|_2<1$, where $\|\cdot\|_2$ is the spectral norm. For every $\nu$ with $\max\{\kappa,\max_{j\in M^<}A_j(\theta^*)\}<\nu<1$, where a maximum over the empty set is zero, there are a norm and a neighborhood of $(x^*,\pi^*)$ in which the step \eqref{eq:md_one_step} is a contraction with the factor $\nu$; in particular, every step reduces the distance to $(x^*,\pi^*)$ by this factor. Hence, if the iterates of \eqref{eq:md_one_step} have $(x^*,\pi^*)$ as a limit point, they converge to it linearly, and so do the cap multipliers $-\log\pi^k$, which therefore have finite total variation.
\end{theorem}
\begin{proof}
\emph{Step 1: the step near the optimum.} Let $E_i=\sum_jv_{ij}x_j\pi_j$, so that $\theta_i=\min\{1,B_i/E_i\}$. At the optimum, $E_i=B_i/\theta^*_i>B_i$ for $i\in N^b$, and $E_i<B_i$ for the other agents, by strict complementarity. Also, $x^*_jA_j(\theta^*)=C_j/\pi^*_j>C_j$ for $j\in M^c$, and $x^*_jA_j(\theta^*)<C_j$ for the other projects, since $A_j(\theta^*)=1$ on $M^0$ and $x^*_j=0$ on $M^<$. These strict inequalities persist near $(x^*,\pi^*)$. There, $\theta_i=B_i/E_i$ on $N^b$ and $\theta_i=1$ otherwise; $x'_j=C_j$ and $\pi'_j=C_j/(x_jA_j(\theta))$ on $M^c$; and $\pi'_j=1$, $x'_j=x_jA_j(\theta)$ on the other projects. Thus, after one step, $x_j=C_j$ on $M^c$ and $\pi_j=1$ off $M^c$, and the step acts on $z_j=\log(x_j\pi_j)$, $j\in M^+$, which is $\log x_j$ on $M^0$ and $\log C_j+\log\pi_j$ on $M^c$, and on $x_j$, $j\in M^<$:
\begin{align*}
\log\theta_i&=\log B_i-\log\Bigl(\sum_{l\in M^+}v_{il}e^{z_l}+\sum_{l\in M^<}v_{il}x_l\Bigr)\qquad(i\in N^b),\\
z'_j&=z_j+\log A_j(\theta)\quad(j\in M^0),\qquad z'_j=\log C_j-\log A_j(\theta)\quad(j\in M^c),\\
x'_j&=x_jA_j(\theta)\quad(j\in M^<).
\end{align*}
This map is smooth near its fixed point. It also gives the spectrum of \eqref{eq:md_one_step} as a map of $(x,\pi)$: near the fixed point, the outputs $x'_j$, $j\in M^c$, and $\pi'_j$, $j\notin M^c$, are constant, so these rows of its Jacobian vanish, and its other eigenvalues are those of the map above, which is \eqref{eq:md_one_step} on the set where these coordinates take their constant values, written in the coordinates $z$ and $(x_j)_{j\in M^<}$.

\emph{Step 2: the linearization.} At the optimum, where $E^*_i=B_i/\theta^*_i$ for $i\in N^b$, $v_{il}e^{z^*_l}/E^*_i=\theta^*_iv_{il}\pi^*_lx^*_l/B_i=s_{il}$ for $l\in M^+$, and $\partial\log A_j/\partial\log\theta_i=P_{ij}$. Hence $\delta\log\theta_i=-\sum_{l\in M^+}s_{il}\,\delta z_l$ up to terms in $\delta x$, the deviation on $M^<$, and $\delta\log A_j=\sum_{i\in N^b}P_{ij}\,\delta\log\theta_i=-(Y\delta z)_j-(Y_-\delta x)_j$ for some matrix $Y_-$. On $M^0$, the step adds $\log A_j$, so there $\delta z'=(I-Y)\delta z$; on $M^c$ it sets $z'_j$ to $\log C_j-\log A_j$, so there $\delta z'=Y\delta z$. Together, $\delta z'=\mathcal J\delta z+(I-2D_0)Y_-\delta x$ with
\[
\mathcal J=D_0+(I-2D_0)Y,
\]
and $\delta x'_j=A_j(\theta^*)\,\delta x_j$ on $M^<$, because $x^*_j=0$ there. The Jacobian is block-triangular, with diagonal blocks $\mathcal J$ and $\mathrm{diag}\bigl(A_j(\theta^*)\bigr)_{j\in M^<}$.

\emph{Step 3: symmetry.} On funded projects, $\pi^*_lA_l(\theta^*)=1$, so \ref{cond:K1} reads $b^*_{il}=P_{il}x^*_l$, and the spending shares are $s_{il}=P_{il}x^*_l/B_i$. Let $P$ also denote the block $(P_{ij})_{i\in N^b,\,j\in M^+}$ of these prices, as in Appendix~\ref{ap:newton}, let $D_B$ be the diagonal matrix of the budgets $B_i$, $i\in N^b$, and let $\hat P=D_B^{-1/2}PD_{x^*}^{1/2}$, the matrix with the entries $b^*_{ij}/\sqrt{B_ix^*_j}$. Then $Y=P^\top D_B^{-1}PD_{x^*}$, and therefore
\[
\hat Y=D_{x^*}^{1/2}YD_{x^*}^{-1/2}=\hat P^\top\hat P,\qquad\text{so that}\qquad\zeta^\top\hat Y\zeta=\|\hat P\zeta\|_2^2\ge0 .
\]
Thus, $\hat Y$ is symmetric and positive semidefinite. The entries of $Y$ are nonnegative, and its row sums are $\sum_lY_{jl}=\sum_{i\in N^b}P_{ij}\le1$, because an agent in $N^b$ exhausts its budget on funded projects. Therefore, every eigenvalue of $Y$, which is also one of $\hat Y$, is at most $1$, and $0\preceq\hat Y\preceq I$.

\emph{Step 4: the factor.} Since $D_0^2=D_0$, $D_{x^*}^{1/2}\mathcal JD_{x^*}^{-1/2}=D_0+(I-2D_0)\hat Y=(I-2D_0)(\hat Y-D_0)$, and $I-2D_0$ is orthogonal, so this matrix has spectral norm $\kappa$. From $0\preceq\hat Y\preceq I$ and $0\preceq D_0\preceq I$, $-I\preceq\hat Y-D_0\preceq I$, so $\kappa\le1$. Suppose that $\kappa=1$, so that $\zeta^\top(\hat Y-D_0)\zeta=\pm1$ for some unit vector $\zeta$.

We show that $\mathcal K^*$, the KKT matrix $\mathcal K$ of \eqref{eq:face_jacobian} at the solution of the face system of $(b^*,\theta^*,\pi^*)$, would then have a nonzero kernel. This contradicts Theorem~\ref{thm:newton_local}, because $b^*$ is nondegenerate. That face has the same $N^b$ and $M^+$ as here, its block of prices at the solution is the matrix $P$ above, and $P_0$ consists of the columns of $P$ in $M^0$. Every agent of $N^b$ exhausts its budget there, so the upper left block of $\mathcal K^*$ is $\mathcal W=D_B-PD_{x^*}P^\top$.

If $\zeta^\top(\hat Y-D_0)\zeta=1$, then $\zeta^\top\hat Y\zeta=1$ and $\zeta^\top D_0\zeta=0$, because the first number is at most $1$ and the second is at least $0$. Thus, $\zeta$ vanishes on $M^0$, and $\hat Y\zeta=\zeta$, because $I-\hat Y$ is positive semidefinite and $\zeta^\top(I-\hat Y)\zeta=0$. Let $w=D_B^{-1/2}\hat P\zeta$. Then $D_{x^*}^{1/2}P^\top w=\hat P^\top\hat P\zeta=\zeta$. Therefore, $w\neq\mathbf{0}$, and $P^\top w=D_{x^*}^{-1/2}\zeta$ vanishes on $M^0$, that is, $P_0^\top w=\mathbf{0}$. Also, $\mathcal Ww=D_Bw-PD_{x^*}P^\top w=PD_{x^*}^{1/2}\zeta-PD_{x^*}^{1/2}\zeta=\mathbf{0}$. Hence $(w,\mathbf{0})\in\ker \mathcal K^*$. In other words, $w$ rescales the factors of a group of agents and capped projects, a free group of the face (Lemma~\ref{lem:face_kernel}).

If $\zeta^\top(\hat Y-D_0)\zeta=-1$, then $\|\hat P\zeta\|_2^2=\zeta^\top\hat Y\zeta=0$ and $\zeta^\top D_0\zeta=1$. Thus, $\zeta$ vanishes on $M^c$, and $PD_{x^*}^{1/2}\zeta=D_B^{1/2}\hat P\zeta=\mathbf{0}$. Hence $d=(\sqrt{x^*_j}\,\zeta_j)_{j\in M^0}$ is nonzero and satisfies $P_0d=\mathbf{0}$, and $(\mathbf{0},d)\in\ker \mathcal K^*$. In other words, the allocation of the semi-funded projects can change along $d$ without changing the spending of any agent, as in Theorem~\ref{thm:alternative_opt}. Therefore $\kappa<1$.

\emph{Step 5: conclusion.} The formulas of Step~1 define a smooth map on a full neighborhood of $(x^*,\pi^*)$, of which $(x^*,\pi^*)$ is therefore an interior fixed point. At the points of this neighborhood with $x\ge\mathbf{0}$ and $\pi\le\mathbf{1}$, this map is the step \eqref{eq:md_one_step}, and it maps such points to such points. By Steps 2 and 4, every eigenvalue of its Jacobian at $(x^*,\pi^*)$ has modulus at most $\max\{\kappa,\max_{j\in M^<}A_j(\theta^*)\}<1$. Let $\nu<1$ be larger than this number. As in the proof of Ostrowski's theorem \cite[Theorem~10.1.3]{ortega1970iterative}, there is a norm in which the Jacobian at $(x^*,\pi^*)$ has norm below $\nu$. Since the map is continuously differentiable, its Jacobian has norm at most $\nu$ on a small ball around $(x^*,\pi^*)$ in that norm, and by the mean value inequality the map reduces the distance between any two points of this ball by the factor $\nu$. In particular, it reduces the distance to the fixed point, so it maps the ball into itself and is a contraction there. An orbit that enters the ball stays there and converges linearly, with an asymptotic convergence factor bounded above by the spectral radius of the Jacobian \cite[Theorem~10.1.4]{ortega1970iterative}. The same bound holds for the convergence of $\log\pi^k$, which near the optimum is $z^k_j-\log C_j$ on $M^c$ and $0$ elsewhere.
\end{proof}

\begin{remark}[Local rates]
\label{rem:md_local_rates}
The spectral radius of the Jacobian is the larger of the spectral radius of $\mathcal J$ and $\max_{j\in M^<}A_j(\theta^*)$. This gives an upper bound on the asymptotic convergence factor. Projects near the funding threshold, with $A_j(\theta^*)$ close to $1$, can therefore slow convergence. This matches what is known for Bregman proximal methods in general. On linearly constrained problems, entropic methods converge linearly along the sharp directions, the constraints whose multipliers are positive \cite[Theorem~2]{azizian2024rate}. The assumptions of that theorem, a Lipschitz continuous gradient and a second-order condition, do not hold for \eqref{eq:lindahl_eq}. The allocations of the unfunded projects converge linearly, with asymptotic contraction factors $A_j(\theta^*)<1$. With exact projections, the cap factors are solved within the step, $\delta z=Y\delta z$ on $M^c$. A formal linearization, which assumes that the exact factors are differentiable in the allocation, then gives on $M^0$ the Schur complement $(I-Y_{00})-Y_{0c}(I-Y_{cc})^{-1}Y_{c0}$, with blocks indexed by $M^0$ and $M^c$; at a nondegenerate solution $I-Y_{cc}$ is invertible, and the eigenvalues of the Schur complement lie in $[0,1]$, as it is similar to a Schur complement of $I-\hat Y$. In experiments from the default starting point on eight random instances, with $n$ from $40$ to $100$ and $m$ from $10$ to $25$, the predicted rates matched the observed ones within $0.002$, for exact projections, for \eqref{eq:md_one_step}, and for the implemented step with the row scaling. One round and exact projections had almost the same rate. With the row scaling, the rate is not a single number. In experiments from the default starting point and from eight random starting points near the optimum, on these eight instances and four further ones, it stayed within $0.002$ of the predicted rate of \eqref{eq:md_one_step} on seven instances. On the other five, it varied with the starting point, from $0.018$ below the prediction to $0.013$ above it.
\end{remark}

\paragraph{The row scaling.} Theorem~\ref{thm:md_local} leaves out the final row scaling, and the implemented step is in general not differentiable at the fixed point, because an agent of $N^b$ is scaled down exactly when it overspends after the column step, $\varrho_i>1$, and $\varrho_i=1$ at the optimum. We now show that the local convergence persists with the row scaling. From $(x,\pi)$, the implemented step computes $\theta=\Theta_{vx}(\pi)$ and $\pi'$ as in \eqref{eq:md_one_step}, then $\varrho_i=\theta_i\sum_jv_{ij}x_j\pi'_j/B_i$ and $\tilde\theta_i=\theta_i\min\{1,1/\varrho_i\}$ as in Appendix~\ref{ap:md_projection}, and it returns $\pi'$ together with the allocation of $D_{\tilde\theta}(vx)D_{\pi'}$,
\begin{equation}
\label{eq:md_one_step_final}
\tilde x_j=\pi'_jx_jA_j(\tilde\theta)\ \le\ x'_j .
\end{equation}
The idea of the proof is to measure the distance to the optimum by the allocation of the funded projects in logarithmic scale and by the cap multipliers, with the weights $x^*_j$ and $C_j$. Apart from a disturbance by the unfunded projects, which decays geometrically, the square of this distance does not increase in a step to first order, with or without the row scaling, and it decreases by a fixed factor over two consecutive steps.

\begin{theorem}[Local convergence with the row scaling]
\label{thm:md_local_final}
Let $b^*$ be a nondegenerate optimal solution (Definition~\ref{def:nondegenerate}), and let $(x^k,\pi^k)$ be the iterates of capped proportional response with exactly one round per step, including the row scaling. For any norm $\|\cdot\|$, there are a neighborhood of $(x^*,\pi^*)$ and constants $\tilde c$ and $\tilde\nu<1$ such that, if $(x^{k_1},\pi^{k_1})$ lies in this neighborhood for some $k_1$, then
\[
\bigl\|(x^k,\pi^k)-(x^*,\pi^*)\bigr\|\le\tilde c\,\tilde\nu^{\,k-k_1}\,\bigl\|(x^{k_1},\pi^{k_1})-(x^*,\pi^*)\bigr\|\qquad\text{for all }k\ge k_1 .
\]
Hence, if the iterates have $(x^*,\pi^*)$ as a limit point, they converge to it linearly, the cap multipliers $\mu^k=-\log\pi^k$ have finite total variation, and Proposition~\ref{prop:md_one_tv} applies.
\end{theorem}
\begin{proof}
We use the notation of Theorem~\ref{thm:md_local} and of its proof: $E_i=\sum_jv_{ij}x_j\pi_j$, the spending shares $s_{il}$, the matrices $D_0$ and $\hat P=D_B^{-1/2}PD_{x^*}^{1/2}$, and $\hat Y=\hat P^\top\hat P$. Let $D_c=I-D_0$, the diagonal matrix with ones on $M^c$ and zeros on $M^0$.

\emph{Step 1: the step near the optimum.} As in Step~1 of that proof, near $(x^*,\pi^*)$ we have $\theta_i=B_i/E_i$ on $N^b$ and $\theta_i=1$ for the other agents, $\pi'_j=C_j/(x_jA_j(\theta))$ on $M^c$ and $\pi'_j=1$ on the other projects. An agent with $\theta^*_i=1$ spends less than $B_i$ at $b^*$, so $\varrho_i<1$ near the optimum, and its factor stays $1$. For $i\in N^b$, $\varrho_i=\sum_jv_{ij}x_j\pi'_j/E_i$, which is $1$ at the optimum, and
\[
\log\tilde\theta_i=\log\theta_i-\max\{0,\log\varrho_i\}.
\]
Thus, near the optimum, the step is a composition of smooth maps and of the function $t\mapsto\max\{0,t\}$, which is applied to the numbers $\log\varrho_i$, $i\in N^b$. These numbers vanish at the optimum. In particular, the step is Lipschitz continuous near the optimum. After one step, $\pi_j=1$ off $M^c$, and we consider such points from now on.

\emph{Step 2: the step to first order.} We describe a point $(x,\pi)$ near the optimum by its unfunded allocations $x_<=(x_j)_{j\in M^<}$ and by a pair $\hat y=(\hat x,\hat\mu)$ of vectors in $\RR^{M^+}$, where, with $\mu=-\log\pi$,
\[
\hat x_j=\sqrt{x^*_j}\,\log\frac{x_j}{x^*_j}\quad(j\in M^+),\qquad\hat\mu_j=\sqrt{C_j}\,(\mu_j-\mu^*_j)\quad(j\in M^c),\qquad\hat\mu_j=0\quad(j\in M^0).
\]
At the optimum, $\hat y$ and $x_<$ vanish, and $\|\hat y\|_2^2=\|\hat x\|_2^2+\|\hat\mu\|_2^2$ is the squared distance described above. Throughout the proof, $\hat\mu$ vanishes on $M^0$, that is, $D_c\hat\mu=\hat\mu$. In this step, we consider only points without unfunded allocations, $x_<=\mathbf{0}$. The step maps such points to such points, because $\tilde x_j=x_jA_j(\tilde\theta)$ on $M^<$. Step~5 adds the unfunded projects. We write $O(\|\hat y\|_2^2)$ for a quantity whose norm is at most a constant times $\|\hat y\|_2^2$ at every such point close enough to the optimum. Two rules produce such quantities. First, if $g$ is twice continuously differentiable near the origin and $g(\mathbf{0})=\mathbf{0}$, then $g(u)=Dg(\mathbf{0})\,u+O(\|\hat y\|_2^2)$ for every quantity $u$ whose norm is at most a constant times $\|\hat y\|_2$, by Taylor's theorem. Second, smooth maps and $t\mapsto\max\{0,t\}$ are Lipschitz continuous, so changing their arguments by $O(\|\hat y\|_2^2)$ changes their values by $O(\|\hat y\|_2^2)$.

Define the map $\mathcal T(\hat y)=(\hat x^+,\hat\mu^+)$ by
\begin{equation}
\label{eq:md_model}
\begin{aligned}
\hat E&=\hat P(\hat x-\hat\mu), &\qquad\hat d&=\hat x-\hat P^\top\hat E, &\qquad\hat\mu^+&=D_c\hat d,\\
\hat\varrho&=\max\bigl\{\mathbf{0},\,\hat P(\hat\mu-\hat\mu^+)\bigr\}, &\qquad\hat x^+&=D_0\hat d-\hat P^\top\hat\varrho,
\end{aligned}
\end{equation}
with the maximum taken entry by entry; $\hat\mu^+$ vanishes on $M^0$ as well. We claim that one step maps a point with $x_<=\mathbf{0}$ and the pair $\hat y$ to a point with $x_<=\mathbf{0}$ and the pair $\mathcal T(\hat y)+O(\|\hat y\|_2^2)$. Here, $\hat d_j$ is, to first order, the scaled logarithmic deviation of $x_jA_j(\theta)$, the bids on project $j$ before its column scaling. Without the row scaling, $\hat\varrho=\mathbf{0}$ and $\mathcal T(\hat y)=(D_0\hat d,D_c\hat d)$, which is the step \eqref{eq:md_one_step} to first order: these bids become the new allocation on $M^0$ and set the new cap multiplier on $M^c$. The row scaling lowers the factors of the agents that overspend after the column step, by $\hat\varrho$, and with them the new allocations, by $\hat P^\top\hat\varrho$. The claim follows from four computations.
\begin{enumerate}[label=\textup{(\roman*)},leftmargin=*,itemsep=1pt,topsep=2pt]
\item \emph{The budget factors.} For $l\in M^+$, $\log(x_l\pi_l)-\log(x^*_l\pi^*_l)=(\hat x_l-\hat\mu_l)/\sqrt{x^*_l}$, because $x^*_l=C_l$ on $M^c$ and $\pi_l=\pi^*_l=1$ on $M^0$. For $i\in N^b$, $\log E_i$ is a smooth function of these numbers, whose partial derivatives at the optimum are the spending shares $s_{il}$, as in Step~2 of the proof of Theorem~\ref{thm:md_local}. Since $\sqrt{B_i}\,s_{il}/\sqrt{x^*_l}=\hat P_{il}$ and $\log\theta_i=\log B_i-\log E_i$, the first rule gives $\sqrt{B_i}\log(\theta_i/\theta^*_i)=-\hat E_i+O(\|\hat y\|_2^2)$.
\item \emph{The cap multipliers.} As a function of the vector $(\log\theta_i)_{i\in N^b}$, $\log A_j$ has the partial derivatives $P_{ij}=\sqrt{B_i}\,\hat P_{ij}/\sqrt{x^*_j}$ at $\theta^*$. Thus, for $j\in M^+$, $\sqrt{x^*_j}\log\bigl(A_j(\theta)/A_j(\theta^*)\bigr)=-(\hat P^\top\hat E)_j+O(\|\hat y\|_2^2)$, and therefore $\sqrt{x^*_j}\log\bigl(x_jA_j(\theta)/(x^*_jA_j(\theta^*))\bigr)=\hat d_j+O(\|\hat y\|_2^2)$. On $M^c$, the new cap multipliers are $\mu'_j=\log\bigl(x_jA_j(\theta)/C_j\bigr)$, and $\mu^*_j=\log A_j(\theta^*)$, since $x^*_j=C_j$. On $M^0$, $\mu'_j=0=\mu^*_j$. Therefore, the new vector $\hat\mu$ is $D_c\hat d+O(\|\hat y\|_2^2)=\hat\mu^++O(\|\hat y\|_2^2)$.
\item \emph{The row scaling.} For $i\in N^b$, the numerator of $\varrho_i$ is $E_i$ with $\pi'$ in place of $\pi$. Hence (i), applied to the numerator with the new cap multipliers of (ii) and to the denominator, gives $\sqrt{B_i}\log\varrho_i=\bigl(\hat P(\hat\mu-\hat\mu^+)\bigr)_i+O(\|\hat y\|_2^2)$. By the second rule, $\sqrt{B_i}\max\{0,\log\varrho_i\}=\hat\varrho_i+O(\|\hat y\|_2^2)$, and so, by Step~1, $\sqrt{B_i}\log(\tilde\theta_i/\theta_i)=-\hat\varrho_i+O(\|\hat y\|_2^2)$. As in (ii), $\sqrt{x^*_j}\log\bigl(A_j(\tilde\theta)/A_j(\theta)\bigr)=-(\hat P^\top\hat\varrho)_j+O(\|\hat y\|_2^2)$.
\item \emph{The allocation.} By \eqref{eq:md_one_step_final}, $\tilde x_j=\pi'_jx_jA_j(\theta)\cdot A_j(\tilde\theta)/A_j(\theta)$. On $M^0$, $\pi'_j=1$ and $A_j(\theta^*)=1$, so by (ii) the first factor contributes $\hat d_j$ to the new $\hat x_j$. On $M^c$, $\pi'_jx_jA_j(\theta)=C_j=x^*_j$, so the first factor contributes $0$. With (iii), the new vector $\hat x$ is $D_0\hat d-\hat P^\top\hat\varrho+O(\|\hat y\|_2^2)=\hat x^++O(\|\hat y\|_2^2)$.
\end{enumerate}

\emph{Step 3: $\mathcal T$ does not increase the norm.} For every pair $\hat y$, with $\hat E$, $\hat d$ and $\hat\varrho$ as in \eqref{eq:md_model},
\begin{equation}
\label{eq:md_lyapunov}
\begin{aligned}
\|\mathcal T(\hat y)\|_2^2=\|\hat y\|_2^2&-\Bigl(\|\hat E+\hat\varrho\|_2^2-\|\hat P^\top(\hat E+\hat\varrho)\|_2^2\Bigr)-\Bigl(\|\hat E\|_2^2-\|D_c\hat P^\top\hat E\|_2^2\Bigr)\\
&-\|\hat\varrho\|_2^2-\|\hat\mu+D_c\hat P^\top\hat E\|_2^2 .
\end{aligned}
\end{equation}
We compute the left-hand side in two parts. Without the row scaling, the pair would be $(D_0\hat d,D_c\hat d)$, whose squared norm is $\|\hat d\|_2^2=\|\hat x\|_2^2-2\langle\hat P\hat x,\hat E\rangle+\|\hat P^\top\hat E\|_2^2$. Here $\hat P\hat x=\hat E+\hat P\hat\mu$, and $\langle\hat P\hat\mu,\hat E\rangle=\langle\hat\mu,D_c\hat P^\top\hat E\rangle$ because $D_c\hat\mu=\hat\mu$. Inserting these and $\|\hat x\|_2^2=\|\hat y\|_2^2-\|\hat\mu\|_2^2$, and completing the square in $\hat\mu$, gives
\[
\|\hat d\|_2^2=\|\hat y\|_2^2-\Bigl(\|\hat E\|_2^2-\|\hat P^\top\hat E\|_2^2\Bigr)-\Bigl(\|\hat E\|_2^2-\|D_c\hat P^\top\hat E\|_2^2\Bigr)-\|\hat\mu+D_c\hat P^\top\hat E\|_2^2 .
\]
The row scaling replaces $D_0\hat d$ by $D_0\hat d-\hat P^\top\hat\varrho$, which adds $-2\langle\hat PD_0\hat d,\hat\varrho\rangle+\|\hat P^\top\hat\varrho\|_2^2$ to the squared norm. Here $\hat PD_0\hat d=\hat P\hat d-\hat P\hat\mu^+=\hat E-\hat P\hat P^\top\hat E+\hat P(\hat\mu-\hat\mu^+)$, and $\langle\hat P(\hat\mu-\hat\mu^+),\hat\varrho\rangle=\|\hat\varrho\|_2^2$, because $\max\{0,t\}^2=t\max\{0,t\}$ for every real $t$. Therefore, the row scaling adds
\begin{align*}
&-2\langle\hat E,\hat\varrho\rangle+2\langle\hat P^\top\hat E,\hat P^\top\hat\varrho\rangle-2\|\hat\varrho\|_2^2+\|\hat P^\top\hat\varrho\|_2^2\\
&\qquad=\Bigl(\|\hat E\|_2^2-\|\hat P^\top\hat E\|_2^2\Bigr)-\Bigl(\|\hat E+\hat\varrho\|_2^2-\|\hat P^\top(\hat E+\hat\varrho)\|_2^2\Bigr)-\|\hat\varrho\|_2^2,
\end{align*}
and the two parts together give \eqref{eq:md_lyapunov}. All four subtracted terms in \eqref{eq:md_lyapunov} are nonnegative: $\|\hat P^\top\|_2=\|\hat P\|_2\le1$, because $\|\hat P\|_2^2$ is the largest eigenvalue of $\hat Y\preceq I$, and $\|D_c\hat P^\top\|_2\le\|\hat P^\top\|_2$. Hence $\|\mathcal T(\hat y)\|_2\le\|\hat y\|_2$.

\emph{Step 4: two steps contract.} By Theorem~\ref{thm:md_local}, $\kappa=\|\hat Y-D_0\|_2<1$. For a vector $\zeta$ that vanishes on $M^0$, $\|\hat P\zeta\|_2^2=\zeta^\top(\hat Y-D_0)\zeta\le\kappa\|\zeta\|_2^2$. Hence $\|\hat PD_c\|_2^2\le\kappa$, and so $\|D_c\hat P^\top\hat E\|_2^2\le\kappa\|\hat E\|_2^2$. For a vector $\zeta$ that vanishes on $M^c$, $\|\hat P\zeta\|_2^2-\|\zeta\|_2^2=\zeta^\top(\hat Y-D_0)\zeta\ge-\kappa\|\zeta\|_2^2$, so $\|\hat P\zeta\|_2^2\ge(1-\kappa)\|\zeta\|_2^2$. Now suppose that $\|\mathcal T(\mathcal T(\hat y))\|_2=\|\hat y\|_2$. By Step~3, neither of the two steps decreases the norm, so the four subtracted terms of \eqref{eq:md_lyapunov} vanish in both.
\begin{enumerate}[label=\textup{(\arabic*)},leftmargin=*,itemsep=1pt,topsep=2pt]
\item In the first step, the second term is at least $(1-\kappa)\|\hat E\|_2^2$, so $\hat E=\mathbf{0}$. Then the fourth term is $\|\hat\mu\|_2^2$, so $\hat\mu=\mathbf{0}$, and the third term gives $\hat\varrho=\mathbf{0}$. Hence $\hat P\hat x=\hat E=\mathbf{0}$, $\hat d=\hat x$, and $\mathcal T(\hat y)=(D_0\hat x,D_c\hat x)$.
\item In the second step, the same argument shows that the second vector of this pair vanishes, that is, $D_c\hat x=\mathbf{0}$.
\item Thus, $\hat x$ vanishes on $M^c$, and $\hat P\hat x=\mathbf{0}$ gives $\hat x=\mathbf{0}$, by the second bound above.
\end{enumerate}
Hence $\|\mathcal T(\mathcal T(\hat y))\|_2<\|\hat y\|_2$ for every $\hat y\ne\mathbf{0}$. The map $\mathcal T$ is continuous, and $\mathcal T(t\hat y)=t\,\mathcal T(\hat y)$ for $t\ge0$, because $\max\{0,ts\}=t\max\{0,s\}$. Therefore, the largest value of $\|\mathcal T(\mathcal T(\hat y))\|_2$ on the unit sphere $\|\hat y\|_2=1$ is attained, and it is a number $\nu_0<1$ with $\|\mathcal T(\mathcal T(\hat y))\|_2\le\nu_0\|\hat y\|_2$ for every $\hat y$.

\emph{Step 5: the unfunded projects, and conclusion.} Now let $x_<$ be arbitrary. Fix a number $\bar A$ with $0<\bar A<1$ and $A_j(\theta^*)<\bar A$ for every $j\in M^<$. Near the optimum, the step has the following three properties, for some constants $c_<$ and $c_{\mathrm{rem}}$.
\begin{enumerate}[label=\textup{(\alph*)},leftmargin=*,itemsep=1pt,topsep=2pt]
\item The unfunded allocations shrink: $\tilde x_j=x_jA_j(\tilde\theta)\le\bar A\,x_j$ for $j\in M^<$, because $A_j(\tilde\theta)$ is close to $A_j(\theta^*)$.
\item They disturb the rest only to first order: the step is Lipschitz continuous (Step~1), and so is the composition of two steps. Therefore, replacing $x_<$ by $\mathbf{0}$ changes the pair obtained after one step, and the pair obtained after two steps, by at most $c_<\|x_<\|_\infty$ in the norm $\|\cdot\|_2$.
\item Without them, one step maps $\hat y$ to $\mathcal T(\hat y)$ up to an error of norm at most $c_{\mathrm{rem}}\|\hat y\|_2^2$, by Step~2, and two steps map it to $\mathcal T(\mathcal T(\hat y))$ up to such an error, because $\mathcal T$ is Lipschitz continuous.
\end{enumerate}
Let one step map a point with $(\hat y,x_<)$ to a point with $(\hat y_1,x_{<,1})$, and a second step map that point to one with $(\hat y_2,x_{<,2})$. By (a) to (c) and Steps~3 and~4,
\[
\|\hat y_1\|_2\le\|\hat y\|_2+c_<\|x_<\|_\infty+c_{\mathrm{rem}}\|\hat y\|_2^2,\qquad\|\hat y_2\|_2\le\nu_0\|\hat y\|_2+c_<\|x_<\|_\infty+c_{\mathrm{rem}}\|\hat y\|_2^2,
\]
and $\|x_{<,1}\|_\infty\le\bar A\|x_<\|_\infty$ and $\|x_{<,2}\|_\infty\le\bar A^2\|x_<\|_\infty$. We measure a point by $\mathrm{dist}=\|\hat y\|_2+\chi\|x_<\|_\infty$ with $\chi=c_</(1-\bar A)$, so that $c_<+\chi\bar A=\chi$ and $c_<+\chi\bar A^2=(1-\bar A+\bar A^2)\chi$. Let $\nu_1=\max\{\nu_0,\,1-\bar A+\bar A^2\}<1$. Then the values $\mathrm{dist}_1$ and $\mathrm{dist}_2$ of $\mathrm{dist}$ after one and two steps satisfy
\[
\mathrm{dist}_1\le\mathrm{dist}+c_{\mathrm{rem}}\,\mathrm{dist}^2\qquad\text{and}\qquad\mathrm{dist}_2\le\nu_1\,\mathrm{dist}+c_{\mathrm{rem}}\,\mathrm{dist}^2 .
\]
Let $\nu_2=(1+\nu_1)/2$, and let $\mathrm{dist}_{\max}\le(1-\nu_1)/(2c_{\mathrm{rem}})$ be so small that (a) to (c) hold at every point with $\mathrm{dist}\le2\,\mathrm{dist}_{\max}$. At a point with $\mathrm{dist}\le\mathrm{dist}_{\max}$, $\mathrm{dist}_1\le2\,\mathrm{dist}$, so (a) applies to the second step as well, and $\mathrm{dist}_2\le\nu_2\,\mathrm{dist}$.

Consider an iterate with $\mathrm{dist}\le\mathrm{dist}_{\max}$. Two steps later, $\mathrm{dist}$ is at most $\nu_2$ times as large, so it is again at most $\mathrm{dist}_{\max}$, and the argument can be repeated. By induction, every two further steps multiply $\mathrm{dist}$ by at most $\nu_2$, and one further step at most doubles it. Near the optimum, on the points with $\pi_j=1$ off $M^c$, $\mathrm{dist}$ is bounded above and below by multiples of $\|(x,\pi)-(x^*,\pi^*)\|$. The step is Lipschitz continuous near the optimum, so a first step from a point whose factors off $M^c$ are not yet $1$ increases the distance to the optimum by at most a constant factor. We choose the neighborhood of the theorem so small that this step ends at a point with $\mathrm{dist}\le\mathrm{dist}_{\max}$. This gives the estimate of the theorem with $\tilde\nu=\sqrt{\nu_2}$. Finally, for $k>k_1$, $\mu^k_j-\mu^*_j=\hat\mu^k_j/\sqrt{C_j}$ on $M^c$ and $\mu^k_j=0=\mu^*_j$ on the other projects, so $\|\mu^{k+1}-\mu^k\|_\infty$ decays geometrically. Hence $\sum_k\|\mu^{k+1}-\mu^k\|_\infty<\infty$, which is the condition of Proposition~\ref{prop:md_one_tv}.
\end{proof}

\section{Newton's method on the active face: proofs}
\label{ap:newton}

The method of Section~\ref{sec:newton} is an active-set method of semismooth Newton type for the dual of \eqref{eq:lindahl_eq}. Near the solutions that we consider, it is Newton's method on a smooth system, and our analysis concerns the structure of that system.

\paragraph{Newton's method on the dual, with active-set updates.} Minimizing the Lagrangian of \eqref{eq:lindahl_eq} column by column (Lemma~\ref{lem:column}) shows that the dual problem amounts to minimizing the function $\mathcal D$ of \eqref{eq:dual_gap} over $\lambda\ge\mathbf{0}$, and that its minimum is $-f^*$: for fixed $\lambda$, the optimal cap multipliers are $\mu_j=\max\{0,\log A_j(e^{-\lambda})\}$. The function $\mathcal D$ is convex but not smooth, and its subdifferential identifies the allocation. The term of project $j$ contributes the vectors $-x_j\bigl(v_{ij}\theta_i/A_j(\theta)\bigr)_{i\in N}$ to $\partial\mathcal D(\lambda)$, where the weight $x_j$ is $C_j$ if $A_j>1$, $0$ if $A_j<1$, and any number in $[0,C_j]$ if $A_j=1$. Thus, $\lambda$ is optimal if and only if, for some such weights, every agent with $\lambda_i>0$ spends $\sum_jv_{ij}\theta_ix_j/A_j(\theta)=B_i$ and every other agent at most $B_i$. The weights are then an optimal allocation. These are complementarity conditions in $(\lambda,x)$: every agent has $\lambda_i=0$ and spends at most $B_i$, or has $\lambda_i>0$ and spends exactly $B_i$; and every project is unfunded with $A_j\le1$, semi-funded with $A_j=1$, or at its cap with $A_j\ge1$. At a strictly complementary solution, capped projects lie on the smooth piece $A_j>1$ of their term, unfunded projects on the piece $A_j<1$, and semi-funded projects at the kink $A_j=1$, with their allocations as the subgradient weights. A face specifies which alternative holds for each agent and each project. On the face, the kinks of $M^0$ become equality constraints, whose multipliers are the allocations of the semi-funded projects. The face system is the optimality system of the resulting smooth problem (Lemma~\ref{lem:face_kkt}), and the sign conditions \eqref{eq:face_signs} are the inequalities that this choice does not enforce.

Our method takes one damped Newton step on the system of the current face, moves every index that violates a sign condition to the class that the violation indicates, and repeats. The sign conditions \eqref{eq:face_signs} state that no agent of $N^b$ has a negative budget multiplier, no other agent overspends, no capped project has a negative cap multiplier, the funding of a semi-funded project lies between zero and its cap, and no unfunded project would be profitable. This is the primal--dual active-set strategy, which can be interpreted as a semismooth Newton method for the complementarity conditions written as a nonsmooth equation \cite{hintermuller2002primal}; see \cite{qi1993nonsmooth} for the local convergence theory of semismooth Newton methods. On a system that is linear on each face, the two are the same iteration. After a full Newton step, the equations of the face hold, and a violated sign condition then coincides exactly with what the semismooth step obtains from the current point. Our system is nonlinear on a face, so before the iteration settles, our rule, which moves an index only when it violates a sign condition, and a rule that obtains the face from the current point alone can select different faces. Near a strictly complementary solution, the sign conditions hold strictly, so no index moves, and the method is Newton's method on the smooth system of one face, to which the classical theory applies (Theorem~\ref{thm:newton_local}). The first face, obtained after a few steps of proportional response, need not be the face of the solution. After each Newton step, we move every index that violates a sign condition, without first solving the current system to high accuracy. The iteration can cycle in general, but with $k_0=20$ the first attempt succeeded in all of our experiments. The features specific to our problem are the size of the system and the conditions under which it is singular. Lemma~\ref{lem:face_kernel} computes the kernel of its Jacobian, Lemma~\ref{lem:face_degeneracy} shows that it is singular precisely when the optimal solution or its multipliers are not unique, and a Newton step reduces to the symmetric linear system \eqref{eq:newton_reduced} with at most $m$ unknowns.

\paragraph{Notation.} Fix a face $(N^b,M^c,M^0,M^<)$ and let $M^+=M^c\cup M^0$. A point $z=(\lambda,x_0)\in\RR^{N^b}\times\RR^{M^0}$, with $x_0=(x_j)_{j\in M^0}$, determines $\theta$ ($\theta_i=e^{-\lambda_i}$ on $N^b$, $\theta_i=1$ elsewhere) and $x$ ($x_j=C_j$ on $M^c$, $x_j=0$ on $M^<$), and with them the appeals $A_j=A_j(\theta)$, the prices $P_{ij}=v_{ij}\theta_i/A_j$ for $j\in M^+$, and the spending $s_i=\sum_{j\in M^+}P_{ij}x_j$. We write the face system \eqref{eq:face_system} as $F(z)=\bigl(F_{N^b}(z),F_0(z)\bigr)=\mathbf{0}$, with $F_{N^b}=\bigl(\log(s_i/B_i)\bigr)_{i\in N^b}$ and $F_0=(\log A_j)_{j\in M^0}$. The logarithms make the merit function of the line search independent of the units of the budgets. The system is defined and analytic wherever $s_i>0$ for all $i\in N^b$. In this appendix, $P$ also denotes the block $(P_{ij})_{i\in N^b,\,j\in M^+}$ of the prices. Let $P_0$ consist of its columns in $M^0$, and let $V_0=(v_{ij})_{i\in N^b,\,j\in M^0}$. Let $D_s$, $D_x$ and $D_{A_0}$ be the diagonal matrices of $(s_i)_{i\in N^b}$, $(x_j)_{j\in M^+}$ and $(A_j)_{j\in M^0}$.

The \emph{face of an optimal pair} $(b^*,\theta^*,\pi^*)$, where $(\theta^*,\pi^*)$ are dual optimal factors, is $N^b=\{i:\theta^*_i<1\}$ with the classes $M^c$, $M^0$ and $M^<$ of Section~\ref{sec:theory_cvxopt}, and $z^*=\bigl((-\log\theta^*_i)_{i\in N^b},(x^*_j)_{j\in M^0}\bigr)$. By \ref{cond:K1} and \ref{cond:K2}, $x^*_j=C_j$ on $M^c$, $x^*_j=0$ on $M^<$, $b^*_{ij}=P_{ij}x^*_j$, and every agent of $N^b$ exhausts its budget, so $F(z^*)=\mathbf{0}$.

\subsection{The face system and its Jacobian}

\begin{lemma}[The face system is an optimality system]
\label{lem:face_kkt}
Let $\widehat{\mathcal D}(\lambda)=\sum_{i\in N^b}B_i\lambda_i+\sum_{j\in M^c}C_j\log A_j(\theta)$, which agrees with $\mathcal D$ at the points of the face with $A_j(\theta)\ge1$ on $M^c$ and $A_j(\theta)\le1$ on $M^0\cup M^<$, in particular at those that satisfy \eqref{eq:face_signs} and the constraints below, and consider the problem of minimizing $\widehat{\mathcal D}(\lambda)$ subject to $\log A_j(\theta)=0$ for $j\in M^0$, with Lagrangian $\widehat{\LL}(\lambda,x_0)=\widehat{\mathcal D}(\lambda)+\sum_{j\in M^0}x_j\log A_j(\theta)$. Then $\nabla_\lambda\widehat{\LL}(\lambda,x_0)=(B_i-s_i)_{i\in N^b}$. Hence $(\lambda,x_0)$ solves \eqref{eq:face_system} if and only if it is a stationary point of $\widehat{\LL}$ that satisfies the constraints: the allocations of the projects in $M^0$ are the multipliers of the constraints that these projects carry no discount.
\end{lemma}
\begin{proof}
Since $\theta_i=e^{-\lambda_i}$ on $N^b$, $\nabla_\lambda\log A_j(\theta)=-(v_{ij}\theta_i/A_j)_{i\in N^b}=-(P_{ij})_{i\in N^b}$. Therefore, $\nabla_\lambda\widehat{\LL}(\lambda,x_0)=\bigl(B_i-\sum_{j\in M^c}C_jP_{ij}-\sum_{j\in M^0}x_jP_{ij}\bigr)_{i\in N^b}=(B_i-s_i)_{i\in N^b}$.
\end{proof}

\paragraph{The Jacobian.} For $i,i'\in N^b$ and $j\in M^+$, $\partial P_{ij}/\partial\lambda_{i'}=-P_{ij}(\delta_{ii'}-P_{i'j})$ and $\partial\log A_j/\partial\lambda_{i'}=-P_{i'j}$. With
\[
\mathcal W=D_s-PD_xP^\top,\qquad\text{that is,}\qquad\mathcal W_{ii'}=\delta_{ii'}s_i-\sum_{j\in M^+}x_jP_{ij}P_{i'j} ,
\]
this gives the Jacobian blocks $\partial s/\partial\lambda=-\mathcal W$ and $\partial s/\partial x_0=P_0$, and therefore
\begin{equation}
\label{eq:face_jacobian}
J(z)=\begin{pmatrix}-D_s^{-1}&\mathbf{0}\\ \mathbf{0}&I\end{pmatrix}\mathcal K(z),\qquad
\mathcal K(z)=\begin{pmatrix}\mathcal W&-P_0\\ -P_0^\top&\mathbf{0}\end{pmatrix}.
\end{equation}
The symmetric matrix $\mathcal K$ is the KKT matrix of the problem of Lemma~\ref{lem:face_kkt}: its blocks are the Hessian $\nabla^2_{\lambda\lambda}\widehat{\LL}=\mathcal W$ and the gradients $\nabla_\lambda\log A_j=-(P_{ij})_{i\in N^b}$ of the constraints, the columns of $-P_0$.

The kernel of the Jacobian has two parts, which correspond to the two kinds of non-uniqueness of Section~\ref{sec:theory_cvxopt}: rescalings of the factors of a group whose budgets and caps balance, and changes of the allocation of $M^0$ that leave the spending of every agent unchanged. For the first part, we call a connected component $\Gamma=(N_\Gamma,M_\Gamma)$ of the bipartite graph on $N^b\cup M^+$, with edges $S\cap(N^b\times M^+)$, a \emph{free group} of the face if $M_\Gamma\subseteq M^c$ and every project of $M_\Gamma$ is valued only by agents of $N^b$. Let $\mathbf{1}_{N_\Gamma}\in\RR^{N^b}$ be the indicator vector of its agents.

\begin{lemma}[Kernel of the Jacobian]
\label{lem:face_kernel}
Let $z$ be a point with $x_j>0$ for all $j\in M^+$ and $s_i>0$ for all $i\in N^b$. Then
\[
\ker\mathcal K(z)=\operatorname{span}\bigl\{(\mathbf{1}_{N_\Gamma},\mathbf{0}):\Gamma\text{ a free group}\bigr\}\ \oplus\ \bigl(\{\mathbf{0}\}\times D_{A_0}\ker V_0\bigr).
\]
In particular, the rank of $J(z)$ is the same at all such points.
\end{lemma}
\begin{proof}
Let $\sigma_j=\sum_{i\in N^b}P_{ij}\le1$, with equality if and only if every agent that values $j$ is in $N^b$. For $d\in\RR^{N^b}$, the definition of $\mathcal W$ gives $d^\top\mathcal Wd=\sum_{j\in M^+}x_j\bigl(\sum_iP_{ij}d_i^2-(\sum_iP_{ij}d_i)^2\bigr)$, with sums over $i\in N^b$. Since $\frac12\sum_{i,i'}P_{ij}P_{i'j}(d_i-d_{i'})^2=\sigma_j\sum_iP_{ij}d_i^2-(\sum_iP_{ij}d_i)^2$, this is a sum of squares:
\[
d^\top\mathcal Wd=\sum_{j\in M^+}x_j\Bigl((1-\sigma_j)\sum_{i\in N^b}P_{ij}d_i^2+\frac12\sum_{i,i'\in N^b}P_{ij}P_{i'j}(d_i-d_{i'})^2\Bigr).
\]
Thus $\mathcal W$ is a weighted Laplacian \cite[Section~13.3]{godsil2001algebraic} of the graph on the agents of $N^b$ in which two agents are joined when they value a common funded project, plus a nonnegative diagonal matrix. Hence $\mathcal W$ is positive semidefinite, and $d^\top\mathcal Wd=0$ if and only if, for every $j\in M^+$, $d$ is constant on the agents of $N^b$ that value $j$, and this constant is zero when $\sigma_j<1$.

A vector $(d_\lambda,d_x)$ lies in $\ker\mathcal K(z)$ if and only if $\mathcal Wd_\lambda-P_0d_x=\mathbf{0}$ and $P_0^\top d_\lambda=\mathbf{0}$. Multiplying the first equation by $d_\lambda^\top$ gives $d_\lambda^\top\mathcal Wd_\lambda=(P_0^\top d_\lambda)^\top d_x=0$. Since $\mathcal W$ is positive semidefinite, this means $\mathcal Wd_\lambda=\mathbf{0}$, and then $P_0d_x=\mathbf{0}$. Therefore,
\[
\ker\mathcal K(z)=\bigl(\ker\mathcal W\cap\ker P_0^\top\bigr)\times\ker P_0 ,
\]
and it remains to compute the two factors. For the second one, $P_0=D_\theta V_0D_{A_0}^{-1}$, with $\theta$ restricted to $N^b$, so $\ker P_0=D_{A_0}\ker V_0$. For the first one, consider the connected components of the bipartite graph on $N^b\cup M^+$. Every agent of $N^b$ lies in a component with a project, because $s_i>0$, and two agents of a component are linked by a chain of agents in which neighbors value a common funded project. Thus, by the sum of squares, $d\in\ker\mathcal W$ if and only if $d$ is constant on the agents of every component, and zero on the components that contain a project with $\sigma_j<1$. For such a $d$ and a project $j\in M^0$, $(P_0^\top d)_j$ is $\sigma_j$ times the constant of the component of $j$. Therefore, $P_0^\top d=\mathbf{0}$ if and only if $d$ is also zero on the components that contain a project of $M^0$. The components that remain have all their projects in $M^c$, valued only by agents of $N^b$: they are the free groups. Hence $\ker\mathcal W\cap\ker P_0^\top$ is spanned by the vectors $\mathbf{1}_{N_\Gamma}$ of the free groups. The dimension of the kernel is the number of free groups plus $\dim\ker V_0$, which does not depend on $z$, and $J$ and $\mathcal K$ have the same rank by \eqref{eq:face_jacobian}.
\end{proof}

\subsection{Proof of Theorem~\ref{thm:newton_local}}
\label{ap:newton_local_proof}

\begin{lemma}[The two kinds of degeneracy]
\label{lem:face_degeneracy}
Let $(b^*,\theta^*,\pi^*)$ be an optimal pair that satisfies strict complementarity, and consider its face.
\begin{enumerate}[label=\textup{(\alph*)},leftmargin=*,itemsep=1pt,topsep=2pt]
\item $\ker V_0=\{\mathbf{0}\}$ if and only if $b^*$ is the unique optimal solution.
\item The face has no free group if and only if $(\theta^*,\pi^*)$ are the unique dual optimal factors.
\end{enumerate}
\end{lemma}
\begin{proof}
By strict complementarity, the projects of $M^c$ are those at their caps, and $0<x^*_j<C_j$ for every $j\in M^0$: such a project has $\pi^*_j=1$, hence $x^*_j<C_j$, and $A_j(\theta^*)=1$, hence $x^*_j>0$.

(a) An agent $i\notin N^b$ values no project of $M^0$, since otherwise $A_j(\theta^*)\ge v_{ij}\theta^*_i=v_{ij}>1$. Therefore, $\sum_{j\in M^0}v_{ij}d_j=0$ for all $i\in N$ if and only if $V_0d=\mathbf{0}$. By Theorem~\ref{thm:alternative_opt}, the allocations of the optimal solutions are the vectors $x^*+d$ with $d$ supported on $M^0$, $V_0d=\mathbf{0}$ and $0\le x^*_j+d_j\le C_j$ on $M^0$, and each of them determines its optimal solution. Since $x^*$ is strictly between its bounds on $M^0$, this set is $\{x^*\}$ if and only if $\ker V_0=\{\mathbf{0}\}$.

(b) By strict complementarity and \ref{cond:K2}, the agents of $N^b$ are those who exhaust their budgets, and the projects of $M^c$ are those at their caps. Thus, the free groups of the face are the balanced groups of $b^*$ (Appendix~\ref{ap:dual_scale}). Indeed, a balanced group has its agents in $N^b$ and its projects in $M^c$, and its projects are valued only by its agents, so it is a connected component of the graph on $N^b\cup M^+$ and a free group. Conversely, a free group contains every agent who values one of its projects and every funded project that one of its agents values, so it is a group of $b^*$, and it is balanced. By Proposition~\ref{prop:dual_scale}(a), the dual optimal factors are the pairs obtained from $(\theta^*,\pi^*)$ by rescaling the balanced groups such that $\theta'\le\mathbf{1}$, $\pi'\le\mathbf{1}$, and $A_j(\theta')\le1$ on the unfunded projects. By strict complementarity, these inequalities hold strictly at $(\theta^*,\pi^*)$, on every balanced group and on every unfunded project, so every balanced group can be rescaled by any number close to $1$. Hence $(\theta^*,\pi^*)$ are the unique dual optimal factors if and only if there is no balanced group, that is, no free group.
\end{proof}

\begin{proof}[Proof of Theorem~\ref{thm:newton_local}]
Under strict complementarity, $x^*_j>0$ on $M^+$ and $s_i=B_i>0$ on $N^b$ at $z^*$, so Lemmas~\ref{lem:face_kernel} and \ref{lem:face_degeneracy} apply: $J(z^*)$ is nonsingular if and only if the face has no free group and $\ker V_0=\{\mathbf{0}\}$, that is, if and only if the optimal solution and the dual optimal factors are unique. These are the classical conditions for the KKT matrix $\mathcal K$ to be nonsingular \cite[Lemma~16.1]{nocedal2006numerical}: the columns of $P_0$ are linearly independent, and $\mathcal W$ is positive definite on the null space of $P_0^\top$.

Let $b^*$ be nondegenerate (Definition~\ref{def:nondegenerate}). Then $F$ is analytic near $z^*$, $F(z^*)=\mathbf{0}$, and $J(z^*)$ is nonsingular. Therefore, Newton's method converges quadratically from every starting point in a neighborhood of $z^*$, with $\|z^+-z^*\|\le c\|z-z^*\|^2$ for a step from $z$ to $z^+$ \cite[Theorem~11.2]{nocedal2006numerical}. Since $\|F(z)\|$ is bounded above and below by multiples of $\|z-z^*\|$ near $z^*$, $\|F(z^+)\|^2\le c'\|F(z)\|^4$, which is below any fixed fraction of $\|F(z)\|^2$ close to $z^*$. The line search therefore accepts the full step. At $z^*$, the conditions \eqref{eq:face_signs} hold strictly, by strict complementarity: $\theta^*_i<1$ on $N^b$, the agents outside $N^b$ spend less than their budgets, $A_j(\theta^*)=1/\pi^*_j>1$ on $M^c$, $0<x^*_j<C_j$ on $M^0$, and $A_j(\theta^*)<1$ on $M^<$. They hold strictly in a neighborhood of $z^*$, which the iterates do not leave.
\end{proof}

\subsection{Proof of Theorem~\ref{thm:newton_hybrid}}
\label{ap:newton_hybrid_proof}

Let step $k$ of capped proportional response compute, for the bids $a^k_{ij}=v_{ij}x^{k-1}_j$, factors $(\theta,\pi)$ with $\pi=\Pi_{a^k}(\theta)$, and return $b^k=D_{\tilde\theta^k}a^kD_{\pi^k}$ with $\pi^k=\pi$ and the row scaling $\tilde\theta^k_i=\theta_i\min\{1,1/\varrho_i\}$ of Appendix~\ref{ap:md_projection}. Let $\mathrm{res}_k$ be the residual \eqref{eq:md_residual} of $(\theta,\pi)$. The face obtained from the iterate is $N^b_k=\{i:\tilde\theta^k_i<1\}$, $M^c_k=\{j:\pi^k_j<1\}$ and $M^<_k=\{j\notin M^c_k:x^k_j\le\vartheta C_j\}$. The remaining projects form $M^0_k$, and Newton's method starts from $\bigl((-\log\tilde\theta^k_i)_{i\in N^b_k},(x^k_j)_{j\in M^0_k}\bigr)$.

\begin{proof}[Proof of Theorem~\ref{thm:newton_hybrid}]
\emph{Step 1: the iterates and the residuals converge.} We show that $b^k\to b^*$ and $\mathrm{res}_k\to0$, which is all that the other steps use. With exact projections, $\mathrm{res}_k=0$, and with summable tolerances, $\mathrm{res}_k\to0$. In both cases, $b^k$ converges to an optimal solution (Propositions~\ref{prop:md_support} and~\ref{prop:md_inexact}), which is $b^*$ because the optimal solution is unique.

It remains to consider exactly one round per step, with $x^k\to x^*$. We first show that the cap multipliers $\mu^k=-\log\pi^k$ converge to $\mu^*=-\log\pi^*$. For an allocation $x$ and the bids $vx$ with the entries $v_{ij}x_j$, let $T_x(\mu)=-\log\Pi_{vx}\bigl(\Theta_{vx}(e^{-\mu})\bigr)$, where the factor of a project with $x_j=0$ is $1$. Then $\mu^k=T_{x^{k-1}}(\mu^{k-1})$ for $k\ge1$. With $V_j$ as in Theorem~\ref{thm:md_one_round}, let $Q=\{\mu\in\RR^m:0\le\mu_j\le\log V_j\text{ for every }j\in M\}$. Since $x\le C$, the map $T_x$ takes values in $Q$ (as in the proof of Lemma~\ref{lem:md_criterion}), so $\mu^k\in Q$ for every $k\ge1$.
\begin{enumerate}
\item[(i)] \emph{Limit points.} The map $(x,\mu)\mapsto T_x(\mu)$ is continuous at every point of $\{x^*\}\times Q$. Indeed, every agent values a project that is funded at $x^*$, so the row sums $\sum_jv_{ij}x_je^{-\mu_j}$ stay bounded away from zero for $\mu\in Q$ and $x$ near $x^*$, and a project with $x^*_j=0$ has the factor $1$ as soon as $x_jV_j\le C_j$. Let $\Omega\subseteq Q$ be the set of the limit points of $(\mu^k)$, and let $\mu^k$ converge to $\omega$ along a subsequence. Along a further subsequence, $\mu^{k-1}$ converges to some $\omega'\in\Omega$, and $\omega=T_{x^*}(\omega')$ because $x^{k-1}\to x^*$. Hence $\Omega\subseteq T_{x^*}(\Omega)$, and by induction $\Omega\subseteq T_{x^*}^l(\Omega)$ for every $l\ge1$, where $T_{x^*}^l$ is $T_{x^*}$ applied $l$ times.
\item[(ii)] \emph{The limit map.} We show that $T_{x^*}^l(\mu)\to\mu^*$ as $l\to\infty$, uniformly in $\mu\in Q$. The map $T_{x^*}$ preserves the order of vectors, since an increase of $\mu$ can only lower the row sums, hence only raise the row factors and the column sums, and hence only lower the column factors. Let $q=(\log V_j)_{j\in M}$ be the largest point of $Q$. Since $T_{x^*}$ takes values in $Q$, the sequence $T_{x^*}^l(\mathbf{0})$ is nondecreasing, the sequence $T_{x^*}^l(q)$ is nonincreasing, and $T_{x^*}^l(\mathbf{0})\le T_{x^*}^l(\mu)\le T_{x^*}^l(q)$ for every $\mu\in Q$. By the continuity in (i), both sequences converge to fixed points of $T_{x^*}$. It therefore suffices to show that $\mu^*$ is the only fixed point. On the unfunded projects, every fixed point is zero, as is $\mu^*$. On the funded projects, a fixed point $\mu$ yields a pair $(\theta,\pi)$ of exact factors, with $\pi=e^{-\mu}$ and $\theta=\Theta_{a^*}(\pi)$, for the bids $a^*=vx^*$ of the instance without the unfunded projects. The pair $(\theta^*,\pi^*)$ is one such pair (see the paragraph before Theorem~\ref{thm:md_local}), and we now show that it is the only one. By Lemma~\ref{lem:md_scaling}, every pair $(\theta,\pi)$ of exact factors satisfies $D_\theta a^*D_\pi=b^*$, so $\log\theta_i+\log\pi_j=\log\theta^*_i+\log\pi^*_j$ on all edges of every group of $b^*$ (Appendix~\ref{ap:dual_scale}). A group contains an agent outside $N^b$ or a project outside $M^c$: otherwise its agents and projects would form a free group, which a nondegenerate optimal solution does not have (Lemma~\ref{lem:face_degeneracy}). By strict complementarity, this agent spends less than its budget at $b^*$, or this project is below its cap, so its factor is $1$ in every pair of exact factors (Lemma~\ref{lem:md_scaling}). Therefore, $\theta=\theta^*$ and $\pi=\pi^*$ on the group by Lemma~\ref{lem:edge_sums}(a), and every agent and every funded project belongs to a group.
\end{enumerate}
By (i) and (ii), $\Omega=\{\mu^*\}$, that is, $\pi^k\to\pi^*$. Therefore, $\mathrm{res}_k\le\max_j|\pi^k_j/\pi^{k-1}_j-1|\to0$ by Lemma~\ref{lem:md_warm_any}. The row factors $\Theta_{a^k}(\pi^{k-1})$ converge to $\Theta_{a^*}(\pi^*)=\theta^*$, and the final row scaling divides them by numbers between $1$ and $1+\mathrm{res}_k$. Hence $\tilde\theta^k\to\theta^*$ and $b^k=D_{\tilde\theta^k}a^kD_{\pi^k}\to D_{\theta^*}a^*D_{\pi^*}=b^*$.

\emph{Step 2: slack constraints are recognized exactly.} By Lemma~\ref{lem:md_criterion}, an agent with $\tilde\theta^k_i<1$ spends at least $(1-\mathrm{res}_k)B_i$ at $b^k$, and a project with $\pi^k_j<1$ has $x^k_j\ge C_j/(1+\mathrm{res}_k)$. Since $b^k\to b^*$ and $\mathrm{res}_k\to0$, for all large $k$ we have $\tilde\theta^k_i=1$ for every agent that spends less than $B_i$ at $b^*$, and $\pi^k_j=1$ for every project with $x^*_j<C_j$. By strict complementarity, these are the agents outside $N^b$ and the projects outside $M^c$, and their factors at the optimum are one as well.

\emph{Step 3: the factors converge.} For $i\in N_j$ and a funded project $j$, $\tilde\theta^k_i\pi^k_j=b^k_{ij}/(v_{ij}x^{k-1}_j)\to b^*_{ij}/(v_{ij}x^*_j)=\theta^*_i\pi^*_j$. Thus, on every group of $b^*$, the edge sums of $(\log\tilde\theta^k,\log\pi^k)$ converge to those of $(\log\theta^*,\log\pi^*)$. As in Step~1, a group contains an agent outside $N^b$ or a project outside $M^c$. By Step~2, the factor of that agent or project equals its optimal value for all large $k$. Therefore, by Lemma~\ref{lem:edge_sums}(b), all factors of the group converge. Their logarithms have the same edge sums in the limit as $(\log\theta^*,\log\pi^*)$ and agree with it at that agent or project, so by part~(a) of the lemma the limits are $\theta^*_i$ and $\pi^*_j$. Every agent belongs to a group, and the unfunded projects are covered by Step~2.

\emph{Step 4: the face and the starting point.} By Steps~2 and~3 and since $\theta^*_i<1$ on $N^b$ and $\pi^*_j<1$ on $M^c$, $N^b_k=N^b$ and $M^c_k=M^c$ for all large $k$. Also, $x^k_j\to0<\vartheta C_j$ on $M^<$ and $x^k_j\to x^*_j>\vartheta C_j$ on $M^0$, so $M^<_k=M^<$ and $M^0_k=M^0$. The starting point $\bigl((-\log\tilde\theta^k_i)_{i\in N^b},(x^k_j)_{j\in M^0}\bigr)$ converges to $z^*$, so for large $k$ it lies in the neighborhood of Theorem~\ref{thm:newton_local}, from which Newton's method converges quadratically to $z^*$ with iterates that satisfy \eqref{eq:face_signs}.
\end{proof}

\subsection{The reduced Newton system}
\label{ap:newton_reduction}

A Newton step $(d_\lambda,d_x)$ at $z$ solves $\mathcal Wd_\lambda-P_0d_x=D_sF_{N^b}$ and $P_0^\top d_\lambda=F_0$. Let $G=P^\top D_s^{-1}P=\sum_{i\in N^b}p_ip_i^\top/s_i$ be the Gram matrix of the rows $p_i=(P_{ij})_{j\in M^+}$ of $P$, let $\Delta$ be the diagonal matrix on $M^+$ with the entries $1/C_j$ on $M^c$ and $0$ on $M^0$, and for a vector indexed by $M^0$ let a bar denote its extension by zeros to $M^+$. Put $w=D_xP^\top d_\lambda+\bar d_x$. Since $\mathcal W=D_s-PD_xP^\top$, the first equation reads $d_\lambda=F_{N^b}+D_s^{-1}Pw$. Substituting this into the definition of $w$ and into the second equation gives $w_j=C_j(Gw+P^\top F_{N^b})_j$ on $M^c$, where $x_j=C_j$, and $(Gw+P^\top F_{N^b})_j=(F_0)_j$ together with $d_{x,j}=w_j-x_j(F_0)_j$ on $M^0$. Hence
\begin{equation}
\label{eq:newton_reduced}
(G-\Delta)\,w=\bar F_0-P^\top F_{N^b},\qquad d_\lambda=F_{N^b}+D_s^{-1}Pw,\qquad d_x=w_{M^0}-D_{x_0}F_0,
\end{equation}
where $D_{x_0}$ is the diagonal matrix of $(x_j)_{j\in M^0}$. This is a symmetric linear system with $|M^+|\le m$ unknowns. Its solutions correspond one to one to the solutions of the Newton system, so $G-\Delta$ is nonsingular precisely when $J(z)$ is. Since $\mathcal W$ is positive semidefinite, $D_x^{1/2}GD_x^{1/2}\preceq I$. Thus the block of $G-\Delta$ on $M^c$, where $x_j=C_j$, is negative semidefinite, and its block on $M^0$, a Gram matrix, is positive semidefinite. The unknown $w$ has the following interpretation: to first order, the step changes the discounted funding $\pi_jx_j=x_j/A_j$ of project $j$ by $w_j/A_j$. Forming $G$ costs $\sum_{i\in N^b}|M_i\cap M^+|^2$ operations and the factorization $O(|M^+|^3)$, and the remaining work is linear in $\nnz(v)$.

\paragraph{Implementation.} We solve \eqref{eq:newton_reduced} by an LU factorization. The step is applied as $\lambda\leftarrow\lambda+\alpha d_\lambda$ and $x_0\leftarrow x_0+\alpha d_x$, with $\alpha$ halved from $1$ until $\|F\|_2^2$ has decreased by the fraction $10^{-4}\alpha$ or is below $10^{-30}$. A trial point whose residual is not finite, for instance because some $s_i\le0$, is rejected in the same way. The search stops when $\alpha<10^{-12}$, or after a failed full step if $\|F\|_\infty\le10^{-12}$ already holds. After every step, every index that violates a condition of \eqref{eq:face_signs} by more than a relative slack of $10^{-12}$ moves: an agent of $N^b$ with $\theta_i>1$ leaves $N^b$, an agent outside $N^b$ that overspends enters it, a project of $M^0$ with $x_j<0$ or $x_j>C_j$ moves to $M^<$ or $M^c$, and a project of $M^c$ with $A_j<1$ or of $M^<$ with $A_j>1$ moves to $M^0$. An agent of $N^b$ that values no funded project of the current face leaves $N^b$. A variable that leaves the system takes the value of its new class, that is, $\theta_i=1$, $x_j=0$ or $x_j=C_j$. An agent that enters $N^b$ starts from $\theta_i=B_i/s_i$, and a project that enters $M^0$ starts from $x_j=C_j$ if it comes from $M^c$ and from $x_j=10^{-3}C_j$ if it comes from $M^<$. The next step is taken on the new face. An attempt succeeds when no index moves and $\|F\|_\infty\le10^{-14}$, or $\|F\|_\infty\le10^{-12}$ once the line search finds no further decrease. Its point is then scaled down by one pass over the rows and the columns to remove rounding errors in the constraints. An attempt fails after $300$ steps, or when the line search fails at a larger residual while no index moves, which includes a linear solve that returns numbers that are not finite. Proportional response then continues with one round per step, the version to which Theorem~\ref{thm:cpr_one} applies; with scalings stopped at summable tolerances it would converge by Theorem~\ref{thm:cpr}\ref{cpr:inexact}. After ten attempts it runs until the time limit, and its iterate is returned. The reported experiments use $k_0=20$ and $\vartheta=10^{-9}$. A funded project that this threshold classifies as unfunded returns to $M^0$ once the condition $A_j\le1$ fails.

It is beneficial to check the signs after every step. The alternative, an active-set method that first solves the system of each face to convergence, reaches the same points, but it spends most of its steps on faces that are discarded. On the tuning instances and the elections, after $50$ steps of proportional response, the warm-up chosen for this alternative, it needed a median of $11$ to $32.5$ Newton steps, depending on the family, against $5$ to $8$ with a check after every step. With a check after every step, a wrong first face costs only a few Newton steps (Table~\ref{tab:warmup}, $k_0=0$), so a shorter warm-up suffices, and we use $k_0=20$.

\subsection{Degenerate optimal solutions}

When the optimal solution or the dual factors are not unique, the Jacobian is singular (Lemma~\ref{lem:face_degeneracy}), but by Lemma~\ref{lem:face_kernel} its rank is constant near the solution. For such systems, Newton's method with the Moore--Penrose inverse $J^+$, that is, with the least-squares solution of minimum norm as its step, still converges quadratically to a nearby solution. The method goes back to Ben-Israel \cite{ben1966newton}. Dedieu and Kim proved its quadratic convergence for analytic systems whose Jacobian has constant rank \cite[Theorem~5]{dedieu2002newton}, and Zeng proved it for twice continuously differentiable systems at the solutions that he calls semiregular \cite[Theorem~4.1]{zeng2023newton}; see also \cite{xu2008convergence}. Therefore, the next theorem follows from these results together with the kernel of Lemma~\ref{lem:face_kernel}.

\begin{theorem}[Newton's method at a degenerate optimal solution]
\label{thm:newton_singular}
Let $(b^*,\theta^*,\pi^*)$ be an optimal pair that satisfies strict complementarity; the optimal solution and the dual optimal factors need not be unique. On its face, Newton's method with steps $-J(z)^+F(z)$ converges quadratically from every starting point close enough to $z^*$. Its limit is a solution of \eqref{eq:face_system} that satisfies \eqref{eq:face_signs}, hence an optimal solution of \eqref{eq:lindahl_eq} with dual optimal factors.
\end{theorem}
\begin{proof}
At $z^*$, $x_j>0$ on $M^+$ and $s_i>0$ on $N^b$, and both remain true on a ball $\mathcal N$ around $z^*$. On $\mathcal N$ the face system $F$ is analytic, and by Lemma~\ref{lem:face_kernel} its Jacobian has the same rank $r$ at every point. We check the two assumptions of Zeng's theorem. First, the solutions of $F(z)=\mathbf{0}$ near $z^*$ form a manifold of dimension $|N^b|+|M^0|-r$, the number of unknowns minus $r$ \cite[Proposition~2]{dedieu2002newton}. This dimension is the nullity of $J(z^*)$, that is, $z^*$ is a semiregular solution \cite[Definition~3.2]{zeng2023newton}. Second, his iteration uses the best approximation of rank $r$ to $J(z)$, which on $\mathcal N$ is $J(z)$ itself, so there it is the iteration $z_{l+1}=z_l-J(z_l)^+F(z_l)$. By \cite[Theorem~4.1]{zeng2023newton}, applied to $F$ on $\mathcal N$, for every neighborhood $\Omega_1\subseteq\mathcal N$ of $z^*$ this iteration converges quadratically to a solution $z^\infty\in\Omega_1$ of the face system, from every starting point close enough to $z^*$. At $z^*$, the conditions \eqref{eq:face_signs} hold strictly, as in the proof of Theorem~\ref{thm:newton_local}, so we can choose $\Omega_1$ such that they hold on it. Then $z^\infty$ satisfies \eqref{eq:face_signs}, and it gives an optimal solution with dual optimal factors by the converse in Proposition~\ref{prop:kkt}.
\end{proof}
Which solution the iteration reaches depends on its starting point. Geometrically, a step is orthogonal to the kernel of the Jacobian, which near the solution set is almost its tangent space, so the iteration aims at the solution nearest to the starting point \cite[Section~6]{zeng2023newton}. At the solution, the kernel in Lemma~\ref{lem:face_kernel} consists of exactly the directions in which Section~\ref{sec:theory_cvxopt} allows optimal pairs to differ: the directions $\ker V_0$ of the polytope of Theorem~\ref{thm:alternative_opt}, which are nonzero for instance when two semi-funded projects have identical columns in $v$, and the rescalings of the free groups, which are the balanced groups of Proposition~\ref{prop:dual_scale}. This local theory does not cover a failure of strict complementarity, where the face itself is ambiguous at the solution and the method may keep changing it. The theory of semismooth Newton methods treats such solutions under a regularity condition on the generalized Jacobian there \cite{qi1993nonsmooth}, which combines the Jacobians of all the faces that are consistent with the solution.

\begin{remark}[The implementation at degenerate solutions]
\label{rem:newton_singular}
Our implementation solves the reduced system \eqref{eq:newton_reduced} by an LU factorization, which is not suited to a singular system. At degenerate solutions, it relies on its safeguards, namely the line search, the sign conditions \eqref{eq:face_signs}, and the return to proportional response. Theorem~\ref{thm:newton_singular} concerns the step $-J(z)^+F(z)$ of the full system. A least-squares solve of the reduced system is in general a different step when the Newton equation has no exact solution, because it minimizes another residual and another norm.
\end{remark}

\section{Splitting methods: formulation and updates}
\label{ap:splitting}

\paragraph{Notation.} For a matrix $b$, $b_j$ is its $j$th column. For a convex function $\phi$ that is continuously differentiable on the interior of its domain, the Bregman distance $B_\phi:\dom(\phi)\times\operatorname{int}\dom(\phi)\to\RR_+$ is
\[
B_\phi(y,x)=\phi(y)-\phi(x)-\langle\nabla\phi(x),y-x\rangle .
\]
It is nonnegative, and when $\phi$ is strictly convex it vanishes only at $y=x$. For the entropy $h$, $B_h(b,b')=\KL(b\|b')$. The indicator function of a nonempty closed set $\mathcal{X}$ is $\I_{\mathcal{X}}(x)=0$ if $x\in\mathcal{X}$ and $\I_{\mathcal{X}}(x)=\infty$ otherwise. The matrices $b$, $\beta$ and $U$ have entries only for the pairs of $S$, and sums over $i\in N$ or $j\in M$ of their entries run over these pairs. We write $\|\cdot\|_F$ for the Frobenius norm of a matrix, the Euclidean norm of its entries.

\subsection{The split formulation and the three iterations}
\label{sec:algorithms}

\paragraph{Constraint splitting reformulation.}
\label{sec:split}
We first introduce a split formulation of model \eqref{eq:lindahl_eq} that places it in standard ADMM form. Introducing an auxiliary variable $\beta$ yields
\begin{align}
\label{eq:lindahl_eq_admm0}
\underset{b\geq 0,\beta = b}{\min} &\sum\limits_{i \in N, j \in M_i} \big(b_{ij}\log(b_{ij}) - b_{ij}\log(\sum\limits_{i' \in N} b_{i'j})-b_{ij}\log(v_{ij}) \big)  \\
\text{s.t.} &\sum\limits_{j \in M_i} \beta_{ij}  \leq B_i \quad  \forall i \in N, \qquad \sum\limits_{i \in N} b_{ij}  \leq C_j  \quad \forall j \in M.
\end{align}
Here $b$ carries the objective and the cap constraints, and the auxiliary variable $\beta$ carries the budget constraints. The split decouples the row-wise and the column-wise constraints. The budget constraints no longer appear in the $b$ subproblem, and the $\beta$ subproblem only enforces them. Define
\begin{align}
\label{eq:lindahl_eq_admm_function}
r_1(b) &= f(b) +\sum\limits_{j \in M}\I_{\RR_+}(C_j -\sum\limits_{i \in N}b_{ij}) +\sum\limits_{i \in N,j \in M_i}\I_{\RR_+}(b_{ij}), \\ 
s_1(\beta) &= \sum\limits_{i \in N}\I_{\RR_+}(B_i -\sum\limits_{j \in M_i}\beta_{ij}).
\end{align}
With these definitions, model \eqref{eq:lindahl_eq_admm0} can be written more compactly as
\begin{align}
\label{eq:lindahl_eq_admm}
\underset{b=\beta}{\min} \ & r_1(b) + s_1(\beta)
\end{align}
This is now in the standard form of ADMM \cite{boyd2011distributed,parikh2014proximal}. The corresponding augmented Lagrangian is
\begin{align}
\label{eq:lindahl_eq_admm_al}
\LL_\rho(b,\beta,U) &= r_1(b) + s_1(\beta)+ \langle U,\beta-b \rangle + \frac{\rho}{2}\|\beta-b\|_F^2,
\end{align}
where $U$ is the dual variable for the equality constraint $b=\beta$, and $\rho$ is the quadratic penalty parameter. ADMM alternates between minimizing this augmented Lagrangian over $b$ and $\beta$, followed by a dual update. The ADMM iteration at step $k$ is
\begin{align}
\label{eq:admm}
b^{k+1} &= \argmin_b \LL_\rho(b,\beta^k,U^k), \\
\beta^{k+1} &= \argmin_\beta \LL_\rho(b^{k+1},\beta,U^k), \\
U^{k+1} & = U^k + \rho (\beta^{k+1} - b^{k+1}).
\end{align}
The appeal of ADMM is that it replaces a difficult joint proximal step by two simpler subproblems. In the present model, however, each column update of $b$ requires the solution of a scalar equation with the Lambert $W$ function. We therefore turn to a Bregman generalization of ADMM that matches the geometry of the problem and has closed-form updates.

\paragraph{Bregman ADMM}
\label{sec:badmm}
Bregman ADMM (BADMM) replaces the quadratic penalty in ADMM by a Bregman divergence \cite{wang2014bregman}.
Because the second argument to the Bregman divergence acts as the ``centering point,'' the update for the second block uses the arguments in reversed order.
The resulting BADMM iteration is
\begin{align}
\label{eq:badmm}
b^{k+1} &= \argmin_b r_1(b) + \langle U^k,\beta^k-b \rangle + \rho B_h(b,\beta^k), \\
\beta^{k+1} &= \argmin_\beta s_1(\beta) + \langle U^k,\beta-b^{k+1} \rangle + \rho B_h(\beta,b^{k+1}), \\
U^{k+1} & = U^k + \tau(\beta^{k+1} -b^{k+1} ).
\end{align}
Here, $\rho$ is the Bregman-penalty parameter, analogous to the augmented Lagrangian parameter in standard ADMM, and $\tau$ is the dual step size. 

We use the entropy $h(b)=\sum_{(i,j)\in S}(b_{ij}\log b_{ij}-b_{ij})$ of mirror descent for the Bregman divergence between $b$ and $\beta$, which matches the relative-entropy structure of the objective and yields closed-form subproblems. The domain of the entropy consists of nonnegative matrices, so the copy $\beta$ of BADMM and LBADMM satisfies $\beta\ge\mathbf{0}$, whereas the copy of standard ADMM carries no sign constraint (Appendix~\ref{ap:admm}).

In this BADMM formulation, the objective is paired with the cap-constrained variable $b$. One could instead attach the budget constraints to $b$, but the $b$-update then loses its separability and is no longer cheap.

\paragraph{Linearized Bregman ADMM}
\label{sec:lbadmm}
Generalized BADMM also adds a Bregman divergence term for each of the variables $b$ and $\beta$, which simplifies the two minimization steps \cite{wang2014bregman}.
This is analogous to the alternating proximal method of multipliers \cite{eckstein1994some,he2002new,shefi2014rate,parikh2014proximal}, where an extra weighted Euclidean term makes the ADMM subproblems cheaper. We use this freedom to linearize the objective function $f$ in the $b$-update. The resulting method has a simpler update rule and a direct connection to proportional response dynamics. We call it linearized Bregman ADMM (LBADMM).

We also switch the constraint split used for BADMM above. For LBADMM, the objective is paired with the budget constraints, while the auxiliary variable carries the cap constraints:
\begin{align}
\label{eq:lindahl_eq_gbadmm_function}
r_2(b) &= f(b)+ \sum\limits_{i \in N}\I_{\RR_+}(B_i -\sum\limits_{j \in M_i}b_{ij})  +\sum\limits_{i \in N,j \in M_i}\I_{\RR_+}(b_{ij}), \\ 
s_2(\beta) &= \sum\limits_{j \in M}\I_{\RR_+}(C_j -\sum\limits_{i \in N}\beta_{ij}).
\end{align}
This split is motivated by the economically relevant regime in which each agent exhausts its budget at the optimum, while many project caps may remain slack. Pairing the objective with the budget constraints therefore makes the main update closer to the natural proportional response dynamics, while the auxiliary variable handles cap feasibility through the splitting residual.

At iteration $k$, the generalized BADMM template gives
\begin{align}
\label{eq:gbadmm}
b^{k+1} &= \argmin_b r_2(b) + \langle U^k, \beta^k-b \rangle + \rho B_h(b,\beta^k) + \rho_b B_{h-f}(b,b^k), \\
\beta^{k+1} &= \argmin_\beta s_2(\beta) + \langle U^k,\beta-b^{k+1} \rangle + \rho B_h(\beta,b^{k+1}) + \rho_\beta B_{\phi_\beta}(\beta,\beta^k), \\
U^{k+1} & = U^k + \tau(\beta^{k+1} -b^{k+1} ).
\end{align}

As before, we use the entropy $h$ for the Bregman penalty between $b$ and $\beta$. For the additional $b$-proximal term, we use the relative-smoothness structure of $f$ and take as its generating function $h-f$, which is convex. This choice cancels the nonlinear part of $f$ in the $b$-subproblem and replaces it by a first-order term at $b^k$. We set $\rho=\rho_b=1$, which simplifies the $b$-update, and this was also the choice of our tuning experiments (Appendix~\ref{ap:implementation_details}). Finally, we set $\rho_\beta=0$, so that $\phi_\beta$ need not be chosen, because the $\beta$-update is already explicit without extra regularization.

\subsection{ADMM}
\label{ap:admm}

\subsubsection{Solving for \texorpdfstring{$b$}{b}}
At iteration $k$, ADMM sets $b$ as the solution of the following optimization problem.
\begin{align}
\label{eq:solve_b_0}
\underset{b\geq 0}{\min} \sum\limits_{i \in N,j \in M_i} \Big( b_{ij}\big(\log(\frac{b_{ij}}{v_{ij}})& -\log(\sum\limits_{i' \in N} b_{i'j})-U_{ij}^k \big) \Big) +\frac{\rho}{2}\|b-\beta^{k}\|_F^2\\
\text{s.t.} \sum\limits_{i \in N} b_{ij} &\leq C_j \quad \forall j \in M.
\end{align}

For fixed $j$, the variables $b_{ij}$ are block separable, so the problem reduces to solving $m$ separate minimizations of the form

\begin{align}
\label{eq:solve_b_1}
\underset{b\geq 0}{\min} \sum\limits_{i \in N} \big( b_{ij}\log(\frac{b_{ij}}{v_{ij}e^{U_{ij}^k}})+&\frac{\rho}{2}(b_{ij}-\beta^k_{ij})^2 \big) - \sum\limits_{i \in N}b_{ij}\log(\sum\limits_{i' \in N} b_{i'j}) \\
\text{s.t.} \sum\limits_{i \in N} b_{ij} &\leq C_j.
\end{align}

If $\sum_{i\in N_j}v_{ij}e^{U^k_{ij}+\rho\beta^k_{ij}}\le1$, the solution is $b_j=\mathbf{0}$ (Proposition~\ref{prop:admm_zero}). Otherwise, all of its entries are positive, and the KKT conditions are

\begin{align}
\label{eq:solve_b_2}
&\log(b_{ij}) - \log(\sum\limits_{i' \in N}b_{i'j})-\log(v_{ij}e^{U^k_{ij}}) + \rho(b_{ij}-\beta^k_{ij})+\mu = 0 \quad \forall i \in N_j, \\
&\sum\limits_{i \in N} b_{ij} \leq C_j,  \mu \geq 0 ,\\
&(\sum\limits_{i \in N} b_{ij}-C_j) \mu = 0.
\end{align}

Solving the system with respect to $b_{ij}$ gives

\begin{align}
\label{eq:solve_b_3}
b_{ij} = \frac{1}{\rho}W(\rho (\sum\limits_{i' \in N}b_{i'j})v_{ij}e^{\rho \beta^k_{ij}+U^k_{ij} - \mu}) \quad \forall i \in N_j.
\end{align}

Here $W$ is the Lambert $W$ function, and there are two cases: either $\mu = 0$ and $\sum\limits_{i \in N} b_{ij} \leq C_j$ or $\mu > 0$ and $\sum\limits_{i \in N} b_{ij} = C_j$. In the first case, $b_{ij}$ becomes

\begin{align}
\label{eq:solve_b_case_1}
&b_{ij} = \frac{1}{\rho}W(\rho (\sum\limits_{i' \in N}b_{i'j})v_{ij}e^{\rho \beta^k_{ij}+U^k_{ij}}), \\
\implies& \rho (\sum\limits_{i \in N}b_{ij}) = \sum\limits_{i\in N} W(\rho (\sum\limits_{i' \in N}b_{i'j})v_{ij}e^{\rho \beta^k_{ij}+U^k_{ij}}).
\end{align}

This is a nonlinear scalar equation for $\rho (\sum\limits_{i \in N}b_{ij})$. Zero always solves it, and we need its positive root. In the second case, $b_{ij}$ becomes

\begin{align}
\label{eq:solve_b_case_2}
&b_{ij} = \frac{1}{\rho}W(\rho C_jv_{ij}e^{\rho \beta^k_{ij}+U^k_{ij} - \mu}), \\
\implies& \rho C_j = \sum\limits_{i\in N} W(\rho C_j v_{ij}e^{\rho \beta^k_{ij}+U^k_{ij}-\mu}).
\end{align}

This is similar to the first case, but the unknown $\mu$ appears only inside the Lambert $W$ function. 

In both nonzero cases, each column reduces to one scalar equation with the Lambert $W$ function, which has no closed form. We solve it by Halley's method, started from the previous iteration's solution, with $W$ evaluated through the Wright $\omega$ function to avoid overflow. An iteration of standard ADMM therefore costs more than one of LBADMM or BADMM, whose updates are closed-form. In our tuning experiments, it cost about twice as much as LBADMM on dense instances ($1.8$ against $0.9$\,ms) and $1.35$ times as much on sparse ones. It needs far fewer iterations, however: $660$ to $720$ to reach $f(b)-f^*\le10^{-6}\sum_iB_i$ on the dense instances, against $7{,}460$ for LBADMM and $1{,}900$ for BADMM.

\subsubsection{Solving for \texorpdfstring{$\beta$}{beta}}
The $\beta$-subproblem for ADMM is

\begin{align}
\label{eq:solve_beta_0}
\min \ & \|\beta-b^{k+1}+U^k/\rho\|_F^2  \\
\text{s.t.} &\sum\limits_{j \in M_i} \beta_{ij} \leq B_i \quad \forall i \in N.
\end{align}

The $\beta$-subproblem separates over the rows, so it reduces to $n$ projections. For row $i$, the problem is

\begin{align}
\label{eq:solve_beta_1}
\min \ \sum\limits_{j\in M_i}&(\beta_{ij} - b^{k+1}_{ij} + U^k_{ij}/\rho)^2  \\
\text{s.t.} &\sum\limits_{j \in M_i} \beta_{ij} \leq B_i.
\end{align}

The solution to this problem can be computed as

\begin{align}
\label{eq:solve_beta_2}
\beta_{ij} &= b^{k+1}_{ij} - U^k_{ij}/\rho -\lambda_i \quad \forall j \in M_i, \\
\lambda_i   &= \frac{1}{|M_i|}\max\{\sum\limits_{j\in M_i}(b^{k+1}_{ij} - U^k_{ij}/\rho)-B_i,0\}.
\end{align}

The copy $\beta$ carries no sign constraint, so the update projects each row onto a half-space, and $\beta$ can have negative entries before convergence.

\begin{proposition}[ADMM sets unfunded projects exactly to zero]
\label{prop:admm_zero}
Let $w_{ij}=U^k_{ij}+\rho\beta^k_{ij}$.
\begin{enumerate}
\item[(a)] Column $j$ of the solution $b^{k+1}$ of \eqref{eq:solve_b_0} is zero if and only if $\sum_{i\in N_j}v_{ij}e^{w_{ij}}\le1$.
\item[(b)] Suppose that ADMM with a fixed $\rho$ converges to a point $(b^*,b^*,U^*)$. Then $U^*_{ij}=\log\theta_i$ for a dual optimal solution $(\theta,\pi)$ of \eqref{eq:lindahl_eq}, and every project $j$ with appeal $A_j=\sum_{i\in N_j}v_{ij}\theta_i<1$ has $b^k_j=\mathbf{0}$ for all large $k$.
\end{enumerate}
\end{proposition}
\begin{proof}
(a) Up to a constant, the column's objective is $g(b_j)-\langle w_j,b_j\rangle+\frac{\rho}{2}\|b_j\|_2^2$, subject to its cap, where $g(b_j)=\sum_{i\in N_j}b_{ij}\log\bigl(b_{ij}/(v_{ij}x_j)\bigr)$ is convex and positively homogeneous. At $b_j=\mathbf{0}$ the cap is slack and the quadratic term has zero derivative, so $b_j=\mathbf{0}$ is optimal if and only if $g(d)\ge\langle w_j,d\rangle$ for every $d\ge\mathbf{0}$. Writing $d=t\,p$ with $t>0$ and $p$ in the simplex, this says $\min_p\sum_ip_i\bigl(\log(p_i/v_{ij})-w_{ij}\bigr)\ge0$, and by Gibbs' inequality this minimum is $-\log\sum_iv_{ij}e^{w_{ij}}$.

(b) The $\beta$-subproblem carries the budgets without a sign constraint, so at the limit its optimality condition gives $U^*_{ij}=-\nu_i$ on every entry of row $i$, where $\nu_i\ge0$ is the multiplier of budget $i$; let $\theta_i=e^{-\nu_i}$. The optimality condition of the $b$-subproblem at the limit, with $\pi_j=e^{-\mu_j}$ for its cap multipliers $\mu_j\ge0$, then gives \ref{cond:K0}--\ref{cond:K2}, so $b^*$ is optimal and $(\theta,\pi)$ is a dual optimal solution. By \ref{cond:K1}, a project with $A_j<1$ is unfunded in every optimal solution, so $\beta^k_j\to\mathbf{0}$, and $U^k\to U^*$. Hence $\sum_iv_{ij}e^{w_{ij}}\to A_j<1$, and (a) gives $b^{k+1}_j=\mathbf{0}$ for all large $k$.
\end{proof}
In mirror descent, by contrast, \eqref{eq:cpr_alloc} multiplies every allocation by a positive factor at each step, so no allocation reaches zero after finitely many steps. If mirror descent converges to a nondegenerate optimal solution, the factors of an unfunded project converge to its appeal $A_j(\theta^*)<1$. They are then eventually bounded away from one, and the allocation decays geometrically. The updates of BADMM and LBADMM are multiplicative in the same way.

\subsection{BADMM}
\label{ap:badmm}

\subsubsection{Solving for \texorpdfstring{$b$}{b}}
\label{sec:badmm_b}
We first write the indicator terms as explicit constraints and substitute the Bregman divergence into the $b$-subproblem. This gives
\begin{align}
\label{eq:badmm_solve_b_0}
\underset{b\geq 0}{\min} \, f(b)-\langle U^k,b \rangle &+ \rho\sum\limits_{i\in N,j \in M_i}( b_{ij}\log(b_{ij})-b_{ij} - \log(\beta^k_{ij})b_{ij}) \\
\text{s.t.} \sum\limits_{i \in N} b_{ij} & \leq C_j \qquad  \forall j \in M.
\end{align}
For fixed $j$, the variables $\{b_{ij}\}_{i \in N}$ form a separate block, so the problem decomposes into $m$ independent subproblems. Consider the update for column $j$ of $b$:
\begin{align}
\label{eq:badmm_solve_b_1}
\underset{b\geq 0}{\min} \, \sum\limits_{i \in N} b_{ij}(\log(b_{ij}^{\rho+1})- &\log(v_{ij}e^{U^k_{ij}+\rho})-\rho \log(\beta^k_{ij})) - \sum\limits_{i\in N}b_{ij}\log(\sum\limits_{i' \in N} b_{i'j}) \\
\text{s.t.} \sum\limits_{i \in N} b_{ij} & \leq C_j.
\end{align}
The KKT conditions for this problem are
\begin{align}
\label{eq:badmm_solve_b_2}
&\log(\frac{b_{ij}^{\rho+1}}{\sum\limits_{i'\in N}b_{i'j}}) -\log(v_{ij}e^{U^k_{ij}}) - \rho \log(\beta^k_{ij}) + \mu = 0 \qquad \forall i \in N_j, \\
&(\sum\limits_{i \in N} b_{ij}- C_j) \mu = 0, \\
&\sum\limits_{i \in N} b_{ij} \leq C_j, \mu \geq 0.
\end{align}
The stationarity condition expresses $b$ through its column sum and the scalar multiplier $\mu$, and eliminating both below gives the closed form. We obtain
\begin{align}
\label{eq:badmm_solve_b_3}
b_{ij} =  \big(\sum\limits_{i'\in N}b_{i'j}\big)^{\frac{1}{\rho+1}}\Big((\beta_{ij}^k)^\rho v_{ij}e^{U^k_{ij}-\mu}\Big)^{\frac{1}{\rho+1}} \qquad \forall i \in N_j.
\end{align}
The update is entropic, and it remains to find its scale. Unlike the probability simplex, the feasible set does not fix the column sum in advance, so we must determine whether the cap constraint is active. Summing over $i$ gives
\begin{align}
\label{eq:badmm_solve_b_4}
\big(\sum\limits_{i\in N}b_{ij}\big)^{\frac{\rho}{\rho+1}} = \sum\limits_{i\in N} \Big( (\beta_{ij}^k)^\rho v_{ij}e^{U^k_{ij}-\mu}\Big)^{\frac{1}{\rho+1}}.
\end{align}

At optimality, there are two cases: either $\mu = 0$ and the cap is slack, or $\mu > 0$ and the cap is tight. In the first case, \eqref{eq:badmm_solve_b_4} determines the scale of column $j$. In the second case, \eqref{eq:badmm_solve_b_3} simplifies because the column sum is fixed at $C_j$, so we can solve for $\mu$ and substitute back. The two cases combine into the update
\begin{align}
\label{eq:badmm_solve_b_5}
Z_{ij} &= \Big((\beta_{ij}^k)^\rho v_{ij}e^{U^k_{ij}}\Big)^{\frac{1}{\rho+1}}, \\
b_{ij} &= 
\begin{cases} 
   Z_{ij} \Big(\sum\limits_{i'\in N}Z_{i'j}\Big)^{\frac{1}{\rho}}\qquad \forall i \in N_j & \text{if} \sum\limits_{i'\in N}Z_{i'j} \leq C_j^{\frac{\rho}{\rho+1}}   \\
  C_j\frac{Z_{ij}}{\sum\limits_{i'\in N}Z_{i'j}} \qquad \forall i \in N_j & \text{otherwise.}
\end{cases} 
\end{align}
\subsubsection{Solving for \texorpdfstring{$\beta$}{beta}}
\label{sec:badmm_beta}
The $\beta$-update is derived in the same way. Writing the indicator term as a constraint and substituting the divergence gives

\begin{align}
\label{eq:badmm_solve_beta_0}
\underset{\beta}{\min} \langle U^k,\beta \rangle &+ \rho\sum\limits_{i\in N,j \in M_i}(\beta_{ij}\log(\beta_{ij})-\beta_{ij} - \log(b^{k+1}_{ij})\beta_{ij}) \\
\text{s.t.} \sum\limits_{j \in M_i} \beta_{ij} & \leq B_i \qquad  \forall i \in N.
\end{align}

For fixed $i$, the variables $\{\beta_{ij}\}_{j \in M_i}$ form a separate block, so we obtain $n$ independent subproblems. Consider the update for row $i$:

\begin{align}
\label{eq:badmm_solve_beta_1}
\underset{\beta}{\min} \sum\limits_{j \in M_i}U^k_{ij}\beta_{ij} &+ \rho\sum\limits_{j\in M_i}(\beta_{ij}\log(\beta_{ij})-\beta_{ij} - \log(b^{k+1}_{ij})\beta_{ij}) \\
\text{s.t.} \sum\limits_{j \in M_i} \beta_{ij} & \leq B_i.
\end{align}

The corresponding KKT conditions are

\begin{align}
\label{eq:badmm_solve_beta_2}
&U^k_{ij} + \rho(\log(\beta_{ij}) - \log(b^{k+1}_{ij})) + \lambda = 0 \qquad \forall j \in M_i, \\
& (\sum\limits_{j \in M_i} \beta_{ij} - B_i)\lambda = 0, \\
& \sum\limits_{j \in M_i} \beta_{ij}   \leq B_i, \lambda \geq 0.
\end{align}

Unlike the $b$-update, the $\beta$-update can be written directly in terms of the dual variable $\lambda$. We then distinguish the cases $\lambda = 0$ and $\lambda > 0$, depending on whether the budget constraint is slack or tight. The resulting update is

\begin{align}
\label{eq:badmm_solve_beta_3}
\beta_{ij} &= L_ib^{k+1}_{ij}\exp\left(-\frac{U^k_{ij}}{\rho}\right) \qquad \forall j \in M_i,\\
L_i &= \min\left\{1,\frac{B_i}{\sum\limits_{j\in M_i} b^{k+1}_{ij}\exp\left(-\frac{U^k_{ij}}{\rho}\right)}\right\}.
\end{align}

Since $s_1(\beta)$ contains only indicator functions, this update is an entropic projection over the rows. The dual variable tilts it, so the update is the entropic projection of $b^{k+1}_{ij}e^{-\frac{U^k_{ij}}{\rho}}$ onto the row-wise simplex constraints.

\subsection{LBADMM}
\label{ap:lbadmm}

\subsubsection{Solving for \texorpdfstring{$b$}{b}}

Substituting $\rho=\rho_b=1$ and the generating function $h-f$ of the proximal term into the $b$-subproblem of \eqref{eq:gbadmm}, dropping constants, and writing the budget indicators as constraints gives

\begin{align}
\label{eq:gbadmm_solve_b_0}
\underset{b\geq 0}{\min} \langle \nabla f(b^k)-U^k,b \rangle &+ \sum\limits_{i\in N,j \in M_i}( 2b_{ij}\log(b_{ij})-2b_{ij} - \log(\beta^k_{ij}b^k_{ij})b_{ij}) \\
\text{s.t.} \sum\limits_{j \in M_i} b_{ij} & \leq B_i \qquad  \forall i \in N.
\end{align}

The switched split makes the problem separable by rows. Hence the $b$-update decomposes into $n$ independent row problems. For row $i$, we solve

\begin{align}
\label{eq:gbadmm_solve_b_1}
\underset{b_{ij}\geq 0}{\min} \sum\limits_{j\in M_i}(\nabla_{ij} f(b^k)-U^k_{ij})b_{ij} &+ \sum\limits_{j \in M_i}( 2b_{ij}\log(b_{ij})-2b_{ij} - \log(\beta^k_{ij}b^k_{ij})b_{ij}) \\
\text{s.t.} \sum\limits_{j \in M_i} b_{ij} & \leq B_i.
\end{align}

The KKT conditions are

\begin{align}
\label{eq:gbadmm_solve_b_2}
&\nabla_{ij} f(b^k)-U^k_{ij} + 2\log(b_{ij})-\log(\beta^k_{ij}b^k_{ij}) + \lambda = 0 \qquad \forall j \in M_i, \\
&(\sum\limits_{j \in M_i} b_{ij} - B_i)\lambda = 0, \\
&\sum\limits_{j \in M_i} b_{ij} \leq B_i, \lambda \geq 0.
\end{align}

The stationarity condition gives $b$ in closed form once the scalar multiplier $\lambda$ is eliminated: it determines $b$ up to a single row-scaling factor, and complementary slackness then determines whether the budget is slack or tight. The resulting update is

\begin{align}
\label{eq:gbadmm_solve_b_3}
b_{ij} &= K_i \sqrt{\beta_{ij}^k b_{ij}^k} \exp \left( -\frac{1}{2} \left( \nabla_{ij}f(b^k) - U_{ij}^k \right) \right) \qquad \forall j \in M_i, \\
K_{i} &= \min \left\{ 1, \frac{B_{i}}{\sum_{j\in M_{i}} \sqrt{\beta_{ij}^{k} b_{ij}^{k}} \exp \left( -\frac{1}{2} \left( \nabla_{ij}f(b^{k}) - U_{ij}^{k} \right) \right)} \right\}.
\end{align}

This is an entropic row projection of a geometric average of the previous $b$-iterate and the auxiliary iterate, tilted by the linearized objective and the dual variable. It is more compact than the BADMM $b$-update.

\subsubsection{Solving for \texorpdfstring{$\beta$}{beta}}
The $\beta$-update enforces the cap constraints, and with $\rho_\beta=0$ its subproblem is

\begin{align}
\label{eq:gbadmm_solve_beta_0}
\underset{\beta}{\min} \langle U^k,\beta \rangle &+ \sum\limits_{i\in N,j \in M_i}(\beta_{ij}\log(\beta_{ij})-\beta_{ij} - \log(b^{k+1}_{ij})\beta_{ij}) \\
\text{s.t.} \sum\limits_{i \in N} \beta_{ij} & \leq C_j \qquad  \forall j \in M.
\end{align}

For fixed $j$, the variables $\{\beta_{ij}\}_{i\in N}$ form an independent block, so the update decomposes into $m$ cap-constrained subproblems. For project $j$, we solve

\begin{align}
\label{eq:gbadmm_solve_beta_1}
\underset{\beta}{\min} \sum\limits_{i \in N}U^k_{ij}\beta_{ij} &+ \sum\limits_{i\in N}(\beta_{ij}\log(\beta_{ij})-\beta_{ij} - \log(b^{k+1}_{ij})\beta_{ij}) \\
\text{s.t.} \sum\limits_{i \in N} \beta_{ij} & \leq C_j.
\end{align}

The KKT conditions are

\begin{align}
\label{eq:gbadmm_solve_beta_2}
&U^k_{ij} + \log(\beta_{ij}) - \log(b^{k+1}_{ij}) + \mu = 0 \qquad \forall i \in N_j, \\
& (\sum\limits_{i \in N} \beta_{ij} - C_j)\mu = 0, \\
& \sum\limits_{i \in N} \beta_{ij}   \leq C_j, \mu \geq 0.
\end{align}

Solving the stationarity condition gives $\beta_{ij}=b^{k+1}_{ij}\exp(-U^k_{ij}-\mu)$. Complementary slackness determines the column-scaling factor, and we obtain

\begin{align}
\label{eq:gbadmm_solve_beta_3}
\beta_{ij} &= L_jb^{k+1}_{ij}\exp(-U^k_{ij}) \qquad \forall i \in N_j,\\
L_j &= \min\left\{1,\frac{C_j}{\sum\limits_{i\in N} b^{k+1}_{ij}\exp(-U^k_{ij})}\right\}.
\end{align}

Thus the $\beta$-update remains an entropic projection, as in BADMM. The difference is that LBADMM projects column-wise onto the cap constraints, with the scaling $L_j$ of project $j$, whereas the BADMM $\beta$-update projects row-wise onto the budget constraints, with the scaling $L_i$ of agent $i$ in \eqref{eq:badmm_solve_beta_3}.

\subsection{LBADMM and proportional response}
\label{ap:lbadmm_dynamics}

LBADMM is a cap-aware modification of proportional response with step size $1/2$. Without caps, proportional response \eqref{eq:pr} is mirror descent with step size $1$ \cite{kroer2025computing}. If mirror descent is run with step size $\frac12$ instead, the contribution update becomes
\begin{align}
\label{eq:proportional_dynamics_half}
    b^{k+1}_{ij} = K_i\sqrt{v_{ij}x^k_j} \sqrt{b^k_{ij}},
\end{align}
where $K_i = B_i/\sum\limits_{j\in M_i}\sqrt{v_{ij}x^k_jb^k_{ij}}$ when the budget constraint is tight.  
The half step follows the logic of proportional response. The agent bids in proportion to the utility that it receives from each project, and then takes a geometric mean with its previous bid $b^k_{ij}$.
The LBADMM update has the same half-step structure after substituting the gradient of $f$, and can be written as
\begin{align}
\label{eq:gbadmm_b_dynamic_0}
b^{k+1}_{ij} &= \underbrace{K_i}_{\substack{\text{Budget} \\ \text{scaling}}} \cdot \underbrace{\sqrt{v_{ij} \cdot \left( \sum\limits_{i' \in N} b_{i'j}^k \right)}}_{\substack{\text{Proportional}\\ \text{response term}}} \cdot \underbrace{\sqrt{\beta^k_{ij}}}_{\substack{\text{Auxiliary} \\ \text{iterate}}} \cdot \underbrace{\exp(U^k_{ij}/2)}_{\substack{\text{Splitting} \\ \text{dual tilt}}}  &\forall i \in N, j\in M_i, \\
\beta^{k+1}_{ij} &= \underbrace{L_j}_{\substack{\text{Cap} \\ \text{scaling}}} \cdot \underbrace{b^{k+1}_{ij}}_{\substack{\text{Primary}\\ \text{iterate}}} \cdot \underbrace{\exp(-U^k_{ij})}_{\substack{\text{Splitting} \\ \text{dual tilt}}}  &\forall i \in N, j\in M_i.
\end{align}

The $b$-update is therefore a proportional-response half step with two modifications. First, it uses the auxiliary iterate $\beta^k$ in place of the previous primary iterate $b^k$. Second, the splitting dual variable tilts the effective valuation. Equivalently, the proportional-response factor uses the adjusted valuation $v_{ij}e^{U^k_{ij}}$. In the limit, the tilt on a funded project is its project factor, $e^{\bar U_{ij}}=\pi_j$, so the adjusted valuation becomes the discounted valuation $v_{ij}\pi_j$ (Proposition \ref{prop:lbadmm_prices}). When $\beta^k=b^k$ and $U^k=0$, and when the budget scaling is active, the update reduces to the half-step proportional response rule in \eqref{eq:proportional_dynamics_half}.

The $\beta$-update then scales the primary iterate to the caps through the column-scaling factor $L_j$. The dual tilt appears with the opposite sign and balances the two split variables across iterations. LBADMM thus keeps the row-wise proportional-response structure of the uncapped dynamics and adds a column-wise correction for the caps.

\section{Splitting methods: convergence}
\label{ap:conv}

\subsection{Residual and ergodic rates}
\label{ap:conv_rates}

We begin with two standard results for Bregman ADMM-type splitting methods. 

\begin{theorem}[Theorem 1 \cite{wang2014bregman}]
\label{thm:residual_convergence}
Let $\{(b^k,\beta^k,U^k)\}_{k \in \NN}$ be a sequence generated by BADMM or LBADMM, and let $w^k = (b^k,\beta^k,U^k)$ denote the current iterate. For a KKT point $w^* = (b^*,\beta^*,U^*)$, which exists because \eqref{eq:lindahl_eq} satisfies Slater's condition (Section \ref{sec:intro_slater}), define the optimality residual $R(k+1)$ and distance measure $D(w^*,w^k)$ by
\begin{align}
R(k+1) &= B_h(b^{k+1},\beta^k)+ \gamma \|b^{k+1}-\beta^{k+1} \|_F^2 + \frac{\rho_b}{\rho} B_{h-f}(b^{k+1},b^k) \\
D(w^*,w^k) & = \frac{1}{2\tau\rho}\|U^*-U^k\|_F^2+B_h(\beta^*,\beta^k)+ \frac{\rho_b}{\rho} B_{h-f}(b^*,b^k)
\end{align}
where $\bar M = \max\{\max_{i}B_i,\max_j C_j\}$, $\gamma\in(0,\frac{1}{2\bar M})$ is a constant, and the dual step size is constant with $0<\tau\le\rho\,(\frac{1}{\bar M}-2\gamma)$; for example, $\gamma=\frac{1}{4\bar M}$ and $\tau=\frac{\rho}{2\bar M}$. For BADMM, the proximal weight $\rho_b$ is zero, and the constraint penalty parameter $\rho$ can be chosen freely. For LBADMM, we fix $\rho_b = \rho = 1$. The iteration starts from $b^0,\beta^0$ with positive entries on the support of $v$ and from $U^0=\mathbf{0}$. Then $D(w^*,w^k)$ is non-increasing, and $R(k+1)$ converges to zero.
\end{theorem}

The residual $R(k+1)$ measures how far the current iterate is from satisfying the KKT conditions. Since $D(w^*,w^k)$ need not converge to zero, Theorem \ref{thm:residual_convergence} by itself gives boundedness rather than full convergence of the sequence $\{(b^k,\beta^k,U^k)\}_{k \in \NN}$.

\begin{remark}
\label{rem:tau_selection}
The proof of Theorem \ref{thm:residual_convergence} in \cite{wang2014bregman} uses the step size only through the inequality $2\rho B_h(\beta^{k+1},b^{k+1})\ge(\tau+2\rho\gamma)\|\beta^{k+1}-b^{k+1}\|_F^2$ at every iteration. The constant step of Theorem \ref{thm:residual_convergence} guarantees it, since $B_h(\beta,b)\ge\|\beta-b\|_F^2/(2\bar M)$ when all entries lie in $[0,\bar M]$. The inequality can also be checked a posteriori with the actual iterates, which permits larger steps. The choice $\tau_k=\rho B_h(\beta^{k+1},b^{k+1})/\|\beta^{k+1}-b^{k+1}\|_F^2$ used in our experiments (Appendix \ref{ap:implementation_details}) satisfies it with $\gamma=\frac{1}{4\bar M}$, because then $2\rho B_h(\beta^{k+1},b^{k+1})=2\tau_k\|\beta^{k+1}-b^{k+1}\|_F^2$ and $\tau_k\ge\frac{\rho}{2\bar M}=2\rho\gamma$. A step size that changes across iterations also changes the weight $\frac{1}{2\tau\rho}$ in $D(w^*,w^k)$, so Theorem \ref{thm:residual_convergence} does not cover it as stated. A non-decreasing $\tau_k$ that satisfies this inequality at every iteration keeps $D$ non-increasing. A non-increasing $\tau_k$ that stays between $\frac{\rho}{2\bar M}$ and the ratio above keeps $D$ bounded and the residuals summable. Indeed, the inequality holds at every step, the weight of $\|U^*-U^k\|_F^2$ in $D$ grows by the factor $\tau_k/\tau_{k+1}$ at step $k$, and these factors multiply to at most $2\bar M\tau_0/\rho$. Such a rule can be enforced after a warm-up period. Our experiments use the ratio itself, which can also increase, whereas Theorem~\ref{thm:convergence} and Proposition~\ref{prop:lbadmm_prices} assume a constant step. We use the ratio because the rules the theory covers were slower in our tuning experiments, on dense and sparse instances with $5000$ agents and $200$ projects. With LBADMM, the non-increasing rule needed $11$ to $13\%$ more time on the dense instances and $35$ to $70\%$ more on the sparse ones to reach $f(b)-f^*\le10^{-6}\sum_iB_i$, and the constant step did not reach $10^{-4}\sum_iB_i$ within the time limit of $10$ seconds. With BADMM at $\rho=0.2$, the value used in our experiments, the non-increasing rule required $2.5$ to $3.8$ times as long as the ratio to reach $10^{-6}\sum_iB_i$ on the sparse instances, and on the dense ones $2.9$ times as long without warm-up, while with a warm-up it mostly failed to reach this level. The constant step ended at $0.016\sum_iB_i$ (sparse) and $0.37\sum_iB_i$ (dense), since $\rho/(2\bar M)$ is set by the largest budget or cap, whereas the ratio is about a weighted average of $\rho/(2b_{ij})$ over bids that are much smaller.
\end{remark}

The next result gives an ergodic sublinear rate for the objective value and the constraint residual.

\begin{theorem}[Theorem 2 \cite{wang2014bregman}]
\label{thm:ergodic_convergence}
Let $\{(b^k,\beta^k,U^k)\}_{k \in \NN}$ be a sequence generated by BADMM or LBADMM under the assumptions of Theorem \ref{thm:residual_convergence}, and let $\bar{b}_T = \frac{1}{T}\sum_{k=1}^Tb^k$ and $\bar{\beta}_T = \frac{1}{T}\sum_{k=1}^T\beta^k$ denote the ergodic averages over the first $T$ iterations. Let $(r,s)=(r_1,s_1)$ for BADMM and $(r,s)=(r_2,s_2)$ for LBADMM, so that the method splits the problem $\min_{b=\beta}r(b)+s(\beta)$, which is \eqref{eq:lindahl_eq_admm} for BADMM. Then, for any KKT point $(b^*,\beta^*,U^*)$ of this problem, we have
\begin{align}
r(\bar{b}_T) + s(\bar{\beta}_T)-(r(b^*) + s(\beta^*)) \leq \frac{D^{(0)}}{T}, \qquad \|\bar{b}_T-\bar{\beta}_T\|_F^2 \leq \frac{D(w^*,w^0)}{\gamma T}
\end{align}
where $\gamma$ is chosen as in Theorem \ref{thm:residual_convergence}, $D^{(0)}=\rho B_h(\beta^*,\beta^0)+\rho_bB_{h-f}(b^*,b^0)$, and $D$ is as in Theorem \ref{thm:residual_convergence}. Since the averages need not be feasible, the left-hand side of the first bound can be negative. By the saddle-point inequality at the KKT point, it is at least $-\|U^*\|_F\,\|\bar b_T-\bar\beta_T\|_F\ge-\|U^*\|_F\sqrt{D(w^*,w^0)/(\gamma T)}$.
\end{theorem}

\begin{remark}
\label{rem:best_iterate}
Summing the inequality $R(k+1)\le D(w^*,w^k)-D(w^*,w^{k+1})$ from the proof of Theorem \ref{thm:residual_convergence} in \cite{wang2014bregman} gives $\sum_{k=1}^{T}R(k)\le D(w^*,w^0)$. Therefore, the smallest residual among the first $T$ iterations satisfies $\min_{1\le k\le T}R(k)\le D(w^*,w^0)/T$, and in particular $\min_{1\le k\le T}\|b^k-\beta^k\|_F^2\le D(w^*,w^0)/(\gamma T)$. The ergodic average in Theorem \ref{thm:ergodic_convergence} cannot simply be replaced by the iterate with the smallest objective value, because the iterates are not feasible and their objective values can lie below the optimal value $f^*$ of \eqref{eq:lindahl_eq}. The objective values of the last iterate do converge, $f(b^k)\to f^*$ and $f(\beta^k)\to f^*$, with no assumption on the optimal solutions (Theorem \ref{thm:convergence}).
\end{remark}

Theorem~\ref{thm:convergence} and Proposition~\ref{prop:lbadmm_prices} are new. They make no assumption on the optimal solutions, which may have zero entries.

\subsection{Proof of Theorem \ref{thm:convergence}}
\label{ap:conv_thm}
Consider BADMM or LBADMM under the assumptions of Theorem \ref{thm:residual_convergence}: a constant $\tau$, positive $b^0,\beta^0$, and $U^0=\mathbf{0}$. Let $X_b$ and $X_\beta$ be the constraint sets of the $b$- and $\beta$-updates (caps and budgets for BADMM, budgets and caps for LBADMM, each with nonnegativity), so that $X_b\cap X_\beta$ is the feasible set $\mathcal{B}$ of \eqref{eq:lindahl_eq}. Every entry of every iterate lies in $[0,\bar M]$, because each entry is bounded by a budget or by a cap.

Two facts are used throughout. First, $h-f=\sum_j(x_j\log x_j-x_j)+\sum_{i,j}b_{ij}\log v_{ij}$, so
\[
B_{h-f}(b,b')=\sum_{j\in M}\Bigl(x_j\log\frac{x_j}{x'_j}-x_j+x'_j\Bigr),
\]
the Kullback--Leibler divergence between the allocations $x$ and $x'$ of $b$ and $b'$. Second, let $U^*$ be a dual optimal solution of the split problem (the multiplier of $b=\beta$). Then $(b^*,b^*,U^*)$ is a KKT point for every $b^*\in\mathcal{B}^*$, with the same $U^*$. Indeed, the dual function $\psi(U)=\min\{f(b)+\langle U,\beta-b\rangle:\ b\in X_b,\ \beta\in X_\beta\}$ satisfies $\psi(U^*)=f^*$, because there is no duality gap, and $\psi(U^*)\le f(b^*)+\langle U^*,b^*-b^*\rangle=f^*$. Therefore, $(b^*,b^*)$ attains the minimum that defines $\psi(U^*)$, which together with feasibility is the KKT system. Thus the KKT points are exactly the pairs of a primal and a dual optimal solution. In terms of \eqref{eq:lindahl_eq}, $U^*$ is determined by the multipliers of the constraints that $\beta$ carries: on funded projects, $U^*_{ij}=-\mu_j=\log\pi_j$ for LBADMM, whose $\beta$ carries the caps, and $U^*_{ij}=-\lambda_i=\log\theta_i$ for BADMM, whose $\beta$ carries the budgets, where $(\lambda,\mu)$ is a dual optimal solution of \eqref{eq:lindahl_eq}. This follows from the optimality conditions of the two subproblems at the KKT point. For LBADMM, $\beta=b^*$ minimizes $\langle U^*,\beta\rangle$ over $X_\beta$, so $-U^*$ lies in the normal cone of $X_\beta$ at $b^*$: $U^*_{ij}=-\mu_j+\eta_{ij}$, where $\mu_j\ge0$ vanishes unless the cap of $j$ binds, and $\eta_{ij}\ge0$ vanishes where $b^*_{ij}>0$. Likewise, $b=b^*$ minimizes $f(b)-\langle U^*,b\rangle$ over $X_b$, so for some budget multipliers $\lambda\ge\mathbf{0}$, which vanish on slack budgets, it minimizes $f(b)-\langle U^*,b\rangle+\sum_i\lambda_i(\sum_jb_{ij}-B_i)$ over $b\ge\mathbf{0}$. Since $\eta\ge\mathbf{0}$ and $\langle\eta,b^*\rangle=0$, $b^*$ then also minimizes the Lagrangian of \eqref{eq:lindahl_eq} with the multipliers $(\lambda,\mu)$ over $b\ge\mathbf{0}$, so $(\lambda,\mu)$ is a dual optimal solution, and $U^*_{ij}=-\mu_j$ wherever $b^*_{ij}>0$, which includes the entries of funded projects (Proposition~\ref{prop:kkt}). For BADMM, rows and columns exchange roles. For $b^*\in\mathcal{B}^*$, we let $w^*=(b^*,b^*,U^*)$ and note that $D(w^*,w^0)$ is finite because $b^0,\beta^0>\mathbf{0}$.

\begin{lemma}
\label{lem:conv_basic}
\begin{enumerate}
\item[(a)] The sequence $\{U^k\}_{k\in\NN}$ is bounded.
\item[(b)] $b^k-\beta^k\to\mathbf{0}$ and $b^{k+1}-\beta^k\to\mathbf{0}$; hence $b^{k+1}-b^k\to\mathbf{0}$ and $\beta^{k+1}-\beta^k\to\mathbf{0}$.
\item[(c)] For every $b^*\in\mathcal{B}^*$ and every $(i,j)$ with $b^*_{ij}>0$, we have $\beta^k_{ij}\ge b^*_{ij}\exp\bigl(-1-D(w^*,w^0)/b^*_{ij}\bigr)$ for all $k$.
\end{enumerate}
\end{lemma}
\begin{proof}
The proof of Theorem \ref{thm:residual_convergence} in \cite{wang2014bregman} gives $R(k+1)\le D(w^*,w^k)-D(w^*,w^{k+1})$ for every KKT point $w^*$. With $w^*=(b^*,b^*,U^*)$, this gives $D(w^*,w^k)\le D(w^*,w^0)$ for all $k$ and $\sum_kR(k)\le D(w^*,w^0)$. Part (a) follows from $\frac{1}{2\tau\rho}\|U^*-U^k\|_F^2\le D(w^*,w^0)$. For (b), $R(k)\to0$ gives $\|b^k-\beta^k\|_F\to0$ and $B_h(b^{k+1},\beta^k)\to0$, and $B_h(y,z)\ge\|y-z\|_F^2/(2\bar M)$ when all entries of $y$ and $z$ lie in $[0,\bar M]$, because the second derivative of $t\log t-t$ is $1/t\ge1/\bar M$ there. For (c), every term $b^*_{ij}\log(b^*_{ij}/\beta^k_{ij})-b^*_{ij}+\beta^k_{ij}$ of $B_h(b^*,\beta^k)$ is nonnegative, so each is at most $D(w^*,w^0)$. Since $\beta^k_{ij}\ge0$, this gives $b^*_{ij}\log(b^*_{ij}/\beta^k_{ij})\le D(w^*,w^0)+b^*_{ij}$, which rearranges to the claim.
\end{proof}

\begin{proof}[Proof of Theorem \ref{thm:convergence}]
\emph{Step 1: an upper bound on the objective.} We use two standard facts about Bregman divergences. The first is the three-point identity \cite[Lemma~3.1]{chen1993convergence}, \cite[Lemma~3]{bauschke2017descent}: for a convex $H$ that is differentiable at $b'$ and $c$,
\[
B_H(b,c)-B_H(b',c)-B_H(b,b')=\langle\nabla H(b')-\nabla H(c),b-b'\rangle .
\]
Together with the optimality condition of a minimization, it gives the three-point property of a Bregman proximal step \cite[Lemma~3.2]{chen1993convergence}, \cite[Lemma~3.1]{lu2018relatively}. Let $\phi$ and $H$ be convex, and let $y^+$ minimize $\phi(y)+B_H(y,z)$ over a convex set $X$, where $H$ is differentiable at $z$ and $y^+$. Then
\[
\phi(y)+B_H(y,z)\ \ge\ \phi(y^+)+B_H(y^+,z)+B_H(y,y^+)\qquad\text{for all }y\in X .
\]
We apply it to both updates, whose iterates are positive on the support of $v$, where $h$ and $h-f$ are differentiable. The $\beta$-update is such a step with $X=X_\beta$, $\phi=\langle U^k,\cdot\rangle$, $H=\rho h$ and $z=b^{k+1}$. The $b$-update has $X=X_b$ and $\phi=f-\langle U^k,\cdot\rangle$, and its two Bregman terms combine into a single Bregman distance, up to a constant. For the kernel $H=\rho h+\rho_b(h-f)$, which is convex because $h-f$ is, $\rho B_h(b,\beta^k)+\rho_bB_{h-f}(b,b^k)$ differs from $B_H(b,z)$ by a constant, where $z$ is the point with $\nabla H(z)=\rho\nabla h(\beta^k)+\rho_b\nabla(h-f)(b^k)$: for BADMM, $z=\beta^k$, and for LBADMM, $z_{ij}=\beta^k_{ij}\bigl(x^k_j/\sum_{i'}\beta^k_{i'j}\bigr)^{1/2}$. Thus, the property holds with these two terms in place of $B_H(\cdot,z)$ on both sides, and $B_H(b,b^{k+1})=\rho B_h(b,b^{k+1})+\rho_bB_{h-f}(b,b^{k+1})$, because a Bregman divergence is linear in its kernel. Dropping the nonnegative terms $\rho B_h(b^{k+1},\beta^k)+\rho_bB_{h-f}(b^{k+1},b^k)$ and $\rho B_h(\beta^{k+1},b^{k+1})$ from the right-hand sides, we obtain, for all $b\in X_b$,
\begin{align*}
&f(b)-\langle U^k,b\rangle+\rho B_h(b,\beta^k)+\rho_bB_{h-f}(b,b^k)\\
&\qquad\ge f(b^{k+1})-\langle U^k,b^{k+1}\rangle+\rho B_h(b,b^{k+1})+\rho_bB_{h-f}(b,b^{k+1}),
\end{align*}
and, for all $\beta\in X_\beta$,
\[
\langle U^k,\beta\rangle+\rho B_h(\beta,b^{k+1})\ \ge\ \langle U^k,\beta^{k+1}\rangle+\rho B_h(\beta,\beta^{k+1}).
\]
Take $b=\beta=b^*\in\mathcal{B}^*$ and add the two inequalities. The terms $\rho B_h(b^*,b^{k+1})$ cancel, and what remains is
\begin{equation}
\label{eq:objective_step}
\begin{aligned}
f(b^{k+1})-f^*\le{}&\langle U^k,b^{k+1}-\beta^{k+1}\rangle+\rho\bigl(B_h(b^*,\beta^k)-B_h(b^*,\beta^{k+1})\bigr)\\
&+\rho_b\bigl(B_{h-f}(b^*,b^k)-B_{h-f}(b^*,b^{k+1})\bigr).
\end{aligned}
\end{equation}
The first term on the right tends to zero by Lemma \ref{lem:conv_basic}(a)--(b). With $w^*=(b^*,b^*,U^*)$, the other two terms equal
\[
\rho\bigl(D(w^*,w^k)-D(w^*,w^{k+1})\bigr)-\frac{1}{2\tau}\bigl(\|U^*-U^k\|_F^2-\|U^*-U^{k+1}\|_F^2\bigr).
\]
The first difference tends to zero because $D(w^*,w^k)$ is non-increasing and bounded below, and the second because $U^k$ is bounded and $U^{k+1}-U^k=\tau(\beta^{k+1}-b^{k+1})\to\mathbf{0}$ (Lemma \ref{lem:conv_basic}(a)--(b)). Hence $\limsup_kf(b^k)\le f^*$.

\emph{Step 2: every limit point is optimal.} Let $\bar b$ be a limit point of $\{b^k\}$. By Lemma \ref{lem:conv_basic}(b), it is also a limit point of $\{\beta^k\}$, so $\bar b\in X_b\cap X_\beta=\mathcal{B}$, because both sets are closed. By Step 1 and the continuity of $f$, $f(\bar b)\le f^*$, so $\bar b$ is optimal. The iterates lie in a compact set, so every subsequence of $\{b^k\}$ has a further subsequence that converges to an optimal solution. Hence the distance from $b^k$ to $\mathcal{B}^*$ tends to zero and $f(b^k)\to f^*$, and the same holds for $\beta^k$, whose limit points are those of $\{b^k\}$. Finally, by Lemma \ref{lem:conv_basic}(c), $\bar b_{ij}>0$ whenever $b^*_{ij}>0$ for some $b^*\in\mathcal{B}^*$. Therefore, the support of $\bar b$ contains the support of every optimal solution, and since $\bar b$ is itself optimal, it equals the union of these supports.

\emph{Step 3: a single limit point.} We use the argument of Opial's lemma \cite{opial1967weak}, with $D$ in place of the squared distance. Let $\bar b$ and $\hat b$ be limit points of $\{b^k\}$. By Step~2, both are optimal with this maximal support, so $\bar w=(\bar b,\bar b,U^*)$ and $\hat w=(\hat b,\hat b,U^*)$ are KKT points with the same $U^*$. By Theorem~\ref{thm:residual_convergence}, $D(\bar w,w^k)$ and $D(\hat w,w^k)$ are non-increasing and nonnegative, so both converge, and so does their difference, in which the dual terms cancel:
\[
\Delta_k=D(\bar w,w^k)-D(\hat w,w^k)=B_h(\bar b,\beta^k)-B_h(\hat b,\beta^k)+\frac{\rho_b}{\rho}\Bigl(B_{h-f}(\bar b,b^k)-B_{h-f}(\hat b,b^k)\Bigr)\ \to\ \Delta_\infty .
\]
We compute $\Delta_\infty$ along two subsequences. Each of the four divergences is a sum of terms $y\log(y/z)-y+z$, where $y$ is an entry of $\bar b$ or $\hat b$, or of its allocation, and $z$ is the matching entry of $\beta^k$, or of $x^k$. Where $y>0$, the limit of $z$ is positive, because $\bar b$ and $\hat b$ have the same support; where $y=0$, the term is $z$ itself. Hence every term converges with $z$. Along a subsequence on which $b^k$, and with it $\beta^k$ (Lemma~\ref{lem:conv_basic}(b)), converge to $\bar b$, this gives
\[
\Delta_\infty=-B_h(\hat b,\bar b)-\frac{\rho_b}{\rho}B_{h-f}(\hat b,\bar b)\ \le\ 0 ,
\]
and along a subsequence on which they converge to $\hat b$,
\[
\Delta_\infty=B_h(\bar b,\hat b)+\frac{\rho_b}{\rho}B_{h-f}(\bar b,\hat b)\ \ge\ 0 .
\]
Therefore, $\Delta_\infty=0$, both terms of the second expression vanish, and $B_h(\bar b,\hat b)=0$ means $\bar b=\hat b$. Thus the bounded sequence $\{b^k\}$ has a single limit point, so it converges, and $\{\beta^k\}$ converges to the same limit, because $\beta^k-b^k\to\mathbf{0}$.
\end{proof}

\begin{remark}
Which optimal solution of maximal support is reached depends on the starting point. On the instance of Table \ref{table:non_unique_lindahl}, LBADMM with $\tau=\rho/(2\bar M)$ from two random starts reached two different optimal solutions with all six entries positive, both with utilities $(18,18)$.
\end{remark}

\subsection{Proof of Proposition \ref{prop:lbadmm_prices}}
\label{ap:prices_proof}
We first prove the statement for LBADMM in five steps and then describe the changes required for BADMM. With $\rho=\rho_b=1$, the LBADMM updates \eqref{eq:gbadmm_solve_b_3} and \eqref{eq:gbadmm_solve_beta_3} read, as in \eqref{eq:gbadmm_b_dynamic_0},
\[
b^{k+1}_{ij}=K^k_i\sqrt{v_{ij}x^k_j\beta^k_{ij}}\;e^{U^k_{ij}/2},\qquad \beta^{k+1}_{ij}=L^k_jb^{k+1}_{ij}e^{-U^k_{ij}},\qquad U^{k+1}=U^k+\tau(\beta^{k+1}-b^{k+1}),
\]
where $K^k_i,L^k_j\in(0,1]$, $K^k_i<1$ only if $\sum_jb^{k+1}_{ij}=B_i$, and $L^k_j<1$ only if $\sum_i\beta^{k+1}_{ij}=C_j$. By Theorem \ref{thm:convergence}, $b^k$ and $\beta^k$ converge to an optimal solution $b^\infty$ with allocation $x^\infty$. Let $M^+=\{j:x^\infty_j>0\}$ be the funded projects and $E=\{(i,j):v_{ij}>0,\ j\in M^+\}$. By \ref{cond:K1} of Proposition~\ref{prop:kkt}, $b^\infty_{ij}>0$ for every $(i,j)\in E$; let $\ell_{ij}=\log\bigl(b^\infty_{ij}/(v_{ij}x^\infty_j)\bigr)$ there.

Theorem~\ref{thm:convergence} gives the convergence of $b^k$ and $\beta^k$, but not of the scalings, for two reasons. First, $b^\infty$ fixes only the products $\theta_i\pi_j$ on its edges, so on a balanced group it fixes the factors only up to a common scale (Proposition~\ref{prop:dual_scale}), and Step~3 shows that this scale converges. Second, on an unfunded project a dual optimal solution must satisfy $A_j\le1$, which cannot be inferred from the updates in the limit, because the bids for such a project tend to zero. Step~5 shows this. The other steps obtain the limits directly from the updates.

\emph{Step 1: funded entries.} For $(i,j)\in E$, the quantities $b^{k+1}_{ij}$, $\beta^k_{ij}$, $\beta^{k+1}_{ij}$ and $x^k_j$ converge to positive limits. Taking logarithms in the two updates,
\begin{equation}
\label{eq:scalings_limit}
U^k_{ij}-\log L^k_j=\log\frac{b^{k+1}_{ij}}{\beta^{k+1}_{ij}}\to0,\qquad 2\log K^k_i+U^k_{ij}=\log\frac{(b^{k+1}_{ij})^2}{v_{ij}x^k_j\beta^k_{ij}}\to\ell_{ij},
\end{equation}
and therefore $2\log K^k_i+\log L^k_j\to\ell_{ij}$.

\emph{Step 2: slack constraints.} If agent $i$'s budget is slack at $b^\infty$, then $K^k_i=1$ for all large $k$: otherwise $\sum_jb^{k+1}_{ij}=B_i$ along a subsequence, and hence in the limit. In the same way, $L^k_j=1$ for all large $k$ if $x^\infty_j<C_j$, in particular for every $j\notin M^+$. An agent who values no funded project has a slack budget, so $K^k_i\to1$ for such an agent.

\emph{Step 3: the scalings converge.} Consider the bipartite graph whose nodes are the agents and the funded projects and whose edges are $E$. Its connected components that contain a project are the groups $\Gamma=(N_\Gamma,M_\Gamma)$ of $b^\infty$ (Appendix~\ref{ap:dual_scale}). Every other component is a single agent who values no funded project, which Step~2 covers. Let $\Gamma$ be a group, with edges $E_\Gamma=\{(i,j)\in E:j\in M_\Gamma\}$. Every entry $(i,j)$ with $v_{ij}>0$ of a column $j\in M_\Gamma$, and every funded entry of a row $i\in N_\Gamma$, lies in $E_\Gamma$. By Step~1, the numbers $2\log K^k_i$ on $N_\Gamma$ and $\log L^k_j$ on $M_\Gamma$ have convergent edge sums, $2\log K^k_i+\log L^k_j\to\ell_{ij}$ on $E_\Gamma$. Thus, by Lemma~\ref{lem:edge_sums}(b), the differences $\log L^k_j-\log L^k_{j'}$ with $j,j'\in M_\Gamma$ converge, and if one scaling of $\Gamma$ converges, all of them do. If $\Gamma$ is not balanced, it has an agent with a slack budget or a project below its cap, whose scaling Step~2 fixes at $1$ for all large $k$, so all scalings of $\Gamma$ converge.

Otherwise $\Gamma$ is balanced: every agent of $N_\Gamma$ exhausts its budget, every project of $M_\Gamma$ is at its cap, and $\sum_{i\in N_\Gamma}B_i=\sum_{j\in M_\Gamma}C_j$. Let $\mathcal{U}^k$ be the sum of $U^k_{ij}$ over $E_\Gamma$, and let $L^k_\Gamma=\max_{j\in M_\Gamma}L^k_j\le1$ be the largest cap scaling of the group. By the dual update and the equality above,
\[
\mathcal{U}^{k+1}-\mathcal{U}^k=\tau\sum_{i\in N_\Gamma}\Bigl(B_i-\sum_{j\in M^+}b^{k+1}_{ij}\Bigr)-\tau\sum_{j\in M_\Gamma}\Bigl(C_j-\sum_i\beta^{k+1}_{ij}\Bigr).
\]
The first sum is nonnegative, since $b^{k+1}$ meets the budgets, and each term of the second is nonnegative, since $\beta^{k+1}$ meets the caps, and positive only if $L^k_j=1$. Therefore, $\mathcal{U}^k$ can decrease only if $L^k_\Gamma=1$, which leads us to compare it with $\mathcal{V}^k=\mathcal{U}^k-|E_\Gamma|\log L^k_\Gamma$. The difference $\mathcal{V}^k-\mathcal{U}^k=-|E_\Gamma|\log L^k_\Gamma$ is nonnegative, since $L^k_\Gamma\le1$, and it vanishes when $L^k_\Gamma=1$, in particular whenever $\mathcal{U}^k$ decreases. Unlike $\mathcal{U}^k$, the sequence $\mathcal{V}^k$ does not depend on the common level of the cap scalings of the group, only on their differences:
\[
\mathcal{V}^k=\sum_{(i,j)\in E_\Gamma}\bigl(U^k_{ij}-\log L^k_j\bigr)+\sum_{(i,j)\in E_\Gamma}\min_{j'\in M_\Gamma}\bigl(\log L^k_j-\log L^k_{j'}\bigr).
\]
The first sum tends to zero by \eqref{eq:scalings_limit}, and the differences in the second converge by Lemma~\ref{lem:edge_sums}(b). Hence $\mathcal{V}^k$ converges, to a number $\bar{\mathcal{V}}$. In other words, $\mathcal{U}^k$ stays below a convergent sequence and can decrease only when the two coincide, and we show that this implies convergence. If $\mathcal{U}^k$ decreases at finitely many steps, it is eventually nondecreasing and bounded above by $\sup_k\mathcal{V}^k$, so it converges. Otherwise, at each step $k$ at which it decreases, $\mathcal{U}^k=\mathcal{V}^k$, so
\[
\mathcal{U}^{k+1}\ \ge\ \mathcal{V}^k-\bigl|\mathcal{U}^{k+1}-\mathcal{U}^k\bigr|,
\]
and the right-hand side tends to $\bar{\mathcal{V}}$ along these steps, because the steps of $\mathcal{U}^k$ tend to zero (Lemma~\ref{lem:conv_basic}(b)). Between two such steps, $\mathcal{U}^k$ does not decrease, so it never falls below its value right after the last decrease. Hence $\liminf_k\mathcal{U}^k\ge\bar{\mathcal{V}}$, and since $\mathcal{U}^k\le\mathcal{V}^k\to\bar{\mathcal{V}}$, $\mathcal{U}^k$ converges to $\bar{\mathcal{V}}$. In both cases, $\mathcal{U}^k$ converges, and so does the common level $\log L^k_\Gamma=(\mathcal{U}^k-\mathcal{V}^k)/|E_\Gamma|$. Hence every $\log L^k_j=\log L^k_\Gamma+(\log L^k_j-\log L^k_\Gamma)$ converges, and by Lemma~\ref{lem:edge_sums}(b), so do the scalings $K^k_i$ of $\Gamma$.

\emph{Step 4: $U$ converges.} On $E$, $U^k_{ij}\to\log\bar L_j$ by \eqref{eq:scalings_limit}, so it remains to consider an entry with $v_{ij}>0$ and $j\notin M^+$. For large $k$, $L^k_j=1$ by Step~2, so $\beta^{k+1}_{ij}=b^{k+1}_{ij}e^{-U^k_{ij}}$, and the dual update reads $U^{k+1}_{ij}=g_k(U^k_{ij})$, with $g_k(y)=y+c_k(e^{-y}-1)$ and $c_k=\tau b^{k+1}_{ij}>0$. Let $c_U$ bound $|U^k_{ij}|$ (Lemma~\ref{lem:conv_basic}(a)); since $b^{k+1}_{ij}\to0$, eventually $c_ke^{c_U}<1$. As $g_k(0)=0$, the mean value theorem gives a point $\xi$ between $0$ and $U^k_{ij}$ such that
\[
U^{k+1}_{ij}=g_k'(\xi)\,U^k_{ij}=(1-\varepsilon_k)\,U^k_{ij},\qquad\text{where }0<\varepsilon_k=c_ke^{-\xi}\le c_ke^{c_U}<1.
\]
In other words, each step moves $U^k_{ij}$ toward zero by the fraction $\varepsilon_k$ of its distance to zero, without changing its sign. Thus, from some step $k_1$ on, $U^k_{ij}$ is $U^{k_1}_{ij}$ times a product of factors in $(0,1)$. The product decreases and stays positive, so $U^k_{ij}$ converges. Its limit need not be zero, because the product tends to zero only if $\sum_k\varepsilon_k=\infty$, and $\varepsilon_k\le c_ke^{c_U}$ is summable when the bids $b^{k+1}_{ij}$ are.

\emph{Step 5: dual optimality.} Let $\theta=\bar K^2$ and $\pi=\bar L$, which lie in $(0,1]$ by Steps 2 and 3, and let $A_j=\sum_iv_{ij}\theta_i$. By Step 1, $b^\infty_{ij}=v_{ij}\theta_i\pi_jx^\infty_j$ on $E$, so $\pi_jA_j=1$ for $j\in M^+$. By Step 2 and the rule for $K$ and $L$, $\theta_i<1$ implies that agent $i$'s budget binds at $b^\infty$, and $\pi_j<1$ implies that project $j$ is at its cap. It remains to show $A_j\le1$ for $j\notin M^+$. The idea is that a project with $A_j>1$ would attract increasing bids, which is impossible for an unfunded project. Fix such a project $j$; if no agent values it, then $A_j=0$. Otherwise let $q_i=v_{ij}\theta_i/A_j$, a probability vector over the agents who value $j$, as in the proof of Lemma~\ref{lem:column}, and let $y^k=\sum_iq_i\log b^k_{ij}$, the $q$-weighted average of the logarithms of the bids for $j$. For large $k$, $L^{k-1}_j=1$ by Step~2, so $\beta^k_{ij}=b^k_{ij}e^{-U^{k-1}_{ij}}$, and the logarithm of the $b$-update reads
\[
\log b^{k+1}_{ij}=\log K^k_i+\tfrac12\log\bigl(v_{ij}x^k_jb^k_{ij}\bigr)+\tfrac12\bigl(U^k_{ij}-U^{k-1}_{ij}\bigr).
\]
Averaging with the weights $q_i$, which sum to one, gives
\[
y^{k+1}=\tfrac12y^k+\tfrac12\log x^k_j+\sum_iq_i\Bigl(\log K^k_i+\tfrac12\log v_{ij}+\tfrac12\bigl(U^k_{ij}-U^{k-1}_{ij}\bigr)\Bigr).
\]
By Jensen's inequality for the concave logarithm, $\log x^k_j=\log\sum_iq_i(b^k_{ij}/q_i)\ge y^k-\sum_iq_i\log q_i$. Hence
\[
y^{k+1}-y^k\ \ge\ \sum_iq_i\Bigl(\log K^k_i+\frac12\log\frac{v_{ij}}{q_i}+\frac12\bigl(U^k_{ij}-U^{k-1}_{ij}\bigr)\Bigr)\ \to\ \frac12\sum_iq_i\log\frac{\theta_iv_{ij}}{q_i}=\frac12\log A_j ,
\]
because $K^k_i\to\sqrt{\theta_i}$ and $U^k-U^{k-1}=\tau(\beta^k-b^k)\to\mathbf{0}$ (Lemma~\ref{lem:conv_basic}(b)). If $A_j>1$, then $y^k\to\infty$, which is impossible, since every bid is at most $\bar M$ and hence $y^k\le\log\bar M$. Hence $A_j\le1$. With $\pi_j=1$ for $j\notin M^+$, the factors satisfy \ref{cond:K0}--\ref{cond:K2} together with the feasible $b^\infty$, so $\lambda=-\log\theta$ and $\mu=-\log\pi$ form a dual optimal solution, by the converse in Proposition~\ref{prop:kkt}.

\paragraph{BADMM} The auxiliary variable of BADMM carries the budgets: $\beta^{k+1}_{ij}=L^k_ib^{k+1}_{ij}e^{-U^k_{ij}/\rho}$ by \eqref{eq:badmm_solve_beta_3}, where $L^k_i\le1$ scales row $i$ to its budget (in Steps~1 to~5, $L^k_j$ scales column $j$ to its cap), and the cap multiplier $\mu^k_j$ of the $b$-update enters as $(b^{k+1}_{ij})^{\rho+1}=x^{k+1}_j(\beta^k_{ij})^\rho v_{ij}e^{U^k_{ij}-\mu^k_j}$ by \eqref{eq:badmm_solve_b_3}. Steps 1, 2 and 5 carry over with the roles of rows and columns exchanged, and Step~3 with the change given below. They show that $L^k$ and $\mu^k$ converge, and that $\theta_i=\bar L_i^{\rho}$ and $\pi_j=e^{-\bar\mu_j}=\min\{1,C_j^\rho/(\sum_{i\in N}Z_{ij})^{\rho+1}\}$, with $Z_{ij}$ as in \eqref{eq:badmm_solve_b_5}, evaluated at the limit, are the factors of a dual optimal solution. In Step~5, the logarithm of this $b$-update, averaged with the weights $q_i$ and with Jensen's inequality applied to $\log x^{k+1}_j$, bounds $\rho(y^{k+1}-y^k)$ from below by a quantity that tends to $\log A_j$. On funded projects, $U^k_{ij}\to\rho\log\bar L_i=\log\theta_i$. On an unfunded project, the dual update $U^{k+1}_{ij}=U^k_{ij}+\tau b^{k+1}_{ij}\bigl(L^k_ie^{-U^k_{ij}/\rho}-1\bigr)$ moves $U_{ij}$ toward $\rho\log L^k_i$ instead of zero, and the mean value theorem gives, as in Step~4, $U^{k+1}_{ij}=(1-\varepsilon_k)U^k_{ij}+\varepsilon_k\rho\log L^k_i$ with $0<\varepsilon_k<1$ for large $k$. If $\sum_k\varepsilon_k<\infty$, which holds when $\sum_kb^k_{ij}<\infty$, the increments are summable and $U_{ij}$ converges. Otherwise $U_{ij}$ converges to $\rho\log\bar L_i$, because $U^{k+1}_{ij}-\rho\log\bar L_i=(1-\varepsilon_k)(U^k_{ij}-\rho\log\bar L_i)+\varepsilon_k\rho\log(L^k_i/\bar L_i)$, where the last factor tends to zero and $\sum_k\varepsilon_k=\infty$. Thus, $U^k$ converges for BADMM as well.

The change in Step~3 concerns a balanced group $\Gamma$. With $\mathcal U^k$ the sum of $U^k_{ij}$ over $E_\Gamma$,
\[
\mathcal U^{k+1}-\mathcal U^k=\tau\sum_{j\in M_\Gamma}\Bigl(C_j-\sum_ib^{k+1}_{ij}\Bigr)-\tau\sum_{i\in N_\Gamma}\Bigl(B_i-\sum_{j\in M^+}\beta^{k+1}_{ij}\Bigr).
\]
Both sums are nonnegative, but a term of the second one need not vanish when the budget of agent $i$ binds, because $\beta^{k+1}_{ij}>0$ also on the unfunded projects that agent $i$ values. Therefore, the roles cannot simply be exchanged. Instead, $\mathcal U^k$ can increase only if some project of $M_\Gamma$ is below its cap at $b^{k+1}$, that is, only if $\min_{j\in M_\Gamma}\mu^k_j=0$. By the logarithm of the $b$-update, $U^k_{ij}-\mu^k_j$ converges on $E_\Gamma$, and $U^k_{ij}-\rho\log L^k_i\to0$ there by Step~1. Hence the numbers $\rho\log L^k_i$ on $N_\Gamma$ and $-\mu^k_j$ on $M_\Gamma$ have convergent edge sums, so the differences $\mu^k_j-\mu^k_{j'}$ within the group converge (Lemma~\ref{lem:edge_sums}(b)), and so does
\[
\mathcal U^k-|E_\Gamma|\min_{j'\in M_\Gamma}\mu^k_{j'}=\sum_{(i,j)\in E_\Gamma}\bigl(U^k_{ij}-\mu^k_j\bigr)+\sum_{(i,j)\in E_\Gamma}\Bigl(\mu^k_j-\min_{j'\in M_\Gamma}\mu^k_{j'}\Bigr).
\]
This sequence lies below $\mathcal U^k$, since $\mu^k\ge\mathbf{0}$, and equals it whenever $\mathcal U^k$ increases. Thus, $\mathcal U^k$ stays above a convergent sequence and can increase only when the two coincide, and the argument of Step~3 with the inequalities reversed shows that $\mathcal U^k$ converges. Hence $\min_{j\in M_\Gamma}\mu^k_j$ converges, and with it every $\mu^k_j$ and every $L^k_i$ of the group.

\paragraph{Discussion.} For LBADMM, the square comes from the half step. The $b$-update takes a geometric mean of the bid $v_{ij}x^k_j$ and $\beta^k_{ij}$, so its budget multiplier enters with exponent $1/2$. On unfunded projects, the dual variable $U$ also converges, but its limit is not a price, since it depends on the path of the iterations.

\section{Experimental details}
\label{ap:implementation_details}

\paragraph{Hardware and software.} We ran all experiments on one machine with an Intel i7-13700K processor ($16$ cores) and $32$ GB of memory under Windows 11, with $16$ threads for every method. The first-order methods and the Newton method are implemented in Python $3.13.9$ with NumPy $2.3.5$, SciPy $1.16.3$ and compiled kernels in Numba $0.62.1$ that are parallel over the agents and operate on the nonzero valuations only. The iterates of the first-order methods do not depend on the number of threads, and the kernels are compiled before any clock starts. MOSEK \cite{mosek} $11.1.10$ is called through its own Fusion interface on the exponential-cone model of \eqref{eq:lindahl_eq} with one cone per nonzero valuation, which is the model of \cite{kroer2025computing}. The comparison of conic solvers in Table~\ref{tab:solvers} also uses MOSEK through CVXPY, COPT \cite{copt} $8.0.3$ through its own interface and through CVXPY, and Clarabel \cite{Clarabel_2024} $0.11.1$, ECOS \cite{Domahidi2013ecos} $2.0.14$ and SCS \cite{odonoghue2016conic} $3.2.11$ through CVXPY \cite{diamond2016cvxpy} $1.8.2$.

\paragraph{Methods and parameters.} We tuned every method on separate instances, namely three dense and four sparse random instances with $n=5{,}000$ and $m=200$, drawn with seeds that no reported instance uses. We then fixed the chosen settings for all reported experiments, including the elections.
\begin{itemize}[leftmargin=*,itemsep=1pt,topsep=2pt]
\item \emph{MD-scaling} stops its scaling at the residual $10^{-4}$, and \emph{MD-scaling (1 round)} takes one round per step. Both start from $x^0=C/2$.
\item \emph{MD-Newton} uses $k_0=20$ steps of MD-scaling (1 round) before its first Newton attempt and doubles the number of steps after a failed attempt. A Newton attempt checks the sign conditions \eqref{eq:face_signs} after every step and takes at most $300$ steps (Appendix~\ref{ap:newton_reduction}). Its time includes both phases and the final scaling. We chose $k_0$ on the tuning instances and on approval versions of the sparse ones (Table~\ref{tab:warmup}). A variant that solves the system of every face to convergence before it changes the face reaches the same points with more Newton steps (Appendix~\ref{ap:newton_reduction}).
\item \emph{LBADMM} uses $\rho=\rho_b=1$ and \emph{BADMM} uses $\rho=0.2$, both with the adaptive dual step size $\tau_k=\rho B_h(\beta^{k+1},b^{k+1})/\|\beta^{k+1}-b^{k+1}\|_F^2$ of Remark~\ref{rem:tau_selection}, with no constant added to the denominator, because an absolute constant would make the step depend on the units of $B$ and $C$. If $\beta^{k+1}=b^{k+1}$, the dual variable remains unchanged, and the step keeps its previous value. Both start from $b^0_{ij}=\beta^0_{ij}=\min\{\min_iB_i/m,\min_jC_j/n\}$ on $S$ and $U^0=\mathbf{0}$.
\item \emph{ADMM} solves the scalar equation of each column (Appendix~\ref{ap:admm}) by Halley's method to the tolerance $10^{-12}$ and adapts its penalty parameter by residual balancing \cite{boyd2011distributed}, starting from $\rho=0.2$.
\item \emph{Frank--Wolfe} uses an exact line search. Its linear subproblem is built once and solved again at every iteration by the warm-started primal simplex method of Gurobi \cite{gurobi}.
\item \emph{MOSEK} runs with its conic tolerances (relative gap, primal and dual feasibility, complementarity) set to $10^{-6}$ and at their default $10^{-8}$, with a time limit of $1{,}200$ seconds on the random instances and $1{,}800$ seconds on the elections. The time that we report for an accuracy level is that of its fastest solve that reaches the level, as measured by the objective gap or the equilibrium gap.
\end{itemize}

\paragraph{Evaluation.} We record the objective value of a method at its first iteration, at every $20$th iteration and when it stops, and for Frank--Wolfe at every iteration. The iterates of MD-scaling are feasible, and the evaluation of their objective value is not included in the times. The iterates of the splitting methods are first made feasible by one scaling pass over the rows and one over the columns, and the time of this pass and of the evaluation counts toward the running time. For the iterates of LBADMM and BADMM, which already satisfy one family of constraints, the pass is the exact KL projection onto $\mathcal{B}$. The curves of the objective gap show the best value found so far. The equilibrium gap is that of the point that a method would return at the time of the checkpoint (Section~\ref{sec:numerical}), which for the splitting methods is the best point found so far.
The evaluation of the equilibrium gap is not included in the times, whereas the final feasibility repair of MD-Newton is. MD-Newton is evaluated during its warm-up, like MD-scaling, and at the moment it returns, and the points that MOSEK returns are evaluated in the same way. The time budgets are those of Section~\ref{sec:numerical}, rounded up to two significant digits. The budget of the large-scale study is fixed, since MOSEK does not fit in the memory of our machine there. The reference value $f^*$ of an instance comes from the reference run of Section~\ref{sec:numerical}. It is an upper bound on the optimal value, and \eqref{eq:dual_gap} bounds the difference. At the point and the multipliers that MD-Newton returns, $f(b)+\mathcal D(\lambda)$ is at most $7.4\cdot10^{-14}\sum_iB_i$ on every instance, so the reference value is within this distance of the optimal value. Objective gaps below $10^{-14}$ are reported as $10^{-14}$.

\paragraph{Instances.} The random families are drawn as described in Section~\ref{sec:numerical}, with $\sum_jC_j=1.25\sum_iB_i$ unless stated otherwise. The dense family is cap-sufficient, whereas the sparse and approval families are not; however, on all of their instances every agent exhausts its budget at the optimum, with $\theta_i\le0.005$, so by Remark~\ref{rem:diag_scale_posterior} every coding of the approvals by a number above one gives the same optimal solutions.
The sweeps of Appendix~\ref{ap:more_results} vary one parameter of the sparse family, namely the number of agents, the ratio $\sum_jC_j/\sum_iB_i$, or the density.

\subsection{Elections}
\label{ap:real_data_information}

Table~\ref{table:data_information} lists the ten elections, which we chose from Pabulib \cite{faliszewski2023participatory} to cover a range of sizes. Their ballots are approvals: we set $v_{ij}=2$ if voter $i$ approves project $j$ and $v_{ij}=0$ otherwise, which meets the normalization $v_{ij}>1$. The cap $C_j$ is the cost of project $j$, and the election's budget is divided equally among the voters, which reflects equal voting power. We treat the projects as divisible, so the experiment evaluates the divisible model on real approval graphs and costs, not the choice of a set of winning projects. Section~\ref{sec:coding} discusses how this coding affects the optimal solution. We use the ballots as published, without merging identical ones. In every election, the columns of $v$ are linearly independent, so the optimal solution is unique (Corollary~\ref{cor:unique_solution}), and no election is cap-sufficient.

In Wroc{\l}aw 2015, every voter approves exactly one project, so \eqref{eq:lindahl_eq} separates over the projects, and its optimal solution is known in closed form: project $j$ receives $x_j=\min\{C_j,\sum_{i\in N_j}B_i\}$, split equally among its voters. We use this election as an exact test. The allocation that MD-Newton returns agrees with the formula up to $3\cdot10^{-14}$ of the caps.
The largest election with overlapping ballots is Warszawa 2023, with \expnum{datasets.poland-warszawa-2023.n} voters and \expnum{datasets.poland-warszawa-2023.nnz} approvals. There, MD-Newton returns in $0.046$ seconds, and MOSEK in $117$ and $126$ seconds at its two tolerances.

\section{Additional experimental results}
\label{ap:more_results}

\begin{figure}[ht]
\centering
\includegraphics[width=\textwidth]{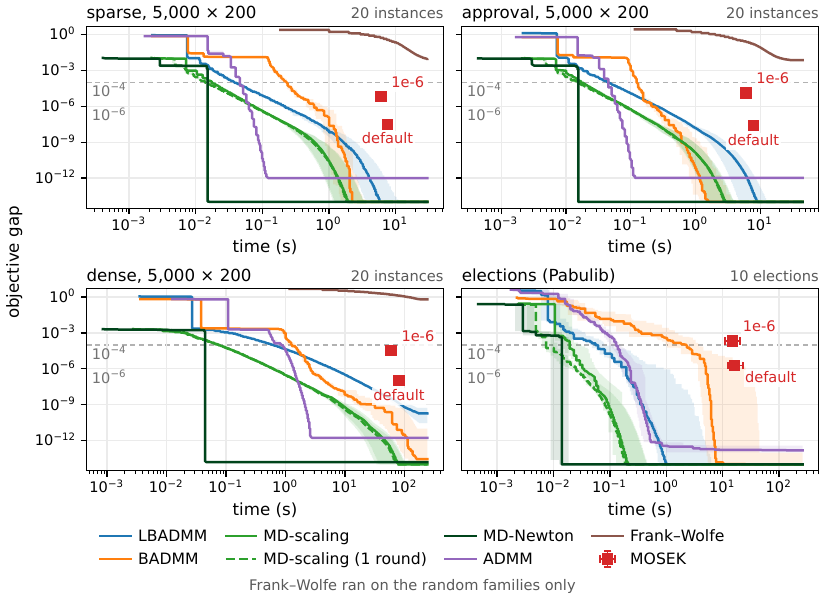}\\[4pt]
\includegraphics[width=\textwidth]{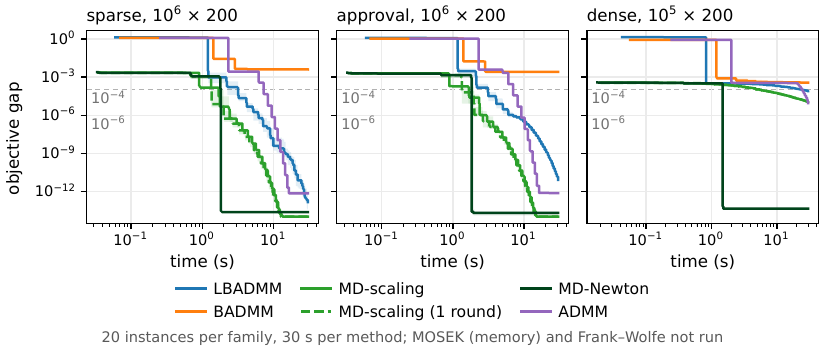}
\caption{Objective gap against time, as in Figures~\ref{fig:overview} and~\ref{fig:overview_large}.}
\label{fig:overview_gap}
\end{figure}

\paragraph{Objective gap.} Table~\ref{tab:main_gap} and Figure~\ref{fig:overview_gap} repeat Table~\ref{tab:main_cert} and Figure~\ref{fig:overview} for the objective gap. By this measure too, MD-Newton is the fastest method to $10^{-6}$ on every family. To the objective gap $10^{-4}$, the one-round version of capped proportional response is the fastest on the sparse and approval families and on the elections, and MD-Newton on the dense family. The reason is the short warm-up of MD-Newton. After its $20$ steps of proportional response, the gap is still about $10^{-3}$, with a median of $2.5\cdot10^{-3}$ on the sparse family and $6\cdot10^{-4}$ on the elections. Proportional response alone reaches $10^{-4}$ there after $50$ to $100$ of its cheap steps, a little before the Newton phase of MD-Newton ends. That phase, $5$ to $8$ Newton steps, takes more time than these steps, but it brings the gap directly to about $10^{-14}$, whereas proportional response alone needs about $600$ steps for the gap $10^{-6}$ on the sparse family and about $3{,}700$ on the dense one. The equilibrium gap decreases later than the objective gap, so by the equilibrium gap MD-Newton is the fastest at $10^{-4}$ as well (Table~\ref{tab:main_cert}).
The times to the equilibrium gap $10^{-6}$ in Table~\ref{tab:large} are those of the first checkpoint at which it is at most this level, so they are upper bounds. For MD-Newton, this checkpoint is the one at which it returns.

\begin{table}[ht]
\caption{Median time in seconds until the objective gap is at most $10^{-4}$ and $10^{-6}$; notation as in Table~\ref{tab:main_cert}. MD-Newton solves to full accuracy, so its times for the two levels coincide, here and in Table~\ref{tab:main_cert}.}
\label{tab:main_gap}
\centering
\resizebox{\textwidth}{!}{\begin{tabular}{lrrrrrrrr}
\toprule
 & \multicolumn{2}{c}{random sparse} & \multicolumn{2}{c}{random approval} & \multicolumn{2}{c}{random dense} & \multicolumn{2}{c}{Pabulib} \\
\cmidrule(lr){2-3}\cmidrule(lr){4-5}\cmidrule(lr){6-7}\cmidrule(lr){8-9}
Method & $10^{-4}$ & $10^{-6}$ & $10^{-4}$ & $10^{-6}$ & $10^{-4}$ & $10^{-6}$ & $10^{-4}$ & $10^{-6}$ \\
\midrule
LBADMM & 0.038 & 0.22 & 0.044 & 0.26 & 0.60 & 6.1 & 0.058 & 0.35 \\
BADMM & 0.23 & 0.60 & 0.12 & 0.22 & 1.3 & 2.6 & 2.2 & 5.0 \\
MD-scaling & 0.017 & 0.074 & 0.017 & 0.082 & 0.074 & 0.62 & 0.020 & 0.040 \\
MD-scaling (1 round) & \textbf{0.014} & 0.071 & \textbf{0.014} & 0.079 & 0.074 & 0.62 & \textbf{0.0087} & 0.024 \\
MD-Newton & 0.015 & \textbf{0.015} & 0.015 & \textbf{0.015} & \textbf{0.044} & \textbf{0.044} & 0.014 & \textbf{0.014} \\
ADMM & 0.045 & 0.063 & 0.044 & 0.062 & 0.85 & 1.4 & 0.14 & 0.23 \\
Frank--Wolfe & $\infty$\,{\scriptsize(0/20)} & $\infty$\,{\scriptsize(0/20)} & $\infty$\,{\scriptsize(0/20)} & $\infty$\,{\scriptsize(0/20)} & $\infty$\,{\scriptsize(0/20)} & $\infty$\,{\scriptsize(0/20)} & -- & -- \\
MOSEK & 6.1 & 7.6 & 6.0 & 7.9 & 59 & 80 & 16 & $\infty$\,{\scriptsize(2/10)} \\
\bottomrule
\end{tabular}
}
\end{table}

\begin{figure}[ht]
\centering
\includegraphics[width=\textwidth]{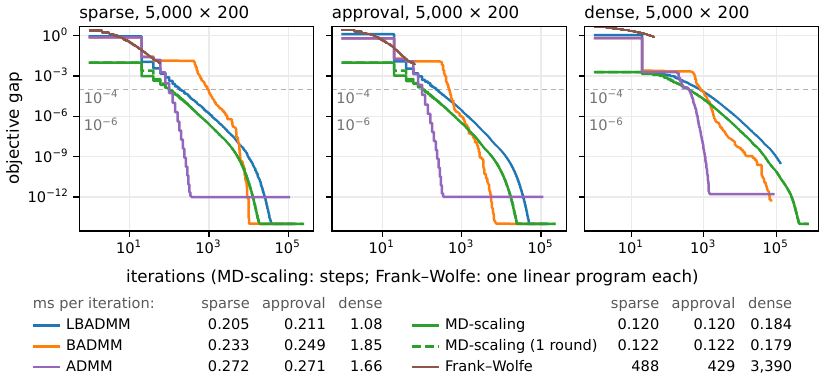}
\caption{Objective gap against the number of iterations on the random families (medians over $20$ instances). The table under the panels gives the time per iteration in milliseconds.}
\label{fig:iterations}
\end{figure}

\begin{figure}[ht]
\centering
\includegraphics[width=.7\textwidth]{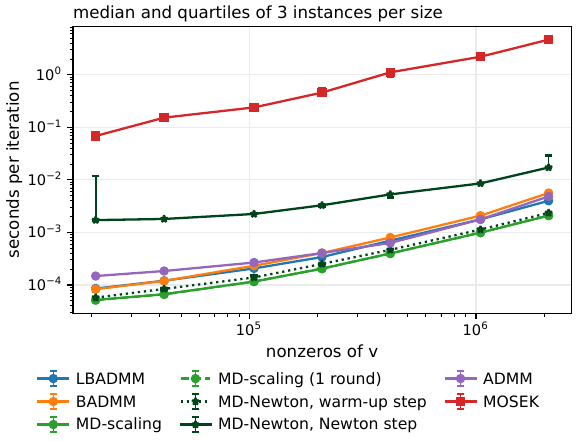}
\caption{Time per iteration against the number of nonzero valuations (size sweep of the sparse family). For MD-Newton, its warm-up steps and its Newton steps are shown separately, each phase's time divided by its number of steps ($4$ to $6$ Newton steps here); for MOSEK, an iteration is an interior-point iteration.}
\label{fig:per_iteration}
\end{figure}

\paragraph{Progress per iteration.} Figure~\ref{fig:iterations} plots the objective gap against the number of iterations on the random families, and Figure~\ref{fig:per_iteration} the time per iteration against the size. ADMM needs the fewest iterations at high accuracy. A likely reason is that it removes the unfunded projects exactly, which Proposition~\ref{prop:admm_zero} proves for a fixed penalty parameter, whereas our runs adapt it. A step of capped proportional response is the cheapest, and it is several times cheaper than an iteration of the other methods on dense instances, where every agent values every project. Frank--Wolfe makes \expnum{frank-wolfe.sparse.iterations} to \expnum{frank-wolfe.approval.iterations} iterations in $30$ seconds on the sparse and approval families and \expnum{frank-wolfe.dense.iterations} in \expnum{frank-wolfe.dense.budget} seconds on the dense one, and ends at objective gaps between \expnum{frank-wolfe.approval.final-gap} and \expnum{frank-wolfe.dense.final-gap} (Table~\ref{tab:fw}). MD-scaling reaches these gaps within \expnum{frank-wolfe.sparse.md-time-to-fw-gap} seconds. Frank--Wolfe thus makes little progress per iteration, even with exact solutions of its linear subproblems. The curvature of $f$ is unbounded near the unfunded projects, which are the zeros of the optimal solution, so its curvature constant is infinite.

\begin{table}[ht]
\caption{Frank--Wolfe on the random families, with MD-scaling for comparison: the objective gap of MD-scaling at its last recorded step (every $20$ steps) that does not exceed the number of iterations of Frank--Wolfe, and the time that MD-scaling needs to reach the final objective gap of Frank--Wolfe.}
\label{tab:fw}
\centering
\resizebox{\textwidth}{!}{\begin{tabular}{lrrrrrrr}
\toprule
 & \multicolumn{5}{c}{Frank--Wolfe} & \multicolumn{2}{c}{MD-scaling} \\
\cmidrule(lr){2-6}\cmidrule(lr){7-8}
 & & & & final & final & obj.\ gap after & time to Frank--Wolfe's \\
Family & run (s) & iterations & s / iteration & obj.\ gap & eq.\ gap & as many steps & final obj.\ gap (s) \\
\midrule
random sparse & 30 & 62 & 0.49 & $9.1\times10^{-3}$ & 0.13 & $2.3\times10^{-4}$ & 0.0070 \\
random approval & 30 & 70 & 0.43 & $7.2\times10^{-3}$ & 0.12 & $2.6\times10^{-4}$ & 0.0069 \\
random dense & 170 & 50 & 3.4 & $6.5\times10^{-1}$ & 0.30 & $1.1\times10^{-3}$ & 0.0027 \\
\bottomrule
\end{tabular}
}
\end{table}

\begin{figure}[ht]
\centering
\includegraphics[width=.49\textwidth]{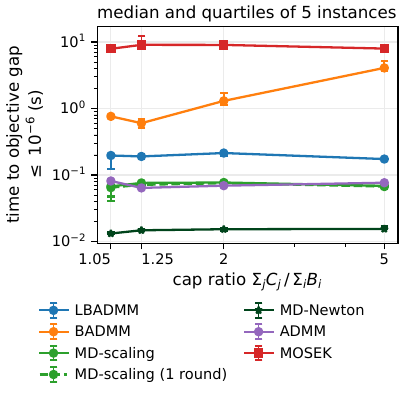}\hfill
\includegraphics[width=.49\textwidth]{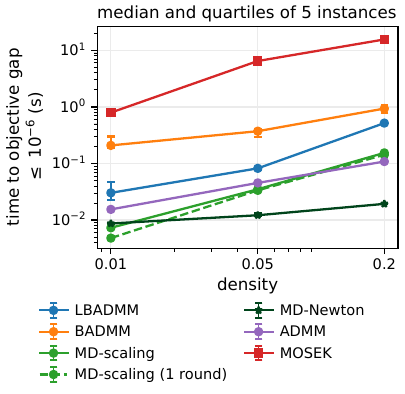}
\caption{Median time to the objective gap $10^{-6}$ against the ratio $\sum_jC_j/\sum_iB_i$ (left) and against the density (right).}
\label{fig:sweeps}
\end{figure}

\paragraph{Sweeps.} Tables~\ref{tab:sweep_size}--\ref{tab:sweep_density} and Figure~\ref{fig:sweeps} vary the size, the tightness of the caps and the density of the sparse family, with three instances per size and five per value of the other two parameters. MD-Newton is the fastest method by both measures in every column except the density $0.01$, where an agent values three projects on average. There, capped proportional response alone reaches the objective gap $10^{-6}$ in \expnum{sweep-density-gap.md-scaling-1-round.density-0-01} seconds and the equilibrium gap $10^{-6}$ in \expnum{sweep-density-cert.md-scaling-1-round.density-0-01} seconds, before MD-Newton returns after \expnum{sweep-density-gap.md-newton.density-0-01} seconds. In the size sweep, the time to the objective gap $10^{-6}$ grows at most about linearly with the number of nonzero valuations. Looser caps slow down BADMM, whose time to this gap grows from \expnum{sweep-caps-gap.badmm.cap-ratio-1-25} seconds at the ratio $1.25$ to \expnum{sweep-caps-gap.badmm.cap-ratio-5} seconds at the ratio $5$, while the times of the other methods to this gap change little. MOSEK misses the objective gap $10^{-6}$ on one instance of the size sweep and on one of the cap sweep, and none of its solutions has an equilibrium gap of at most $10^{-6}$.

\paragraph{Levels not reached.} Apart from Frank--Wolfe and MOSEK (Section~\ref{sec:numerical}), the methods miss an accuracy level in only a few experiments. Outside the large-scale study, this happens only for the equilibrium gap and only with the splitting methods. BADMM misses the equilibrium gap $10^{-6}$ on two elections, Warszawa 2023 and Warszawa 2020 Ursyn{\'o}w, and on two instances of the cap sweep, with the ratios $2$ and $5$, and on three of these four also the equilibrium gap $10^{-4}$ (Tables~\ref{tab:main_cert} and \ref{tab:sweep_caps}). In all four cases, its best equilibrium gap still improved by a factor between $18$ and $165$ during the second half of its time. For instance, on Ursyn{\'o}w it decreased from $1.8\cdot10^{-3}$ after half of the $36$ seconds to $1.003\cdot10^{-4}$ at the end. LBADMM misses the equilibrium gap $10^{-6}$ on Warszawa 2023, where it progresses slowly: its objective gap decreases from $1.5\cdot10^{-6}$ after $13$ seconds to $2.6\cdot10^{-7}$ after $260$ seconds, while its equilibrium gap stays between $1.3\cdot10^{-5}$ and $8.0\cdot10^{-5}$ from $21$ seconds on.

In the large-scale study, LBADMM, ADMM and both versions of capped proportional response miss $10^{-6}$ on the dense family (Table~\ref{tab:large}). However, their objective gaps still decreased during the second half of the $30$ seconds, by median factors between $2$ and $38$. BADMM, in contrast, ends on every large family with almost the same objective gap as after half of its time, with medians of $4.0\cdot10^{-3}$, $2.6\cdot10^{-3}$ and $3.7\cdot10^{-4}$ on the sparse, approval and dense families. On the sparse family, which we examined in detail, this is an initial plateau. The likely reason is that the dual variable of BADMM starts at zero and has to reach $\log\theta_i$ on the funded projects (Proposition~\ref{prop:lbadmm_prices}), while the agent factors $\theta_i$ decrease with the number of agents. On instances drawn like the large sparse family with $5{,}000$ to $10^6$ agents, the median of $\log\theta_i$ decreases from $-8.0$ to $-13.3$, and the number of iterations that BADMM requires before its objective gap falls below $10^{-3}$ increases from $640$ to $1{,}140$. With $10^6$ agents, these iterations take about $80$ seconds, whereas BADMM performs about $420$ iterations in $30$ seconds. Afterwards, its objective gap keeps decreasing, to $10^{-4}$ after $1{,}360$ iterations and to $8.2\cdot10^{-6}$ after $3{,}000$.

\begin{table}[ht]
\caption{Size sweep: median time in seconds to the objective gap $10^{-6}$ (top) and to the equilibrium gap $10^{-6}$ (bottom).}
\label{tab:sweep_size}
\centering
\resizebox{.9\textwidth}{!}{\begin{tabular}{lrrrrrrr}
\toprule
voters $n$ & 1{,}000 & 2{,}000 & 5{,}000 & 10{,}000 & 20{,}000 & 50{,}000 & 100{,}000 \\
nonzeros & 21k & 42k & 105k & 209k & 418k & 1.0M & 2.1M \\
\midrule
LBADMM & 0.084 & 0.096 & 0.23 & 0.28 & 0.42 & 0.44 & 0.89 \\
BADMM & 0.14 & 0.60 & 1.0 & 0.81 & 1.6 & 5.3 & 12 \\
MD-scaling & 0.037 & 0.042 & 0.071 & 0.093 & 0.12 & 0.13 & 0.23 \\
MD-scaling (1 round) & 0.036 & 0.037 & 0.069 & 0.084 & 0.11 & 0.11 & 0.20 \\
MD-Newton & \textbf{0.011} & \textbf{0.011} & \textbf{0.014} & \textbf{0.020} & \textbf{0.030} & \textbf{0.056} & \textbf{0.12} \\
ADMM & 0.028 & 0.038 & 0.063 & 0.10 & 0.17 & 0.41 & 0.95 \\
MOSEK & 2.0 & 4.4 & 7.7 & 15 & 39 & 74\,{\scriptsize(2/3)} & 154 \\
\bottomrule
\end{tabular}
}\\[6pt]
\resizebox{.9\textwidth}{!}{\begin{tabular}{lrrrrrrr}
\toprule
voters $n$ & 1{,}000 & 2{,}000 & 5{,}000 & 10{,}000 & 20{,}000 & 50{,}000 & 100{,}000 \\
nonzeros & 21k & 42k & 105k & 209k & 418k & 1.0M & 2.1M \\
\midrule
LBADMM & 0.20 & 0.40 & 0.83 & 0.89 & 1.8 & 1.1 & 2.6 \\
BADMM & 0.19 & 0.86 & 2.7 & 1.2 & 2.6 & 6.4 & 26 \\
MD-scaling & 0.085 & 0.13 & 0.24 & 0.26 & 0.51 & 0.37 & 0.59 \\
MD-scaling (1 round) & 0.075 & 0.13 & 0.34 & 0.25 & 0.52 & 0.25 & 0.54 \\
MD-Newton & \textbf{0.011} & \textbf{0.011} & \textbf{0.014} & \textbf{0.020} & \textbf{0.030} & \textbf{0.056} & \textbf{0.12} \\
ADMM & 0.041 & 0.046 & 0.074 & 0.12 & 0.22 & 0.55 & 1.3 \\
MOSEK & $\infty$\,{\scriptsize(0/3)} & $\infty$\,{\scriptsize(0/3)} & $\infty$\,{\scriptsize(0/3)} & $\infty$\,{\scriptsize(0/3)} & $\infty$\,{\scriptsize(0/3)} & $\infty$\,{\scriptsize(0/3)} & $\infty$\,{\scriptsize(0/3)} \\
\bottomrule
\end{tabular}
}
\end{table}

\begin{table}[ht]
\caption{Cap sweep: median time in seconds to the objective gap $10^{-6}$ (left) and to the equilibrium gap $10^{-6}$ (right).}
\label{tab:sweep_caps}
\centering
\resizebox{.49\textwidth}{!}{\begin{tabular}{lrrrr}
\toprule
$\sum_j C_j / \sum_i B_i$ & 1.05 & 1.25 & 2 & 5 \\
nonzeros & 104k & 104k & 104k & 104k \\
\midrule
LBADMM & 0.20 & 0.19 & 0.21 & 0.17 \\
BADMM & 0.76 & 0.60 & 1.3 & 4.1 \\
MD-scaling & 0.067 & 0.076 & 0.077 & 0.069 \\
MD-scaling (1 round) & 0.065 & 0.071 & 0.075 & 0.067 \\
MD-Newton & \textbf{0.013} & \textbf{0.015} & \textbf{0.015} & \textbf{0.015} \\
ADMM & 0.081 & 0.064 & 0.069 & 0.077 \\
MOSEK & 7.9 & 9.1 & 9.1\,{\scriptsize(4/5)} & 8.0 \\
\bottomrule
\end{tabular}
}\hfill
\resizebox{.49\textwidth}{!}{\begin{tabular}{lrrrr}
\toprule
$\sum_j C_j / \sum_i B_i$ & 1.05 & 1.25 & 2 & 5 \\
nonzeros & 104k & 104k & 104k & 104k \\
\midrule
LBADMM & 0.46 & 0.64 & 0.77 & 1.1 \\
BADMM & 0.77 & 0.70 & 2.9\,{\scriptsize(4/5)} & 7.3\,{\scriptsize(4/5)} \\
MD-scaling & 0.15 & 0.22 & 0.33 & 0.35 \\
MD-scaling (1 round) & 0.13 & 0.21 & 0.33 & 0.35 \\
MD-Newton & \textbf{0.013} & \textbf{0.015} & \textbf{0.015} & \textbf{0.015} \\
ADMM & 0.13 & 0.076 & 0.076 & 0.12 \\
MOSEK & $\infty$\,{\scriptsize(0/5)} & $\infty$\,{\scriptsize(0/5)} & $\infty$\,{\scriptsize(0/5)} & $\infty$\,{\scriptsize(0/5)} \\
\bottomrule
\end{tabular}
}
\end{table}

\begin{table}[ht]
\caption{Density sweep: median time in seconds to the objective gap $10^{-6}$ (left) and to the equilibrium gap $10^{-6}$ (right).}
\label{tab:sweep_density}
\centering
\resizebox{.42\textwidth}{!}{\begin{tabular}{lrrr}
\toprule
density & 0.01 & 0.05 & 0.2 \\
nonzeros & 15k & 55k & 204k \\
\midrule
LBADMM & 0.030 & 0.082 & 0.52 \\
BADMM & 0.21 & 0.37 & 0.94 \\
MD-scaling & 0.0073 & 0.035 & 0.15 \\
MD-scaling (1 round) & \textbf{0.0048} & 0.034 & 0.14 \\
MD-Newton & 0.0087 & \textbf{0.012} & \textbf{0.019} \\
ADMM & 0.015 & 0.045 & 0.11 \\
MOSEK & 0.79 & 6.5 & 16 \\
\bottomrule
\end{tabular}
}\hfill
\resizebox{.42\textwidth}{!}{\begin{tabular}{lrrr}
\toprule
density & 0.01 & 0.05 & 0.2 \\
nonzeros & 15k & 55k & 204k \\
\midrule
LBADMM & 0.055 & 0.47 & 1.5 \\
BADMM & 0.24 & 0.49 & 1.8 \\
MD-scaling & 0.0098 & 0.14 & 0.40 \\
MD-scaling (1 round) & \textbf{0.0053} & 0.18 & 0.40 \\
MD-Newton & 0.0087 & \textbf{0.012} & \textbf{0.019} \\
ADMM & 0.025 & 0.072 & 0.19 \\
MOSEK & $\infty$\,{\scriptsize(0/5)} & $\infty$\,{\scriptsize(0/5)} & $\infty$\,{\scriptsize(0/5)} \\
\bottomrule
\end{tabular}
}
\end{table}

\paragraph{Conic solvers.} Table~\ref{tab:solvers} compares seven combinations of a conic solver and an interface at their default tolerances on the tuning instances. MOSEK through its own interface is the fastest on the dense instances, and, apart from SCS, the solvers are close to each other on the sparse ones. The median equilibrium gap is above $10^{-6}$ for every solver, although most reach objective gaps between $10^{-6}$ and $10^{-8}$. In the main comparison, every solve of MOSEK on the random families and on the elections ends with the status optimal. This comparison is the reason why the reported experiments use MOSEK through its own interface.

\begin{table}[ht]
\caption{Conic solvers at their default tolerances on the tuning instances: solver-reported time, objective gap and equilibrium gap of the returned point. Medians over the solves that returned a point, with $(k/N)$ when only $k$ of $N$ did. SCS stops at its time limit of $600$ seconds.}
\label{tab:solvers}
\centering
\resizebox{.85\textwidth}{!}{\begin{tabular}{lrrrrrr}
\toprule
 & \multicolumn{3}{c}{tuning dense (1M nonzeros)} & \multicolumn{3}{c}{tuning sparse (105k nonzeros)} \\
\cmidrule(lr){2-4}\cmidrule(lr){5-7}
Method & time (s) & obj.\ gap & eq.\ gap & time (s) & obj.\ gap & eq.\ gap \\
\midrule
MOSEK (own API) & \textbf{92} & $3.3\times10^{-7}$ & $2.7\times10^{-5}$ & 9.9 & $3.9\times10^{-8}$ & $2.2\times10^{-5}$ \\
MOSEK via CVXPY & 251 & $3.4\times10^{-9}$ & $2.5\times10^{-5}$ & 11 & $1.6\times10^{-7}$ & $2.5\times10^{-5}$ \\
COPT (own API) & 496 & $2.8\times10^{-7}$ & $1.4\times10^{-4}$ & 7.0 & $4.0\times10^{-8}$ & $2.4\times10^{-5}$ \\
COPT via CVXPY & 147 & $1.6\times10^{-5}$ & $6.9\times10^{-4}$ & \textbf{6.3} & $2.1\times10^{-6}$ & $2.0\times10^{-4}$ \\
Clarabel via CVXPY & 255 & $4.6\times10^{-7}$ & $9.1\times10^{-6}$ & 6.6\,{\scriptsize(3/4)} & $1.1\times10^{-7}$ & $9.3\times10^{-6}$ \\
ECOS via CVXPY & 141 & $4.0\times10^{-6}$ & $1.2\times10^{-5}$ & 6.4 & $2.5\times10^{-8}$ & $1.1\times10^{-6}$ \\
SCS via CVXPY & 606 & $6.2\times10^{-2}$ & $1.5\times10^{-1}$ & 600 & $6.0\times10^{-5}$ & $3.5\times10^{-1}$ \\
\bottomrule
\end{tabular}
}
\end{table}

\paragraph{The warm-up of MD-Newton.} Table~\ref{tab:warmup} shows how MD-Newton behaves with $k_0=0$, $10$, $20$, $50$ and $100$ steps of capped proportional response before its first Newton attempt. These are five of the eleven values, from $0$ to $1{,}000$, that we tested on the tuning instances and on the ten elections. Newton's method converged in all cases, and at the first attempt in all but two. On Wroc{\l}aw 2015, where every voter approves a single project, it needed two attempts without any step of proportional response and three after two steps. The first attempts fail numerically: because of rounding, Newton's method cycles between two inconsistent faces until no step size of the damped step reduces the residual; after the warm-up, the first face classifies the agents and projects correctly, and Newton's method converges from it. Thus, the warm-up is not needed for convergence on these instances, but it makes the first attempt reliable, and it is cheap. On the random families, the time is almost flat from $k_0=0$ to $k_0=20$. On the elections, the first ten steps halve the number of Newton steps, from $16$ to $8.5$. A long warm-up costs more time than the Newton steps that it saves. We use $k_0=20$, which was within $14$ percent of the best tested value on every tuning instance, a smaller margin than that of any other tested value.

\begin{table}[ht]
\caption{MD-Newton with $k_0$ steps of capped proportional response before its first Newton attempt: time in seconds until it returns, and number of Newton steps (``steps''). Medians over the tuning instances and the approval versions of the sparse ones (four sparse, four approval and three dense instances) and over the ten elections; the time on an instance is the best of five repetitions.}
\label{tab:warmup}
\centering
\begin{tabular}{rrrrrrrrr}
\toprule
 & \multicolumn{2}{c}{sparse} & \multicolumn{2}{c}{approval} & \multicolumn{2}{c}{dense} & \multicolumn{2}{c}{elections} \\
\cmidrule(lr){2-3}\cmidrule(lr){4-5}\cmidrule(lr){6-7}\cmidrule(lr){8-9}
$k_0$ & time & steps & time & steps & time & steps & time & steps \\
\midrule
0 & \textbf{0.011} & 7 & \textbf{0.011} & 7 & 0.052 & 10 & 0.020 & 16 \\
10 & \textbf{0.011} & 6 & \textbf{0.011} & 6 & 0.049 & 10 & \textbf{0.011} & 8.5 \\
20 & \textbf{0.011} & 5 & \textbf{0.011} & 5 & \textbf{0.046} & 9 & 0.013 & 8 \\
50 & 0.014 & 5 & 0.015 & 5 & 0.048 & 8 & 0.017 & 7 \\
100 & 0.020 & 5 & 0.019 & 5 & 0.052 & 7 & 0.023 & 6 \\
\bottomrule
\end{tabular}
\end{table}

\begin{figure}[ht]
\centering
\includegraphics[width=.49\textwidth]{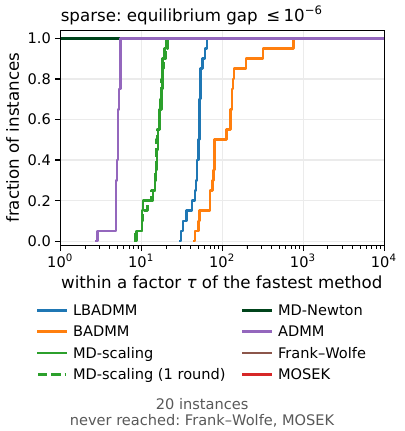}\hfill
\includegraphics[width=.49\textwidth]{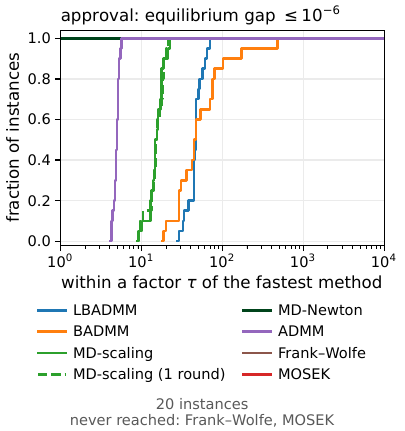}\\
\includegraphics[width=.49\textwidth]{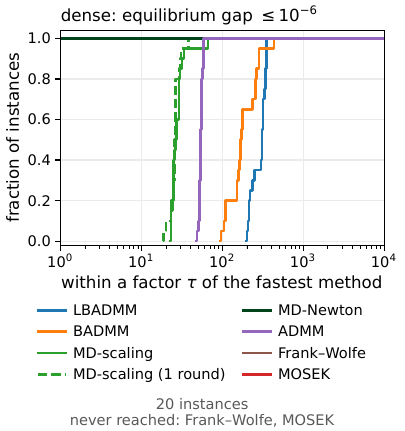}
\caption{Performance profiles for the equilibrium gap $10^{-6}$ on the sparse (top left), approval (top right) and dense (bottom) random families.}
\label{fig:profiles}
\end{figure}

\begin{figure}[ht]
\centering
\includegraphics[width=.49\textwidth]{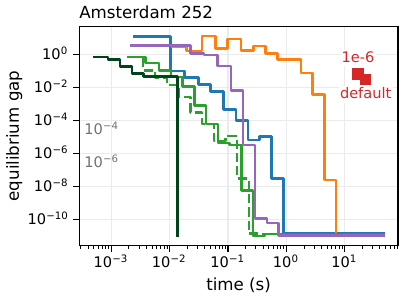}\hfill
\includegraphics[width=.49\textwidth]{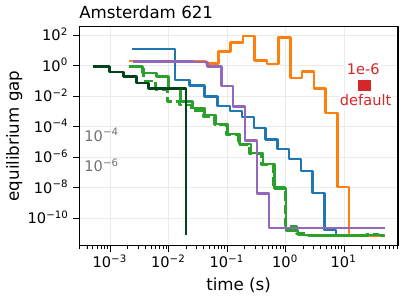}\\
\includegraphics[width=.49\textwidth]{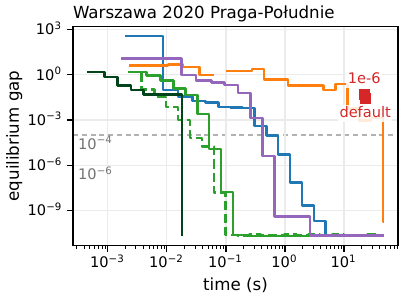}\hfill
\includegraphics[width=.49\textwidth]{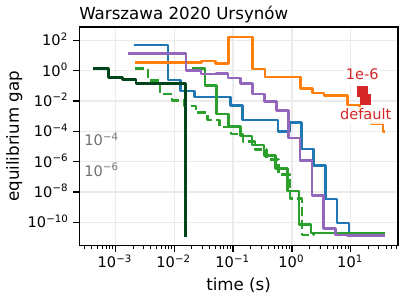}\\
\includegraphics[width=.49\textwidth]{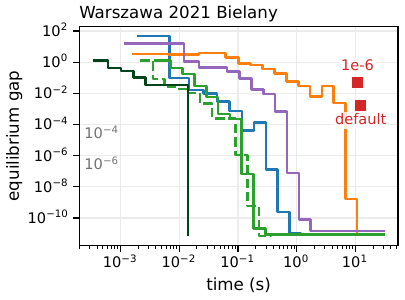}\hfill
\includegraphics[width=.49\textwidth]{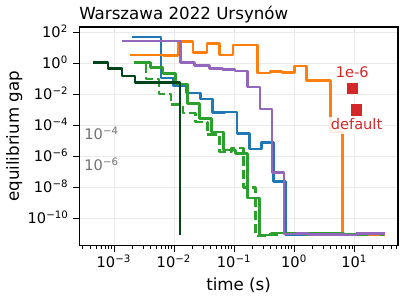}\\[4pt]
\includegraphics[width=\textwidth]{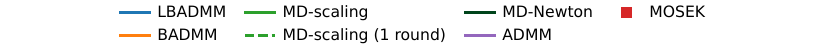}
\caption{Equilibrium gap against time on the individual elections (first part).}
\label{fig:elections_a}
\end{figure}

\begin{figure}[ht]
\centering
\includegraphics[width=.49\textwidth]{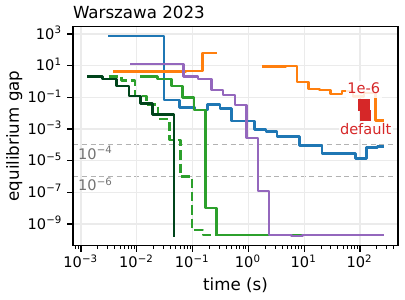}\hfill
\includegraphics[width=.49\textwidth]{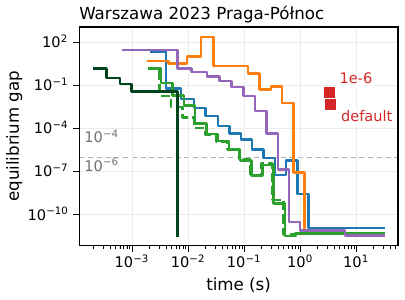}\\
\includegraphics[width=.49\textwidth]{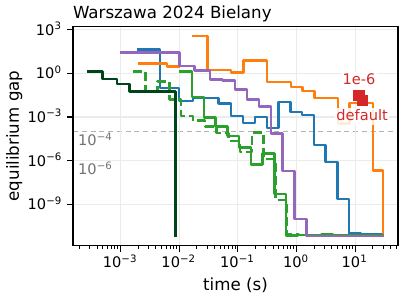}\hfill
\includegraphics[width=.49\textwidth]{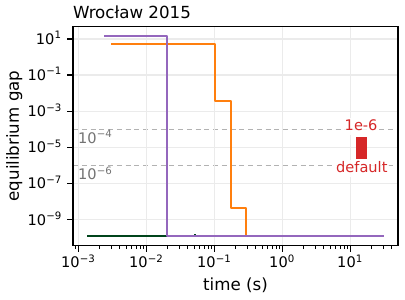}\\[4pt]
\includegraphics[width=\textwidth]{figures/real-instance-legend.pdf}
\caption{Equilibrium gap against time on the individual elections (second part).}
\label{fig:elections_b}
\end{figure}

\paragraph{Performance profiles and individual elections.} Figure~\ref{fig:profiles} shows performance profiles for the equilibrium gap $10^{-6}$, that is, for each factor $\tau$, the fraction of instances on which a method is within the factor $\tau$ of the fastest method. Figures~\ref{fig:elections_a} and \ref{fig:elections_b} show the equilibrium gap over time for each election.

\end{document}